\documentclass[a4paper,11pt]{article}
\pdfoutput=1

\usepackage[T1]{fontenc}
\usepackage[utf8]{inputenc}
\usepackage[english]{babel}
\usepackage{amsmath,amssymb,amsfonts,mathtools,amsthm}
\usepackage{latexsym}
\usepackage[mathcal]{euscript}
\usepackage{mathrsfs,bm}
\usepackage{graphicx,array,float,booktabs}
\usepackage{cancel,slashed}
\usepackage{xcolor,microtype,enumitem}
\usepackage{tikz}
\usetikzlibrary{arrows.meta}

\newif\ifusejhep
\IfFileExists{jheppub.sty}{\usejheptrue}{\usejhepfalse}
\ifusejhep
  \usepackage{jheppub}
  \let\paperabstract\abstract
  \newcommand{\printfrontmatter}{\maketitle}
\else
  \usepackage{lmodern}
  \usepackage[margin=28mm]{geometry}
  \usepackage{authblk}
  \usepackage[numbers,sort&compress]{natbib}
  \usepackage{hyperref}
  
  \newcommand{\affiliation}[2][]{\affil[#1]{\parbox[t]{0.9\linewidth}{\centering #2}}}
  \newcommand{\emailAdd}[1]{\date{\small\href{mailto:#1}{\texttt{#1}}}}
  \newcommand{\paperabstract}[1]{\def\abstracttext{#1}}
  \newcommand{\printfrontmatter}{%
    \maketitle
    \begin{abstract}\abstracttext\end{abstract}
    \clearpage\tableofcontents\clearpage}
\fi
\usepackage{cleveref}
\hypersetup{
    colorlinks=true,
    linkcolor=blue!55!black,
    citecolor=blue!55!black,
    urlcolor=blue!55!black
}

\definecolor{ink}{RGB}{26,64,100}
\definecolor{sea}{RGB}{0,108,111}
\definecolor{rust}{RGB}{154,66,33}
\numberwithin{equation}{section}
\newcommand{\dd}{\mathrm{d}}
\newcommand{\ii}{\mathrm{i}}
\newcommand{\GN}{G_{\!N}}
\newcommand{\cH}{\mathcal H}
\newcommand{\cA}{\mathcal A}
\newcommand{\cK}{\mathcal K}
\newcommand{\cD}{\mathcal D}
\newcommand{\cL}{\mathcal L}
\newcommand{\cB}{\mathcal B}
\newcommand{\cP}{\mathcal P}
\newcommand{\cQ}{\mathcal Q}
\newcommand{\R}{\mathbb R}
\newcommand{\Z}{\mathbb Z}
\newcommand{\one}{\mathbf{1}}
\newcommand{\sh}{\mathrm{sh}}
\newcommand{\cl}{\mathrm{cl}}
\newcommand{\ve}{\varepsilon}
\newcommand{\av}[1]{\left\langle #1\right\rangle}
\newcommand{\ket}[1]{\lvert #1\rangle}
\newcommand{\bra}[1]{\langle #1\rvert}
\newcommand{\ip}[2]{\langle #1,#2\rangle}
\newcommand{\norm}[1]{\lVert #1\rVert}
\DeclareMathOperator{\Tr}{Tr}
\DeclareMathOperator{\rank}{rank}
\DeclareMathOperator{\Var}{Var}
\DeclareMathOperator{\Sch}{Sch}
\DeclareMathOperator{\Diff}{Diff}
\DeclareMathOperator{\Ad}{Ad}

\newcommand{\be}{\begin{equation}}
\newcommand{\ee}{\end{equation}}
\newcommand{\bea}{\begin{eqnarray}}
\newcommand{\eea}{\end{eqnarray}}

\newcommand{\bi}{\begin{itemize}}
\newcommand{\ei}{\end{itemize}}

\title{Null Cone Quantization and the Counting of States in Three-Dimensional Gravity}
\author[a,b]{Dmitry S. Ageev}
\affiliation[a]{Department of Mathematical Methods for Quantum Technologies,
Steklov Mathematical Institute of Russian Academy of Sciences,
Gubkina str. 8, Moscow 119991, Russia}
\affiliation[b]{Institute for Theoretical and Mathematical Physics,
Lomonosov Moscow State University, 119991 Moscow, Russia}
\emailAdd{ageev@mi-ras.ru}

\paperabstract{We investigate the quantization of causal diamonds in
three-dimensional vacuum Einstein gravity with an arbitrary
cosmological constant. Following the characteristic formulation
of gravity on intersecting null hypersurfaces, we allow the
geometry of their common spacelike circle to fluctuate and
terminate the null generators on spacelike caps before the
formation of caustics. We solve the characteristic constraints,
derive the reduced symplectic form and identify the global
conditions required for the boundary data to admit a disk
filling. We then construct a quantization in a neighborhood
of the round solutions and examine whether an upper bound
on the gravitational clock suffices to restrict the number
of accessible states. We find that every nontrivial clock
sector remains infinite-dimensional, even when supplemented
by an arbitrarily small positive upper bound on the
integrated contribution of the normal connection to the
transverse constraint. We explain how this result is
compatible with the absence of local gravitational degrees
of freedom and examine its implications for the gluing
arguments underlying gravitational entropy. Finally, we
compare the resulting Lorentzian prescription with the
semiclassical density of states of the rotating BTZ black
hole and determine how the logarithmic corrections to the
entropy depend on the choice of ensemble.}

\begin{document}
\printfrontmatter

\section{Introduction}

A central question in quantum gravity is how to define the quantum
degrees of freedom associated with a finite spacetime region without
referring to a fixed background geometry. In a background-independent
description, the geometry of the region, including the clocks and
reference frames used to identify its points, must be treated
dynamically. This makes the problem of defining a Hilbert space for
a finite region inseparable from the problem of identifying its
physical boundary observables and specifying how amplitudes are
composed when neighboring regions are joined \cite{Donnelly:2016auv,Speranza:2017gxd,Chandrasekaran:2018aop,Adami:2021nnf,Sheikh-Jabbari:2022mqi,Adami:2024gdx,Freidel:2021cjp}. Null hypersurfaces
provide a particularly useful setting for this construction, since
their characteristic initial data determine the spacetime geometry
in a domain of dependence and their constraint equations encode
the evolution of geometric information along null generators \cite{Rendall:1990Characteristic,Hopfmuller:2016scf,Chandrasekaran:2018aop,Adami:2020ugu,Adami:2021nnf,Adami:2023wbe}.

The starting point of the present work is the recent
proposal of Chandrasekaran~\cite{Chandrasekaran:2026uzk} (see also \cite{Ageev20206} for higher dimensional extension) for an algebraic
quantization of gravity from the null cone, which we
generalize to three-dimensional Einstein gravity with
an arbitrary cosmological constant. A particularly
interesting feature of this proposal is that a bound
on the size of a causal diamond was argued to imply
a finite-dimensional Hilbert space in four dimensions,
whereas in two-dimensional Jackiw--Teitelboim gravity
coupled to matter the same geometric restriction admits
infinitely many orthogonal states. Three-dimensional
gravity provides a natural setting in which to investigate
the origin of this difference, as it admits nontrivial
transverse geometry despite the absence of local
gravitational radiation.

In its four-dimensional formulation, this approach
constructs an algebra of observables for a finite causal
diamond by dressing bulk observables to a reference frame
at the intersection of two null cones~\cite{Chandrasekaran:2026uzk,Hopfmuller:2016scf,Chandrasekaran:2018aop,Chandrasekaran:2019ewn}. The reduced phase space retains both
the geometric data on the corner and the radiative degrees of freedom
propagating along the null hypersurfaces. An important consequence
of the null constraints is that gravitational focusing relates the
shear of the null generators to the affine distance required to
reach a prescribed corner area. This relation plays a central role
in the quantization: it restricts the allowed radiative excitations
in a diamond of bounded size and enters the argument for the
finiteness of its Hilbert space \cite{Chandrasekaran:2026uzk}. It also provides the geometric
input for relating the Lorentzian trace to black hole entropy.

The purpose of this paper is to develop the corresponding
construction in three-dimensional Einstein gravity with
cosmological constant. Although the classical characteristic
formulation and the general strategy of quantization are closely
related to their four-dimensional counterparts, the reduced
phase space has a different structure, with important consequences
for the quantum theory. In three dimensions the transverse sections
of a null hypersurface are one-dimensional. Their null second
fundamental form is therefore entirely determined by its trace,
and the shear vanishes identically, even for an arbitrarily
distorted null congruence. Since the cosmological constant does
not contribute to null focusing, the length density along an
affinely parametrized generator varies linearly with affine
parameter \cite{Raychaudhuri:1953yv}. There is consequently no local gravitational
polarization whose focusing could provide the frequency-dependent
restriction on states found in four dimensions \cite{Deser:1983tn,Achucarro:1986uwr,Witten:1988hc}. Nevertheless,
the absence of local propagating degrees of freedom does not
eliminate the geometric degrees of freedom associated with
an embedded boundary \cite{Adami:2020ugu,Adami:2021nnf,Adami:2022ktn,Adami:2023fbm,Adami:2023wbe,Adami:2024rkr}. Understanding their role is the central
problem addressed here.

We begin with a spacelike circle $S$ at which two null
hypersurfaces intersect. Rather than requiring their generators
to converge to regular vertices, we terminate the hypersurfaces
at spacelike cuts and fill these cuts with spacelike disks.
This gives a finite region whose initial and final hypersurfaces
have disk topology and whose common boundary carries a marked
null frame. The construction provides an open family of
configurations around a round causal diamond while avoiding
the additional restrictions associated with the existence
of smooth vertices. We solve the characteristic Einstein
equations in terms of four functions on $S$: the length density
$R$, the two rescaled null expansions $A$ and $B$, and the
normal connection $W$. Their evolution determines the intrinsic
geometry of both null hypersurfaces and, through a development
into the constant-curvature model spacetime, reconstructs the
metric in a neighborhood of the common circle. The development
also makes explicit the global return conditions that distinguish
a circle bounding a disk from a noncontractible quotient cycle.

We next derive the symplectic structure of the complete initial
disk, including the contributions of its null boundary, spacelike
cap, and joints \cite{CrnkovicWitten87,Lee:1990nz,Sheikh-Jabbari:2022mqi,Adami:2023wbe,Adami:2023fbm,Adami:2024gdx,Freidel:2021cjp}. The resulting phase space separates naturally
into a canonical pair associated with the circumference and
the local normalization of the null frame, and a second sector
describing the shape of the embedded circle. The latter can be
expressed in terms of two boost-invariant functions, $J$ and
$M$, which characterize the failure of extrapolated null rays
to meet at a common vertex and the variation of their directions
around the circle. Their Poisson brackets form a centrally
extended algebra closely related to two projective
transformation algebras \cite{Adami:2020ugu,Adami:2022ktn,Witten:1987ty,Barnich:2006av,Taghiloo:2024ewx,Adami:2024rkr}. For vanishing cosmological constant
the shape sector reduces to a cotangent bundle over the
degree-one component of
$\mathrm{Diff}^+(S^1)/\mathrm{PSL}(2,\mathbb R)$ \cite{AndradeeSilva:2022iic,AndradeeSilva:2023cci,AndradeeSilva:2023okr}, while for
nonzero cosmological constant it separates into two commuting
projective sectors. The distinction between the clock and
shape contributions is essential: filling the inner boundary
with a cap cancels the corresponding interface terms without
removing the shape degrees of freedom.

The quantum theory requires a choice of admissible configurations
and a representation of their observables. We construct a
neighborhood of the round solution in which the null expansions
retain their prescribed signs, both null walls remain embedded,
and the inner cuts admit spacelike caps. The shape variables
are restricted to bounded phase-space disks whose widths
decrease exponentially with angular frequency. We then quantize
these disks using a holomorphic polarization with a positive
resolution of the admissible data. The resulting shape
observables are Toeplitz operators \cite{Berezin:1974du,Bordemann:1993zv}, and their products contain
contact terms that distinguish the measurement of a classical
product from two successive quantum insertions. This distinction
is important when imposing the nonlinear constraints and
constructing the operators that prepare gravitational states.

We use the relative action of gravitational sources to define
an algebra of observables that compares preparations made
from the same incoming state. Its inner product is fixed by
requiring agreement between the direct evaluation of the
relative amplitude and the resolution of the identity at
the intermediate cut. This construction leads to two useful
representations of the length-changing algebra: a regular
representation with a continuous length spectrum and a sharp
length representation in which the incident length is an
eigenvalue. Although the representations have the same norm
on the common algebra, their weak closures differ. In the
regular representation the observables generate the full
bounded-operator algebra on the Hilbert space, and the same
irreducibility property holds in the sharp representation.
We also construct unitary evolutions generated by suitable
boundary Hamiltonians and establish convergence of their
angular-mode approximations. The resulting framework permits
nontrivial quantum correlations between marked generators
without introducing local graviton oscillators.

We then investigate the gravitational clock and the extent
to which its constraint can restrict the number of states.
The clock is defined by comparing the loss of proper length
between the common circle and the inner cuts along generators
with the same reference labels. Its local reading is invariant
under boosts of the null frame but transforms as a density
under relabelings of the circle. Averaging this density using
the transported reference measure gives a clock operator
whose spectral projection selects causal diamonds of bounded
size. We show that this projection can have arbitrarily small
probability in a prepared state while its range remains
infinite-dimensional. More strongly, the positive quadratic
quantity obtained by integrating the transverse null constraint,
which measures the contribution of the normal connection,
does not remove this infinite multiplicity when bounded by
a positive spectral cutoff. Thus, unlike the four-dimensional
case, the null constraints do not provide a bound on the
number of states through a tower of radiative excitations.
The absence of shear is not merely the absence of a graviton
sector; it changes the mechanism by which geometric focusing
can constrain the quantum state count.

The relation to black hole entropy makes this distinction
particularly concrete \cite{Bekenstein:1973ur,Hawking:1975vcx,Wald:1993nt,Iyer:1994ys,Adami:2021kvx,Adami:2023fbm}. We analyze marginal curves, for which
one of the null expansions vanishes, and determine when
such a curve can bound a regular disk. The global return
conditions rule out a contractible marginal disk in flat
and anti-de Sitter space, while positive curvature admits
a regular disk only at a fixed circumference. Nontrivial
return becomes possible when the spatial circle represents
a quotient cycle, as in the BTZ geometry. We use this
example to relate the corner boost charge to the BTZ mass,
angular momentum, angular velocity, and surface gravity.
The Lorentzian turn then defines a candidate entropy
whenever the associated weighted Hilbert space trace exists.
In the regular capped-disk representation, however, the
trace diverges on every nonzero clock subspace. We therefore
distinguish the geometric boost contribution from the
independent question of whether a finite state count exists.

We also derive conditional consequences of a finite counting
measure and compare them with the semiclassical BTZ density
of states. The Lorentzian replica construction separates
the contribution of the gravitational corner from the
entropy associated with the multiplicity of states, while
the one-loop determinant with Brown--Henneaux boundary
conditions provides an independent calculation in the
asymptotically anti-de Sitter theory \cite{Brown:1986nw,Coussaert:1995zp,Maloney:2007ud,Giombi:2008vd}. We show explicitly
how the logarithmic terms depend on the ensemble, including
whether one fixes the thermal potentials, the mass and spin,
or the circumference. These comparisons clarify which
entropy statements follow from the null-cone construction
and which require additional assumptions about the spectrum
and its measure.

Finally, we consider the dependence of the gluing construction
on spatial topology. The inner product of different fillings
defines a Gram matrix, and its kernel determines the null
states that must be quotiented. For surfaces with nontrivial
cycles, the global holonomies of the flat model connection
supply additional data, and the symplectic form contains
pairings between these holonomies and the relative frames
along the identified edges. We derive the associated
intersection brackets and give conditions under which
connected preparations can be represented in terms of
disconnected ones. This analysis shows why gluing across
an internal circle is not, by itself, sufficient to establish
a finite-dimensional Hilbert space or a factorization
of all spatial topologies \cite{Witten:1988hc,Goldman:1986InvariantFunctions,Atiyah:1982fa}.

Taken together, these results provide a three-dimensional
realization of the null-boundary quantization program,
with a reduced phase space, a concrete algebra of observables,
and a controlled prescription for gluing finite regions.
They also identify a sharp limitation of the analogy with
four dimensions: gravitational focusing constrains the
clock but, in the absence of shear, does not suppress the
infinite family of shape states at fixed clock reading.
The distinction between local gravitational radiation,
global embedding data, and the measure used in gluing is
therefore essential to understanding the Hilbert space
and the possible entropy of a finite causal diamond.\footnote{Author used AI tools and takes responsibility for it and the manuscript you are reading.}

The paper is organized as follows. In Section~\ref{sec:class} we construct the classical phase space of intersecting null hypersurfaces, derive its symplectic structure on a filled disk, and solve the global return conditions in the three constant-curvature geometries. Section~\ref{sec:quant} develops the quantum theory, introducing the admissible configuration space, the holomorphic representation of the shape variables, the relative action algebra, and the prescriptions for unitary evolution and gluing. In Section~\ref{sec:entropy} we construct the gravitational clock and study the Hilbert space selected by a bound on its reading, establishing the consequences of the transverse constraint for state counting. We then examine marginal curves and their relation to black hole geometries in Section~\ref{sec:marginal}, derive the replica entropy and compare it with the semiclassical BTZ density of states in Section~\ref{sec:replicas}, and finally discuss the role of spatial topology, factorization and null states in Section~\ref{sec:topology}. The appendices provide the detailed derivation of the symplectic structure and canonical shape coordinates, the construction of the quantum representation and its unitary dynamics, and the one-loop calculations and convergence estimates used in the main text.

\section{The reduced phase space of intersecting null cones}
\label{sec:class}

Let $S$ be a smooth spacelike circle embedded in a
three-dimensional spacetime. At each point of $S$, there
are two independent null directions orthogonal to the
circle. We denote the corresponding future-directed null
normals by $\ell$ and $n$, with $\ell$ pointing outwards
and $n$ pointing inwards, and normalize them such that
$\ell\cdot n=-1$. Following the null geodesics generated
by $-\ell$ and $n$ gives rise to two null hypersurfaces,
$H_p$ and $H_q$, extending inwards from $S$ into its past
and future, respectively.

When $S$ is a round circle lying in a spacelike plane
in Minkowski space, the generators of each hypersurface
converge to a common vertex. Together, the two null
hypersurfaces bound a causal diamond. This configuration,
however, is rather special. A generic deformation of the
embedding of $S$, even one that preserves its intrinsic
metric, changes the relative directions of the null
generators and hence their focusing properties. Although
the generators continue to define smooth null hypersurfaces
over a finite affine distance, they no longer necessarily
converge to a single point.

\begin{figure}[t!]
\centering
\begin{tikzpicture}[x=1.02cm,y=1.02cm,>=Stealth,font=\small]
\begin{scope}[xshift=-3.6cm]
\fill[ink!4] (-2.25,0)--(-.78,1.47)--(.78,1.47)--(2.25,0)--(.78,-1.47)--(-.78,-1.47)--cycle;
\draw[densely dashed,gray] (-.78,1.47)--(0,2.25)--(.78,1.47) (-.78,-1.47)--(0,-2.25)--(.78,-1.47);
\draw[sea,very thick] (-2.25,0)--(-.78,-1.47)--(.78,-1.47)--(2.25,0);
\draw[ink,thick] (-2.25,0)--(-.78,1.47)--(.78,1.47)--(2.25,0);
\draw[sea,->,thick] (1.19,-1.06)--(1.74,-.51) node[below right] {$\ell$};
\draw[ink,->,thick] (1.74,.51)--(1.19,1.06) node[above right] {$n$};
\foreach \x in {-2.25,2.25}{\fill (\x,0) circle (1.55pt);}
\node[left] at (-2.25,0) {$S$};\node[right] at (2.25,0) {$S$};
\node at (0,0) {$\mathcal D$};
\node[above] at (0,1.46) {$\Sigma_1$};\node[below] at (0,-1.46) {$\Sigma_0$};
\node[left] at (-1.6,.85) {$H_q$};\node[left] at (-1.6,-.85) {$H_p$};
\end{scope}
\begin{scope}[xshift=3.45cm]
\fill[sea!5] (0,0) circle (1.98);
\fill[sea!15] (0,0) circle (.88);
\foreach \x in {0,20,...,340}{\draw[sea!54,thin] (\x:.88)--(\x:1.98);}
\draw[sea,very thick] (0,0) circle (1.98);
\draw[sea,thick] (0,0) circle (.88);
\draw[rust,thick,->] (36:.88)--(36:1.97) node[above right] {$v=1$};
\node at (0,0) {$\Sigma_0$};\node at (253:1.4) {$H_p$};
\draw[thin] (125:.9)--(125:2.16) node[above left] {$C_0$};
\node[right] at (1.98,0) {$S$};
\node[below] at (0,-2.02) {$\Sigma_0\cup H_p$};
\end{scope}
\end{tikzpicture}
\caption{Left: a meridional section of the capped region
$\mathcal D$. The null hypersurfaces $H_p$ and $H_q$
intersect at the spacelike circle $S$ and terminate at
the spacelike caps $\Sigma_0$ and $\Sigma_1$, respectively.
The dashed lines indicate their continuation to common
vertices in the round Minkowski configuration.
Right: the initial hypersurface $\Sigma_0\cup H_p$,
viewed along the time direction. The null annulus $H_p$
is filled at its inner boundary $C_0$ by the spacelike
disk $\Sigma_0$. The variable $v$ measures the ratio
of the local length density of a cut to that of $S$,
so that $v=1$ at the outer boundary. The contributions
of the annulus and the cap to the symplectic form at
their common boundary $C_0$ carry opposite orientations.}
\label{fig:diamond}
\end{figure}
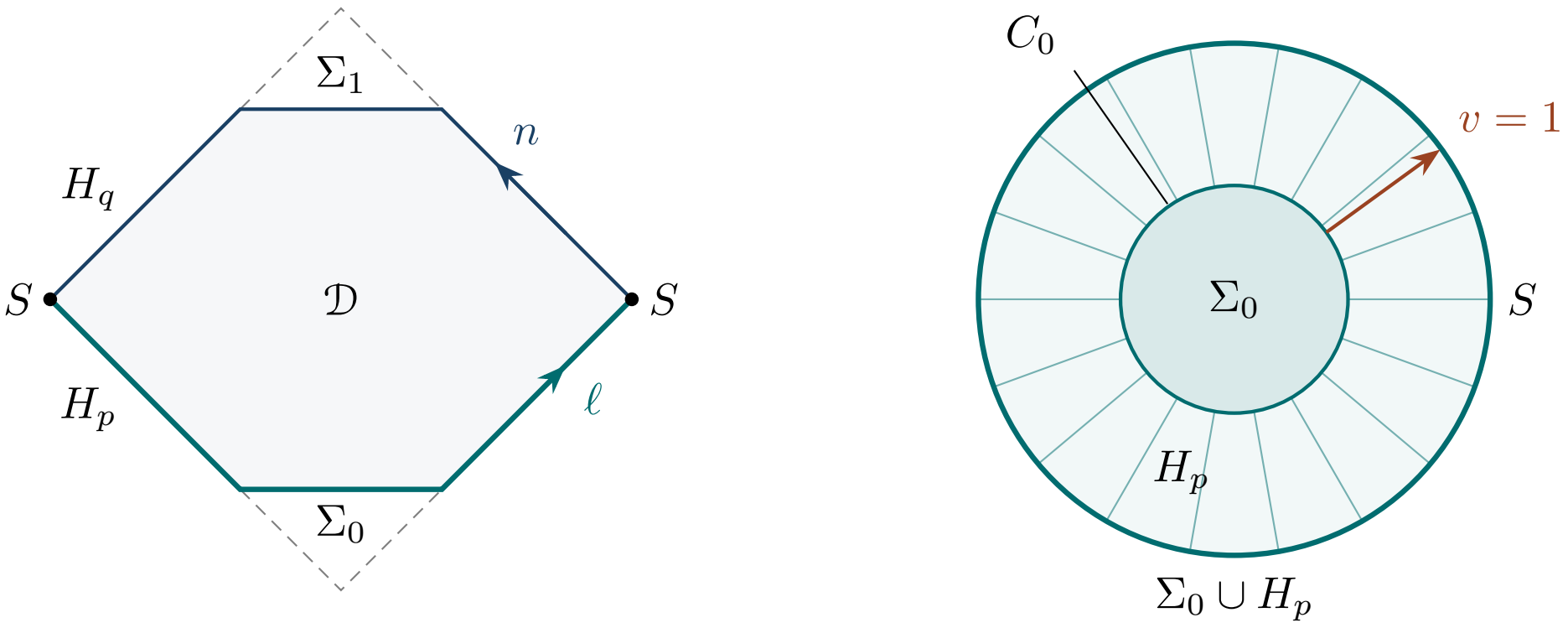

Rather than requiring the existence of regular vertices,
we therefore work with truncated null hypersurfaces.
We terminate $H_p$ and $H_q$ at spacelike cuts $C_0$ and
$C_1$, respectively, chosen before the formation of
caustics. We then fill each cut with a spacelike disk
$\Sigma_i$, with $\partial\Sigma_i=C_i$. The resulting
spacetime region $\mathcal D$, illustrated in
Figure~\ref{fig:diamond}, is bounded by the two null
hypersurfaces and their spacelike caps. In particular,
the unions $\Sigma_0\cup H_p$ and $\Sigma_1\cup H_q$
define initial and final hypersurfaces of disk topology,
both having $S$ as their boundary. This construction
allows us to consider an open family of configurations
around the round causal diamond without imposing the
additional geometric restrictions associated with the
existence of smooth vertices.

To describe the gravitational phase space associated with
this region, we follow the characteristic construction
of Chandrasekaran~\cite{Chandrasekaran:2026uzk,Rendall:1990Characteristic,Adami:2021nnf,Adami:2023wbe}. In addition to the intrinsic
geometric data on a null hypersurface, we retain a labeling
of its generators and a choice of normal frame at its
exposed boundaries. Here, by an exposed boundary we mean
a cut that is treated as an independent boundary of the
system, rather than as an interface between two pieces
of a larger hypersurface \cite{Adami:2020ugu,Adami:2021nnf,Adami:2023wbe,Adami:2022ktn,Adami:2023fbm}.

The distinction is important because boundary data that
are independent when two regions are considered separately
are no longer independent once the regions are joined.
In the present construction, for example, the data on
the inner boundary of $H_p$ must be matched to those on
the boundary of $\Sigma_0$. Once this matching is performed,
$C_0$ becomes an internal interface of the complete initial
hypersurface $\Sigma_0\cup H_p$, and the corresponding
corner contributions to the symplectic form cancel.
The circle $S$, on the other hand, remains an external
boundary of the initial hypersurface.

This distinction acquires particular significance in
three spacetime dimensions. Since the transverse sections
of a null hypersurface are one-dimensional, their intrinsic
geometry is entirely determined by a length element.
There is no independent conformal geometry and,
consequently, no shear degrees of freedom of the kind
that encode gravitational radiation in higher dimensions \cite{Raychaudhuri:1953yv,Hopfmuller:2016scf,Adami:2023wbe}.
Nevertheless, the intrinsic metric of a spacelike circle
does not determine its extrinsic geometry: circles with
the same induced metric can have inequivalent embeddings
and give rise to geometrically distinct null hypersurfaces.

The question, then, is which of these extrinsic geometric
data survive the gravitational constraints and the
subsequent symplectic reduction. Answering this question
requires considering the complete initial hypersurface,
including its spacelike cap, rather than counting the
characteristic data on the two null hypersurfaces
independently. As we shall see, the resulting reduced
phase space retains a nontrivial sector associated with
the shape of the embedded circle, even when its intrinsic
metric is held fixed.

We begin by identifying the geometric data on $S$ and
determining how the Einstein equations propagate these
data along the null generators. We then construct the
symplectic form on the filled disk and impose the global
conditions associated with its topology.

\subsection{The null constraints and the metric}
\label{sec:null}

We begin by recalling the equations of three-dimensional
Einstein gravity in the first-order formulation. This
formulation is particularly convenient for our purposes,
as it makes explicit both the absence of local propagating
gravitational degrees of freedom and the origin of the
boundary contributions to the symplectic structure.

The fundamental variables are the triad one-form $e^I$
and the Lorentz connection one-form $\omega^{IJ}$.
We assume that the triad is invertible, so that it defines
a nondegenerate spacetime metric
\begin{equation}
    g_{ab}=\eta_{IJ}e^I_a e^J_b,
    \qquad
    \eta_{IJ}=\operatorname{diag}(-1,1,1).
\end{equation}
Capital Latin indices refer to the internal Lorentz space,
whose orientation is fixed by $\epsilon_{012}=1$.
The curvature of the Lorentz connection is
\begin{equation}
    F^{IJ}
    =\dd\omega^{IJ}
     +\omega^I{}_K\wedge\omega^{KJ}.
\end{equation}
Writing $c=(8\pi\GN)^{-1}$, where $\GN$ is Newton's
constant, the bulk action with cosmological constant
$\Lambda$ and its associated symplectic potential
two-form are
\begin{equation}
    I_{\rm bulk}
    =\frac c2\int_{\cD}\epsilon_{IJK}\,e^I\wedge
    \left(F^{JK}-\frac{\Lambda}{3}e^J\wedge e^K\right),
    \qquad
    \theta_{\rm P}
    =-\frac c2\epsilon_{IJK}\,e^I\wedge
    \delta\omega^{JK}.
    \label{eq:pal}
\end{equation}
Here $\delta$ denotes the exterior derivative on field
space. The symplectic potential arises from the total
derivative in the variation of the bulk action. Its
minus sign follows from integrating by parts the term
containing $D\delta\omega^{IJ}$, where $D$ denotes the
Lorentz-covariant exterior derivative \cite{CrnkovicWitten87,Lee:1990nz,Iyer:1994ys}.

An important simplification of the first-order
formulation in three dimensions is that the momentum
conjugate to the spatial connection is linear in the
triad. Indeed, the internal duality map between $e^I$
and $\epsilon_{IJK}e^K$ is invertible. Consequently,
unlike in the corresponding four-dimensional
formulation, there is no need to impose additional
simplicity constraints relating the momentum variables
to the triad.

Independent variation of the connection and the triad
gives, respectively, the torsion-free condition and
the curvature equation,
\begin{equation}
    De^I=0,
    \qquad
    F^{IJ}=\Lambda e^I\wedge e^J,
    \qquad
    R_{abcd}
    =\Lambda(g_{ac}g_{bd}-g_{ad}g_{bc}).
    \label{eq:spaceform}
\end{equation}
The first equation determines the connection uniquely
in terms of the invertible triad, while the second,
expressed in metric variables by the third equation,
implies that the spacetime has constant sectional
curvature $\Lambda$. Thus every vacuum solution is
locally isometric to Minkowski, de Sitter, or anti-de
Sitter space, depending on the sign of $\Lambda$.

The absence of local gravitational degrees of freedom
can also be understood directly from the canonical
constraint structure. On a two-dimensional spatial
hypersurface, the spatial triad and Lorentz connection
carry six independent components each, giving a total
of twelve phase space components per spatial point.
The spatial restrictions of the torsion and curvature
equations provide six first-class constraints. Each
first-class constraint removes one phase space
component through the constraint itself and another
through the associated gauge transformation. The
resulting count therefore leaves no local physical
degrees of freedom in the interior \cite{Deser:1983tn,Achucarro:1986uwr,Witten:1988hc}.

This counting, however, does not determine the phase
space of a region with boundary. In the presence of
a boundary, transformations that would ordinarily be
regarded as pure gauge can acquire nonvanishing surface
charges and act nontrivially on the boundary data \cite{Lee:1990nz,Wald:1999wa,Donnelly:2016auv,Speranza:2017gxd,Adami:2020ugu,Adami:2021nnf,Adami:2022ktn,Adami:2023wbe,Adami:2023fbm,Freidel:2021cjp,Speranza:2022lxr}.
Determining which transformations remain gauge and
which generate physical motions therefore requires
keeping track of the surface contributions to the
symplectic structure.

For the capped region introduced above, this requires
a consistent treatment of the null hypersurfaces,
the spacelike caps, and the joints at which they meet.
The corresponding variational principle and boundary
terms are derived in Appendix~\ref{app:A} \cite{Gibbons:1976ue,Lehner:2016vdi,Jubb:2016qzt,Hayward:1993my,Parattu:2015gga,Chandrasekaran:2021hxc,Sheikh-Jabbari:2022mqi,Adami:2024gdx,Harlow:2019yfa}.

We now turn to the characteristic formulation of the
Einstein equations. The natural starting point is the
circle $S$ at which the two null hypersurfaces meet.
We first identify the geometric data carried by $S$
and then show how the null constraint equations
determine the geometry of successive cuts of $H_p$
and $H_q$ in terms of these data.

The two null hypersurfaces $H_p$ and $H_q$ meet along
the spacelike circle $S$. To determine the geometry of either
hypersurface, we begin by asking how the separation between
neighbouring generators changes as we move away from $S$.
The initial separation is fixed by the intrinsic metric of
the circle, and its initial rate of change is fixed by the
expansion of the corresponding family of null geodesics.

\paragraph{Geometric data on the circle.}

We begin by identifying the geometric data on the common
boundary $S$ of the two null hypersurfaces $H_p$ and $H_q$.
In four spacetime dimensions, the intrinsic geometry of
a spacelike cut of a null hypersurface is described by
its area element together with its conformal metric.
The variation of these quantities along the null generators
determines the expansion and the shear of the corresponding
congruence. In three spacetime dimensions, however, the cuts
are one-dimensional, so that their intrinsic metric is
completely specified by the length element, and the
trace-free part of its variation vanishes identically.
The expansion therefore contains all the information about
the local change in the intrinsic geometry of a cut along
either of its null normals.

To describe the intrinsic geometry of $S$, we introduce
a periodic coordinate $y$, with $y\sim y+2\pi$, which
will subsequently serve to label the null generators
of both hypersurfaces. In this coordinate, the induced
metric on $S$ takes the form
\begin{equation}
 \dd s_S^2=R^2(y)\,\dd y^2,
\end{equation}
where $R(y)>0$ is the proper length per unit coordinate
interval. The proper distance between two neighbouring
points labelled by $y$ and $y+\dd y$ is consequently
$R(y)\,\dd y$, and the total circumference of the circle
is given by
\begin{equation}
 L=\int_0^{2\pi}R(y)\,\dd y .
\end{equation}
Throughout the following discussion, we use the
abbreviation
\[
 \oint f\equiv\int_0^{2\pi}f(y)\,\dd y
\]
for integration over a complete period of the coordinate
$y$. Although the length density $R(y)$ depends on the
choice of parametrization of the circle, the length
element $R(y)\,\dd y$ and its integral $L$ are independent
of this choice.

In addition to the intrinsic metric, we must specify how
the circle is embedded in the ambient spacetime and how
the two families of null generators meet along it.
For this purpose, we introduce a null frame
$(\ell,n,m)$ adapted to $S$, where
\[
 m=\frac{1}{R}\,\frac{\partial}{\partial y}
\]
is the unit spacelike tangent oriented in the direction
of increasing $y$. The two remaining frame vectors
$\ell$ and $n$ are future-directed null normals to $S$,
chosen to be tangent to the generators of $H_p$ and
$H_q$, respectively. With the time orientations adopted
above, $\ell$ is directed outwards and $n$ inwards.
Denoting the spacetime inner product by a dot, we fix
their relative normalization by requiring
$\ell\cdot n=-1$, so that the inner products of the
adapted frame are
\begin{equation}
 \begin{aligned}
 \ell\cdot\ell&=n\cdot n=0,
 &\qquad \ell\cdot n&=-1,\\
 m\cdot\ell&=m\cdot n=0,
 &\qquad m\cdot m&=1 .
 \end{aligned}
\end{equation}

The extrinsic geometry of $S$ can now be described in
terms of the variation of this frame as we move along
the circle. Let $\nabla$ denote the Levi-Civita connection
of the spacetime metric, and let $\nabla_m$ denote
covariant differentiation along the unit tangent $m$.
The null expansions associated with the two families
of generators are defined by
\begin{equation}
 \Theta_\ell=m\cdot\nabla_m\ell,
 \qquad
 \Theta_n=m\cdot\nabla_m n .
\end{equation}
These expressions are the one-dimensional counterparts
of the traces of the null second fundamental forms
associated with the two null normals.

To understand their geometric meaning, consider a family
of neighbouring cuts obtained by displacing the points
of $S$ along the null geodesics with initial tangent
$\ell$. Let $u$ be an affine parameter along these
geodesics, with $u=0$ at $S$, and let $r(u,y)\,\dd y$
be the length element on the displaced cut, where the
label $y$ is held fixed along each generator. The
expansion $\Theta_\ell$ measures the fractional rate
at which the proper separation between neighbouring
generators changes at $S$,
\begin{equation}
 \Theta_\ell(y)
 =\left.\frac{1}{r(u,y)}
       \frac{\partial r(u,y)}{\partial u}
   \right|_{u=0},
 \qquad r(0,y)=R(y).
\end{equation}
An analogous interpretation holds for $\Theta_n$ upon
displacing the circle along the other family of null
generators. It is therefore convenient to introduce
the quantities
\begin{equation}
 A(y)=R(y)\Theta_\ell(y),
 \qquad
 B(y)=R(y)\Theta_n(y),
\end{equation}
which give the initial rates of change of the length
density along the generators of $H_p$ and $H_q$,
respectively.

While the two expansions determine how the length
element changes under displacements normal to the
circle, we must also keep track of how the null
normals themselves vary from one generator to the
next. At each point of $S$, the vectors $\ell$ and $n$
span a two-dimensional Lorentzian plane orthogonal
to the tangent $m$. The collection of these planes
along the circle defines the normal bundle of $S$.
The spacetime Levi-Civita connection induces a
connection on this bundle by projecting the covariant
derivative of a normal vector back onto the normal
plane.

To express this connection in the chosen null frame,
we write $\nabla_y\equiv\nabla_{\partial_y}$ for
covariant differentiation along the coordinate
tangent $\partial_y=Rm$. Differentiating the null
condition $\ell\cdot\ell=0$ along the circle gives
\[
 \ell\cdot\nabla_y\ell=0,
\]
which implies that $\nabla_y\ell$ can have components
only along $\ell$ and $m$. Its tangential component
is already determined by the expansion,
\[
 m\cdot\nabla_y\ell=R\Theta_\ell=A,
\]
whereas its component along $\ell$ is determined
by the function
\begin{equation}
 W(y)=-n\cdot\nabla_y\ell .
\end{equation}
The one-form $W(y)\,\dd y$ is the connection one-form
of the normal bundle in the chosen null frame.
It describes the infinitesimal Lorentz boost relating
the normal frames at neighbouring points of the
circle under parallel transport in the normal bundle.

The remaining derivatives of the frame vectors follow
by differentiating their mutual inner products.
Collecting the resulting expressions, we obtain the
frame equations along $S$,
\begin{equation}
 \begin{aligned}
 \nabla_y\ell&=W\ell+Am,\\
 \nabla_y n&=-Wn+Bm,\\
 \nabla_y m&=B\ell+An .
 \end{aligned}
 \label{eq:frame}
\end{equation}
Together with the intrinsic length density $R$, the
three functions $A$, $B$ and $W$ thus specify the
local geometry of the circle and the variation of
its adapted frame in the ambient spacetime.

There remains, however, a freedom in the choice of
the null frame at each point of $S$. The normalization
$\ell\cdot n=-1$ fixes the product of the scales of
the two null normals while allowing them to be
rescaled by reciprocal positive factors. Such a
rescaling corresponds to a local Lorentz boost in
the normal plane, parametrized by a smooth periodic
function $\sigma(y)$, which we refer to as the
boost rapidity. Under this transformation,
\begin{equation}
 \ell\longmapsto e^{\sigma(y)}\ell,
 \qquad
 n\longmapsto e^{-\sigma(y)}n,
 \qquad
 m\longmapsto m .
\end{equation}
It follows directly from \eqref{eq:frame} that the
geometric data transform according to
\begin{equation}
 \begin{aligned}
 R&\longmapsto R,\\
 A&\longmapsto e^\sigma A,\\
 B&\longmapsto e^{-\sigma}B,\\
 W&\longmapsto W+\sigma',
 \end{aligned}
\end{equation}
where a prime denotes differentiation with respect
to $y$. The transformation of $A$ and $B$ reflects
the dependence of the null expansions on the
normalization of the generators, while the
inhomogeneous term in the transformation of $W$
is characteristic of a connection under a local
change of frame.

Having identified the geometric data on the common
circle and their dependence on the choice of null
frame, we can now determine how these data propagate
away from $S$. We first consider the generators of
$H_p$, along which the null constraint equations
determine the evolution of the length density,
the normal connection and the transverse expansion.
The corresponding equations on $H_q$ will then
follow by interchanging the roles of the two null
normals.

\paragraph{Transport along the generators.}

We now consider how the geometric data specified on $S$
determine the geometry of successive cuts of the null
hypersurface $H_p$. For this purpose, we extend the
coordinate $y$ away from $S$ by assigning to each null
generator the value of $y$ at which it intersects the
circle and keeping this value fixed along the generator.
Points on neighbouring cuts can then be identified by
following the same family of null geodesics, allowing us
to compare their intrinsic geometries.

Along each generator, we introduce an affine parameter
$u$ that vanishes at $S$ and increases towards the future.
The choice of the null normal $\ell$ on $S$ fixes the
normalization of this parameter through the condition
\[
 \left.\frac{\partial}{\partial u}\right|_{S}=\ell .
\]
We extend $\ell$ over the entire hypersurface $H_p$ by
identifying it with the tangent to the affinely
parametrized null generators, so that
\begin{equation}
 \ell=\frac{\partial}{\partial u},
 \qquad
 \nabla_\ell\ell=0 .
\end{equation}
Since $H_p$ extends from the common circle into its past,
the affine parameter takes negative values in the
interior of $H_p$ and approaches zero as we move towards
$S$ along the future-directed generators.

The pair $(u,y)$ provides a system of coordinates on
$H_p$ for as long as the generators remain regular and
do not intersect. Each surface of constant $u$ defines
a spacelike cut of $H_p$, whose induced metric we write
as
\begin{equation}
 \dd s^2\big|_{u=\mathrm{const.}}
 =r^2(u,y)\,\dd y^2,
 \qquad r(0,y)=R(y).
\end{equation}
The function $r(u,y)$ measures the proper separation
per unit coordinate interval between neighbouring
generators on the cut at affine parameter $u$.
Determining this function is therefore equivalent to
determining the evolution of the intrinsic geometry
of the cuts along $H_p$.

To describe their extrinsic geometry, we extend the
null frame introduced on $S$ to a frame adapted to
each of these cuts. The unit tangent in the direction
of increasing $y$ is given by
\[
 m=\frac{1}{r}\frac{\partial}{\partial y},
\]
while the future-directed null vector $n$ is uniquely
determined by requiring that it be orthogonal to the
cut and satisfy $\ell\cdot n=-1$. Although $\ell$ is
parallel transported along the generators, the vectors
$m$ and $n$ must in general vary along them in order
to remain adapted to the successive cuts.

We can now associate with every cut the same geometric
quantities that were introduced on the common circle.
Denoting the two null expansions and the normal
connection evaluated on the cut at $u$ by
$\Theta_\ell(u,y)$, $\Theta_n(u,y)$ and $W(u,y)$,
respectively, we define
\begin{equation}
 \begin{aligned}
 A(u,y)&=r(u,y)\Theta_\ell(u,y),\\
 B(u,y)&=r(u,y)\Theta_n(u,y),\\
 W(u,y)&=-n\cdot\nabla_y\ell .
 \end{aligned}
\end{equation}
To simplify the notation, we shall suppress the
dependence on the generator label $y$ whenever no
ambiguity arises, writing $A(u)$, $B(u)$ and $W(u)$
for the quantities evaluated on a general cut, while
reserving $A$, $B$ and $W$ for their initial values
on $S$. With this convention, the frame equations
\eqref{eq:frame} hold on every cut of $H_p$, with
the corresponding coefficients evaluated at $u$.

The evolution of the adapted frame along the
generators follows from the relation between the
coordinate vectors $\partial_u$ and $\partial_y$.
Since the label $y$ is transported along the null
generators, these vector fields commute,
\[
 [\partial_u,\partial_y]=0 .
\]
The absence of torsion then implies that the covariant
derivative of the separation vector $\partial_y$ along
a generator coincides with the variation of the
generator tangent $\ell$ across neighbouring generators.
Writing $\nabla_u\equiv\nabla_{\partial_u}$ and using
$\partial_y=rm$, we obtain
\begin{equation}
 \nabla_u(rm)=\nabla_y\ell .
\end{equation}
Substituting the first of the frame equations
\eqref{eq:frame} and expanding the derivative on the
left-hand side gives
\begin{equation}
 \frac{\partial r}{\partial u}\,m+r\nabla_u m
 =W(u)\ell+A(u)m .
\end{equation}
Since $m$ has unit norm, its covariant derivative
$\nabla_u m$ is orthogonal to $m$. Taking the inner
product of this equation with $m$ therefore gives
\[
 \frac{\partial r}{\partial u}=A(u),
\]
in agreement with the interpretation of the null
expansion as the fractional rate of change of the
length element. The remaining component determines
the variation of the unit tangent along the generators,
\[
 \nabla_u m=\frac{W(u)}{r}\ell .
\]

The transport equation for the transverse null normal
$n$ follows from the requirement that the inner products
of the adapted frame be preserved along each generator.
Differentiating $n\cdot n=0$ and $\ell\cdot n=-1$ with
respect to $u$, and using the affine geodesic equation
$\nabla_u\ell=0$, we find that $\nabla_u n$ is
orthogonal to both null normals and must therefore
be proportional to $m$. The coefficient of
proportionality is fixed by differentiating the
orthogonality condition $n\cdot m=0$, which gives
\[
 m\cdot\nabla_u n
 =-n\cdot\nabla_u m
 =\frac{W(u)}{r}.
\]
Collecting these results, we arrive at the transport
equations along the generators of $H_p$,
\begin{equation}
 \begin{aligned}
 \partial_u r&=A(u),\\
 \nabla_u\ell&=0,\\
 \nabla_u m&=\frac{W(u)}{r}\ell,\\
 \nabla_u n&=\frac{W(u)}{r}m .
 \end{aligned}
 \label{eq:transport}
\end{equation}
These equations exhibit the two distinct roles played
by the expansion and the normal connection. While the
expansion determines the change in the proper separation
between neighbouring generators, the normal connection
determines how the frame adapted to the cuts evolves
relative to a frame that is parallel transported along
the generators.

\paragraph{The null constraint equations.}

The relations obtained so far follow from the
geometric properties of a null hypersurface, the
choice of affine parametrization and the absence of
torsion. To determine how the quantities $A(u)$,
$B(u)$ and $W(u)$ themselves evolve along the
generators, we must now make use of the Einstein
equations.

The adapted frame satisfies two sets of differential
equations on $H_p$. The frame equations
\eqref{eq:frame} determine its variation along each
spacelike cut, whereas the transport equations
\eqref{eq:transport} determine its variation along
the null generators. Since both sets of equations
describe the same frame on $H_p$, their compatibility
is governed by the spacetime curvature. This provides
a convenient way of obtaining the characteristic
constraint equations directly in terms of the
geometric quantities introduced above.

In three spacetime dimensions, the vacuum Einstein
equations with cosmological constant $\Lambda$ imply
\begin{equation}
 R_{ab}=2\Lambda g_{ab},
\end{equation}
where $R_{ab}$ is the Ricci tensor of the spacetime
metric $g_{ab}$. Since the Riemann tensor in three
dimensions is completely determined by the Ricci
tensor, the spacetime has constant sectional curvature
$\Lambda$, and its Riemann tensor takes the form
\begin{equation}
 R_{abcd}
 =\Lambda\left(g_{ac}g_{bd}-g_{ad}g_{bc}\right).
\end{equation}
Consequently, for any spacetime vector field $V$
defined along $H_p$, the commutator of covariant
derivatives in the two coordinate directions is
given by
\begin{equation}
 \begin{aligned}
 [\nabla_u,\nabla_y]V
 &\equiv\nabla_u\nabla_y V-\nabla_y\nabla_u V\\
 &=\Lambda r\bigl[
      (m\cdot V)\ell-(\ell\cdot V)m
    \bigr],
 \end{aligned}
\end{equation}
where we have used $\partial_u=\ell$ and
$\partial_y=rm$. In particular, applying this identity
to the two null normals gives
\begin{equation}
 \begin{aligned}
 [\nabla_u,\nabla_y]\ell&=0,\\
 [\nabla_u,\nabla_y]n&=\Lambda r m .
 \end{aligned}
 \label{eq:null-curvature}
\end{equation}

We first consider the curvature identity involving
$\ell$, which determines the evolution of the length
density and the normal connection. Since $\ell$ is
parallel transported along the generators, the second
term in the commutator vanishes, and the frame and
transport equations give
\begin{equation}
 \begin{aligned}
 [\nabla_u,\nabla_y]\ell
 &=\nabla_u\bigl(W(u)\ell+A(u)m\bigr)\\
 &=\left(\partial_u W(u)
        +\frac{A(u)W(u)}{r}\right)\ell
   +\partial_u A(u)\,m .
 \end{aligned}
\end{equation}
The linear independence of $\ell$ and $m$ requires
both coefficients to vanish separately. Using
$A(u)=\partial_u r$, we obtain
\begin{equation}
 \partial_u^2r=0,
 \qquad
 \partial_u\bigl(rW(u)\bigr)=0 .
\end{equation}
The first equation determines the intrinsic geometry
of successive cuts, while the second determines the
evolution of the connection on their normal bundles.

The remaining constraint governs the expansion along
the transverse null normal $n$. This information is
needed to determine how the geometry changes when
we leave $H_p$ along the other family of null
geodesics. Evaluating the second curvature identity
in \eqref{eq:null-curvature}, we find
\begin{equation}
 \begin{aligned}
 [\nabla_u,\nabla_y]n
 ={}&-\left(\partial_u W(u)
       +\frac{A(u)W(u)}{r}\right)n\\
 &+\left[
       \partial_u B(u)
       -\partial_y\!\left(\frac{W(u)}{r}\right)
       -\frac{W(u)^2}{r}
   \right]m .
 \end{aligned}
\end{equation}
The component along $n$ vanishes by virtue of the
constraint on the normal connection obtained above,
while the component along $m$ yields an independent
equation for $B(u)$. We thus arrive at the complete
set of null constraint equations on $H_p$,
\begin{equation}
 \begin{aligned}
 \partial_u^2 r&=0,\\
 \partial_u\bigl(rW(u)\bigr)&=0,\\
 \partial_u B(u)
 &=\Lambda r
   +\partial_y\!\left(\frac{W(u)}{r}\right)
   +\frac{W(u)^2}{r}.
 \end{aligned}
 \label{eq:null}
\end{equation}

The geometric content of the first of these equations
can also be understood directly from the Raychaudhuri
equation. On a spacelike cut of a null hypersurface,
the null second fundamental form measures the variation
of the induced metric along the generators. In the
present case, the cut is one-dimensional and its null
second fundamental form has only one independent
component,
\begin{equation}
 K^{(\ell)}_{yy}
 =\frac{1}{2}\partial_u\bigl(r^2\bigr)
 =r\,\partial_u r .
\end{equation}
Taking the trace with respect to the induced metric
gives the expansion
\begin{equation}
 \Theta_\ell(u,y)
 =\frac{1}{r^2}K^{(\ell)}_{yy}
 =\frac{\partial_u r}{r}.
\end{equation}
Since the second fundamental form is entirely
determined by its trace, its trace-free part, which
defines the shear of the null congruence, vanishes
identically. Furthermore, the vacuum Einstein
equations imply that
\[
 R_{ab}\ell^a\ell^b
 =2\Lambda g_{ab}\ell^a\ell^b=0,
\]
so the cosmological constant makes no direct
contribution to the focusing of the null generators.
The Raychaudhuri equation for an affinely parametrized
null congruence therefore reduces to
\begin{equation}
 \partial_u\Theta_\ell=-\Theta_\ell^2,
\end{equation}
which, upon substituting
$\Theta_\ell=\partial_u r/r$, is precisely the first
equation in \eqref{eq:null} \cite{Raychaudhuri:1953yv}.

The linear dependence of the length density on affine
parameter is thus a consequence of the dimensionality
of the transverse geometry and the vacuum Einstein
equations. In particular, it holds for an arbitrarily
distorted initial circle, without imposing rotational
symmetry or requiring the expansion to be constant
from one generator to the next.

\paragraph{Integration of the null constraints.}

The constraint equations \eqref{eq:null} admit a
natural order of integration. Once the intrinsic
geometry of the cuts has been determined from the
first equation, the second fixes the normal connection
along each generator. These two quantities then
provide the source for the evolution of the transverse
expansion through the third equation. The entire
system can consequently be integrated in terms of
the geometric data specified on the common circle.

We begin with the initial conditions
\begin{equation}
 \begin{aligned}
 r(0,y)&=R(y),&
 \qquad \partial_u r(0,y)&=A(y),\\
 W(0,y)&=W(y),&
 \qquad B(0,y)&=B(y).
 \end{aligned}
\end{equation}
Integrating the first two equations in
\eqref{eq:null} along each generator gives
\begin{equation}
 r(u,y)=R(y)+uA(y),
 \qquad
 W(u,y)=\frac{R(y)W(y)}{R(y)+uA(y)} .
\end{equation}
The rate of change of the length density is therefore
constant along each generator, while the normal
connection varies inversely with the length density.
Both statements hold throughout the portion of the
null hypersurface on which $r$ remains positive and
the adapted coordinates remain regular.

To integrate the remaining constraint, it is useful
to introduce a quantity that measures the accumulated
change of the unit tangent to the cuts as we move
along a generator. Recalling from \eqref{eq:transport}
that $\nabla_u m=(W(u)/r)\ell$ and that $\ell$ is
parallel transported, we define
\begin{equation}
 k(u,y)=\int_0^u
        \frac{W(s,y)}{r(s,y)}\,\dd s ,
 \label{eq:k}
\end{equation}
where $s$ denotes the affine parameter along the
same generator. The geometric meaning of this
quantity follows from the identity
\begin{equation}
 \nabla_u\bigl(m-k\ell\bigr)=0 .
\end{equation}
Thus $m-k\ell$ is the parallel transport of the
initial unit tangent on $S$, and $k\ell$ measures
the difference between this transported vector and
the unit tangent adapted to the cut at $u$.

Using the solutions for the length density and the
normal connection, the integral in \eqref{eq:k}
can be evaluated explicitly,
\begin{equation}
 k(u,y)
 =\int_0^u\frac{RW}{(R+sA)^2}\,\dd s
 =\frac{uW}{R+uA}
 =\frac{uW}{r}.
\end{equation}
Two useful identities follow immediately from this
expression,
\begin{equation}
 \partial_u k=\frac{W(u)}{r},
 \qquad
 W(u)=W-Ak .
\end{equation}
The first allows us to express the derivative of
the normal connection along the cut as a derivative
with respect to the affine parameter,
\[
 \partial_y\!\left(\frac{W(u)}{r}\right)
 =\partial_u k',
\]
where the prime denotes differentiation with respect
to $y$ at fixed $u$. The second identity allows us
to treat the quadratic term in the same manner,
\[
 \frac{W(u)^2}{r}
 =(W-Ak)\partial_u k
 =\partial_u\!\left(Wk-\frac{1}{2}Ak^2\right),
\]
where we have used the fact that $A$ and $W$ are
evaluated on $S$ and are therefore independent
of $u$.

The constraint governing the transverse expansion
can consequently be written in the form
\begin{equation}
 \partial_u B(u)
 =\Lambda(R+uA)
 +\partial_u\!\left(
      k'+Wk-\frac{1}{2}Ak^2
   \right).
\end{equation}
Integrating from the common circle to the cut at
affine parameter $u$, and using $k(0,y)=0$, we
obtain the complete solution of the null constraints
on $H_p$,
\begin{equation}
 \begin{aligned}
 r&=R+uA,\\
 W(u)&=\frac{RW}{r},\\
 B(u)&=B+\Lambda\left(uR+\frac{1}{2}u^2A\right)
       +k'+Wk-\frac{1}{2}Ak^2,
 \qquad k=\frac{uW}{r}.
 \end{aligned}
 \label{eq:sol}
\end{equation}
The expression for $B(u)$ makes explicit the distinct
contributions of the spacetime curvature and the
normal connection to the evolution of the transverse
expansion. Although the cosmological constant drops
out of the Raychaudhuri equation along the generators,
it enters the transverse expansion through the
curvature of the plane spanned by the two null
normals.

The same construction applies to the second null
hypersurface $H_q$, with the roles of the two null
normals interchanged. We introduce an affine parameter
$w$ along its generators, normalized by
\[
 w\big|_S=0,
 \qquad
 \left.\frac{\partial}{\partial w}\right|_S=n .
\]
Since $H_q$ extends into the future of $S$, the
parameter $w$ takes positive values in its interior.
The vector $n$ now generates the null hypersurface,
while $\ell$ plays the role of the transverse null
normal.

Under this interchange, the two initial expansions
are exchanged and the normal connection changes sign.
The latter follows by differentiating the normalization
condition $\ell\cdot n=-1$ along the circle, which
gives
\[
 -\ell\cdot\nabla_y n
 =n\cdot\nabla_y\ell=-W .
\]
The solution of the null constraints on $H_q$ is
therefore obtained from \eqref{eq:sol} through the
replacements
\begin{equation}
 u\longmapsto w,\qquad
 A\longmapsto B,\qquad
 B\longmapsto A,\qquad
 W\longmapsto -W .
\end{equation}
In particular, the length element on a cut of $H_q$
at affine parameter $w$ is given by
\[
 \bigl(R(y)+wB(y)\bigr)\,\dd y .
\]

We have thus determined the intrinsic geometry and
the evolution of the adapted null frame on both
hypersurfaces in terms of the four functions
$(R,A,B,W)$ on their common circle. The absence
of shear in three spacetime dimensions means that
no additional conformal metric data need to be
specified along the generators. Once the corner
data and the normalization of the null normals have
been chosen, the null constraints determine the
geometry of every successive cut for as long as
the two congruences remain regular. We may therefore
proceed to specify the cuts at which the two null
hypersurfaces are terminated and relate their
locations to the geometric data on $S$.

\paragraph{The inner cuts and the gravitational clock.}

Having determined the evolution of the intrinsic geometry
along the null generators, we can now specify the portions
of $H_p$ and $H_q$ that enter the boundary of the spacetime
region under consideration. As described above, we
terminate the two null hypersurfaces at spacelike cuts
$C_0$ and $C_1$, respectively, which form the boundaries
of the spacelike caps $\Sigma_0$ and $\Sigma_1$. To specify
the locations of these cuts in a geometrically meaningful
way, we make use of the change in the proper separation
between neighbouring null generators as we move away
from the common circle $S$.

Recall that the coordinate $y$ labels the generators of
both null hypersurfaces according to their points of
intersection with $S$. Following the generators from
$S$ to either of the inner cuts therefore provides a
natural identification of points on the three circles
$S$, $C_0$ and $C_1$. This identification allows us to
compare their length elements locally, by considering
the proper separation between the same pair of
neighbouring generators on different cuts.

We introduce a dimensionless parameter $\ve$, with
$0<\ve<1$, and require that the length element on each
inner cut be a fixed fraction $\ve$ of the corresponding
length element on $S$. Denoting the proper length
elements on the three circles by $\dd s_{C_0}$,
$\dd s_{C_1}$ and $\dd s_S$, respectively, our
prescription amounts to imposing
\begin{equation}
 \dd s_{C_0}=\dd s_{C_1}
 =\ve\,\dd s_S
 =\ve R(y)\,\dd y .
 \label{eq:cut-condition}
\end{equation}
In particular, both inner cuts have circumference
$\ve L$, although the condition \eqref{eq:cut-condition}
is stronger than a restriction on their total
circumferences, since it is imposed separately along
each generator. The parameter $\ve$ thus specifies the
extent of the two null hypersurfaces in terms of their
intrinsic geometry, independently of the normalization
of the affine parameters.

For a general configuration of the corner data, the
affine displacement required to reach a cut satisfying
\eqref{eq:cut-condition} varies from one generator to
the next. It is therefore useful to establish how the
length element of a cut is related to the function
$r(u,y)$ when the cut is no longer a surface of constant
affine parameter. Consider, for example, a cut of $H_p$
specified by
\[
 u=U(y),
\]
where $U(y)$ is a smooth periodic function giving the
affine position of the cut along each generator. The
tangent to this curve, parametrized by $y$, is
\begin{equation}
 \frac{\dd}{\dd y}
 =\partial_y+U'(y)\partial_u
 =r\,m+U'(y)\ell ,
\end{equation}
where the frame vectors and the length density on the
right-hand side are evaluated at $u=U(y)$. Since $\ell$
is null and orthogonal to $m$, the squared norm of this
tangent is
\begin{equation}
 \bigl(rm+U'\ell\bigr)\cdot
 \bigl(rm+U'\ell\bigr)=r^2 .
\end{equation}
The induced metric on the cut is consequently given by
\begin{equation}
 \dd s_{C_0}^2=r^2\bigl(U(y),y\bigr)\,\dd y^2 .
\end{equation}
The absence of derivatives of $U$ in this expression
is a consequence of the degeneracy of the metric
induced on a null hypersurface, whose degenerate
direction coincides with the tangent to its null
generators.

We may therefore implement the prescription
\eqref{eq:cut-condition} by requiring that the length
density decrease from $R(y)$ to $\ve R(y)$ along each
generator of either hypersurface. Let $\Delta u_p(y)$
and $\Delta w_q(y)$ denote the signed affine displacements
from $S$ to $C_0$ and $C_1$, respectively. Using the
solutions of the null constraints obtained above, the
conditions determining these displacements become
\begin{equation}
 \begin{aligned}
 R(y)+A(y)\Delta u_p(y)&=\ve R(y),\\
 R(y)+B(y)\Delta w_q(y)&=\ve R(y).
 \end{aligned}
\end{equation}
Introducing the abbreviation $a=1-\ve$ for the
fractional decrease in the length element, we obtain
\begin{equation}
 \Delta u_p=-\frac{aR}{A},
 \qquad
 \Delta w_q=-\frac{aR}{B}.
 \label{eq:affine-displacements}
\end{equation}

The time orientations of the two null hypersurfaces
now impose restrictions on the allowed corner data.
Since $C_0$ lies to the past of $S$ and $C_1$ lies
to its future, the corresponding affine displacements
must satisfy $\Delta u_p<0$ and $\Delta w_q>0$.
It follows from \eqref{eq:affine-displacements} that
\begin{equation}
 A(y)>0,\qquad B(y)<0
\end{equation}
at every point of the common circle. In other words,
the congruence generated by $\ell$ expands as it
approaches $S$ from the past, while the congruence
generated by $n$ contracts as it leaves $S$ towards
the future. Throughout the following discussion,
we restrict ourselves to configurations for which
the null hypersurfaces remain smooth and embedded
between the common circle and their respective
inner cuts.

The monotonic variation of the length density along
each generator allows us to introduce a dimensionless
parameter
\begin{equation}
 v=\frac{r}{R},
 \label{eq:relative-length}
\end{equation}
where $r$ denotes the length density evaluated at
a point of either null hypersurface and $R$ its value
at the corresponding point of $S$. In terms of the
affine parameters introduced above, this quantity
takes the form
\begin{equation}
 \begin{aligned}
 v(u,y)&=1+\frac{A(y)}{R(y)}u
 &&\text{on }H_p,\\
 v(w,y)&=1+\frac{B(y)}{R(y)}w
 &&\text{on }H_q.
 \end{aligned}
\end{equation}
On both hypersurfaces, $v$ increases from $\ve$ at
the inner cut to unity at the common circle when
we follow the generators towards $S$. Since the
numerator and denominator of \eqref{eq:relative-length}
transform in the same way under a relabelling of the
generators, their ratio provides a geometrically
defined parameter along the two null congruences.

We can now relate this intrinsic parametrization to
the construction of a gravitational clock on a finite
null cone. The basic idea is to measure the affine
interval required for the length element to change
between two prescribed values, using the rate of
change of the length density to fix the normalization
of the measurement. The need for such a normalization
arises because the affine separation between two
geometrically specified cuts still depends on the
choice of null frame at $S$.

Indeed, under a local boost of rapidity $\sigma(y)$,
the initial tangents to the two families of null
geodesics are rescaled according to
\[
 \ell\longmapsto e^\sigma\ell,
 \qquad
 n\longmapsto e^{-\sigma}n .
\]
Since the locations of the cuts are fixed by their
intrinsic length elements, the affine parameters
required to reach them must transform inversely
to the corresponding generator tangents. The affine
displacements therefore transform as
\begin{equation}
 \Delta u_p\longmapsto e^{-\sigma}\Delta u_p,
 \qquad
 \Delta w_q\longmapsto e^\sigma\Delta w_q .
\end{equation}
At the same time, the rates of change of the length
density transform according to
\[
 A\longmapsto e^\sigma A,
 \qquad
 B\longmapsto e^{-\sigma}B .
\]
The dependence on the normalization of the null
generators consequently cancels when the magnitude
of each affine displacement is multiplied by the
magnitude of the corresponding rate of change of
the length density.

In three spacetime dimensions, the linearity of $r$
in the affine parameter implies that this rate is
constant along each generator. We may therefore
evaluate it either at the inner cut or at the common
circle, obtaining the same result. Moreover, since
the two inner cuts are defined by the same fractional
decrease in the length element, the resulting clock
readings agree on the two sides. We denote their
common value by $u_*(y)$, so that
\begin{equation}
 u_*(y)
 =|A(y)|\,|\Delta u_p(y)|
 =|B(y)|\,|\Delta w_q(y)|
 =(1-\ve)R(y).
 \label{eq:reading}
\end{equation}

The particularly simple form of \eqref{eq:reading}
reflects the absence of shear in three spacetime
dimensions. In four dimensions, the shear encountered
along a null generator contributes to gravitational
focusing and thereby affects the affine interval
required to attain a prescribed area element. In the
present case, the evolution of the length density is
linear, and the normalized affine interval is entirely
determined by the difference between the length
densities at its endpoints.

It is important to distinguish the invariance of the
clock reading under local boosts from its behaviour
under a change of the generator label. Since $u_*(y)$
is proportional to $R(y)$, it transforms as a density
under a reparametrization of the circle. The invariant
quantity associated with an infinitesimal interval
of generators is therefore
\begin{equation}
 u_*(y)\,\dd y
 =(1-\ve)R(y)\,\dd y
 =\dd s_S-\dd s_{C_i},
 \qquad i=0,1,
\end{equation}
which measures the decrease in proper length between
the corresponding infinitesimal segments of $S$ and
either inner cut. We return in Section~\ref{sec:clock}
to the construction of an averaged gravitational
clock from these local measurements.

\paragraph{Reconstructing the spacetime geometry.}

The solution of the null constraints determines the
intrinsic geometry of the two null hypersurfaces and
the evolution of their adapted frames in terms of
the corner data $(R,A,B,W)$. To reconstruct the
spacetime metric in the region between the two
hypersurfaces, we must additionally specify how
points in the interior are to be located relative
to the geometric data on $S$. Such a prescription
is particularly useful in a diffeomorphism-invariant
theory, where the coordinate values assigned to a
spacetime point acquire a geometric meaning only
after the coordinate system has been related to
the dynamical fields or to specified boundary data.

A natural construction in the present setting is
provided by the two families of null geodesics
orthogonal to the common circle. Starting from the
point of $S$ labelled by $y$, we first follow the
generator of $H_p$ through an affine displacement
$u$. At the point reached in this way, the cut of
constant $u$ possesses a second future-directed null
normal, transverse to $H_p$. We then follow the null
geodesic with this initial tangent through an affine
displacement $w$. The endpoint of these two successive
geodesic displacements defines a spacetime point
labelled by the three coordinates $(u,w,y)$.

We choose the origin of the second affine parameter
to lie on $H_p$, so that the first null hypersurface
is described by $w=0$. When the first displacement
vanishes, the second geodesic starts directly from
$S$ with initial tangent $n$ and therefore coincides
with a generator of $H_q$. In this way, the affine
parameter $w$ introduced previously on $H_q$ extends
to a family of null geodesics emanating from all
the cuts of $H_p$, and the two original null
hypersurfaces are represented by
\begin{equation}
 H_p:\quad w=0,
 \qquad
 H_q:\quad u=0,
 \qquad
 S:\quad u=w=0 .
\end{equation}

To carry out this construction explicitly, we make
use of the fact that every solution of the vacuum
Einstein equations in three spacetime dimensions
is locally isometric to a spacetime of constant
curvature $\Lambda$ \cite{Achucarro:1986uwr,Witten:1988hc}. Depending on the sign of the
cosmological constant, the corresponding model
spacetime is Minkowski, de Sitter or anti-de Sitter
space. This allows us to represent the common circle
and its adapted frame in a fixed model geometry,
where the null geodesics and their relative positions
can be determined explicitly.

For $\Lambda\ne0$, it is convenient to realize the
constant-curvature spacetime as a three-dimensional
quadric in a flat four-dimensional ambient space.
Let $X$ denote the ambient position vector of a
point on the quadric, which is defined by the
constraint
\begin{equation}
 X\cdot X=\frac{1}{\Lambda}.
 \label{eq:quadric}
\end{equation}
Here the dot denotes the inner product of the flat
ambient metric, whose restriction to vectors tangent
to the quadric gives the physical spacetime metric.
For $\Lambda>0$ the ambient metric has signature
$(-,+,+,+)$ and the quadric describes de Sitter
space, whereas for $\Lambda<0$ the ambient metric
has signature $(-,-,+,+)$ and the quadric describes
anti-de Sitter space. In the latter case, we work
on the universal covering spacetime and use the
quadric representation locally. When $\Lambda=0$,
we take $X$ to be the ordinary position vector in
three-dimensional Minkowski space, with no quadratic
constraint imposed upon it.

We now represent the common circle $S$ by a curve
$X(y)$ in the corresponding model spacetime and
retain the notation $(\ell,n,m)$ for the image of
its adapted frame. This procedure, in which the
curve and its frame are reconstructed in the
constant-curvature model from their intrinsic and
extrinsic geometric data, is referred to as the
development of the curve. Since $m$ is the unit
tangent to $S$ and $R\,\dd y$ is its length element,
the position vector satisfies
\begin{equation}
 X'(y)=R(y)m(y),
\end{equation}
where a prime on an ambient vector denotes its
ordinary derivative with respect to $y$ in the
flat ambient space.

To express the remaining frame equations in this
representation, we must distinguish ordinary
differentiation in the ambient space from covariant
differentiation within the physical spacetime.
For $\Lambda\ne0$, the position vector $X$ is
normal to the quadric, as follows by differentiating
\eqref{eq:quadric} along any curve contained in it.
Consequently, a vector $V$ tangent to the physical
spacetime satisfies $V\cdot X=0$, and its ambient
derivative along the circle obeys
\begin{equation}
 V'\cdot X=-V\cdot X' .
\end{equation}
The tangential projection of $V'$ is the spacetime
covariant derivative $\nabla_y V$, while its normal
component is obtained using $X\cdot X=1/\Lambda$.
Combining these two contributions gives
\begin{equation}
 V'=\nabla_y V-\Lambda(V\cdot X')X .
 \label{eq:ambient-derivative}
\end{equation}

Since both null normals are orthogonal to
$X'=Rm$, their ambient derivatives have no component
normal to the quadric. For the unit tangent $m$,
however, we have $m\cdot X'=R$, so that its ambient
derivative acquires an additional contribution
$-\Lambda R X$. Substituting the frame equations
\eqref{eq:frame} into \eqref{eq:ambient-derivative},
we obtain the following system of ordinary
differential equations for the developed curve
and its frame,
\begin{equation}
 \begin{aligned}
 X'&=Rm,\\
 \ell'&=W\ell+Am,\\
 n'&=-Wn+Bm,\\
 m'&=B\ell+An-\Lambda R X .
 \end{aligned}
 \label{eq:develop}
\end{equation}
The same equations apply in Minkowski space upon
setting $\Lambda=0$, in which case ordinary
differentiation in the model spacetime coincides
with covariant differentiation in Cartesian
coordinates.

Given the four functions $(R,A,B,W)$ on $S$, the
system \eqref{eq:develop} determines the position
and the adapted frame along the entire developed
curve once their values have been specified at a
single reference point, which we may take to be
$y=0$. Different choices of the initial position
and frame, with the same inner products and
orientations, are related by an isometry of the
model spacetime. The additional requirement that
the developed curve and its frame return to their
initial values after one complete circuit of $S$
will lead to global restrictions on the corner
data, which we discuss below.

\paragraph{Construction of the adapted spacetime coordinates.}

The advantage of the ambient representation is that
affinely parametrized null geodesics of the
constant-curvature spacetime are represented by
straight lines in the flat ambient space. To see
this, consider a point $X$ on the quadric and a
null vector $\ell$ tangent to it. Since
$X\cdot\ell=0$ and $\ell\cdot\ell=0$, the curve
obtained by an affine displacement $u$ along
$\ell$ satisfies
\begin{equation}
 \begin{aligned}
 (X+u\ell)\cdot(X+u\ell)
 &=X\cdot X+2uX\cdot\ell+u^2\ell\cdot\ell\\
 &=\frac{1}{\Lambda}.
 \end{aligned}
\end{equation}
The entire straight line therefore lies on the
quadric, and the vanishing of its ambient acceleration
implies the vanishing of its covariant acceleration
within the physical spacetime. The parameter $u$
is consequently an affine parameter along the
corresponding null geodesic.

Applying this observation to every point of the
developed circle, we obtain an explicit representation
of the first null hypersurface,
\begin{equation}
 X_u(y)=X(y)+u\ell(y).
\end{equation}
Here and in what follows, the subscript $u$ on an
ambient vector indicates that the vector is evaluated
on the cut of $H_p$ at affine parameter $u$, while
partial derivatives of ambient vectors will be
written explicitly. In particular, we denote the
adapted frame at $X_u(y)$ by $(\ell,n_u,m_u)$,
where the generator tangent $\ell$ remains constant
along each straight null line in the ambient space.

To determine the unit tangent $m_u$ to the displaced
cut, we differentiate its position vector with
respect to the generator label $y$ at fixed $u$.
Using \eqref{eq:develop}, we find
\begin{equation}
 \begin{aligned}
 \partial_y X_u
 &=X'+u\ell'\\
 &=Rm+u(W\ell+Am)\\
 &=(R+uA)m+uW\ell .
 \end{aligned}
\end{equation}
Recalling the expressions $r=R+uA$ and $k=uW/r$
obtained in solving the null constraints, the tangent
to the cut can be written as
\begin{equation}
 \partial_y X_u=r(m+k\ell).
\end{equation}
Since $m$ is a unit spacelike vector orthogonal to
the null vector $\ell$, the combination $m+k\ell$
also has unit norm. We therefore obtain
\begin{equation}
 m_u=m+k\ell .
 \label{eq:transported-tangent}
\end{equation}
This expression provides an explicit realization
of the geometric interpretation of $k$ introduced
in \eqref{eq:k}. The initial tangent $m$ is parallel
transported along the null generator in the ambient
representation, while the tangent adapted to the
successive cuts differs from it by a displacement
in the null direction $\ell$.

To construct the second family of null geodesics,
we must determine the future-directed null normal
$n_u$ transverse to $H_p$ at the point $X_u$.
Its normalization and its orthogonality to the
displaced cut require
\begin{equation}
 n_u\cdot\ell=-1,\qquad
 n_u\cdot m_u=0,\qquad
 n_u\cdot n_u=0 .
 \label{eq:transverse-normal}
\end{equation}
For nonvanishing cosmological constant, we must
also require that $n_u$ be tangent to the physical
spacetime at $X_u$, which imposes the additional
condition
\begin{equation}
 n_u\cdot X_u=0 .
\end{equation}

The solution of these conditions can be obtained
by expanding $n_u$ in the ambient basis determined
by the initial position and frame. The normalization
$n_u\cdot\ell=-1$ fixes the coefficient of $n$ to
be unity, while orthogonality to $m_u=m+k\ell$
fixes the coefficient of $m$ to be $k$. We may
therefore write
\begin{equation}
 n_u=n+km+\alpha\ell+\beta X ,
\end{equation}
where the functions $\alpha(u,y)$ and $\beta(u,y)$
remain to be determined. Substituting this expression
into the tangency condition gives
\begin{equation}
 0=n_u\cdot X_u=-u+\frac{\beta}{\Lambda},
\end{equation}
and hence $\beta=\Lambda u$. The requirement that
$n_u$ be null then gives
\begin{equation}
 0=n_u\cdot n_u
 =k^2-2\alpha+\Lambda u^2,
\end{equation}
which fixes the remaining coefficient to be
$\alpha=(k^2+\Lambda u^2)/2$. For $\Lambda=0$,
the expansion of $n_u$ involves only the three
initial frame vectors, and the same result follows
upon omitting the term proportional to $X$.

Having determined the transverse null normal on
each cut of $H_p$, we can now follow the null
geodesic with initial tangent $n_u$ through an
affine displacement $w$. Denoting the ambient
position vector of its endpoint by $Z(u,w,y)$,
we obtain the explicit map from the adapted
coordinates to the model spacetime,
\begin{equation}
 \begin{aligned}
 X_u&=X+u\ell,\\
 m_u&=m+k\ell,\\
 n_u&=n+\Lambda uX+km
       +\frac{1}{2}\bigl(k^2+\Lambda u^2\bigr)\ell,\\
 Z(u,w,y)&=X_u+w n_u .
 \end{aligned}
 \label{eq:dress}
\end{equation}
All the quantities on the right-hand side are
determined by the initial position and frame on
$S$, together with the solution of the null
constraints. The restrictions of this map to the
two original null hypersurfaces are
\begin{equation}
 \begin{aligned}
 Z(u,0,y)&=X(y)+u\ell(y),\\
 Z(0,w,y)&=X(y)+wn(y),
 \end{aligned}
\end{equation}
so that the construction reproduces both families
of null generators with their original affine
normalizations.

\paragraph{The spacetime metric in the adapted coordinates.}

The explicit expression \eqref{eq:dress} allows us
to reconstruct the spacetime metric throughout the
region covered by the adapted coordinates. Since
the physical metric is induced by the flat ambient
metric, its components are obtained by taking the
inner products of the coordinate tangent vectors,
\begin{equation}
 g_{\alpha\beta}
 =\partial_\alpha Z\cdot\partial_\beta Z,
 \qquad \alpha,\beta\in\{u,w,y\}.
 \label{eq:induced-spacetime-metric}
\end{equation}
To evaluate these expressions, we must first
determine how the direction of the second family
of null geodesics varies as we change either the
affine position $u$ on the first generator or the
generator label $y$.

The required derivatives follow from the transport
equations \eqref{eq:transport} and the frame equations
\eqref{eq:frame}, taking into account the distinction
between spacetime covariant derivatives and ordinary
ambient derivatives. Along the generators of $H_p$,
the covariant derivative of the transverse null
normal is
\[
 \nabla_u n_u=\frac{W(u)}{r}m_u .
\]
For $\Lambda\ne0$, its ambient derivative also
contains a component normal to the quadric.
Differentiating $n_u\cdot X_u=0$ with respect to
$u$ and using $\partial_u X_u=\ell$, we obtain
\[
 \partial_u n_u\cdot X_u
 =-n_u\cdot\ell=1 .
\]
Since $X_u\cdot X_u=1/\Lambda$, the normal component
of the ambient derivative is therefore $\Lambda X_u$.
Along the cut, the corresponding normal component
vanishes because $n_u$ is orthogonal to
$\partial_y X_u=rm_u$. We consequently have
\begin{equation}
 \begin{aligned}
 \partial_u n_u
 &=\Lambda X_u+\frac{W(u)}{r}m_u,\\
 \partial_y n_u
 &=-W(u)n_u+B(u)m_u .
 \end{aligned}
 \label{eq:ambient-normal-derivatives}
\end{equation}
These expressions remain valid in Minkowski space,
where the contribution proportional to $\Lambda$
is absent.

Differentiating the position vector
$Z=X_u+wn_u$ with respect to the three adapted
coordinates and using
\eqref{eq:ambient-normal-derivatives}, we obtain
\begin{equation}
 \begin{aligned}
 \partial_u Z
 &=\ell+w\left(
       \Lambda X_u+\frac{W(u)}{r}m_u
     \right),\\
 \partial_w Z
 &=n_u,\\
 \partial_y Z
 &=\bigl(r+wB(u)\bigr)m_u-wW(u)n_u .
 \end{aligned}
 \label{eq:coordinate-vectors}
\end{equation}
The normalization and orthogonality relations of
the adapted frame immediately imply
\begin{equation}
 g_{ww}=0,\qquad
 g_{wy}=0,\qquad
 g_{uw}=-1 .
\end{equation}
These relations express the fact that the curves
of constant $u$ and $y$ are affinely parametrized
null geodesics, with tangent $\partial_w$, orthogonal
to the spacelike cuts of constant $u$ and $w$.

The angular component of the metric follows from
the squared norm of the last vector in
\eqref{eq:coordinate-vectors},
\begin{equation}
 g_{yy}=\bigl(r+wB(u)\bigr)^2 .
\end{equation}
This expression has a direct geometric interpretation.
Starting from a cut of $H_p$ with length density $r$,
the length density continues to vary linearly along
the transverse null geodesics, with initial rate of
change $B(u)$ determined by the transverse expansion
on that cut.

The mixed component $g_{uy}$ receives contributions
from both the variation of the transverse null normal
along the generators and its variation around the
cut. Taking the inner product of $\partial_u Z$ and
$\partial_y Z$, we find
\begin{equation}
 \begin{aligned}
 g_{uy}
 &=wW(u)
   +\frac{wW(u)}{r}\bigl(r+wB(u)\bigr)\\
 &=wW(u)\left(2+\frac{wB(u)}{r}\right).
 \end{aligned}
\end{equation}
The first contribution arises from the pairing of
the two null normals, while the second arises from
the components of the coordinate vectors tangent
to the cut. Finally, the squared norm of
$\partial_u Z$ gives
\begin{equation}
 g_{uu}
 =w^2\left(\Lambda+\frac{W(u)^2}{r^2}\right),
\end{equation}
where the term proportional to $\Lambda$ originates
from the normal component of the ambient derivative
of $n_u$.

Combining these expressions, we arrive at the
spacetime line element in the adapted coordinates,
\begin{equation}
 \begin{aligned}
 \dd s^2={}&-2\,\dd u\,\dd w
       +\bigl(r+wB(u)\bigr)^2\dd y^2\\
 &+2wW(u)\left(2+\frac{wB(u)}{r}\right)
       \dd u\,\dd y\\
 &+w^2\left(\Lambda+\frac{W(u)^2}{r^2}\right)
       \dd u^2 .
 \end{aligned}
 \label{eq:metric}
\end{equation}
The functions $r$, $B(u)$ and $W(u)$ appearing
in this expression are evaluated at the point
$(u,y)$ on $H_p$ and are given explicitly by
\eqref{eq:sol}. Consequently, the spacetime metric
throughout the coordinate neighbourhood is determined
by the four functions $(R,A,B,W)$ on the common
circle, together with the cosmological constant.

As a consistency check, restricting the metric to
the two original null hypersurfaces gives
\begin{equation}
 \begin{aligned}
 \dd s^2\big|_{H_p}
 &=(R+uA)^2\,\dd y^2,\\
 \dd s^2\big|_{H_q}
 &=(R+wB)^2\,\dd y^2 .
 \end{aligned}
\end{equation}
These are precisely the degenerate metrics obtained
by integrating the null constraints independently
on the two hypersurfaces. Their common restriction
to $S$ reproduces the initial metric
$R^2(y)\,\dd y^2$, as required by the matching of
the intrinsic geometries at the corner.

The range of validity of the adapted coordinates
can also be examined directly from the reconstructed
metric. Its determinant is
\begin{equation}
 \det(g_{\alpha\beta})
 =-\bigl(r+wB(u)\bigr)^2 ,
\end{equation}
so that the coordinate system becomes locally
singular when the length density of the transverse
congruence vanishes. Even before such a focal point
is reached, distinct null geodesics may intersect
and assign more than one set of coordinates to
the same spacetime point. We therefore restrict the
construction to the region in which the map
\eqref{eq:dress} remains injective and nonsingular.

\paragraph{Geometric specification of bulk points and
gravitational dressing.}

The construction leading to \eqref{eq:metric} also
provides a geometric prescription for identifying
spacetime points relative to the boundary data.
A point in the interior is specified by choosing
a point $y$ on the common circle, following the
corresponding null generator through an affine
displacement $u$, and then following the transverse
null geodesic through a second affine displacement
$w$. Each step of this prescription is determined
by the spacetime geometry together with the chosen
labelling and null frame on $S$.

In this sense, the map $Z$ provides a gravitational
dressing of bulk points relative to the marked
circle and its adapted frame \cite{Donnelly:2016auv,Speranza:2017gxd}. The dressing specifies
how a fixed set of labels $(u,w,y)$ is associated
with a physical point as the spacetime geometry
varies over the space of solutions. This observation
allows us to give a precise meaning to the comparison
of metric components evaluated at corresponding
points of different geometries.

Let $\mathcal U$ denote the domain of the adapted
coordinates and let $\mathcal M$ denote the physical
spacetime equipped with the metric $g$. Identifying
the developed geometry with the corresponding
region of the physical spacetime through the local
isometry introduced above, we may regard the
geodesic construction as a map
\begin{equation}
 Z:\mathcal U\longrightarrow\mathcal M,
 \qquad
 (u,w,y)\longmapsto Z(u,w,y).
\end{equation}
The metric \eqref{eq:metric} is then the pullback
of the physical metric to the space of coordinate
labels,
\begin{equation}
 g^{\mathrm{dress}}=Z^*g .
 \label{eq:dressed-metric}
\end{equation}
Here the pullback $Z^*g$ assigns to two tangent
vectors in $\mathcal U$ the spacetime inner product
of their images under the differential of $Z$.
In components, this is precisely the construction
given in \eqref{eq:induced-spacetime-metric}.

To understand the significance of this prescription
for diffeomorphism invariance, consider a spacetime
diffeomorphism $\phi:\mathcal M\to\mathcal M$ acting
on the metric by pullback. When the geometric data
used to locate the bulk points are transformed
consistently with the metric, the corresponding
transformation of the dressing map is
\begin{equation}
 g\longmapsto\phi^*g,
 \qquad
 Z\longmapsto\phi^{-1}\circ Z .
\end{equation}
The dressed metric is invariant under this
simultaneous transformation, since the composition
property of the pullback gives
\begin{equation}
 \begin{aligned}
 g^{\mathrm{dress}}
 &\longmapsto
 (\phi^{-1}\circ Z)^*(\phi^*g)\\
 &=Z^*(\phi^{-1})^*(\phi^*g)\\
 &=Z^*g .
 \end{aligned}
\end{equation}

A different situation arises when we change the
reference data on $S$ while keeping the physical
spacetime geometry fixed. A change in the labelling
of the generators, a displacement of the circle,
or a change in the normalization of its null frame
can alter the geodesic prescription assigning a
spacetime point to a given triple $(u,w,y)$.
Consequently, the components of the dressed metric
can change even though the underlying spacetime
geometry remains the same.

This distinction will be important in the
construction of the reduced phase space. Simultaneous
transformations of the spacetime fields and the
geometric data used in the dressing leave the
dressed observables invariant, whereas transformations
of the reference data relative to the spacetime
can act nontrivially on these observables. Determining
which of the latter transformations represent
physical motions of the boundary degrees of freedom
requires an analysis of the symplectic structure
and its corner contributions.

Before undertaking this analysis, however, we must
address a global aspect of the reconstruction.
Although the null constraints determine the local
geometry in terms of the functions $(R,A,B,W)$,
the periodicity of these functions alone does not
guarantee that the development \eqref{eq:develop}
describes a closed spacelike curve with a
single-valued adapted frame. The requirement that
$S$ bound a smooth disk therefore imposes additional
global conditions on the admissible corner data.

\paragraph{Closure around the circle.}

The reconstruction of the spacetime metric began with a choice of
position and oriented null frame at a single point of the common
circle $S$. Integrating \eqref{eq:develop} from $y=0$ to $y=2\pi$
then determines the position and frame at the end of one circuit.
Although the coefficients $R$, $A$, $B$ and $W$ are periodic, a
solution of a differential equation with periodic coefficients need
not return to its initial value. For the developed curve to represent
the boundary of a smooth disk in the constant-curvature spacetime,
we must require
\[
 X(2\pi)=X(0),\qquad
 (\ell,n,m)(2\pi)=(\ell,n,m)(0).
\]
These conditions restrict the allowed corner data even in a
neighbourhood of a round disk.

In Minkowski space we can separate the return of the frame from
the closure of the curve. Since the Lorentz group in three spacetime
dimensions has three continuous parameters, the return of the
oriented frame gives three conditions. Integrating $X'=Rm$ supplies
three further conditions on the displacement of the curve,
\[
 X(2\pi)-X(0)=\int_0^{2\pi}R(y)m(y)\,\dd y=0 .
\]
Together these conditions require the Poincaré transformation
relating the final position and frame to the initial ones to be
the identity.

For $\Lambda\ne0$, a displacement of the base point also changes
the tangent space in which the frame takes its values. It is then
convenient to describe the position and frame together by an
isometry of the constant-curvature model. The corresponding
connection combines the coframe, which measures infinitesimal
displacements, with the Lorentz connection, which describes changes
of frame. Its curvature vanishes by the torsion-free and
constant-curvature equations. The group element obtained by
transport around a loop is called the holonomy of the connection.
Since $S$ can be contracted to a point within the smooth disk,
the holonomy of this flat connection around $S$ must be trivial \cite{Witten:1988hc,Goldman:1986InvariantFunctions}.

This distinction matters because Levi-Civita parallel transport
of a tangent vector around the same contractible circle can give
a nontrivial Lorentz transformation when $\Lambda\ne0$. In
Section~\ref{sec:return} we express the return of the position
and frame in terms of the variables that describe the shape
of the circle.

\subsection{The symplectic form on a filled disk}\label{sec:disk}

The role of the common circle in the variational problem depends
on which portions of the boundary we keep separate. When two
regions meet at $S$, we may initially retain a copy of the circle
and a choice of null frame on each side. We can then vary the
relative boost of the two frames and ask which geometric quantity
is conjugate to that variation. To compute the Poisson brackets
of the data on a single initial surface, we instead need the
symplectic form of the entire disk bounded by $S$.

We denote this disk by $\mathbb D=\Sigma_0\cup H_p$, where the
spacelike cap $\Sigma_0$ fills the inner boundary $C_0$ of the
null annulus $H_p$. The two pieces induce opposite orientations
on $C_0$, so their contributions there cancel when the data are
matched, leaving $S$ as the only boundary of $\mathbb D$ \cite{Lehner:2016vdi,Jubb:2016qzt,Hayward:1993my}.
Evolution carries these initial data to $\Sigma_1\cup H_q$,
and including the outgoing hypersurface as an independent part
of the initial surface would count the same solution twice.

\paragraph{Variations of the circle and its frame, symplectic potential.}

To evaluate the symplectic form, we compare nearby solutions
by developing their disks in the same constant-curvature model.
A variation then moves the embedded circle and changes the
adapted frame at each of its points. We write $\delta$ for the
exterior derivative on the space of solutions and $\xi=\delta X$
for the displacement of the developed position at fixed label
$y$. Resolving this displacement along the adapted frame gives
\[
 \xi=f\ell+gn+x_m m .
\]
Here $f$ and $g$ measure the displacements along the two null
normals, while $x_m$ measures the proper tangential displacement.
They are one-forms on the space of solutions, meaning that each
assigns a function of $y$ to a specified infinitesimal variation.

Because the base point moves under a variation, we compare frame
vectors at neighbouring positions using the spacetime Levi-Civita
connection. We denote the resulting covariant variation by
$\nabla_\delta$. Preservation of the inner products of the frame
leaves three independent coefficients in its infinitesimal Lorentz
transformation. We denote the boost in the normal plane by
$b=-n\cdot\nabla_\delta\ell$ and the tangential components of the
variations of $\ell$ and $n$ by $\alpha$ and $\beta_m$, respectively.
The frame variations then take the form
\[
 \begin{aligned}
 \nabla_\delta\ell&=b\ell+\alpha m,\\
 \nabla_\delta n&=-bn+\beta_m m,\\
 \nabla_\delta m&=\beta_m\ell+\alpha n .
 \end{aligned}
\]

The requirement that $m$ remain tangent to the varied circle
determines $\alpha$ and $\beta_m$ from the displacement $\xi$.
Indeed, varying $X'=Rm$ at fixed $y$ and using the absence of
torsion gives
\[
 (\delta R)m+R\nabla_\delta m
 =\nabla_\delta X'=\nabla_y\xi .
\]
On substituting the frame equations into the right-hand side,
we find
\[
 \begin{aligned}
 \nabla_y\xi={}&(f'+Wf+Bx_m)\ell
                 +(g'-Wg+Ax_m)n\\
               &+(x_m'+Af+Bg)m .
 \end{aligned}
\]
The combinations $f'+Wf$ and $g'-Wg$ arise because the two
null normals have opposite boost weights. Writing
$\mathcal D_\pm=\partial_y\pm W$ for the corresponding differential
operators, we obtain
\begin{equation}
 \begin{aligned}
 \delta R&=x_m'+Af+Bg,\\
 \alpha&=\frac{\mathcal D_-g+Ax_m}{R},\qquad
 \beta_m=\frac{\mathcal D_+f+Bx_m}{R}.
 \end{aligned}
 \label{eq:tilts}
\end{equation}
Thus a displacement along $n$ whose magnitude varies around
the circle generally changes the direction of $\ell$, even
when its boost $b$ vanishes. This dependence of the adapted
frame on the angular derivatives of the displacement is the
origin of the derivative terms in the Poisson brackets of
normal deformations.


We write $\Theta_D$ for the symplectic potential of the filled
disk and $\Omega_D=\delta\Theta_D$ for its exterior derivative
on the space of solutions. The constant $c$ denotes the coefficient
of the length density in the local boost charge, fixed by the
normalization of the Palatini action \eqref{eq:pal}. We choose the spacetime volume form
$\epsilon_g$ so that $\epsilon_g(\ell,n,m)=-1$, and use $X$
also for the development of the disk whose boundary curve is
$X(y)$. With these conventions, the calculation in
Appendix~\ref{app:A} gives
\begin{equation}
 \begin{aligned}
 \Theta_D&=c\oint Rb
       +2c\Lambda\int_{\mathbb D}X^*(\iota_\xi\epsilon_g),\\
 \Omega_D&=c\oint\left(
       \delta R\wedge b+R\alpha\wedge\beta_m
                 +\Lambda R f\wedge g\right).
 \end{aligned}
 \label{eq:omega}
\end{equation}
In the first line, $\iota_\xi\epsilon_g$ denotes the two-form
obtained by inserting the displacement $\xi$ into the first
argument of the spacetime volume form. Its pullback by $X$
measures the oriented volume swept out by the moving disk to
first order in the variation. In the second line the wedge
products antisymmetrize pairs of variations in the space of
solutions. Although the potential contains an integral over
the interior when $\Lambda\ne0$, the resulting two-form can
be evaluated entirely on $S$ \cite{CrnkovicWitten87,Lee:1990nz,Hopfmuller:2016scf,Chandrasekaran:2018aop,Adami:2021nnf,Sheikh-Jabbari:2022mqi,Adami:2023wbe,Adami:2023fbm,Freidel:2021cjp}.

To see which deformations are generated by the corner data,
let $V$ be a vector tangent to the space of solutions and
denote the value of a one-form on $V$ by a subscript $V$,
as in $b_V=b(V)$. Varying the frame equations and using the
constant-curvature commutator gives
\[
 \begin{aligned}
 \delta W&=b'+B\alpha-A\beta_m,\\
 \delta A&=\alpha'-W\alpha+Ab+\Lambda Rg,\\
 \delta B&=\beta_m'+W\beta_m-Bb+\Lambda Rf .
 \end{aligned}
\]
These relations allow us to express the pairing of an arbitrary
variation $\delta$ with $V$ directly in terms of variations of
the four corner functions. For example, the terms proportional
to $f_V$ in \eqref{eq:omega} give
\[
 c\oint\bigl[\alpha(f_V'+Wf_V)-Abf_V-\Lambda Rg f_V\bigr]
 =-c\oint f_V\,\delta A ,
\]
where the integration by parts produces no endpoint term on the
circle. Collecting the remaining coefficients in the same way
gives
\begin{equation}
 \Omega_D(\delta,V)=c\oint
 \left(b_V\,\delta R+x_{m,V}\,\delta W
       -f_V\,\delta A+g_V\,\delta B\right).
 \label{eq:contract}
\end{equation}

On an open set of regular embeddings, the three components of
the displacement and the boost can be prescribed independently
as smooth functions on the circle. If a variation pairs to zero
with every $V$ in \eqref{eq:contract}, it must therefore leave
$R$, $W$, $A$ and $B$ unchanged. By uniqueness of the solution
of \eqref{eq:develop}, the remaining freedom in the developed
curve is a rigid change of its initial position and frame.
Quotienting by these common isometries removes the degeneracy
of the two-form. This also explains why two extensions of a
Hamiltonian that agree on the data satisfying the closure
conditions generate the same flow of invariant observables.
Their differentials agree on all allowed variations, so their
Hamiltonian vector fields differ at most by a null direction.


Now we adopt the convention that the Hamiltonian vector field $X_H$
of a functional $H$ satisfies
\[
 \Omega_D(\delta,X_H)=\delta H,\qquad
 X_H O=\{O,H\}
\]
for every observable $O$. Consider a deformation specified by
four fixed functions of $y$, with $s_0$ the boost rate, $h_0$
the rate of change of the angular label, and $f_0,g_0$ the
velocities along $\ell,n$. Moving through an angular interval
$h_0$ displaces the point by $Rh_0$ along $m$ and changes the
normal frame by a boost $Wh_0$, as follows from the first
frame equation. The components of the full deformation are
therefore
\[
 x_{m,X_H}=Rh_0,\qquad b_{X_H}=s_0+h_0W,\qquad
 f_{X_H}=f_0,\qquad g_{X_H}=g_0 .
\]
The two terms involving $h_0$ in \eqref{eq:contract} combine
into $h_0\,\delta(RW)$. Since all four rates are held fixed
under $\delta$, the resulting variation integrates to the
boundary Hamiltonian
\begin{equation}
 H_{\rm rim}=c\oint
       \bigl(s_0R+h_0RW-f_0A+g_0B\bigr).
 \label{eq:Hrim}
\end{equation}

For a unit boost applied uniformly around the circle, the
charge is $cL$, with $L=\oint R$ the circumference of $S$.
Allowing the boost to vary with $y$ identifies the local
charge density $K(y)=cR(y)$. To find its conjugate variable,
recall that a boost of rapidity $\sigma(y)$ rescales $A$ by
$e^\sigma$. On the branch $A>0$ selected by the inner cuts,
we may therefore use the logarithm of $A$ relative to a
positive reference value $A_0$, fixed in the chosen angular
coordinate and with the same units as $A$. Defining the
rapidity $\Gamma$ in this way gives
\begin{equation}
 \Gamma(y)=\log\frac{A(y)}{A_0},\qquad
 K(y)=cR(y),\qquad
 \{\Gamma(y),K(z)\}=\delta_{2\pi}(y-z).
 \label{eq:boostpair}
\end{equation}
Here $\delta_{2\pi}$ is the periodic Dirac distribution,
normalized to integrate to unity over a period. Equivalently,
the charge $\oint \sigma K$ shifts $\Gamma(y)$ by $\sigma(y)$ \cite{Donnelly:2016auv,Speranza:2017gxd,Chandrasekaran:2019ewn,Adami:2020ugu,Adami:2022ktn,Freidel:2021cjp,Speranza:2022lxr}.
When two copies of the circle are retained with the same
labelling, the difference of their rapidities measures the
relative boost of the two frames.

\paragraph{Separating the clock from the shape of the circle.}

The local clock reading \eqref{eq:reading} is proportional
to $R$ at fixed $\ve$, so the pair $(R,\Gamma)$ describes the
clock and its conjugate variable. To identify the remaining
degrees of freedom, we first observe that $W$ and $\Gamma'$
both acquire the same additive term $\sigma'$ under a local
boost. Their difference is consequently independent of the
normalization of the generators. We denote this difference
by $D$ and introduce two functions $J$ and $M$ by
\begin{equation}
 \begin{aligned}
 D&=W-\Gamma',\\
 J&=RD+R',\\
 M&=AB+D'+\frac12D^2-\frac12\Lambda R^2 .
 \end{aligned}
 \label{eq:JM}
\end{equation}
The cancellation of the boost factors in $AB$ ensures that
$J$ and $M$, like $D$, are independent of the normalization
of the null frame. In Hamiltonian language this means that
both shape functions Poisson commute with the local boost
charge $K$.

To understand why it is useful to take these particular
combinations, we must also examine their brackets with
$\Gamma$. For a fixed smooth periodic function $F$, let
$\delta_F$ be the flow generated by $c\oint F\Gamma$.
Its variation is $c\oint(F/A)\,\delta A$, so
\eqref{eq:contract} identifies the corresponding displacement
as $f_V=-F/A$ with $g_V=x_{m,V}=b_V=0$. Substitution into
\eqref{eq:tilts} and the variations of the frame coefficients
then gives $\delta_F R=-F$, $\delta_F A=0$ and
\begin{equation}
 \begin{aligned}
 \delta_F D&=\frac{F'+DF}{R},\\
 \delta_F(AB)&=-(\partial_y+D)\delta_F D-\Lambda RF .
 \end{aligned}
 \label{eq:Gammaflow}
\end{equation}
The variation of $RD$ is thus $F'$, which cancels the
variation of $R'$ in $J$. Similarly, the two terms in
$\delta_F(AB)$ cancel the variations of $D'+D^2/2$ and
$-\Lambda R^2/2$ in $M$. Since $F$ was arbitrary, both
$J$ and $M$ commute with $\Gamma$ as well as with $R$.

Conversely, we can recover the original data by setting
$A=A_0e^\Gamma$, $D=(J-R')/R$, $W=D+\Gamma'$ and solving
the last equation in \eqref{eq:JM} for $B$. Wherever these
variables give regular coordinates on the reduced phase
space, the vanishing mixed brackets separate the symplectic
form into a clock contribution and a shape contribution,
\begin{equation}
 \Omega_D=\Omega_{\rm cl}+\Omega_{\sh},\qquad
 \Omega_{\rm cl}=c\oint\delta R\wedge\delta\Gamma,
 \qquad p_R=-c\Gamma .
 \label{eq:split}
\end{equation}
Here $p_R$ is the momentum conjugate to $R$ in the convention
$\Omega_{\rm cl}=\oint\delta p_R\wedge\delta R$. The remaining
form $\Omega_{\sh}$ describes the variations of $J$ and $M$
that are compatible with closure of the disk.


The meaning of the shape variables becomes particularly simple
when we describe the null rays independently of the cut chosen
to represent them. In the developed spacetime, the ray through
$X(y)$ has position $X(y)+u\ell(y)$ and length density
$r=R+uA$. Since $A>0$, we may eliminate $u$ in favour of $r$
and write
\[
 X+u\ell=Q+rP,\qquad
 P=\frac{\ell}{A},\qquad Q=X-RP .
\]
The vector $P$ is the displacement along the ray per unit change
of length density, and $Q$ is the point reached by extrapolating
that ray to $r=0$. The extrapolation is useful even though the
physical hypersurface ends at $r=\ve R$ and need not extend
smoothly to zero length density.

Differentiating $P$ with respect to $y$ and using
$\Gamma'=A'/A$ gives $P'=m+DP$. In the derivative of
$Q=X-RP$, the term $Rm$ therefore cancels the tangential
component of $RP'$. A second derivative of $P$ gives
\[
 P''=An+Dm+(AB+D'+D^2)P-\Lambda RX .
\]
Taking the relevant inner products and using \eqref{eq:JM},
we obtain
\begin{equation}
 \begin{aligned}
 P\cdot P&=0,\qquad P'=m+DP,\qquad P'\cdot P'=1,\\
 Q'&=-JP,\qquad P''\cdot P''=-2M .
 \end{aligned}
 \label{eq:PQ}
\end{equation}
The first of the shape functions thus measures how the
extrapolated endpoint changes from one generator to the next.
In particular, $J=0$ everywhere precisely when all the
extrapolated rays meet at a common point. The second function
$M$ determines the squared norm of the second derivative of
the normalized null direction $P$ around the circle.

Now choose a different cut on these same rays, with positive
length density $r(y)$ in the original labelling. Its position
is $Q+rP$, and its tangent satisfies
\[
 (Q+rP)'=rP'+(r'-J)P .
\]
Since $P$ is null and orthogonal to $P'$, this tangent has
squared norm $r^2$. Dividing by $r$ gives the new unit tangent
and shows that the coefficient $D$ on the new cut is
$(J-r')/r$. The functions $P$ and $Q$ are unchanged, so
\eqref{eq:PQ} gives the same $J$ and $M$ on every such cut.

This observation allows us to locate the two contributions
to \eqref{eq:split} on the initial surface. Transport the
generator labels and the affine normalization from $S$ to
$C_0$ while keeping $\ve$ fixed. The length density becomes
$\ve R$, whereas the slope $A$ and hence $\Gamma$ are
unchanged. The disk bounded by $C_0$ therefore carries the
form $\Omega_{\sh}+\ve\Omega_{\rm cl}$, expressed in the
original data on $S$. Subtracting the contribution of the
cap from that of the filled disk gives
\[
 \Omega_{\Sigma_0}=\Omega_{\sh}+\ve\Omega_{\rm cl},
 \qquad
 \Omega_{H_p}=(1-\ve)\Omega_{\rm cl}.
\]
The shape contributions at the two ends of the null annulus
cancel because they enter with opposite orientations. The cap
retains the entire shape contribution, which would be lost if
we replaced its geometry by a condition on its circumference
alone.

\paragraph{Poisson brackets of the shape variables.}

We can characterize the remaining symplectic structure by
computing the transformations generated by $J$ and $M$. For
two smooth periodic test functions $Y$ and $F$, define the
charge and its action on an observable $O$ by
\[
 \cQ[Y,F]=c\oint(YJ+FM),\qquad
 \delta_{\cQ}O=\{O,\cQ[Y,F]\}.
\]
The functions $Y$ and $F$ allow us to probe the two shape
variables independently at different points of the circle.
For later use we introduce two differential operators by
specifying their action on a periodic function $h$,
\[
 \cL_M h=-h'''+2Mh'+M'h,\qquad
 \cB_J h=2Jh'+J'h .
\]
Both operators are skew-adjoint under integration over the
circle, since periodicity removes all endpoint terms in
integrations by parts.

To obtain the flow generated by $\cQ[Y,F]$, we first vary
$J$ and $M$ at fixed $Y,F$ and collect the terms proportional
to $\delta D$. After integrating by parts, the coefficient
of $\delta D$ is $C=RY-F'+DF$, and the variation takes the
form
\[
 \delta\cQ=c\oint\bigl[
    (YD-Y'-\Lambda RF)\delta R+C\,\delta D
       +FB\,\delta A+FA\,\delta B\bigr].
\]
Since $\delta D=\delta W-(\delta A/A)'$, a further integration
by parts puts this expression in the form \eqref{eq:contract}.
The corresponding displacement has components
\[
 b_V=YD-Y'-\Lambda RF,\qquad
 x_{m,V}=C,\qquad
 f_V=-FB-\frac{C'}{A},\qquad g_V=FA .
\]
For example, the combination $x_{m,V}'+Af_V+Bg_V$ vanishes,
as it must for a transformation that leaves the clock reading
fixed. Applying the same displacement to $J$ and $M$, as
detailed in Appendix~\ref{app:B}, gives
\begin{equation}
 \begin{aligned}
 \delta_{\cQ}J&=\cB_JY+\cL_M F,\\
 \delta_{\cQ}M&=\cL_M Y-\Lambda\cB_J F .
 \end{aligned}
 \label{eq:currents}
\end{equation}
In particular, the transformation generated by $\cQ[Y,0]$
acts on $J$ as $YJ'+2Y'J$, the infinitesimal transformation
of a density of weight two. The transformation of $M$ contains
the additional term $-Y'''$. We can trace this term to the
dependence of $\Gamma$ on the angular coordinate.

Indeed, the full angular deformation in \eqref{eq:Hrim},
with $h_0=Y$ and all other rates zero, acts on the density
$A$ by $\delta_Y A=(YA)'$. It follows that
$\delta_Y\Gamma=Y\Gamma'+Y'$. Since $W$ transforms as the
component of a one-form under a change of angular coordinate,
the combination $D=W-\Gamma'$ transforms as
\[
 \delta_Y D=YD'+Y'D-Y'' .
\]
The term $D'$ in $M$ then contributes $-Y'''$, while the
terms proportional to $Y''$ cancel in $D'+D^2/2$. This
calculation also explains the relation between the angular
charge of the full disk and its action on the shape alone.
Using $J=R(W-\Gamma')+R'$ and integrating by parts gives
\[
 c\oint YRW=\cQ[Y,0]+c\oint R(Y\Gamma'+Y') .
\]
The second term acts only on the clock pair, so the two
charges generate the same transformations of $J$ and $M$.

For a second pair of test functions $Z,G$, let
$[Y,Z]=YZ'-ZY'$ denote the coefficient of the Lie bracket
of the vector fields $Y\partial_y$ and $Z\partial_y$, with
the same convention for the other pairs. Applying
\eqref{eq:currents} to the smeared charges gives
\begin{equation}
 \begin{aligned}
 \{\cQ[Y,F],\cQ[Z,G]\}
 ={}&\cQ\bigl[[Y,Z]-\Lambda[F,G],\,
                 [Y,G]+[F,Z]\bigr]\\
    &-c\oint\bigl(FZ'''+YG'''\bigr).
 \end{aligned}
 \label{eq:algebra}
\end{equation}
The last integral is independent of the dynamical fields and
therefore gives a central term in the charge algebra \cite{Adami:2020ugu,Adami:2022ktn,Witten:1987ty,Barnich:2006av,Taghiloo:2024ewx,Adami:2024rkr}. The
cosmological constant enters the first line through the
bracket of two transformations generated by $M$, a feature
that will allow us to separate the two systems of closure
conditions when $\Lambda\ne0$.

\subsection{Returning to the same frame and moving the cut}
\label{sec:return}

We can now return to the global conditions on the developed
curve. The representation $X=Q+RP$ separates the choice of
a cut from the geometry of the family of rays. In particular,
the periodicity of $R$ and $\Gamma$ allows us to reconstruct
the position and frame from $P$ and $Q$ through
\[
 X=Q+RP,\qquad \ell=A_0e^\Gamma P,\qquad m=P'-DP .
\]
The other null normal is fixed by its orthogonality to $m$
and by $\ell\cdot n=-1$. It remains to determine which shape
data make this reconstruction single-valued after a complete
circuit of $S$.

\paragraph{Closure in Minkowski space.}

In three-dimensional Minkowski space the future null directions
at a point form a circle, which we refer to as the celestial
circle. In an inertial frame with metric of signature $(-,+,+)$,
we represent the direction of angle $\psi$ by the null vector
\[
 l(\psi)=(1,\cos\psi,\sin\psi).
\]
Here $l(\psi)$ has unit time component, whereas the physical
null normal $\ell$ also carries a choice of affine scale.
We work in the component containing the round disk and choose
the orientation for which the angle increases through one
complete turn,
\[
 \psi'(y)>0,\qquad \psi(y+2\pi)=\psi(y)+2\pi .
\]
Writing $P$ as a positive multiple of $l(\psi)$, the
normalization $P'\cdot P'=1$ fixes that multiple to be
$1/\psi'$, since $\partial_\psi l$ has unit norm and is
orthogonal to $l$.

The angular dependence of $P$ determines $M$ through
\eqref{eq:PQ}, while the net displacement of $Q$ is obtained
by integrating $Q'=-JP$. To express the result, we use the
Schwarzian derivative of a function $h$ with $h'\ne0$,
\[
 \Sch(h)=\frac{h'''}{h'}-\frac32
                      \left(\frac{h''}{h'}\right)^2 .
\]
Differentiating $P=l(\psi)/\psi'$ twice and imposing
$Q(2\pi)=Q(0)$ gives
\begin{equation}
 \begin{aligned}
 P&=\frac{l(\psi)}{\psi'},\qquad
 M=-\frac12(\psi')^2-\Sch(\psi),\\
 0&=\oint\frac{J}{\psi'}\,l(\psi) .
 \end{aligned}
 \label{eq:flat}
\end{equation}
While the winding condition makes $P$ and its derivatives
periodic, the last line supplies the three translational conditions
because its components are the integrals of $J/\psi'$
against $1$, $\cos\psi$ and $\sin\psi$. Together these
requirements implement the return of both the position
and the oriented frame.

To see how these three integrals enter the symplectic form,
we express the null normal and the unit tangent in terms of
the angular map $\psi$ as
\[
 \ell=\rho\,l(\psi),\qquad
 m=\partial_\psi l+h\,l(\psi),
\]
where $\rho>0$ fixes the affine scale and $h$ describes the
component of the tangent along the null direction. Comparing
the variation and the angular derivative of $\ell$ with their
frame decompositions gives
\[
 A=\rho\psi',\qquad
 b=\frac{\delta\rho}{\rho}-h\,\delta\psi,\qquad
 W=\frac{\rho'}{\rho}-h\psi' .
\]
In particular, $\delta\rho/\rho=\delta\Gamma-
\delta\psi'/\psi'$. Substitution into $\Theta_D=c\oint Rb$
and integration by parts on the circle produces the coefficient
$c[(R/\psi')'-Rh]=cJ/\psi'$ of $\delta\psi$. Consequently
\begin{equation}
 \Theta_D=c\oint R\,\delta\Gamma+\oint p_\psi\,\delta\psi,
 \qquad p_\psi=\frac{cJ}{\psi'} .
 \label{eq:flatprimitive}
\end{equation}

The second term identifies $p_\psi$ as the momentum conjugate
to the angular map $\psi$. A rigid Lorentz transformation
acts on the celestial circle by a projective transformation,
whose infinitesimal generators have angular components
$1$, $\cos\psi$ and $\sin\psi$. The last equation in
\eqref{eq:flat} therefore says that $\oint p_\psi\,\delta\psi$
vanishes whenever $\delta\psi$ comes from such a transformation.
This is precisely the condition for the momentum to define
a covector on the quotient of angular maps by rigid changes
of Lorentz frame.

Denoting the group of orientation-preserving diffeomorphisms
of the circle by $\Diff^+(S^1)$ and the projective action of
the connected Lorentz group by $\mathrm{PSL}(2,\R)$, the
shape sector in the winding-one component is consequently
described by the cotangent bundle
\[
 T^*\!\left(\Diff^+(S^1)/\mathrm{PSL}(2,\R)\right),
\]
restricted to the data that admit the required regular
embedding and filling. The quotient removes the freedom to
choose a single inertial frame for the whole development,
while the first term of \eqref{eq:flatprimitive} retains the
local boost variable at the boundary \cite{AndradeeSilva:2022iic,AndradeeSilva:2023cci,Witten:1987ty}.

\paragraph{Closure at nonzero cosmological constant.}

When $\Lambda\ne0$, the bracket \eqref{eq:algebra} suggests
combining $J$ and $M$ so that their transformations separate.
Choose a constant $\kappa$ satisfying $\kappa^2=-\Lambda$ and
define the two potentials $T_\pm$ and the corresponding
parameters $\xi_\pm$ by
\begin{equation}
 \begin{aligned}
 T_\pm&=M\pm\kappa J,\qquad
 \xi_\pm=Y\pm\kappa F,\\
 \delta_{\cQ}T_\pm
 &=-\xi_\pm'''+2T_\pm\xi_\pm'+T_\pm'\xi_\pm .
 \end{aligned}
 \label{eq:chiral}
\end{equation}
The second line follows by adding and subtracting the two
equations in \eqref{eq:currents} with the indicated weights.
Each potential responds only to its own parameter, so these
combinations give two commuting systems \cite{Brown:1986nw,Coussaert:1995zp,Adami:2022ktn}, subject to the
reality conditions appropriate to the sign of $\Lambda$.

The geometric reason for this separation is that the
constant-curvature equations give two flat connections on
Lorentz vectors. Let $e$ denote the coframe, so that $e(U)$
is the vector of internal Lorentz components of a spacetime
tangent $U$. We use the cross product defined by
$(a\times b)\cdot d=\epsilon_g(a,b,d)$ in an oriented
orthonormal frame. If $\nabla$ is the Lorentz covariant
derivative on internal vectors, the two connections act on
an internal vector $V$ by
\[
 \nabla^\pm_U V=\nabla_U V\pm\kappa\,e(U)\times V .
\]
In their curvatures, the term linear in $\kappa$ vanishes
by the torsion equation, while the quadratic term cancels
the spacetime curvature by $\kappa^2=-\Lambda$ and the
constant-curvature equation \eqref{eq:spaceform}. This
cancellation makes both connections flat on the disk.

Along $S$ we have $e(\partial_y)=Rm$ and $m\times\ell=\ell$
with our choice of orientation. In frames parallel for the
two flat connections, the coefficient $W$ in the angular
frame equations is consequently shifted to $W\pm\kappa R$,
while $A$ and $B$ remain unchanged. The coefficient $D$ is
shifted by the same amount, and the flat expression for the
potential becomes
\[
 \begin{aligned}
 AB+(D\pm\kappa R)'
       +\frac12(D\pm\kappa R)^2
 &=AB+D'+\frac12D^2-\frac12\Lambda R^2
       \pm\kappa(R'+RD)\\
 &=M\pm\kappa J .
 \end{aligned}
\]
Thus the same two potentials that separate the Poisson
brackets also describe the return of the two flat frames \cite{Brown:1986nw,Adami:2022ktn,Witten:1987ty}.

To test this return, associate to each potential the
Hill equation, a second-order linear equation with periodic
coefficients,
\[
 \chi_\pm''-\frac12T_\pm\chi_\pm=0 .
\]
For either sign, choose two independent solutions $\chi_1$
and $\chi_2$ and form their ratio $z=\chi_1/\chi_2$. At
a zero of $\chi_2$ we may use the reciprocal ratio, so
$z$ defines a map to the projective line. Since the
equation has no first derivative term, the Wronskian
$\chi_1'\chi_2-\chi_1\chi_2'$ is constant. Differentiating
$z$ gives $z''/z'=-2\chi_2'/\chi_2$, so that
\[
 \Sch(z)=\left(\frac{z''}{z'}\right)'
         -\frac12\left(\frac{z''}{z'}\right)^2
        =-2\frac{\chi_2''}{\chi_2}=-T_\pm .
\]
Changing the basis of solutions replaces $z$ by a fractional
linear transformation and leaves its Schwarzian derivative
unchanged.

The matrix relating a basis of solutions after a full
circuit to its initial value is the monodromy matrix of
this equation. Conservation of the Wronskian gives it unit
determinant, so a scalar monodromy matrix is either the
identity or its negative, both of which act trivially on
the ratio $z$. In the component near the round disk one
may parametrize the projective maps by angles $\phi_\pm$
and write
\begin{equation}
 \begin{aligned}
 T_\pm&=\mathcal T(\phi_\pm),\\
 \mathcal T(\phi)&=-\Sch(e^{\ii\phi})
             =-\frac12(\phi')^2-\Sch(\phi).
 \end{aligned}
 \label{eq:Sch}
\end{equation}
For a real angular map, $e^{\ii\phi}$ and $\tan(\phi/2)$
give the same Schwarzian derivative because they are related
by a fractional linear transformation.

For anti-de Sitter space we take $\kappa=\sqrt{-\Lambda}$,
so the two potentials are real and their angular maps each
wind once around the circle in the disk component. Since
we work on the universal cover, we must also verify that
the lifted curve returns to the same value of the unwrapped
time coordinate. For de Sitter space we take
$\kappa=\ii\sqrt{\Lambda}$, so real $J$ and $M$ give
complex conjugate potentials. The corresponding projective
curve is then a complex immersion close to the equatorial
circle of the complex projective line.

There is a further distinction between the return of a
vector frame and that of a frame lifted to the spin group.
The polar frame adapted to a round disk makes one full
spatial turn along its boundary. A rotation through $2\pi$
returns the vector frame to itself but lifts to $-\one$ in
the spin representation, where $\one$ is the identity
matrix. Since the two possible signs are discrete, a smooth deformation
within this component preserves the sign of the lift. For more
general immersions, scalar
monodromy alone determines neither the appropriate lift
nor the existence of a smooth disk filling, so these
conditions must be checked separately.


A common reference configuration for the three signs of
$\Lambda$ is a round circle of circumference $2\pi r_0$,
with $r_0>0$ chosen so that the required expansions have
opposite signs. In a uniform angular coordinate the data
are
\[
 R=r_0,\qquad J=0,\qquad M=-\frac12,\qquad
 AB=\frac12(\Lambda r_0^2-1).
\]
Since $R'=J=0$ implies $D=0$, the last relation follows
directly from the definition of $M$. On this configuration,
$\cB_J$ vanishes and $\cL_M=-\partial_y^3-\partial_y$.
The parameters that leave both shape functions unchanged
therefore satisfy
\[
 Y'''+Y'=0,\qquad F'''+F'=0 .
\]
The periodic solutions of each equation are spanned by
$1$, $\cos y$ and $\sin y$. These six independent parameters
form the stabilizer of the reference data and account for
the six rigid motions of the model geometry. For a deformed
circle their representatives in the angular coordinate
depend on the shape, a fact that enters the construction of
canonical coordinates in Appendix~\ref{app:A}.

\paragraph{Affine transport and Hamiltonian evolution of a cut.}

We now examine how the symplectic description depends on the
prescription used to move the boundary along the null rays.
Let $t$ label the family of cuts and let a dot denote
differentiation with respect to $t$. If we advance every
generator at unit affine speed while keeping its affine
normalization fixed, the only nonzero rate in
\eqref{eq:Hrim} is $f_0=1$. The Hamiltonian is then
$-c\oint A$, and the variations of the frame coefficients
give
\[
 \begin{aligned}
 \dot R&=A,& \dot A&=0,\\
 \dot W&=-\frac{AW}{R},&
 \dot B&=\Lambda R+\left(\frac{W}{R}\right)'
                         +\frac{W^2}{R}.
 \end{aligned}
\]
These are precisely the characteristic equations evaluated
on the moving cut, with $t$ playing the role of affine
parameter.

A different question arises if we prescribe the rate of
change of the length density itself. Suppose that the desired
motion is $\dot R=v_0(t,y,R)$, where $v_0$ is a given smooth
function. The corresponding affine speed $f_0=v_0/A$ now
depends on the data. If we keep the frame normalization
fixed, \eqref{eq:contract} pairs this motion with a variation
$\delta$ to give
\[
 -c\oint\frac{v_0}{A}\,\delta A
 =-c\oint v_0\,\delta\Gamma .
\]
When $v_0$ depends on $R$, this one-form need not be closed
and hence need not be the variation of a Hamiltonian.
The distinction is important because the derivation of
\eqref{eq:Hrim} held all four prescribed rates fixed.

The canonical pair in \eqref{eq:split} gives a natural
Hamiltonian evolution that realizes the prescribed motion
of $R$ while leaving the shape unchanged. Choosing the
Hamiltonian to be linear in $p_R=-c\Gamma$, we obtain
\begin{equation}
 \begin{aligned}
 H_v&=-c\oint v_0(t,y,R)\,\Gamma,\\
 \dot R&=v_0,\qquad
 \dot\Gamma=-\frac{\partial v_0}{\partial R}\Gamma,
 \qquad \dot J=\dot M=0 .
 \end{aligned}
 \label{eq:lift}
\end{equation}
The variation of $v_0$ in $H_v$ supplies the additional
term proportional to $\delta R$, which determines the
change in rapidity required by this Hamiltonian evolution.

To compare the two prescriptions over a finite displacement,
let $R_i(y)$ and $\Gamma_i(y)$ be the initial values and
write $R(t,y)=F_t(y,R_i(y))$ for the solution of the first
evolution equation. Differentiating that equation with
respect to $R_i$ gives
\[
 \partial_t\!\left(\frac{\partial F_t}{\partial R_i}\right)
 =\frac{\partial v_0}{\partial R}
                 \frac{\partial F_t}{\partial R_i}.
\]
It follows from \eqref{eq:lift} that the product of
$\Gamma$ and $\partial F_t/\partial R_i$ is constant along
the flow. Since the initial map is the identity, the finite
transformation is
\[
 R=F_t(y,R_i),\qquad
 \Gamma=\frac{\Gamma_i}{\partial F_t/\partial R_i}.
\]

For the inner cut $R=\ve R_i$ the canonical transformation
therefore sends $\Gamma_i$ to $\Gamma_i/\ve$, preserving
$c\oint\delta R\wedge\delta\Gamma$. Transporting the original
affine normalization to the same cut instead keeps $\Gamma_i$
fixed and multiplies the clock contribution by $\ve$. The
difference $(1-\ve)\Omega_{\rm cl}$ is exactly the
symplectic contribution of the intervening null annulus
computed above. The two prescriptions reach the same
intrinsic cut but assign different normal frames to it.


When two regions are joined along a common circle, their
boundary contributions can be compared only after the angular
labels and normal frames have been identified. Let the
subscripts $+$ and $-$ now distinguish the two regions.
After expressing the two ordered frames in the same orientation,
write $y_-=Y(y_+)$ for the identification of their angular
coordinates, with $Y'>0$. Let $\gamma(y_+)$ denote the
rapidity of the relative boost, so that
\[
 \ell_+=e^\gamma\,\ell_-\circ Y,\qquad
 n_+=e^{-\gamma}\,n_-\circ Y .
\]
Here $U_-\circ Y$ means that the quantity $U_-$ is evaluated
at $y_-=Y(y_+)$, and primes on $Y$ and $\gamma$ denote
derivatives with respect to $y_+$.

The common length element gives $R_+=Y'R_-\circ Y$, while
the expansion along $\ell$ also acquires the boost factor,
so that $A_+=Y'e^\gamma A_-\circ Y$. Using the same numerical
reference value $A_0$ in the two markings, this gives the
transformation law for $\Gamma$. For the normal connection,
the corresponding relation is
\[
 W_+=Y'W_-\circ Y+\gamma' .
\]
Subtracting the derivative of the transformed rapidity then
gives
\[
 D_+=Y'D_-\circ Y-\frac{Y''}{Y'} .
\]
The term proportional to $Y''$ cancels against the derivative
of the Jacobian in $R_+'$ when forming $J_+$. In the
combination $D_+'+D_+^2/2$ the remaining derivatives of $Y$
assemble into the Schwarzian derivative. The full matching
conditions are therefore
\begin{equation}
 \begin{aligned}
 R_+&=Y'R_-\circ Y,\\
 \Gamma_+&=\Gamma_-\circ Y+\gamma+\log Y',\\
 J_+&=(Y')^2J_-\circ Y,\\
 M_+&=(Y')^2M_-\circ Y-\Sch(Y).
 \end{aligned}
 \label{eq:match}
\end{equation}
The last two equations reproduce the angular transformations
in \eqref{eq:currents} when the identification is infinitesimally
close to the identity \cite{Donnelly:2016auv,Speranza:2017gxd,Chandrasekaran:2019ewn,Adami:2022ktn,Adami:2023fbm,Adami:2024gdx,Freidel:2021cjp,Speranza:2022lxr}.

As long as the two copies of the boundary are retained,
their relative identification specifies which generators
and which choices of affine normalization are to be compared.
Once the matching conditions are imposed and the regions
are joined, a common transformation acts on both copies of
the same geometric data. Because the two regions induce
opposite orientations on
the common circle, their contributions to the charge of this
transformation cancel. The relative choice of frame can thus
be measured at an exposed boundary, while a common change of
the matched frame carries no charge on the internal circle.

\section{Quantization and dynamics on a capped cone}\label{sec:quant}

The classical analysis has identified the data on the common
circle $S$ that determine the geometry of the two null
hypersurfaces. We now wish to prepare quantum states of this
geometry and to compute amplitudes for deformations of the
circle. A useful starting point is to ask which degrees of
freedom can fluctuate when the circumference of $S$ is held
fixed.

In four spacetime dimensions, fixing the total area of a cut
leaves room for fluctuations both in the distribution of area
among the generators and in the two radiative polarizations.
In three dimensions the corresponding quantity is the
circumference $L$. Since the cuts are one-dimensional, their
shear vanishes identically and there are no independent
radiative data along the generators. Even at fixed $L$,
however, we can vary the proper separation of neighbouring
marked generators and the shape of the family of null rays.
The separation of the classical symplectic form into clock
and shape contributions allows us to treat these two kinds
of fluctuations independently.

To see why we shall also need to compare states of different
circumferences, consider a displacement of $S$ along the
outgoing null normal $\ell$. If $f(y)$ is the infinitesimal
affine displacement of the generator labelled by $y$, the
corresponding changes in the length density and circumference
are
\[
 \delta R(y)=A(y)f(y),\qquad
 \delta L=\oint A(y)f(y),
\]
where $A$ is the initial rate of change of $R$ along $\ell$
and $\oint$ denotes integration over one period of $y$.
A displacement supported on a small arc of $S$ can therefore
change the total length. Even when a later displacement
restores the original circumference, the intermediate states
enter the amplitude for the combined operation.

There is a further geometric restriction on the states over
which we may sum. The null hypersurfaces must remain embedded
until they reach their inner cuts, and the two null expansions
must retain the signs required by the chosen time orientations.
An unrestricted Gaussian in local coordinates on the space
of shapes can assign positive weight to configurations that
violate these conditions. We shall first identify a family
of admissible data at fixed cap parameter $0<\ve<1$ and then
construct a resolution of the identity supported on this
family. The resulting inner product will allow us to compare
amplitudes computed with and without an intermediate cut.

\subsection{Admissible data and states at fixed length}
\label{sec:labels}

\paragraph{The circumference and the distribution of length.}

Let $y$ be the angular coordinate of period $2\pi$ that labels
the null generators on $S$. Since the length element is
$R(y)\,\dd y$, the fraction of the circumference contained
in the interval from $y$ to $y+\dd y$ is $\rho(y)\,\dd y$,
where
\[
 L=\oint R,\qquad \rho(y)=\frac{R(y)}{L},\qquad
 \oint\rho=1 .
\]
For example, the fraction of the circumference between two
fixed marks $y_1$ and $y_2$ is $\int_{y_1}^{y_2}\rho(y)\,\dd y$.
This fraction can vary while $L$ remains fixed, which is why
the distinction between the circumference and the length
profile matters once the generators have been marked.

We take as reference geometries the round disks of
Section~\ref{sec:return}, with circumferences in an interval
$(L_-,L_+)$ satisfying $0<L_-<L_+$. On a round circle of
radius $r_0=L/(2\pi)$ the initial rates of change of the
length density along $\ell$ and $n$ obey
\[
 AB=\frac12\bigl(\Lambda r_0^2-1\bigr).
\]
For a positive cosmological constant we therefore choose
$L_+<2\pi/\sqrt{\Lambda}$, so that the product $AB$ stays
strictly negative throughout the reference family.

To parametrize positive profiles of unit integral, we write
$\rho$ as a normalized exponential and expand its logarithm
in real Fourier modes. For each integer $n\geq1$ there are
two orthonormal modes,
\[
 \frac{\cos(ny)}{\sqrt{\pi}},\qquad
 \frac{\sin(ny)}{\sqrt{\pi}} .
\]
We denote them collectively by $e_j(y)$, with $j$ specifying
both the frequency $n_j$ and the choice of sine or cosine.
Assigning a real coordinate $X_j$ to each mode, we set
\begin{equation}
 \begin{aligned}
 R(y)&=L\rho(y),\qquad
 \rho(y)=\frac{e^{h(y)}}{\displaystyle\oint e^h},\\
 h(y)&=\sum_{j:\,n_j\geq1}
       \epsilon_j\tanh(X_j)\,e_j(y),\qquad
 \epsilon_j=\delta_h e^{-\tau n_j}.
 \end{aligned}
 \label{eq:profile}
\end{equation}
The constant mode of $h$ drops out because adding a constant
multiplies the numerator and denominator of $\rho$ by the
same factor. When all $X_j$ vanish, the profile is uniform
and $R=L/(2\pi)$.

The positive constants $\delta_h$ and $\tau$ control the
amplitude and the angular regularity of the allowed profiles.
The use of $\tanh(X_j)$ allows each $X_j$ to range over the
whole real line while keeping the magnitude of the corresponding
Fourier coefficient below $\epsilon_j$. Since each angular
derivative contributes a power of $n_j$, the exponential
decay of $\epsilon_j$ gives a uniform bound on every fixed
number of derivatives of $h$. This choice will allow us to
use Gaussian wavefunctions in the $X_j$ without leaving the
prescribed neighbourhood of the uniform profile.


To determine how the change of variables affects the symplectic
structure, recall that the momentum conjugate to the length
density is $p_R=-c\Gamma$, where $\Gamma$ is the rapidity of
the chosen null frame and the boost charge per unit length
is $c=1/(8\pi G_N)$, with $G_N$ Newton's constant.
Varying \eqref{eq:profile} at fixed generator labels gives
\[
 \delta\rho=\rho\left(\delta h-\oint\rho\,\delta h\right),
 \qquad
 \delta R=\rho\,\delta L+L\,\delta\rho .
\]
The subtraction in the first equation ensures that
$\oint\delta\rho=0$. Consequently the first term in
$\delta R$ changes the circumference at fixed profile, while
the second redistributes a fixed total length among the
generators.

Substituting this decomposition into the canonical one-form
of the clock sector gives
\[
 \oint p_R\,\delta R
 =P_L\,\delta L+\oint R(p_R-P_L)\,\delta h,
 \qquad P_L=\oint\rho\,p_R .
\]
The momentum $P_L$ conjugate to the circumference is thus the
proper-length average of the local momentum $-c\Gamma$.
A uniform boost shifts $p_R$ and $P_L$ by the same amount
and leaves their difference unchanged.

For the subsequent quantization it is convenient to replace
the bounded length coordinate by a dimensionless coordinate
$x$ ranging over $\R$. We choose a monotone map $L(x)$
from $\R$ onto $(L_-,L_+)$ and denote the momenta conjugate
to $x$ and $X_j$ by $p_x$ and $P_j$, respectively. Using
$\delta\tanh(X_j)=\operatorname{sech}^2(X_j)\,\delta X_j$,
we obtain
\begin{equation}
 \begin{aligned}
 L(x)&=L_-+\frac{L_+-L_-}{1+e^{-x}},\qquad
 p_x=\frac{\dd L}{\dd x}P_L,\\
 P_j&=\epsilon_j\operatorname{sech}^2(X_j)
        \oint e_j R(p_R-P_L),\\
 \oint p_R\,\delta R&=p_x\,\delta x+\sum_jP_j\,\delta X_j .
 \end{aligned}
 \label{eq:profilemom}
\end{equation}
Fixing $L$ and identifying configurations related by the
Hamiltonian flow of $L$ removes the single canonical pair
$(x,p_x)$. The profile pairs $(X_j,P_j)$ remain available
to describe fluctuations at fixed circumference. If we fix
the entire intrinsic metric in the chosen labelling and
perform the corresponding reduction, these profile pairs
are removed as well.


Having separated the overall length from its angular
distribution, we turn to the data that describe the shape
of the null rays. We use the real canonical coordinates
$(q_j,k_j)$ constructed in Appendix~\ref{app:A}, in which
the shape part of the symplectic form reads
\[
 \Omega_{\sh}=\sum_{j:\,n_j\geq2}
                    \delta k_j\wedge\delta q_j .
\]
The construction first imposes the return of the developed
position and frame around $S$ and removes the freedom to
apply a rigid isometry to the entire disk. At the round
solution the constant and first harmonics in the two
deformation parameters generate precisely these rigid
motions. This accounts for the absence of the modes
$n_j=0,1$ in the shape sector, even though the first
harmonics of the length profile are retained.

Rescaling $q_j$ and $k_j$ by reciprocal constants preserves
the symplectic form and allows both coordinates to have
the dimensions of the square root of action. In each
canonical plane we choose a disk centred on the reference
configuration and restrict the data to
\begin{equation}
 q_j^2+k_j^2\leq d_j^2,\qquad
 d_j=\delta_s e^{-\tau n_j},\qquad \delta_s>0 .
 \label{eq:domain}
\end{equation}
Here $\delta_s$ sets the scale of the shape fluctuations,
while the same decay parameter $\tau$ as in
\eqref{eq:profile} controls the higher harmonics. Each disk
in \eqref{eq:domain} is a region in the phase space of one
mode, distinct from the spacelike disk bounded by $S$.

The reason for keeping $\ve$ strictly positive can be seen
on the round solutions. Since the inner cuts have length
element $\ve R(y)\,\dd y$, their reference radii are bounded
below by $\ve L_-/(2\pi)$. Thus the reference annuli end before the generators focus,
with a uniform lower bound on the separation of the cuts
from the vertices. Using this uniform lower bound,
Appendix~\ref{app:A} shows that $\delta_h$ and $\delta_s$
can be chosen sufficiently small for $-AB$ to remain bounded
away from zero, for both null hypersurfaces to remain embedded,
and for each inner cut to admit a spacelike cap.

The smallness assumption enters only after we have solved
the nonlinear constraints and the global closure conditions.
It controls the range of canonical coordinates for which the
resulting exact geometries remain admissible. When we subsequently remove the cutoff on the
number of angular modes, we keep $\ve$, $\delta_h$, $\delta_s$
and $\tau$ fixed.

\paragraph{Quantization of a bounded shape mode.}

The restriction \eqref{eq:domain} raises a question about
the quantum resolution of the identity. Consider a single
canonical pair $(q,k)$ with $q^2+k^2\leq d^2$. At zero elapsed
time the propagator must act as the identity on the space of
states. In the usual Weyl prescription on the full canonical
plane, this operator corresponds to the constant symbol $1$.
Restricting the phase space integral to the disk replaces
that symbol by the indicator function of the disk.

To see the effect of this replacement, denote the Weyl
quantization of a symbol $a$ by $\operatorname{Op}_{\rm W}(a)$.
The squared Hilbert--Schmidt norm of an operator $T$ is
$\Tr(T^\dagger T)$ whenever the trace is finite. For the
indicator of the disk the Weyl norm identity gives
\[
 \left\|\operatorname{Op}_{\rm W}
   \bigl(\one_{\{q^2+k^2\leq d^2\}}\bigr)\right\|_{\rm HS}^2
 =\frac{1}{2\pi\hbar}\int_{q^2+k^2\leq d^2}\dd q\,\dd k
 =\frac{d^2}{2\hbar}.
\]
The identity on the infinite-dimensional Schr\"odinger space
has infinite Hilbert--Schmidt norm \cite{Folland89}, since every orthonormal
basis vector contributes unity to the trace. A restriction
of the integration range alone would therefore fail to
reproduce the propagator even at zero time.

We instead choose the space of wavefunctions and its inner
product together, so that integration over the allowed
labels gives the identity on that space. We use a holomorphic
polarization, in which the two real coordinates of a shape
mode are combined into a complex coordinate $z_j$ and the
wavefunctions depend holomorphically on $z_j$. This is a
choice of quantization in addition to the classical
restriction \eqref{eq:domain}.

For each mode let $b_j$ be the squared radius of its disk
in the dimensionless coordinate $z_j$. We equip this disk
with a normalized Gaussian measure and denote its unnormalized
radial moments by $m_l(b_j)$, where $l$ is a nonnegative
integer. Explicitly, our conventions are
\begin{equation}
 \begin{aligned}
 z_j&=\frac{q_j-\ii k_j}{\sqrt{2\hbar}},\qquad
 b_j=\frac{d_j^2}{2\hbar},\\
 m_l(b)&=\int_0^b s^l e^{-s}\,\dd s,\\
 \dd\mu_j(z_j)&=
 \frac{\one_{\{|z_j|^2\leq b_j\}}e^{-|z_j|^2}}
      {\pi m_0(b_j)}\,\dd^2z_j .
 \end{aligned}
 \label{eq:mu}
\end{equation}
Here $\dd^2z$ is the Euclidean area measure on the complex
plane, $\one_E$ is the indicator of a set $E$, and $s=|z|^2$
is the squared radial coordinate. The normalization follows
from $\dd^2z=\tfrac12\dd s\,\dd\theta$ in polar coordinates
$z=\sqrt{s}\,e^{\ii\theta}$ and $m_0(b)=1-e^{-b}$.


Now consider a single disk of squared radius $b$ with measure
$\mu_b$ given by \eqref{eq:mu}. Angular integration makes
the monomials orthogonal, while the radial moments determine
their squared norms,
\[
 \int \bar z^{\,l}z^{\,l'}\,\dd\mu_b
 =\delta_{ll'}\frac{m_l(b)}{m_0(b)} .
\]
Here $\delta_{ll'}$ is the Kronecker delta, so normalizing
each monomial gives the holomorphic basis
\begin{equation}
 e_l^{(b)}(z)=
 \left(\frac{m_0(b)}{m_l(b)}\right)^{1/2}z^l,
 \qquad l=0,1,2,\ldots .
 \label{eq:basis}
\end{equation}
We denote the vector represented by $e_l^{(b)}$ by $\ket{l}$,
so that $\ket{0}$ is the normalized constant function.

To combine the shape modes, let
$\mu=\bigotimes_{j:\,n_j\geq2}\mu_j$ be the product of the
one-disk probability measures. We begin with holomorphic
polynomials that depend on only finitely many of the $z_j$,
often called cylinder polynomials, and take their closure
in $L^2(\mu)$. The resulting Hilbert space $\cH_{\sh}$ has
an orthonormal basis consisting of the products
\[
 \prod_{j:\,n_j\geq2}e_{l_j}^{(b_j)}(z_j),
 \qquad l_j=0\quad\text{for all but finitely many }j .
\]
This construction allows arbitrarily many modes to be excited
while providing a common reference state for the remaining
factors.

For the length profile we choose the coordinates $X_j$ to
be independent standard Gaussian variables in the reference
measure $\nu$. Because the coefficients in \eqref{eq:profile}
are bounded functions of $X_j$, every such profile satisfies
the prescribed mode bounds. Combining the profile and shape
sectors, we obtain the Hilbert space $\cK$ at a specified
circumference and the regular Hilbert space $\cH$ in which
the circumference can fluctuate,
\begin{equation}
 \begin{aligned}
 \nu&=\bigotimes_{j:\,n_j\geq1}\mathcal N(0,1),\\
 \cK&=L^2(\nu)\otimes\cH_{\sh},\\
 \cH&=L^2(\R,\dd x)\otimes\cK .
 \end{aligned}
 \label{eq:H}
\end{equation}
The same space $\cK$ describes the remaining degrees of
freedom at each allowed value of $L$. A state in $\cH$ can
therefore be written as a $\cK$-valued wavefunction $\Psi(x)$
with squared norm $\int_{\R}\|\Psi(x)\|_{\cK}^2\,\dd x$.
A state at one prescribed circumference is described directly
in the corresponding copy of $\cK$, since a single value of
$x$ has zero Lebesgue measure in $\cH$.

At fixed $L$ the constant function in the product measure
$\nu\otimes\mu$ is a normalized reference vector. If the
entire length density is prescribed, the profile factor
$L^2(\nu)$ is absent and the remaining space is $\cH_{\sh}$.
In the representation with fluctuating profiles, translations
of the $X_j$ must account for the change in the Gaussian
measure. For a displacement $s$ of a single coordinate the
unitary translation acts by
\[
 (U_j(s)\Psi)(\ldots,X_j,\ldots)
 =e^{sX_j/2-s^2/4}\Psi(\ldots,X_j-s,\ldots).
\]
The exponential is the square root of the ratio of the
Gaussian densities at $X_j-s$ and $X_j$. Equivalently, on
any finite set of active coordinates we may absorb the square
root of the density into the wavefunction and translate the
resulting half-density with respect to Lebesgue measure.

\paragraph{Shape observables, the resolution of the identity and the spectrum of a single shape mode.}

The preceding choice of inner product determines how functions
of the admissible shape data enter a matrix element. Let $\cP$
be the orthogonal projection from $L^2(\mu)$ onto $\cH_{\sh}$.
For a bounded function $f$ of the shape labels, multiplication
by $f$ need not preserve holomorphicity. Projecting the result
back onto $\cH_{\sh}$ defines the Toeplitz operator $T_f$ \cite{Berezin:1974du,Bordemann:1993zv},
whose matrix elements are
\[
 T_f=\cP f\cP\big|_{\cH_{\sh}},\qquad
 \ip{\Phi}{T_f\Psi}=\int\overline{\Phi(z)}f(z)\Psi(z)\,\dd\mu(z).
\]
Here $z$ denotes the collection of all shape coordinates,
and $f$ between the projections denotes multiplication by
that function. Taking $f=1$ reproduces the inner product on
$\cH_{\sh}$, so the integral over admissible labels gives
the required identity operator.

More generally, a measurable set $E$ of shape configurations
is assigned the positive operator $T_{\one_E}$. These operators
form a positive operator-valued measure, with probability
$\int_E|\Psi|^2\,\dd\mu$ in a normalized shape state $\Psi$.
The operator $T_f$ is the first moment of $f$ with respect
to this measure. In this way the geometric restrictions hold
on every label used in the resolution, even when the operators
associated with different functions of those labels fail to
commute.

A distinction arises when an observable is nonlinear in the
shape data. Evaluating $fg$ at a single label gives $T_{fg}$,
whereas two successive operator insertions introduce a projection
between the multiplications by $g$ and $f$. Inserting
$\one=\cP+(\one-\cP)$ in the expression for $T_{fg}$ gives
\begin{equation}
 T_fT_g=T_{fg}-\cP f(\one-\cP)g\cP .
 \label{eq:contact}
\end{equation}
For $f=\bar g$ the difference is positive, as can be seen
directly from
\[
 \ip{\Psi}{(T_{|g|^2}-T_g^\dagger T_g)\Psi}
 =\|(\one-\cP)g\Psi\|^2 .
\]
In particular, the classical term $J^2$ in the transverse
Hamiltonian gives $T_{J^2}$, whereas two successive insertions
of the shape observable $J$ give $T_J^2$. The same distinction
will enter the comparison of a source with its reflection
across a cut.


We can see the effect of the projection explicitly on a single
disk of squared radius $b$. In the state $\ket{l}$, the
probability density of $s=|z|^2$ is $s^l e^{-s}/m_l(b)$ on
$[0,b]$. We denote its mean by $r_l=m_{l+1}(b)/m_l(b)$ and
set $r_{-1}=0$ to include the lowest basis state in the
formulas below.

Multiplication by $z$ preserves holomorphicity and raises
the degree of a monomial by one, while its adjoint
$T_{\bar z}=T_z^\dagger$ lowers the degree. Inverting the
definition of $z$ in \eqref{eq:mu} gives
\[
 T_q=\sqrt{\frac{\hbar}{2}}(T_z+T_z^\dagger),\qquad
 T_k=\ii\sqrt{\frac{\hbar}{2}}(T_z-T_z^\dagger).
\]
Using the normalization factors in \eqref{eq:basis} and
the identity $(q^2+k^2)/2=\hbar|z|^2$, we obtain
\begin{equation}
 \begin{aligned}
 T_z\ket{l}&=\sqrt{r_l}\ket{l+1},\\
 [T_q,T_k]\ket{l}&=\ii\hbar(r_l-r_{l-1})\ket{l},\\
 T_{(q^2+k^2)/2}\ket{l}&=\hbar r_l\ket{l}.
 \end{aligned}
 \label{eq:diskshift}
\end{equation}
The effect of the intermediate projection in \eqref{eq:contact}
can now be read off from the difference between the two
quantizations of the quadratic expression,
\[
 \left(T_{(q^2+k^2)/2}-\frac{T_q^2+T_k^2}{2}\right)\ket{l}
 =\frac{\hbar}{2}(r_l-r_{l-1})\ket{l}.
\]

The large-$l$ behaviour follows from the way the radial
probability distribution changes with the degree of the
monomial. Passing from $\ket{l}$ to $\ket{l+1}$ multiplies
this distribution by $s/r_l$. If $\langle\,\cdot\,\rangle_l$
denotes expectation in the original radial distribution,
the change in its mean is
\[
 r_{l+1}-r_l
 =\frac{\langle s^2\rangle_l-\langle s\rangle_l^2}
        {\langle s\rangle_l}>0 .
\]
The inequality is strict because the radial distribution
has nonzero variance. As $l$ increases, the factor $s^l$
concentrates the probability arbitrarily close to the edge
$s=b$, and hence $r_l$ increases to $b$.

For comparison, if one formally extends the radial integral
of a single mode to the whole complex plane at fixed $l$,
then $m_l(\infty)=l!$ and $r_l=l+1$. The commutator in
\eqref{eq:diskshift} then reduces to $\ii\hbar$ on every
basis vector. At finite $b$, the same difference
$r_l-r_{l-1}$ tends to zero as $l$ increases, so the effect
of the boundary of the disk is particularly pronounced in
states of high degree.

We have thus obtained an infinite sequence of mutually
orthogonal states whose eigenvalues of the quadratic
observable approach the finite upper bound
$\hbar b=d^2/2$. Consequently, a bound on the classical
amplitude of a shape mode does not by itself bound the
number of quantum states carried by that mode. This feature
of the chosen quantization will enter the state counting
problem below.

\subsection{Relative action operators and the physical inner product}
\label{sec:source}

The construction at fixed circumference gives us a space of states
for the length profile and the shape of the null generators. To
compute a transition amplitude, we must also specify how a
deformation of the geometry acts on these states. In particular,
a displacement of part of the common circle $S$ can change its
circumference, so a sequence of deformations can pass through
several values of $L$ even when the initial and final lengths agree.

To determine the inner product, consider two preparations that
begin with the same incoming state. Their overlap can be computed
by following the second preparation forwards and the first one
backwards, or by cutting the history at $S$ and summing over a
complete set of intermediate states. The two calculations must
give the same result for every pair of preparations. To keep track of the change in
circumference at the intermediate circle, we shall vary the boost
of one normal frame relative to the other.

\paragraph{State preparations and transition from classical phase to operators}

Let $H$ be the reduced Hamiltonian generating the reference
evolution between times $t_i$ and $t_f$. Following the relative
action construction of \cite{Buchholz:2019rem,Chandrasekaran:2026uzk}, we add to the action a
functional $F$ of the form
\[
 F=\int_{t_i}^{t_f} f(t)\,\dd t ,
 \qquad H_F(t)=H(t)-f(t).
\]
Here $f(t)$ is a real function of the canonical data at time $t$,
with support in the interval during which the preparation acts.
For example, to probe an observable $O$ one can take
$f(t)=j(t)O(t)$, where the prescribed function $j(t)$ controls
the strength and duration of the coupling. Since the action contains $-H$, adding the source $F$
amounts to replacing $H$ by $H-f$.

Recall that $x$ parametrizes the total circumference $L(x)$,
the $X_j$ describe its distribution among the marked generators,
and the pairs $(q_j,k_j)$ describe the shape. In these coordinates
a history contributes the phase $\exp(\ii I_H/\hbar)$, where
\begin{equation}
 \begin{aligned}
 I_H={}&\int_{t_i}^{t_f}\dd t\,\bigg[
    p_x\dot x+\sum_{j:\,n_j\geq1}P_j\dot X_j\\
 &\hspace{22mm}
    +\frac12\sum_{j:\,n_j\geq2}(k_j\dot q_j-q_j\dot k_j)-H
    \bigg]+[\chi]_{t_i}^{t_f}.
 \end{aligned}
 \label{eq:reducedaction}
\end{equation}
A dot denotes a time derivative and $n_j$ is the angular
frequency of mode $j$. The momenta conjugate to $x$ and $X_j$
are $p_x$ and $P_j$, respectively. In the shape sector we have
chosen a symmetric expression for the canonical one-form, since
\[
 \frac12(k_j\dot q_j-q_j\dot k_j)
 = k_j\dot q_j-\frac12\frac{\dd}{\dd t}(q_jk_j).
\]
The endpoint contribution $[\chi]_{t_i}^{t_f}=\chi(t_f)-\chi(t_i)$
collects such total derivatives together with the joint terms
where boundary segments meet.


To compose short intervals of evolution using \eqref{eq:reducedaction},
we must specify how to sum over the intermediate states. For the real coordinates we use the
midpoint prescription, while for the shape modes we insert the
holomorphic resolution of the identity on the admissible disks.
The polarization and the local correction required in the
short-time limit are additional inputs to the quantization,
as explained in Appendix~\ref{app:C}.

For a finite set of active real coordinates $\bm X=(x,X_1,\ldots,X_m)$,
we write the conjugate
momenta as $\bm p=(p_x,P_1,\ldots,P_m)$ and the shape labels as $z$. A factor
$e^{-\ii\bm s\cdot\bm p/\hbar}$ in the Hamiltonian translates
the real coordinates by the vector $\bm s$. Indeed, if the
incoming and outgoing positions are $\bm X_i$ and $\bm X_f$,
the momentum integral gives
\[
 \int\frac{\dd^{m+1}\bm p}{(2\pi\hbar)^{m+1}}\,
 e^{\ii\bm p\cdot(\bm X_f-\bm X_i-\bm s)/\hbar}
 =\delta^{(m+1)}(\bm X_f-\bm X_i-\bm s),
\]
where the delta distribution enforces $\bm X_f=\bm X_i+\bm s$.
At a given outgoing position $\bm X$, the incoming position is
therefore $\bm X-\bm s$ and the midpoint is $\bm X-\bm s/2$.

For a Hamiltonian expanded in these translations, the resulting
operator acts on a wavefunction $\Psi$ according to
\begin{equation}
 \begin{aligned}
 H_F(\bm X,\bm p,z)
 &=\sum_{\bm s}e^{-\ii\bm s\cdot\bm p/\hbar}h_{\bm s}(\bm X,z),\\
 (\widehat H_F\Psi)(\bm X)
 &=\sum_{\bm s}
    T_{h_{\bm s}(\bm X-\bm s/2,\,\cdot)}\Psi(\bm X-\bm s).
 \end{aligned}
 \label{eq:mid}
\end{equation}
For each fixed midpoint, $T$ denotes the projection of
multiplication by $h_{\bm s}$ onto holomorphic shape states.
The dot in the subscript marks the argument on which this
projection acts. We have absorbed the
square root of the Gaussian density of the active profile
coordinates into $\Psi$, so that translations act on these
half-densities by shifting their arguments. Reversing the step
leaves its midpoint fixed, and $T_h^\dagger=T_{\bar h}$.
Consequently the relation $h_{-\bm s}=\overline{h_{\bm s}}$
ensures Hermiticity for finite or norm-convergent sums.


Let $U_F(t_f,t_i)$ denote the unitary propagator generated by
$\widehat H_F$, and let $U_0(t_f,t_i)$ be the propagator with
the source switched off. Composing the perturbed evolution
with the inverse reference evolution gives an operator on the
incoming states,
\[
 S_I(F)=U_0(t_f,t_i)^\dagger U_F(t_f,t_i),
 \qquad I=I_H .
\]
Geometrically, this composition identifies the final surfaces
of the two histories and leaves both open ends on the initial
surface. In particular, $S_I(0)=\one$, while adding a constant
$a$ to the perturbed action multiplies $S_I(F)$ by the phase
$e^{\ii a/\hbar}$.

We shall need to compare preparations both when we change
the reference action and when we apply two sources in succession.
Let $V$ be the change in the reference action, and let $G$ and $F$
act in the presence of a common source $N$. If the support of $F$
lies entirely to the future of that of $G$, the two composition
rules take the form
\begin{equation}
 \begin{aligned}
 S_{I+V}(F)&=S_I(V)^\dagger S_I(V+F),\\
 S_I(F+N)S_I(N)^\dagger S_I(G+N)
   &=S_I(F+G+N).
 \end{aligned}
 \label{eq:relative}
\end{equation}
The first identity uses $U_V$ as the reference propagator.
To establish the second, choose $t_*$ between the supports
of $G$ and $F$. The histories with sources $F+N$ and
$N$ agree before $t_*$, whereas those with sources $G+N$ and
$N$ agree after $t_*$. Cancelling the common evolution on each
interval gives
\[
 U_{F+N}U_N^\dagger U_{G+N}
 =U_{F+N}(t_f,t_*)\,U_{G+N}(t_*,t_i)
 =U_{F+G+N},
\]
where propagators without time arguments act over the full
interval. The argument allows the reference Hamiltonian and
the common source to depend on time.

As shown in Appendix~\ref{app:B}, a simultaneous diffeomorphism
of the fields and embeddings changes both endpoint terms by
the same amount, so the phase cancels in the relative operator.
A relative boost at $S$ acts on just one preparation, and its
phase survives in the overlap.

\paragraph{Operations that change the circumference.}

To isolate the effect of a change in circumference, we group
all operations on the profile and shape into operators on the
fixed-length space $\cK$. In the regular representation the
Hilbert space $\cH$ consists of $\cK$-valued wavefunctions
$\Psi(x)$ with finite norm
\[
 \norm{\Psi}^2=\int_{\R}\norm{\Psi(x)}_{\cK}^2\,\dd x .
\]
Since $L(x)$ is
strictly increasing, a translation $x\mapsto x+s$ selects
a different circumference for every $s\ne0$. The physical
change in length is $L(x+s)-L(x)$, which generally depends
on the initial value of $x$.

Let $D_s$ be the translation $(D_s\Psi)(x)=\Psi(x-s)$.
We describe a single step by an operator $D_s A_s$, where
$A_s(x)$ acts on the profile and shape at the incoming
position $x$. Thus
\[
 (D_s A_s\Psi)(x+s)=A_s(x)\Psi(x).
\]
In this convention a midpoint coefficient in \eqref{eq:mid}
is evaluated at $x+s/2$ when the step starts at $x$.
If a second step of size $r$ follows the first, its
coefficient must be evaluated at $x+s$.

We form finite sums of such steps and also allow countable
sums when the coefficient norms are summable. For two
preparations $A$ and $B$, the resulting multiplication rule
and the norm controlling these sums are
\begin{equation}
 \begin{aligned}
 A&=\sum_s D_s A_s,\qquad
 \norm{A}_{\Sigma}=\sum_s\sup_x\norm{A_s(x)}<\infty,\\
 (AB)_u(x)&=\sum_{r+s=u}A_r(x+s)B_s(x).
 \end{aligned}
 \label{eq:words}
\end{equation}
Here $u$ denotes the net shift of the coordinate $x$. In
particular, $\norm{A}\leq\norm{A}_{\Sigma}$ because the
translations are unitary, and the multiplication rule gives
$\norm{AB}_{\Sigma}\leq\norm{A}_{\Sigma}\norm{B}_{\Sigma}$.

For the coefficients $A_s(x)$ we take uniform limits of finite
sums of products $a(x)C$, with $a$ bounded and uniformly
continuous and $C$ a bounded operation on $\cK$. The allowed
operations on the profile are generated by translations of
finitely many $X_j$, multiplication by phases $e^{\ii\sum_j a_j X_j}$
with finitely many nonzero real coefficients $a_j$, and multiplication by bounded
uniformly continuous functions of finitely many $X_j$. On
the shape sector we use the projected insertions $T_f$. We
denote by $\cA$ the operator norm closure of the algebra of
finite sums in \eqref{eq:words} and their adjoints.

The stronger norm $\norm{\cdot}_{\Sigma}$ is useful for
deciding when a time-dependent Hamiltonian generates an
evolution in $\cA$. If $\widehat H(t)$ is integrable in
this norm, the $n$th term in the time-ordered expansion of
the propagator has sum norm bounded by
\[
 \frac{1}{n!}\left(\frac{1}{\hbar}
 \int_{t_i}^{t_f}\norm{\widehat H(t)}_{\Sigma}\,\dd t\right)^n .
\]
The expansion therefore converges in operator norm as well,
and the resulting evolution can be approximated by finite
sums of the operations just described.

\paragraph{Comparing amplitudes with and without a cut.}

Consider preparations $A_1,A_2$ acting on the same incoming
state $\Psi_i(x)=\psi(x)\Omega$, where $\psi$ is a normalized
wave packet in $x$ and $\Omega$ is a unit vector of $\cK$.
We take the inner product to be antilinear in its first
argument. The generator of a uniform boost of the common
circle is $cL$, so it is convenient to introduce the length
scale $\lambda=\hbar/c=8\pi\GN\hbar$. For a relative rapidity
$\eta$, the unitary boost $B_\eta$ and the overlap of the two
preparations are
\begin{equation}
 \begin{aligned}
 (B_\eta\Psi)(x)&=e^{\ii\eta L(x)/\lambda}\Psi(x),\\
 G_{12}(\eta)&=\ip{A_1\Psi_i}{B_\eta A_2B_\eta^\dagger\Psi_i}.
 \end{aligned}
 \label{eq:boostoverlap}
\end{equation}
Conjugation places a boost phase at each end of the second
preparation. For a history that starts at $x$ and shifts the
length coordinate by $s$, the two phases combine to give
\[
 e^{\ii\eta L(x+s)/\lambda}e^{-\ii\eta L(x)/\lambda}
 =e^{\ii\eta[L(x+s)-L(x)]/\lambda}.
\]
Thus a preparation preserving the circumference is unaffected
by the conjugation, while a transition between different
circumferences is distinguished by its dependence on $\eta$.

We first follow the entire history without inserting a set
of intermediate states at $S$. The momentum integral at
each step enforces the displacement in \eqref{eq:mid}, so
the second preparation arrives at $x+s$. If the first
preparation has forward shift $r$, following it backwards
takes us from this same position to $x+s-r$. Its incoming
coefficient and wavefunction must therefore be evaluated
at $x+s-r$. Summing over the two shifts gives
\begin{equation}
 \begin{aligned}
 G_{12}(\eta)=\sum_{r,s}\int_{\R}\dd x\,
  &\overline{\psi(x+s-r)}\,\psi(x)
   e^{\ii\eta[L(x+s)-L(x)]/\lambda}\\
  &{}\times
  \ip{(A_1)_r(x+s-r)\Omega}{(A_2)_s(x)\Omega}_{\cK}.
 \end{aligned}
 \label{eq:uncut}
\end{equation}

We next separate the two histories at the common circle.
Let $x_f$ be the coordinate there and let $\{u_a\}$ be an
orthonormal basis of $\cK$. Writing $\Phi_1=A_1\Psi_i$ and
$\Phi_2=B_\eta A_2B_\eta^\dagger\Psi_i$, the intermediate
resolution of the identity gives
\[
 \int_{\R}\dd x_f\sum_a
  \ip{\Phi_1(x_f)}{u_a}_{\cK}\,
  \ip{u_a}{\Phi_2(x_f)}_{\cK}.
\]
Summing first over $a$ contracts the profile and shape states
at the same $x_f$. Expanding both preparations and substituting
$x_f=x+s$ then recovers \eqref{eq:uncut}, including both
endpoint phases.

For real $\eta$, the Cauchy--Schwarz inequality applied first
to the basis sum and then to the integral bounds the absolute
sum by
\[
 \norm{\Phi_1}\norm{\Phi_2}
 =\norm{A_1\Psi_i}\,\norm{A_2B_\eta^\dagger\Psi_i}.
\]
This bound extends the agreement from finite sums to their
operator norm closure. It also specifies what the comparison
has determined. Once the uncut prescription and the incoming
state are fixed, the same amplitude is obtained by integrating
over a single intermediate length coordinate with measure
$\dd x_f$ and contracting the remaining data with the inner
product on $\cK$. The incoming state itself is common to
both calculations and remains a separate choice.

\paragraph{Preparing a state of sharply specified length.}

To approach a prescribed circumference $L(x_i)$ in the regular
representation, choose a smooth compactly supported function
$\psi_0$ with unit $L^2$ norm and set
\[
 \psi_\delta(x)=\delta^{-1/2}
          \psi_0\!\left(\frac{x-x_i}{\delta}\right),
 \qquad \delta>0 .
\]
The prefactor preserves the norm as the width $\delta$ tends
to zero. We keep the profile and shape vector $\Omega$ fixed
while narrowing the packet.

In \eqref{eq:uncut}, the two incoming wavefunctions can
contribute to the same intermediate position only if their
supports overlap after a relative shift $s-r$. For example,
if $\psi_0$ is supported in $[-1,1]$, their product vanishes
whenever $|s-r|>2\delta$. For finite sums of shifts there
are only finitely many nonzero differences $s-r$, so for
sufficiently small $\delta$ only the terms with $s=r$
contribute. In those terms the weight is $|\psi_\delta(x)|^2$,
and continuity of the remaining factors gives
\begin{equation}
 \begin{aligned}
 G_{12}^{\,i}(\eta)=\sum_s
   &e^{\ii\eta[L(x_i+s)-L(x_i)]/\lambda}\\
   &{}\times
   \ip{(A_1)_s(x_i)\Omega}{(A_2)_s(x_i)\Omega}_{\cK}.
 \end{aligned}
 \label{eq:sharp}
\end{equation}
The superscript $i$ records the prescribed incoming value
$x_i$. For general elements of $\cA$ the limit follows by
approximating each preparation in operator norm by finite
sums. The error in the overlap is uniform in $\delta$ because
all the incoming packets have norm one.

At finite resolution, the terms with $r\ne s$ describe
interference between histories that start at different
positions and reach the same final position. Once the initial position is
specified exactly, different shifts have distinct endpoints.
The surviving terms in \eqref{eq:sharp} still contain the
full inner product of all profile and shape amplitudes
associated with a given shift.


Although the overlaps have a limit, there is no normalized
wavefunction in $L^2(\R,\dd x)$ supported at a single point.
To realize the limiting state as a vector, we equip the same
set of position labels with counting measure and define
\[
 \cH_{\rm d}=\ell^2(\R_{\rm discrete};\cK),\qquad
 \norm{\Phi}_{\rm d}^2
    =\sum_{x\in\R}\norm{\Phi(x)}_{\cK}^2 .
\]
Every vector in this space has at most countable support.
In particular, the vector $\ket{x_i}\otimes\Omega$ equals
$\Omega$ at $x_i$ and vanishes elsewhere. Applying the same
finite shifts and multipliers as in \eqref{eq:words} to
this vector reproduces \eqref{eq:sharp}.

We can also see directly why specifying the length and the
state on $\cK$ determines the extension to $\cA$. A state
concentrated at $x_i$ evaluates each bounded uniformly
continuous scalar multiplier $a$ at $x_i$. This evaluation
is a character of the multiplier algebra, since it preserves
products. A vector representing the state is an eigenvector
of $a$ with eigenvalue $a(x_i)$, and a shift by $s$ changes
the eigenvalue to $a(x_i+s)$. For $s\ne0$ a real multiplier
can distinguish these points, so the two vectors are orthogonal.
For a fixed state vector $\Omega$ at this length and a
coefficient $C(x)$, the resulting expectation is
\[
 \omega_{x_i,\Omega}(D_s C)=
 \begin{cases}
  \ip{\Omega}{C(x_i)\Omega}_{\cK},&s=0,\\
  0,&s\ne0 .
 \end{cases}
\]
Linearity and continuity then determine the state on all of $\cA$.

As shown in Appendix~\ref{app:C}, the regular and discrete
representations give the same operator norm on $\cA$.
Their difference is apparent in the treatment of ideal
length measurements. If $|\psi_0|^2$ is even, monotonicity
of $L(x)$ gives
\[
 \Pr_{\psi_\delta}\{L\leq L(x_i)\}
   =\int_{-\infty}^{x_i}|\psi_\delta(x)|^2\,\dd x
   =\frac12
\]
for every $\delta>0$, whereas the discrete vector at $x_i$
assigns probability one to this event. The indicator of the
interval is discontinuous at $x_i$ and falls outside the
continuous clock multipliers used in taking the limit.

A normal state on $\cB(\cH)$, the algebra of all bounded
operators on the regular Hilbert space, is represented by
a density operator. Its position distribution is absolutely
continuous with respect to $\dd x$, so \eqref{eq:sharp}
has no normal extension to $\cB(\cH)$. A related distinction
concerns the dynamics. In the discrete representation the
matrix element
\[
 \bra{x_i}D_s\ket{x_i}=
 \begin{cases}
  1,&s=0,\\
  0,&s\ne0
 \end{cases}
\]
is discontinuous at the origin. Although each finite shift
is unitary, there is no self-adjoint momentum generating
this family of shifts by continuous evolution \cite{Stone:1932UnitaryGroups,ReedSimon80}.

\paragraph{Completeness of the preparation algebra.}

To establish that the preparations generate a dense set of
states, we determine their commutant, the set of bounded
operators commuting with every element of $\cA$. We first
consider a single shape disk of squared radius $b$. In the
monomial state $\ket{l}$ the radial variable $r=|z|^2$ has
probability density $r^l e^{-r}/m_l(b)$ on $[0,b]$, where
$m_l(b)=\int_0^b r^l e^{-r}\,\dd r$. Denote this measure
by $\nu_l$ and its mean by $r_l=m_{l+1}(b)/m_l(b)$.

Choose a smooth radial
function $F(r)$ that is nonnegative, nonincreasing and
nonconstant, and that vanishes in a neighbourhood of $b$.
Rotational invariance makes its Toeplitz operator $T_F$
diagonal in the monomial basis. Writing $f_l$ for the
eigenvalue on $\ket{l}$ and using
$\dd\nu_{l+1}=(r/r_l)\,\dd\nu_l$ gives
\begin{equation}
 \begin{aligned}
 f_l&=\frac{1}{m_l(b)}\int_0^b F(r)r^l e^{-r}\,\dd r,\\
 f_{l+1}-f_l&=\frac{\operatorname{Cov}_l(F,r)}{r_l}<0 .
 \end{aligned}
 \label{eq:eigen}
\end{equation}
To determine the sign of the covariance with respect to
$\nu_l$, we write it as a double integral,
\[
 \operatorname{Cov}_l(F,r)=\frac12
 \int_0^b\!\int_0^b
   [F(r)-F(s)](r-s)\,\dd\nu_l(r)\,\dd\nu_l(s).
\]
The integrand is nonpositive and is strictly negative on
a set of positive measure because $F$ decreases on part of
the interval. As $l$ increases, $\nu_l$ concentrates in
the neighbourhood of $b$ where $F$ vanishes, so the
eigenvalues decrease strictly to zero.

Each $f_l$ is isolated in the spectrum of $T_F$. A continuous
function on the spectrum can consequently equal one at $f_l$
and zero at every other spectral value, including the limit
point zero. Applying this function to $T_F$ gives the rank-one
projector $\ket{l}\bra{l}$ in the one-mode algebra. If $h_1$
is a nonzero, nonnegative smooth function supported in the
interior of the radial interval, then
\[
 \bra{l+1}T_{z h_1}\ket{l}
 =\frac{\displaystyle\int_0^b h_1(r)r^{l+1}e^{-r}\,\dd r}
        {\sqrt{m_{l+1}(b)m_l(b)}}>0 .
\]
Placing the projectors onto $\ket{l+1}$ and $\ket{l}$ on
the two sides of this operator isolates the transition from
one state to the next. Taking products and adjoints yields
all matrix units $\ket{l}\bra{m}$ on that disk.

For any finite set of shape modes, an operator commuting
with these matrix units must act as the identity on those
modes tensored with an operator on the remaining ones.
Given two basis vectors, choose a finite set containing
every mode excited in either vector. Outside that set both
vectors equal the constant reference vector. Their matrix
element of a commuting operator is therefore their inner
product times its expectation in the reference vector.
Since these vectors span a dense subspace, the operator
must be scalar. The same argument applies to the profile
modes, for which the Weyl operators act irreducibly on each
finite set of coordinates.

It follows that any operator commuting with the profile,
shape and length multipliers acts by scalar multiplication
at each $x$, up to sets of measure zero in the regular
representation. Commutation with every $D_s$ then makes
the multiplier constant. Writing $\cA_{\rm reg}$ and
$\cA_{\rm d}$ for the two represented algebras and a double
prime for the double commutant, we conclude that
\begin{equation}
 \cA_{\rm reg}''=\cB(\cH),\qquad
 \cA_{\rm d}''=\cB(\cH_{\rm d}).
 \label{eq:factors}
\end{equation}
These weak operator closures imply that every nonzero vector
is cyclic \cite{ReedSimon80}, so the preparations acting on it generate a dense
linear span. A normalized vector thus defines a pure state on
$\cA$ even if its length distribution has nonzero variance.

\subsection{Evolution and gluing}\label{sec:sewing}

The preparation algebra contains finite translations in both
representations, although only the regular representation
admits their infinitesimal generator. We illustrate the
consequences for dynamics with two motions that couple the
circumference to the shape variables. We then turn to the
composition of amplitudes when the circle is an internal
boundary.

\paragraph{Evolution along the transverse null normal.}

On the incoming hypersurface $H_p$, the vector $\ell$ is tangent
to the null generators and $n$ is the other future-directed null
normal to a cut, normalized by $\ell\cdot n=-1$. The rate of
change of the length density along $n$ is $B=R\Theta_n$, where
$\Theta_n$ is the transverse expansion. A displacement along $n$
with constant affine velocity $g_0$ has classical charge
$c\oint g_0B$, where $\oint$ denotes integration over the
generator label $y$ of period $2\pi$.

To exhibit the dependence of this charge on the shape, consider
the section of phase space on which the length density and its
conjugate momentum are both uniform,
\[
 R(y)=r=\frac{L}{2\pi},\qquad p_R(y)=P_L .
\]
Even on this section the transverse expansion can vary around
the circle. The displacement by $g_0$ therefore changes the
profile as well as the circumference. In restricting the motion
to the uniform section, we compensate the nonconstant part of
the profile motion and retain the change of total length
$\dot L=g_0\oint B$.

Recall from \eqref{eq:JM} that the two shape functions are
\[
 J=RD+R',\qquad
 M=AB+D'+\frac12D^2-\frac12\Lambda R^2,\qquad
 D=W-\Gamma' .
\]
Here $W$ is the normal connection, $\Gamma$ is the boost rapidity
and a prime on a field denotes an angular derivative. The
initial slope along $\ell$ is $A=A_0 e^\Gamma$, where $A_0>0$
fixes the reference normalization. On the chosen section
$D=J/r$ and $\Gamma=-P_L/c$ is independent of $y$, so we can
divide by $A$ before integrating the expression for $M$.
Periodicity removes the integral of $D'$ and gives
\[
 \oint B=\frac{1}{A}\left(
   \oint M-\frac{1}{2r^2}\oint J^2+\pi\Lambda r^2\right).
\]
Using $p_x=L'(x)P_L$, with $L'(x)=\dd L/\dd x$, we find the
Hamiltonian for the transverse motion on this section,
\begin{equation}
 H_\perp=\frac{cg_0}{A_0}
 \exp\!\left(\frac{p_x}{cL'(x)}\right)
 \left(\oint M-\frac{1}{2r^2}\oint J^2+\pi\Lambda r^2\right).
 \label{eq:opposite}
\end{equation}
As a check, Hamilton's equation gives
$\dot L=L'(x)\,\partial H_\perp/\partial p_x=H_\perp/c$,
in agreement with the geometric rate $g_0\oint B$.

In the quadratic term, both factors of $J(y)$ are evaluated
on the same classical shape. The projection rule
\eqref{eq:contact} therefore assigns to this term the integral
of $T_{J(y)^2}$. Replacing it by the integral of $T_{J(y)}^2$
would insert an additional projection between the two factors
and would change the Hamiltonian.

\paragraph{Finite translations and the range of boost covariance.}

The exponential dependence of \eqref{eq:opposite} on $p_x$
raises a question about its representation by the shifts in
\eqref{eq:words}. We can obtain an evolution in the common
algebra by specifying a bounded continuation of the classical
symbol outside a chosen range of $x$ and $p_x$. We multiply
the symbol by smooth cutoff functions of compact support in
these variables, both equal to one on the range of interest.
We then choose a momentum interval of width $P$ containing
the support of the momentum cutoff in its interior and extend
the resulting function periodically in $p_x$.

The Fourier modes of the periodic symbol have the form
$e^{-2\pi\ii m p_x/P}$, so the corresponding displacements
are $s_m=2\pi\hbar m/P$ with $m\in\mathbb Z$. Integration by
parts in $p_x$ gives bounds on the coefficients that decay
faster than any fixed inverse power of $|m|$, uniformly over
the chosen range of $x$ and the admissible shape data. The coefficients are consequently summable, and the midpoint
prescription \eqref{eq:mid} gives a bounded self-adjoint
Hamiltonian whose unitary evolution belongs to $\cA$.

The need to specify the continuation has a geometric origin.
Suppose a nonzero self-adjoint generator $\widehat P$ of affine
displacements transformed by exact dilation under all boosts,
\[
 B_\eta\widehat P B_\eta^\dagger=e^\eta\widehat P .
\]
On the orthogonal complement of its kernel, which is invariant
under these boosts, define
$K=\log(|\widehat P|/P_0)$ with $P_0$ a positive constant of
the same dimensions as $\widehat P$. Functional calculus then
gives $B_\eta K B_\eta^\dagger=K+\eta\one$. For the unitary
group $W_s=e^{\ii sK}$ this implies
\[
 W_s^\dagger B_\eta W_s=e^{\ii s\eta}B_\eta,\qquad
 W_s^\dagger\widehat L W_s=\widehat L+\lambda s\one ,
\]
where $\widehat L$ acts by multiplication by $L(x)$. The
second equality follows from the first by using the boost
generator in \eqref{eq:boostoverlap}. Unitary equivalence
would require the spectrum of the circumference on this
subspace to be invariant under all real translations. Such
a spectrum is incompatible with positive length, and in
our chosen family $L$ is also bounded above. This obstruction
explains why a local classical charge cannot retain exact
global dilation covariance in the quantum theory.

\paragraph{Continuous transport in the regular representation.}

In the regular representation we can also generate a continuous
motion of the length coordinate with a Hamiltonian of the form
\[
 H=p_xv(x,z)+\mathcal V(x,z),
\]
where $v$ is the prescribed velocity of the length coordinate
and $\mathcal V$ is a real potential. Projecting the shape dependence
gives $A_v(x)=T_{v(x,\,\cdot)}$ and
$T_{\mathcal V}(x)=T_{\mathcal V(x,\,\cdot)}$.
Since the momentum acts as $-\ii\hbar\partial_x$ on regular
wavefunctions, the symmetric ordering of $p_xv$ gives
\begin{equation}
 \begin{aligned}
 (\widehat H\Psi)(x)
  ={}&-\ii\hbar\left[A_v(x)\partial_x\Psi(x)
        +\frac12\bigl(\partial_x A_v(x)\bigr)\Psi(x)\right]\\
     &+T_{\mathcal V}(x)\Psi(x).
 \end{aligned}
 \label{eq:generator}
\end{equation}
The derivative in the second term inside the brackets acts
only on the coefficient, as follows by averaging the two
orders of $-\ii\hbar\partial_x$ and $A_v$. For bounded
self-adjoint coefficients with three bounded $x$ derivatives
and piecewise norm-continuous time dependence in these norms,
the Fourier truncation argument of Appendix~\ref{app:C}
constructs the unitary propagator.

To see why such a motion need not be available in the
discrete representation, let the velocity be a single
shape coordinate $v=q_{j_0}$ and take $\mathcal V=0$. Since the
operator $T_{q_{j_0}}$ is independent of $x$ and commutes
with the Hamiltonian, the Heisenberg equation integrates to
\[
 \widehat x(t)=\widehat x(0)+tT_{q_{j_0}} .
\]
The single-mode commutator in \eqref{eq:diskshift} rules out
normalizable eigenvectors of $T_{q_{j_0}}$. Indeed, in such an eigenvector
the expectation of its commutator with the bounded operator
$T_{k_{j_0}}$ would vanish. Yet on the monomial basis the
commutator divided by $\ii\hbar$ is diagonal with entries
$r_l-r_{l-1}>0$, where $r_{-1}=0$. Its expectation is
therefore strictly positive in every nonzero vector.

Let $\mu_\Omega$ denote the probability distribution of
the velocity $T_{q_{j_0}}$ in the fixed fibre state $\Omega$.
For any bounded continuous test function $a$, the expectation
in the narrowing product packet of width $\delta$ is
\[
 \begin{aligned}
 \bigl\langle a(\widehat x(t))\bigr\rangle_\delta
 &=\int_{\R}\dd x\,|\psi_\delta(x)|^2
             \int_{\R}a(x+tu)\,\dd\mu_\Omega(u)\\
 &\longrightarrow\int_{\R}a(x_i+tu)\,\dd\mu_\Omega(u)
                 \qquad(\delta\to0).
 \end{aligned}
\]
The absence of velocity eigenvectors means that $\mu_\Omega$
assigns zero probability to every individual velocity. For
$t\ne0$ the limiting position distribution likewise assigns
zero probability to each point. Every normal state on
$\cH_{\rm d}$, however, has at most countable position support,
since its density operator is a countable mixture of vector
states with countable support. The limiting distribution of
this regular evolution therefore cannot be realized by a
normal state in the discrete representation.

\paragraph{Convergence as the number of angular modes increases.}

In three spacetime dimensions the null constraints determine
the radial dependence of the geometry from the corner data,
so there is no independent sum over graviton modes along a
generator. The limit relevant to both classes of evolution
concerns the number of angular modes retained in the data.

We truncate the inputs in \eqref{eq:profile} and
\eqref{eq:domain} at frequency $N$ before evaluating the
geometric observables. The Fourier amplitudes of the
logarithmic length profile and the radii of the shape disks
are bounded by $\delta_h e^{-\tau n}$ and $\delta_s e^{-\tau n}$,
respectively. For each fixed derivative order $a$, the omitted tail of
the logarithmic profile is therefore bounded, up to a constant
independent of the labels, by
\[
 \sum_{n>N} n^a e^{-\tau n}
 =O(e^{-\tau' N}),\qquad 0<\tau'<\tau .
\]
The regularity of the shape coordinates and the uniform
bounds away from zero on the denominators give the same
estimate on the real circle for fixed smooth functions of
$R,J,M$ and finitely many of their derivatives. For analytic
observables the estimate extends to a sufficiently narrow
complex strip with a reduced decay exponent. Projection onto
the holomorphic subspace preserves these bounds because
$\norm{T_f-T_g}\leq\norm{f-g}_\infty$.

The estimates also apply to measurements that compare
frames at different marked points. The frame equations
\eqref{eq:develop} form a linear system along the circle,
so variation of constants bounds the error in the transported
frame by the initial error and the integrated error in the
coefficients, up to a uniform factor. In Appendix~\ref{app:four}
we use four marked points to construct two cross ratios,
estimate their difference and compute a nonvanishing
commutator.

To determine how the truncation affects an amplitude, let
$U_N(t,s)$ and $U(t,s)$ be the propagators generated by the
truncated and full Hamiltonians $\widehat H_N$ and $\widehat H$.
Differentiating $U_N(t_f,t)U(t,t_i)$ with respect to the
intermediate time, integrating over $t$ and using unitarity
gives the Duhamel estimate
\begin{equation}
 \begin{aligned}
 &\norm{\bigl(U_N(t_f,t_i)-U(t_f,t_i)\bigr)\Psi_i}\\
 &\qquad\leq\frac{1}{\hbar}\int_{t_i}^{t_f}
  \norm{\bigl(\widehat H_N(t)-\widehat H(t)\bigr)
                           U(t,t_i)\Psi_i}\,\dd t .
 \end{aligned}
 \label{eq:duhamel}
\end{equation}
For bounded Hamiltonians, convergence in the integrated
sum norm of \eqref{eq:words} gives operator norm convergence
of the propagators. Uniformly bounded strong approximations
give strong convergence by dominated convergence on each
initial vector. For the unbounded generator in
\eqref{eq:generator}, the differentiation requires the
domain estimates of Appendix~\ref{app:C}.

To see where this estimate ceases to apply, consider the
problem of reconstructing the rapidity at an individual point.
Solving \eqref{eq:profilemom} for the Fourier components of
the local momentum would require the factor
\[
 \frac{1}{\epsilon_j\operatorname{sech}^2 X_j}
   =\frac{e^{\tau n_j}}{\delta_h}\cosh^2 X_j .
\]
This factor grows at least exponentially with frequency
and is unbounded even at fixed frequency as $|X_j|$ grows.
The estimates therefore do not construct a pointwise rapidity
operator. They control the limit $N\to\infty$ at fixed cap
parameter and fixed widths of the admissible data, leaving
the restrictions on the shape disks in place.

\paragraph{Gluing along a common circle.}

We have seen how to resolve a single amplitude into a sum
over intermediate states when both preparations use the same
coordinates and normal frame at $S$. To join two independently
described regions, we must first identify the generator labels
and normalizations used on the two sides. Write $\cH_-$ and
$\cH_+$ for their spaces of boundary states, and let
$V:\cH_-\to\cH_+$ be the unitary map implementing the passive
change of description in \eqref{eq:match}. This identification
transports the measure, polarization and admissible domain
together with the labels.

Suppose that the angular coordinates are related by
$y_-=Y(y_+)$ with $Y'>0$, and let $\gamma$ be the relative
rapidity of the ordered null frames. The matching conditions
for the length and boost variables are
\[
 R_+=Y'R_-\circ Y,\qquad
 \Gamma_+=\Gamma_-\circ Y+\gamma+\log Y' .
\]
In the length polarization the canonical one-form is
$-c\oint\Gamma\,\delta R$. Expressing both one-forms in
the coordinate $y_+$ and holding $Y$ and $\gamma$ fixed
gives their difference as
\[
 -c\oint(\gamma+\log Y')\,\delta R_+
 =\delta\left[-c\oint R_+(\gamma+\log Y')\right].
\]
The expression in brackets is the clock contribution to
the generating function of the identification. The differences
of the symplectic potentials of the shape sector and of the
joint terms supply the remaining boundary phase.

To see what must be summed over at the common circle,
consider first a state $w\in\cH_-$ on one side and a state
$u\in\cH_+$ on the other. Once $w$ has been expressed in
the same frame as $u$, the pairing is $\ip{Vw}{u}$. A
resolution of this inner product sums over a single common
length, profile and polarized shape state. The length
resolution uses an integral in the regular representation
and a sum in the discrete representation.

For a general superposition we replace the rank-one map
$\ket{u}\bra{w}$ by a trace-class map $X:\cH_-\to\cH_+$.
The operator $V^\dagger X$ then acts on $\cH_-$ and has a
well-defined trace. If $b$ is a bounded operation on the
minus side, its representative on the plus side is
$VbV^\dagger$. The contraction $\mathcal J_V$ and the
difference $C_b$ of the two boundary actions are
\begin{equation}
 \begin{aligned}
 \mathcal J_V(X)&=\Tr(V^\dagger X),\\
 C_bX&=VbV^\dagger X-Xb,\qquad
 \mathcal J_V(C_bX)=0 .
 \end{aligned}
 \label{eq:seam}
\end{equation}
The last equality follows from cyclicity of the trace and
expresses the freedom to move an insertion from one side
of the identified boundary to the other. The opposite
orientations account for the minus sign in $C_b$. In
particular, two such operations obey
$[C_b,C_d]=C_{[b,d]}$, so a scalar central term in $[b,d]$
cancels because $C_{\one}=0$.

\paragraph{Completeness of the matching constraints.}

The preceding argument shows that every difference $C_bX$
is annihilated by the contraction. We can now use the
irreducibility result \eqref{eq:factors} to establish the
converse in trace norm. After identifying the two spaces by
$V$, set $T=V^\dagger X$. The matching difference then
takes the form $V^\dagger C_bX=bT-Tb$.

Every continuous linear functional on the trace class can
be written as $T\mapsto\Tr(KT)$ for a bounded operator $K$.
It vanishes on all the matching differences precisely when
\[
 \Tr\bigl(K(bT-Tb)\bigr)=\Tr\bigl((Kb-bK)T\bigr)=0
\]
for every trace-class $T$ and every allowed operation $b$.
Since the trace pairing separates bounded operators, this
condition says that $K$ belongs to the commutant of the
preparation algebra. When all the operations of $\cA$ are
included, \eqref{eq:factors} implies that $K$ is scalar.
Thus the trace is, up to normalization, the only continuous
functional annihilating the matching differences.

A closed linear subspace is determined by the continuous
functionals that vanish on it. Returning to the original
two spaces therefore gives
\[
 \ker\mathcal J_V
  =\overline{\operatorname{span}\{C_bX\}}^{\,\norm{\cdot}_1},
 \qquad \norm{X}_1=\Tr\sqrt{X^\dagger X},
\]
where the span includes every allowed $b$ and every
trace-class map $X$. This is the sense in which the internal
matching constraints account for the entire kernel of the
gluing operation.

Finally, let $V_i$ and $V_f$ identify the two descriptions
before and after a displacement of the internal circle,
and let $U_-$ and $U_+$ describe the evolutions on its two
sides. If these evolutions describe the same motion of
the circle, the identification can be made at either end
of the evolution, so that $V_fU_-=U_+V_i$. Substitution in
\eqref{eq:seam} and cyclicity of the trace then give
\[
 \begin{aligned}
 \mathcal J_{V_f}(U_+ X U_-^\dagger)
 &=\Tr\bigl(U_-V_i^\dagger XU_-^\dagger\bigr)\\
 &=\mathcal J_{V_i}(X).
 \end{aligned}
\]
The amplitude between fixed exterior states is therefore
unchanged when we insert a matched internal cut and move
it through the region. Closing the exterior boundaries
requires an additional sum over the exterior states
themselves. We next study this sum for a causal diamond
whose size is bounded by the gravitational clock.

\section{The Hilbert space of a causal diamond and black hole entropy}
\label{sec:entropy}

One of the central questions in the quantum theory of
a finite gravitational region is whether its size places
an upper bound on the number of independent states that
can be prepared within it. In the case of a causal diamond,
the null generators of its boundary provide a natural means
of formulating this question in geometric terms. Indeed,
the construction of the inner cuts in Section~\ref{sec:class}
associates with each generator a clock reading that is
independent of the normalization of its affine parameter.
For a round diamond with uniformly spaced markings, the
common reading of these clocks characterizes the size of
the region. For a general diamond, the readings depend on
the generator, and the choice of an averaging prescription
becomes part of the definition of the geometric restriction
under which the states are to be counted.

\subsection{The gravitational clock on the null cone}
\label{sec:clock}

\paragraph{From individual generators to a single reading.}
Recall that the reference angle $y$ of period $2\pi$ labels the
generators at the common circle $S$. Two neighbouring generators
enclose a length $R(y)\,\dd y$ on $S$ and a length
$\ve R(y)\,\dd y$ on either inner cut, where $0<\ve<1$ is fixed.
Setting $a=1-\ve$, we obtain a loss of length $aR(y)\,\dd y$
from $S$ to the cut. By \eqref{eq:reading}, the loss per unit
reference angle is the local clock reading $u_*(y)=aR(y)$.
The readings on the two sheets agree generator by generator,
even when the affine separations from $S$ differ.

Let $L=\oint R$ denote the circumference, where
$\oint f=\int_0^{2\pi}f(y)\,\dd y$. An observer who samples
generators uniformly in the reference angle assigns probability
$\dd y/(2\pi)$ to the interval $\dd y$. An observer who samples
points uniformly in proper length on $S$ assigns probability
$R(y)\,\dd y/L$ to the same interval. To compare the resulting
means, write $R=L\rho$, where $\rho(y;X)$ is the normalized
profile of \eqref{eq:profile} with real mode coordinates $X=(X_j)$.
Since $\oint\rho=1$, the angular mean $U$ and the proper-length
mean $T$ are
\begin{equation}
 \begin{aligned}
 U&=\frac{1}{2\pi}\oint u_*=\frac{aL}{2\pi},\\
 T&=\frac{1}{L}\oint R u_*=aL I(X),
 \qquad I(X)=\oint \rho^2 .
 \end{aligned}
 \label{eq:clock}
\end{equation}
We adopt $T$ as the gravitational clock of the diamond, following
the weighting by the local transverse length scale in \cite{Chandrasekaran:2026uzk}.
In one transverse dimension this scale is $R(y)$, so that a
portion of the circle with a larger reading also receives
greater weight in the average.

For example, consider a small redistribution of length at fixed
circumference, described by $\rho(y)=(1+\alpha\cos y)/(2\pi)$
with $|\alpha|$ sufficiently small. The angular mean remains
$aL/(2\pi)$, while the proper-length mean becomes
\[
 T=\frac{aL}{2\pi}\left(1+\frac{\alpha^2}{2}\right).
\]
The term linear in $\alpha$ integrates to zero, but the
correlation between the reading and its weight survives at
second order.

To express the measurement in arbitrary coordinates, let
$\dd\mu_0$ be the fixed measure on the set of generators that
equals $\dd y$ in the reference angle, and let $\dd\ell_S$ be
the proper length element on $S$. The quantity being averaged
is the loss $a\,\dd\ell_S$ per unit of $\dd\mu_0$. Under a
passive relabelling both measures acquire the same Jacobian,
so their ratio and the two averages remain unchanged.

Replacing $\dd\mu_0$ by $(2\pi/L)\,\dd\ell_S$ separately on each
geometry would change the marking itself. Equal angles would
then correspond to equal proper lengths, and every generator
would give $aL/(2\pi)$. Keeping the original marking allows
the clock to detect a redistribution of length at fixed $L$.

\paragraph{The clock operator.}
In the regular representation, a state is a wavefunction
$\Psi(x,X)$ taking values in the shape Hilbert space
$\cH_{\sh}$. As $x$ ranges over the real line, $L(x)$ increases
from $L_-$ to $L_+$, with neither endpoint attained. The profile
coordinates $X_j$ carry the product measure $\nu$ of independent
standard Gaussians. Since $x$ and
the $X_j$ act by commuting multiplication operators, their joint
functional calculus assigns to $T$ the operator
\[
 (\widehat T\Psi)(x,X)=aL(x)I(X)\Psi(x,X).
\]

To relate this expression to transport along the cone, recall
that $v=r/R$ is the ratio of the length density $r$ on a cut
to its value on $S$. As we follow a generator from the inner
cut to $S$, $v$ increases from $\ve$ to $1$, and the change
in $r$ is $R\,\dd v$. Thus the integral along the generator
gives $u_*=\int_\ve^1 R\,\dd v$. Inserting this integral into
the proper-length average gives the clock operator and its
quadratic form,
\begin{equation}
 \begin{aligned}
 \widehat T
 &=L^{-1/2}\left[\oint R\left(\int_\ve^1 R\,\dd v\right)\right]
     L^{-1/2},\\
 \norm{\widehat T^{1/2}\Psi}^2
 &=a\int_{\mathbb R}\dd x\int\dd\nu(X)\,
       L(x)I(X)\norm{\Psi(x,X)}_{\sh}^2 .
 \end{aligned}
 \label{eq:clockform}
\end{equation}
Here $R$ and $L$ denote multiplication by the corresponding
functions of $x$ and $X$, and $\norm{\cdot}_{\sh}$ is the norm
in $\cH_{\sh}$. The two factors of $L^{-1/2}$ supply the
normalization of the average. At fixed $x$ and $X$, the clock
acts by the same scalar on every shape state.

\paragraph{Bounds at fixed circumference.}
The dependence of the reading on the profile can be bounded
uniformly over the family of geometries introduced in
Section~\ref{sec:labels}. Recall that
$\rho=e^h/\oint e^h$, where the coefficient of the $j$th
sine or cosine mode in $h$ has magnitude at most
$\epsilon_j=\delta_h e^{-\tau n_j}$. Here $n_j$ is the
frequency of the mode and $\delta_h,\tau>0$ are fixed.
Each normalized basis function has absolute value at most
$1/\sqrt{\pi}$, so the Fourier series gives the finite bound
\[
 |h(y)|\leq H_h,\qquad
 H_h=\frac{1}{\sqrt{\pi}}\sum_j\epsilon_j .
\]
The normalization of $\rho$ and the bound on $h$ imply
\begin{equation}
 \begin{aligned}
 I(X)&=\frac{1}{2\pi}
       +\oint\left(\rho-\frac{1}{2\pi}\right)^2,\\
 1&\leq 2\pi I(X)\leq\cosh^2 H_h .
 \end{aligned}
 \label{eq:bounds}
\end{equation}
Indeed, expanding the square and using $\oint\rho=1$ gives
the first identity. Since $T-U=aL[I(X)-1/(2\pi)]$, the two
averages agree only for the uniform profile, which minimizes
$T$ at fixed $L$.

To obtain the upper bound, write $\langle f\rangle$ for the
angular average $(2\pi)^{-1}\oint f$ and set $w=e^h$.
The inequalities $e^{-H_h}\leq w\leq e^{H_h}$ give
\[
 0\leq\left\langle(w-e^{-H_h})(e^{H_h}-w)\right\rangle
   =2\cosh H_h\,\langle w\rangle-\langle w^2\rangle-1 .
\]
Dividing by $\langle w\rangle^2$ and completing the square
then yields
\[
 2\pi I(X)=\frac{\langle w^2\rangle}{\langle w\rangle^2}
 \leq \cosh^2 H_h
   -\left(\frac{1}{\langle w\rangle}-\cosh H_h\right)^2 .
\]
Consequently $\widehat T$ is a bounded positive operator on
the entire regular Hilbert space $\cH$, with an upper bound
$aL_+\cosh^2 H_h/(2\pi)$. The estimate uses only the uniform
bound on $h$, so the admissible profiles need not attain it.

\paragraph{The Hilbert space selected by the clock.}
Let $d>0$ be the largest clock reading allowed for the causal
diamond $\cD$. Since the two null sheets have the same local
readings and use the same measure on $S$, a single spectral
projection enforces the size restriction on both sheets. For a
given profile the inequality $T\leq d$ is equivalent to
$L(x)\leq d/(aI(X))$. By the lower bound in \eqref{eq:bounds},
every such circumference also satisfies $L(x)\leq 2\pi d/a$,
independently of the upper endpoint $L_+$ of the chosen family.

\begin{figure}[t!]
\centering
\begin{tikzpicture}[x=1.88cm,y=1.46cm,>=Stealth,font=\small]
 \fill[sea!13] (1,1) -- (1,3) -- (1.5,3)
   -- plot[domain=1.5:4.5,samples=90] (\x,{4.5/\x})
   -- cycle;
 \draw[gray!78,dashed] (1,.43)--(1,3.26)
   (5.35,.43)--(5.35,3.26) (.48,3)--(5.35,3)
   (4.5,.43)--(4.5,1);
 \draw[gray!75] (.48,1)--(5.35,1);
 \draw[sea,thick] (1,1)--(4.5,1);
 \draw[rust,very thick]
   plot[domain=1.5:4.5,samples=90] (\x,{4.5/\x});
 \draw[->] (.48,.43)--(5.94,.43) node[right] {$L$};
 \draw[->] (.48,.43)--(.48,3.62) node[above] {$2\pi I$};
 \node[sea!85!black] at (1.75,1.52) {$T<d$};
 \draw[rust,thin,->] (3.17,2.38)
   node[above right,inner sep=2pt] {$T=d$}
   to[bend right=12] (2.53,1.80);
 \node[left] at (.48,1) {$1$};
 \node[left] at (.48,3) {$\cosh^2 H_h$};
 \node[below] at (1,.43) {$L_-$};
 \node[below] at (5.35,.43) {$L_+$};
 \node[below] at (4.5,.43) {$2\pi d/a$};
\end{tikzpicture}
\caption{The clock bound for $L_-<2\pi d/a<L_+$.
The curve $T=d$ meets the line of uniform profiles, $2\pi I=1$,
at the largest circumference allowed by the clock. The shaded
region satisfies both the clock inequality and the uniform
estimate $2\pi I\leq\cosh^2 H_h$ indicated by the upper dashed
line. The measure $\nu$ on the profile coordinates determines which
parts of this region contribute to the state sum.}
\label{fig:clock}
\end{figure}
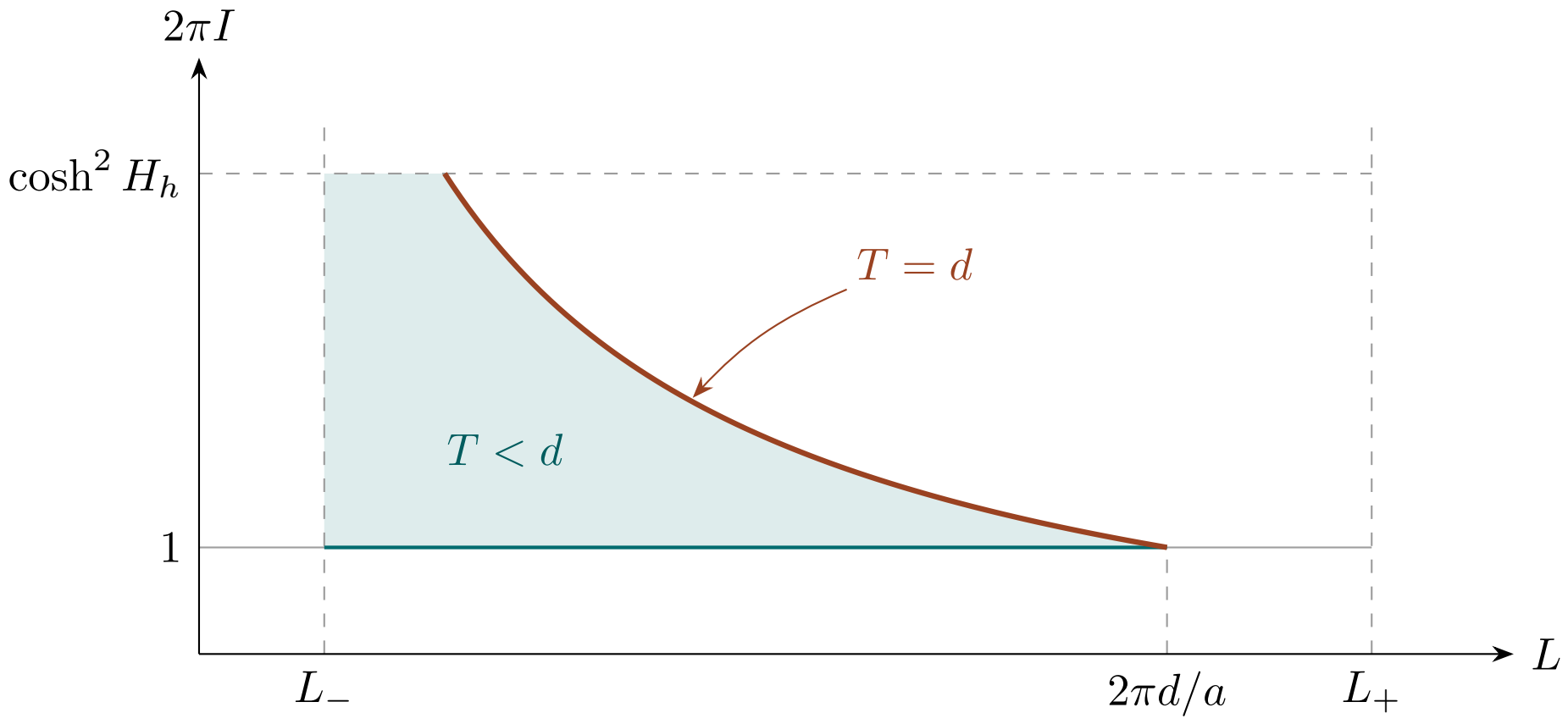

To compare this bound with the black hole entropy formula,
we introduce the dimensionless circumference
$\widehat s=\widehat L/(4\GN\hbar)$, where $\GN$ is Newton's
constant in three spacetime dimensions. The projection $P_d$,
its range $\cH_{\cD}$ and the resulting bounds on that range
are
\begin{equation}
 \begin{aligned}
 P_d&=\one_{[0,d]}(\widehat T)
     =\one_{\{L(x)\leq d/(aI(X))\}}\otimes\one_{\sh},
 \qquad \cH_{\cD}=P_d\cH,\\
 L(x)&\leq L_{\max}=\min\{L_+,\,2\pi d/a\},
 \qquad \widehat s\leq s_*\,\one,\qquad
 s_*=\frac{L_{\max}}{4\GN\hbar}.
 \end{aligned}
 \label{eq:projector}
\end{equation}
The indicator function multiplies the wavefunction in the
variables $(x,X)$, while $\one_{\sh}$ is the identity on the
shape space. At a given circumference, \eqref{eq:bounds}
translates the clock restriction into a bound on the departure
of the profile from uniformity,
\[
 \oint\left(\rho-\frac{1}{2\pi}\right)^2
 \leq \frac{d}{aL}-\frac{1}{2\pi}.
\]
As Figure~\ref{fig:clock} illustrates, the range of allowed
profiles narrows as $L$ approaches $2\pi d/a$.

The lower endpoint $L_-$ also determines when the size restriction
first admits states. If $d\leq aL_-/(2\pi)$, the projector
vanishes because $L(x)>L_-$ throughout the chart. For any
larger $d$, we can choose a nonempty interval of circumferences
just above $L_-$ for which the uniform profile satisfies the
clock inequality strictly. We can choose the interval so that the inequality
continues to hold for all sufficiently small $h$ in the uniform
norm. The exponential bound on the Fourier tail then allows us
to restrict only finitely many $X_j$ to small intervals about
zero. This event has positive Gaussian probability and hence
gives a nonzero subspace of allowed states.

Suppose two wave packets have disjoint ranges of clock readings,
both contained in $[0,d]$. The projector $P_d$ acts as the
identity on their entire span, so it preserves the relative
phase in any coherent superposition of the two packets.
It also commutes with every boost of the normal frame, since
the boost charges depend only on the length density and hence
act by multiplication in the same variables.

To see what would change if we fixed the clock to a single
value in the classical theory, let $P_L$ denote the momentum
conjugate to $L$ at fixed profile. Since $I(X)$ is independent
of both $L$ and $P_L$, the momentum
\[
 \pi_T=\frac{P_L}{aI(X)}
 \qquad\text{satisfies}\qquad
 \{T,\pi_T\}=1 .
\]
Classical reduction at fixed $T$ would identify points on the
level surface related by the Hamiltonian flow of $T$, which
translates $\pi_T$. The projection in \eqref{eq:projector}
makes no such identification.

The canonical relation suggests using $\pi_T$ to translate
a wave packet from one reading to another. To examine the
range of such translations, recall that $p_x=L'(x)P_L$, where
$L'(x)=\dd L/\dd x>0$. Symmetric ordering of the two factors
in $\pi_T$ gives the differential expression
\[
 \widehat\pi_T=\frac12\left[
    \frac{1}{aI(X)L'(x)}\,\widehat p_x
    +\widehat p_x\,\frac{1}{aI(X)L'(x)}\right],
 \qquad \widehat p_x=-\ii\hbar\,\partial_x .
\]
At fixed $X$ the allowed readings satisfy
$aI(X)L_-<T<aI(X)L_+$ and $T\leq d$. On the interior of
this interval the change of variable from $x$ to $T$ has
Jacobian $\partial_x T=aI(X)L'(x)$. Absorbing the square
root of the inverse Jacobian into the wavefunction gives
\[
 \Phi(T,X)=\frac{\Psi(x,X)}{\sqrt{aI(X)L'(x)}},
 \qquad T=aL(x)I(X).
\]
The factor multiplying $\Psi$ ensures that
$\norm{\Phi(T,X)}_{\sh}^2\,\dd T=\norm{\Psi(x,X)}_{\sh}^2\,\dd x$.
When the derivative acts on this factor, it accounts for the
term from differentiating $1/(aI(X)L'(x))$ in the symmetric
ordering. Thus $\widehat\pi_T$ acts as $-\ii\hbar\,\partial_T$
on smooth half-densities supported away from the endpoints
of the allowed interval.

If a self-adjoint realization generated translations of the
reading by every real amount $b$, its unitaries would satisfy
\[
 e^{\ii b\widehat\pi_T/\hbar}\,\widehat T\,
 e^{-\ii b\widehat\pi_T/\hbar}=\widehat T+b\,\one .
\]
Unitary conjugation preserves the spectrum, whereas a bounded,
nonempty spectrum cannot be invariant under all translations.
No choice of boundary conditions can therefore extend the local
derivative to a generator satisfying this relation for every
$b$.

For the state count, the important consequence of
\eqref{eq:projector} is that narrowing the interval of readings
constrains the circumference and its distribution among the
generators while leaving the shape space unrestricted.
We are thus led to ask how many mutually orthogonal states can
share the same probability distribution of clock readings.

\subsection{Preparing a state in a bounded diamond}
\label{sec:prepare}

If an incoming state has very little weight in the allowed
range of clock readings, does the diamond admit only a few
independent states? We can address this question by comparing
the probability of a reading in $[0,d]$ with the number of
orthogonal states that survive the same selection.

\paragraph{The probability of satisfying the clock bound.}
In the regular representation the incoming action prepares
a normalized wavefunction $\chi_i(x,X)$ with values in
the shape space $\cH_{\sh}$. The coordinate $x$ determines
the circumference $L(x)$, while the coordinates $X=(X_j)$
determine the length profile $\rho=e^h/\oint e^h$ and carry
the product measure $\nu$ of independent standard Gaussians.
Recall that $T=aL(x)I(X)$, where $I(X)=\oint\rho^2$
and $a=1-\ve$ is the fractional loss of length from the common
circle to either inner cut.

Measuring whether the reading lies in $[0,d]$ amounts to
applying the spectral projector $P_d$ of \eqref{eq:projector}.
Since $P_d$ acts as the identity on the shape space at each
allowed pair $(x,X)$, the probability of this outcome is
\[
 p_d=\norm{P_d\chi_i}^2
    =\int_{\mathbb R}\dd x\int\dd\nu(X)\,
      \one_{\{aL(x)I(X)\leq d\}}\,
      \norm{\chi_i(x,X)}_{\sh}^2 .
\]
Even for an entangled state, the clock statistics depend only
on the joint probability distribution of $x$ and $X$. If the
shape is correlated with these variables, conditioning on a
clock reading can in turn change the probabilities of different
shape outcomes.

Consider a product state in which the length coordinate has
a Gaussian distribution of mean $\bar x$ and variance
$\sigma_x^2>0$. We choose the constant wavefunction $1$ in
the profile space $L^2(\nu)$ and an arbitrary unit vector
$\xi$ in $\cH_{\sh}$, so that
\[
 \chi_i(x,X)=\psi(x)\,\xi,\qquad
 |\psi(x)|^2=\frac{1}{\sqrt{2\pi}\,\sigma_x}
       \exp\!\left[-\frac{(x-\bar x)^2}{2\sigma_x^2}\right].
\]
The constant wavefunction assigns the coordinates $X_j$ their
full Gaussian law $\nu$, so the length profile fluctuates
even though the wavefunction is independent of $X$.

At fixed $X$, the clock condition is $L(x)\leq d/(aI(X))$.
To express this inequality in terms of the Gaussian variable
$x$, we extend the inverse of $L(x)$ to all trial
circumferences $l$ by setting
\[
 x(l)=
 \begin{cases}
 -\infty, & l\leq L_-,\\[2pt]
 \displaystyle\log\!\left(\frac{l-L_-}{L_+-l}\right),
     & L_-<l<L_+,\\[5pt]
 +\infty, & l\geq L_+ .
 \end{cases}
\]
Since $L(x)$ is increasing, we integrate up to
$x\bigl(d/(aI(X))\bigr)$ at fixed profile. In terms of the
standard normal cumulative distribution function $\Phi_{\rm G}$,
averaging over the profiles gives
\begin{equation}
 p_d=\int\dd\nu(X)\,
 \Phi_{\rm G}\!\left(
   \frac{x\bigl(d/(aI(X))\bigr)-\bar x}{\sigma_x}\right).
 \label{eq:prob}
\end{equation}

If $d/(aI(X))\leq L_-$, no circumference in the chosen family
is allowed for that profile. If $d/(aI(X))\geq L_+$, every
circumference is allowed. Between these limits the Gaussian
density is strictly positive, so the threshold established
in Section~\ref{sec:clock} also applies to this preparation,
\[
 p_d>0\quad\Longleftrightarrow\quad d>\frac{aL_-}{2\pi}.
\]
Indeed, $I(X)\geq1/(2\pi)$ by \eqref{eq:bounds}, and $L(x)>L_-$
at every finite $x$. Above the threshold, an interval of
circumferences just above $L_-$ and a neighbourhood of the
uniform profile satisfy the bound with positive probability.

Suppose we now fix the incoming circumference at
$L_i\in(L_-,L_+)$ and keep the same profile and shape states.
In the discrete representation $\cH_{\rm d}$ a vector can be
supported at this single length. The integral over $x$ then
drops out, leaving
\[
 p_d=\int\dd\nu(X)\,\one_{\{I(X)\leq d/(aL_i)\}},
 \qquad U=\frac{aL_i}{2\pi}.
\]
Here $U$ is the angular mean of the local readings and the
minimum of the weighted clock at this circumference. For
$d>U$, every profile sufficiently close to uniform satisfies
the strict bound. To see why this set has positive probability,
choose a frequency above which the tail of the Fourier series
for $h$ is uniformly small. It then suffices to restrict finitely
many independent Gaussian coordinates $X_j$ to small intervals
about zero, each of positive probability.

At $d=U$ the clock accepts only the uniform profile
$\rho=1/(2\pi)$. Since $h$ has zero angular mean, this requires
$h=0$ and hence $X_j=0$ for every $j$, an event of zero
probability under $\nu$. Thus a fluctuating profile gives
$p_d>0$ precisely for $d>U$. If the uniform density is
prescribed as part of the boundary data, the clock reads $U$
with certainty and the state survives at equality.

\paragraph{Approaching the minimum reading.}
At fixed $L_i$, write $d=U(1+\delta)$, where $\delta>0$ is
the fractional excess above the minimum. The identity in
\eqref{eq:bounds} gives an exact description of the profiles
that survive,
\[
 2\pi I(X)-1
   =2\pi\oint\left(\rho-\frac{1}{2\pi}\right)^2
   \leq\delta .
\]
As $\delta$ decreases, progressively more Fourier modes must
fluctuate close to zero at the same time. With
$t=\log(1/\delta)$ and $\tau$ the exponential decay rate of
the Fourier amplitudes in \eqref{eq:profile}, Appendix~\ref{app:E}
gives the asymptotic estimate
\begin{equation}
 \log p_d=-\frac{t^2}{4\tau}
           -\frac{t\log t}{2\tau}+O(t)
 \qquad (\delta\downarrow0).
 \label{eq:small}
\end{equation}

To understand the two terms, take angular averages with
respect to $\dd y/(2\pi)$. The quantity $2\pi I-1$ is the
variance of $e^h$ divided by the square of its mean. Since
$h$ is uniformly bounded, the mean value theorem bounds
$|e^{h(y)}-e^{h(y')}|$ above and below by fixed positive
multiples of $|h(y)-h(y')|$. Squaring and averaging over
both angles compares the two variances. As $h$ has zero mean,
$2\pi I-1$ is therefore bounded above and below by fixed
positive multiples of
\[
 \oint h^2=\sum_j\epsilon_j^2\tanh^2 X_j,\qquad
 \epsilon_j=\delta_h e^{-\tau n_j},
\]
where $n_j$ is the frequency of mode $j$ and $\delta_h$ is
the fixed width of the profile distribution.

The exponential decay of $\epsilon_j$ allows us to choose a
cutoff frequency $N=t/(2\tau)+O(1)$ so that the sum of
$\epsilon_j^2$ above $N$ is a sufficiently small fraction
of $\delta$. The first $N$ frequencies contribute $2N$ real
Fourier coefficients, one sine and one cosine coefficient
per frequency. The allowed set of these coefficients lies
between two balls of radii proportional to $\sqrt{\delta}$.
Their volumes scale as $\delta^N/N!$ up to factors exponential
in $N$.

The density of $\tanh X_j$ is bounded on $(-1,1)$ and has
a positive lower bound near zero. Since the smallest retained
$\epsilon_j$ is of order $\sqrt{\delta}$, we can choose
the inner ball to stay within this neighbourhood in every
variable $\tanh X_j$. Rescaling to the Fourier coefficients
contributes a density factor $1/\epsilon_j$ per mode. Summing
the logarithms of these factors over both modes at each
frequency gives $2\tau\sum_{n=1}^N n+O(N)$, so that
\[
 \log p_d=-Nt+\tau N(N+1)-\log(N!)+O(N).
\]
Substituting $N=t/(2\tau)+O(1)$ gives the quadratic term in
\eqref{eq:small}, while Stirling's formula for $N!$ gives the
term proportional to $t\log t$.

\paragraph{The states that survive the projection.}
By \eqref{eq:small}, the probability of satisfying the clock
bound decreases faster than any power of $\delta$. For every
$p_d>0$, however, the state conditioned on a successful clock
measurement is the unit vector
\[
 \chi_d=\frac{P_d\chi_i}{\sqrt{p_d}} .
\]
For a product preparation the projection changes only the
length and profile part of the wavefunction. In particular,
if we repeat the same preparation with orthonormal shape
vectors $\xi_1,\xi_2,\ldots$, all the incoming states have
the same clock distribution. Writing $\chi_i^{(m)}$ for the
state with shape $\xi_m$, we obtain
\[
 \bigl\langle P_d\chi_i^{(m)},P_d\chi_i^{(n)}\bigr\rangle
   =p_d\,\langle\xi_m,\xi_n\rangle_{\sh}
   =p_d\,\delta_{mn}.
\]
After normalization the states remain mutually orthogonal,
however small their common probability of preparation. Since
even a single shape disk has infinitely many orthogonal
monomial states, this construction gives an infinite family
with the same distribution of accepted readings.

\paragraph{The states accessible from one preparation.}
We can now ask how much of the projected space is accessible
if we start from a single accepted state $\chi_d$ and vary
the operations performed before a final clock measurement.
Let $\cA$ be the algebra of preparations, including the
translations that change the circumference.

Consider first a state $\chi_d$ obtained from a wave packet
in the regular representation. The closure of $\cA\chi_d$ is
a nonzero subspace invariant under every element of $\cA$.
By the irreducibility established in \eqref{eq:factors}, this
subspace must be all of $\cH$. Applying the final clock
projection therefore gives
\[
 \overline{P_d\cA\chi_d}=P_d\cH=\cH_{\cD}.
\]
Here the overline denotes closure in the Hilbert space norm.
Indeed, for any target state $\varphi\in\cH_{\cD}$ we can
choose $A_n\in\cA$ such that $A_n\chi_d\to\varphi$.
The identity $P_d\varphi=\varphi$ then gives
\[
 \norm{P_d A_n\chi_d-\varphi}
 \leq \norm{A_n\chi_d-\varphi}\longrightarrow0 .
\]
For an exactly specified incoming circumference, the same
argument in the discrete representation gives the projected
space $P_d\cH_{\rm d}$, provided the operations can still
change the circumference.

This argument allows intermediate configurations to lie
outside the selected range. For example, let $D_s$ translate
the length coordinate from $x$ to $x+s$. A displacement
followed by its inverse returns the original state, since
\[
 P_dD_{-s}D_s\chi_d=\chi_d .
\]
If we impose the bound again after the first displacement,
the unnormalized final vector becomes $P_dD_{-s}P_dD_s\chi_d$.
This intermediate selection removes any component that
temporarily exceeds the clock bound, even when the inverse
displacement would have brought it back. The conclusion that the
preparable states are dense in the projected space thus
refers to a protocol in which the clock is tested again
only after the entire sequence of operations.

\subsection{What the transverse constraint bounds}
\label{sec:trans}

The preparations of Section~\ref{sec:prepare} give infinitely
many orthogonal states with the same distribution of clock
readings. Does the transverse Einstein equation,
which governs the expansion along the second null normal,
restrict this family to a finite number of states?

In four spacetime dimensions the change in Hawking mass
between the cap and the corner bounds the energy carried by
radiation. The estimate in Section~5.3 of \cite{Chandrasekaran:2026uzk} separates
the contributions of shear and normal connection to this
change at quadratic order in the metric perturbation. Once
the symplectic form fixes the normalization of a graviton,
the two contributions have opposite dependences on its radial
frequency. In the high-frequency regime at fixed angular
momentum, the shear contribution grows with radial frequency
while the normal connection contribution falls. Their sum limits the
number of radiative modes available at a given energy.

In three spacetime dimensions the cuts of the cone are curves,
so the shear vanishes identically. The transverse constraint
still contains a positive term quadratic in the normal
connection. To determine what this term measures, we first
compare the transverse expansions of the two cuts in a common
normalization of their null frames.

\paragraph{Comparing the cuts at fixed fractional length.}
Let $\ell=\partial_u$ be the future-directed affine tangent
to the generators of the incoming sheet $H_p$, with $u=0$
on the common circle $S$. On $S$ the length density is $R(y)$
and the two null expansions are $\Theta_\ell=A/R>0$ and
$\Theta_n=B/R<0$, with $\ell\cdot n=-1$. Along each generator
the length density evolves as $r=R+uA$. Since the inner cut
is defined by $r=\ve R$, it is natural to use the affine
parameter
\[
 v=\frac{r}{R}=1+\frac{A}{R}u,\qquad
 \widetilde\ell=\partial_v=\frac{R}{A}\ell .
\]
The two cuts now lie at $v=\ve$ and $v=1$. Since $R/A$ can
vary around the circle, a derivative with respect to $y$
at fixed $v$ generally moves us between different values of
$u$. More explicitly, the tangent to the new cut is
\[
 \left.\partial_y\right|_v=\left.\partial_y\right|_u
      +(v-1)\left(\frac{R}{A}\right)'\ell .
\]
In the following transport equations a prime denotes the
angular derivative at fixed $v$.

Let $\widetilde n$ be the other future-directed null normal
to a cut of constant $v$, normalized by
$\widetilde\ell\cdot\widetilde n=-1$. We write
$\widetilde W=-\widetilde n\cdot\nabla_y\widetilde\ell$ for
the normal connection and $\widetilde B=r\Theta_{\widetilde n}$
for the transverse expansion multiplied by the length density.
A subscript on either coefficient specifies the cut on which
it is evaluated. At $S$ the two choices of cuts agree and
the change of frame is the boost
$(\ell,n)\mapsto((R/A)\ell,(A/R)n)$.

Write $W=-n\cdot\nabla_y\ell$ for the original normal
connection on $S$, and recall from \eqref{eq:JM} that
$D=W-A'/A$ and $J=RD+R'$. The boost law at $S$, followed
by the transport equation $\partial_v(r\widetilde W)=0$,
therefore gives
\begin{equation}
 \begin{aligned}
 \widetilde W_1&=W+\frac{R'}{R}-\frac{A'}{A}
                  =\frac{J}{R},
 &\widetilde B_1&=\frac{AB}{R},\\
 r&=vR,
 &\widetilde W(v)&=\frac{J}{vR}.
 \end{aligned}
 \label{eq:vframe}
\end{equation}
Thus $J$ is the conserved product $r\widetilde W$ on each
generator. Substituting these expressions in the transverse
equation of \eqref{eq:null}, with cosmological constant
$\Lambda$, gives
\begin{equation}
 \partial_v\widetilde B
 =\Lambda vR+\frac{1}{v^2}\left(\frac{J}{R^2}\right)'
              +\frac{1}{v^3}\frac{J^2}{R^3}.
 \label{eq:cross}
\end{equation}

\paragraph{The integrated constraint.}
The angular derivative in \eqref{eq:cross} acts on
$\widetilde W/r$, whereas the quadratic term contains
$\widetilde W^2/r$. The extra factor of $\widetilde W$
in the latter gives one additional inverse power of $v$.
To keep track of the two contributions, define
\[
 \alpha_\ve=\int_\ve^1\frac{\dd v}{v^2}=\ve^{-1}-1,\qquad
 \beta_\ve=\int_\ve^1\frac{\dd v}{v^3}
             =\frac{\ve^{-2}-1}{2}.
\]
We first integrate along each generator and then around the
circle, using $\oint f=\int_0^{2\pi}f(y)\,\dd y$ and
$L=\oint R$. Periodicity removes the angular derivative in
the second integration, giving
\begin{equation}
 \begin{aligned}
 \widetilde B_1-\widetilde B_\ve
   &=\tfrac12\Lambda(1-\ve^2)R
     +\alpha_\ve\left(\frac{J}{R^2}\right)'
     +\beta_\ve\frac{J^2}{R^3},\\
 Q_\perp&=\oint\frac{J^2}{R^3}\\
   &=\frac{1}{\beta_\ve}
      \left[\oint(\widetilde B_1-\widetilde B_\ve)
        -\tfrac12\Lambda(1-\ve^2)L\right]\geq0 .
 \end{aligned}
 \label{eq:trans}
\end{equation}
For a round disk $J$ vanishes, and the cosmological term
accounts for the entire change in $\widetilde B$. Subtracting
this contribution isolates a quantity $Q_\perp$ that is
nonnegative for either sign of $\Lambda$. Since $R>0$,
equality holds precisely when $J$ vanishes everywhere on $S$.

\paragraph{Prescribing the expansion on both cuts.}
Integrating around the circle in \eqref{eq:trans} discards
information about how the expansion varies from one generator
to the next. Suppose first that we prescribe
$R$, $\widetilde B_1$ and $\widetilde B_\ve$ as functions of
the same generator label $y$. Setting $p=J/R^2$ in the first
line gives the Riccati equation
\begin{equation}
 p'=\frac{\widetilde B_1-\widetilde B_\ve
             -\tfrac12\Lambda(1-\ve^2)R}{\alpha_\ve}
      -\frac{\beta_\ve}{\alpha_\ve}Rp^2 .
 \label{eq:riccati}
\end{equation}
A value of $p$ at one point determines a local solution,
which must remain smooth and return to its initial value
after one circuit. Together these requirements leave at
most two choices for the initial value.

Indeed, two distinct smooth periodic solutions $p_1$ and $p_2$
cannot meet, since uniqueness would then force them to coincide.
Subtracting their equations and dividing by $p_1-p_2$ gives
\[
 \frac{\dd}{\dd y}\log|p_1-p_2|
   =-\frac{\beta_\ve}{\alpha_\ve}R(p_1+p_2).
\]
The left-hand side integrates to zero, so every distinct pair
must satisfy $\oint R(p_1+p_2)=0$. If three solutions existed,
we could order them as $p_1<p_2<p_3$ around the entire circle.
Applying this condition to $(p_1,p_2)$ and $(p_1,p_3)$ would
give $\oint R(p_3-p_2)=0$, which is impossible since the
integrand is strictly positive.

For each of the possible solutions we recover $J=R^2p$.
The remaining shape function $M$ then follows from
\eqref{eq:JM} by using
\[
 D=\frac{J-R'}{R},\qquad AB=R\widetilde B_1,\qquad
 M=AB+D'+\tfrac12 D^2-\tfrac12\Lambda R^2 .
\]
For each candidate we must still check that the developed
curve closes with the same oriented frame and that the null
sheets remain embedded up to the prescribed cuts. These
tests may leave one, both or neither of the candidate pairs
$(J,M)$. The restriction to at most two pairs arises already
in the classical problem with data prescribed on both cuts.

\paragraph{Shape states at a fixed angular frequency.}
Suppose instead that the only additional information is an
upper bound on $Q_\perp$. The radial dependence in
\eqref{eq:cross} is already fixed by $R$ and $J$, so there
is no independent radial frequency to assign to an excitation
of the normal connection. In the absence of local graviton
oscillators, the radiative factor in the vacuum theory is
one-dimensional.
The shape of the marked circle still supplies independent
quantum states.

To exhibit these states, let $P_d$ be the projection onto
clock readings in $[0,d]$ and assume $P_d\ne0$. Choose a
normalized wavefunction $\psi_d$ of the circumference and
profile supported in this range. We excite one angular mode from
\eqref{eq:domain}, with canonical coordinates $(q,k)$, and
hold its frequency fixed. The admissible data for this mode
fill a disk $|z|^2\leq b$ in the complex coordinate
$z=(q-\ii k)/\sqrt{2\hbar}$. Its normalized holomorphic
monomials are
\[
 e_l^{(b)}(z)=\left(\frac{m_0(b)}{m_l(b)}\right)^{1/2}z^l,
 \qquad m_l(b)=\int_0^b t^l e^{-t}\,\dd t,\qquad l=0,1,\ldots .
\]
Writing $\one_{\rm tail}$ for the constant unit vector on all
remaining disks, we obtain
\begin{equation}
 \begin{aligned}
 \Psi_l&=\psi_d\otimes e_l^{(b)}\otimes\one_{\rm tail},\\
 \ip{\Psi_l}{\Psi_{l'}}&=\delta_{ll'},\qquad P_d\Psi_l=\Psi_l .
 \end{aligned}
 \label{eq:sequence}
\end{equation}
The matrix units constructed after \eqref{eq:eigen} take
the constant vector on the chosen disk to each of these
monomials. Starting with $\psi_d$ and the constant shape
vector, we can therefore approximate every state in
\eqref{eq:sequence} using the preparation algebra. Since
these operations act on the shape alone, all the states
have the same distribution of clock readings. What changes with $l$ is the
probability law of the squared radius $t=|z|^2$ on the disk,
\[
 \frac{t^l e^{-t}}{m_l(b)}\,\dd t,\qquad 0\leq t\leq b .
\]
This measure concentrates near $t=b$ as $l$ grows. The
integer $l$ is the degree of a polynomial on one disk, so the
angular frequency of the underlying deformation stays fixed
throughout the sequence.

\paragraph{The spectral bound on the transverse observable.}
The concentration of the states in \eqref{eq:sequence} near
the boundary gives no control over the phase of $z$. Even at
large $l$, a monomial samples all phases equally, while
$Q_\perp$ can vary with the phase.
To determine how many states obey both bounds, we shall
construct wavefunctions that concentrate near a chosen point
on the boundary of each of finitely many disks.

In the quantization of Section~\ref{sec:labels}, let $\cP$
denote the orthogonal projection onto the holomorphic shape
space. We quantize the single classical function $Q_\perp$
by its first moment, the positive Toeplitz operator
\[
 \widehat Q_\perp=T_{Q_\perp}=\cP Q_\perp\cP .
\]
Here $Q_\perp$ acts by multiplication on the space of all
labels. The clock also acts by multiplication and is independent
of the shape labels, so it commutes with both $Q_\perp$ and
$\cP$. Consequently $\widehat Q_\perp$ commutes with the
clock and with its spectral projection $P_d$.

For a positive upper bound $q_*$, the product of the two
spectral projections selects states satisfying both
restrictions. We shall show that, whenever $P_d\ne0$,
\begin{equation}
 \rank\!\left(P_d\,\one_{[0,q_*]}(\widehat Q_\perp)\right)
     =\infty\quad(q_*>0),\qquad
 \ker\widehat Q_\perp=\{0\}.
 \label{eq:rank}
\end{equation}
Thus arbitrarily small positive intervals at the bottom of
the spectrum contain infinitely many independent states,
although zero itself has no normalizable eigenvector.

\paragraph{Concentrating the wavefunction where the connection vanishes.}
The proof uses two properties of the classical coordinates.
First, $Q_\perp$ is continuous on the compact closure of the
admissible data, so setting all but finitely many shape
coordinates to zero approximates it uniformly. Second, in
the local projective coordinates used for the shape, $J=0$
is equivalent to $k_j=0$ for every $j$. By continuity, $Q_\perp$ still vanishes at points of the
closed disks for which all these momenta are zero.

Choose a finite set of modes $\mathcal F$ large enough that
the function $Q_{\mathcal F}$ obtained by setting the other
shape coordinates to zero satisfies
\[
 \sup |Q_\perp-Q_{\mathcal F}|<q_*/4 .
\]
This estimate holds uniformly in the length and profile.
For each retained mode, let $z_j=(q_j-\ii k_j)/\sqrt{2\hbar}$
and let $b_j$ be the squared radius of its disk.
The boundary point $z_j=\sqrt{b_j}$ for every $j\in\mathcal F$
has all retained momenta equal to zero. Consequently
$Q_{\mathcal F}$ vanishes there for every choice of length
and profile.

To concentrate at this particular point, use the holomorphic
polynomials
\begin{equation}
 F_m(z)=C_m\prod_{j\in\mathcal F}
      \left(\frac{1+z_j/\sqrt{b_j}}{2}\right)^m ,
 \qquad m=1,2,\ldots ,
 \label{eq:peak}
\end{equation}
where $C_m>0$ normalizes $F_m$ in the product measure of the
retained disks. Before taking the $m$th power, the modulus
of the product has maximum one, attained only at the chosen
point. Outside any neighbourhood of that point the modulus
is bounded by some $\lambda<1$. In a smaller neighbourhood
of positive measure it exceeds a number $\lambda_1$ with
$\lambda<\lambda_1<1$. The probability outside the original
neighbourhood is thus bounded by a constant times
$(\lambda/\lambda_1)^{2m}$.

By uniform continuity we can make $Q_{\mathcal F}$ uniformly
small in such a neighbourhood. The concentration estimate
then lets us choose one $m$ for which its expectation in
$F_m$ is less than $q_*/4$ for every allowed length and
profile. Combining this with the truncation error yields
\[
 \bigl\langle\Psi,\widehat Q_\perp\Psi\bigr\rangle<q_*/2,
 \qquad
 \Psi=\psi_d\otimes F_m\otimes\eta,\qquad \norm{\eta}=1 ,
\]
where $\eta$ is any unit vector on the remaining disks.
Here we used that the expectation of a Toeplitz operator
in a holomorphic state is the integral of its classical
symbol against the probability density of that state.

\paragraph{From an expectation bound to a spectral bound.}
A small expectation still allows some probability above
$q_*$. The crucial point is that the estimate holds on
every unit vector of the infinite-dimensional subspace
obtained by fixing $\psi_d$ and $F_m$ and varying $\eta$.
Write $E_{q_*}=\one_{[0,q_*]}(\widehat Q_\perp)$. Positivity
and the spectral theorem give, for each such vector,
\[
 q_*\,\norm{(\one-E_{q_*})\Psi}^2
   \leq\bigl\langle\Psi,\widehat Q_\perp\Psi\bigr\rangle
   <q_*/2 .
\]
Since $P_d\Psi=\Psi$ and the two projections commute,
$\norm{P_dE_{q_*}\Psi}^2>1/2$. The joint projection is
therefore injective on this infinite-dimensional subspace,
which proves the rank assertion in \eqref{eq:rank}.

To determine the kernel, suppose that a state $\Psi$ has
zero expectation of $\widehat Q_\perp$. The integrand
$Q_\perp|\Psi|^2$ is nonnegative, so $\Psi$ can have support
only where $J=0$. In the chosen coordinates this requires
all the $k_j$ to vanish. Already on one disk the line
$k_j=0$ has zero measure with respect to the smooth area
density defining its inner product. Thus the only such
Hilbert space vector is zero.

Both conclusions refer to the spectral projection of the
first moment $\widehat Q_\perp$. A different measurement
would first resolve the classical labels and then accept
those with $Q_\perp\leq q_*$. Its probability is given by
the expectation of the positive operator
$T_{\one_{\{Q_\perp\leq q_*\}}}$. Since holomorphic
projection does not in general preserve products, this
operator need not be a projection or agree with $E_{q_*}$.

\paragraph{Removing the cap and forming a common vertex.}
The absence of a zero eigenvector raises a separate geometric
question. If we impose $Q_\perp=0$ on the classical data before
quantization, what becomes of the generators as the inner cut
shrinks? To answer it, return to the developed curve $X(y)$
representing $S$ in the constant-curvature model. As in
\eqref{eq:PQ}, define the null direction $P$ and the endpoint
$Q$ of the extrapolated generator by
\[
 P=\frac{\ell}{A},\qquad Q=X-RP,\qquad
 X_v=Q+vRP .
\]
Here $X_v$ denotes the position on the cut labelled by $v$,
and $Q$ is the point reached at $v=0$ on each generator.
Primes on these vectors denote ordinary derivatives in the
flat ambient space. With $m=X'/R$ the unit tangent to $S$,
the frame equations \eqref{eq:develop} give
\[
 P'=m+DP,\qquad Q'=-(R'+RD)P=-JP .
\]
All generators therefore reach the same point at $v=0$
precisely when $J=0$. For this point to be a regular past
vertex, the future null directions $P(y)$ must also traverse
its sky once, meaning that each null direction at the vertex
occurs exactly once as $y$ runs around the circle.

The obstruction to removing the cap when $J\ne0$ can already
be detected on the inner cut. Denote its developed position
by $X_\ve=Q+\ve RP$. Since $P^2=0$, $m\cdot P=0$ and
$m^2=1$, differentiation gives
\begin{equation}
 \begin{aligned}
 X_\ve'&=\ve Rm-(1-\ve)JP,\\
 (X_\ve')^2&=\ve^2 R^2,\qquad
 (X_\ve'')^2\longrightarrow J^2 .
 \end{aligned}
 \label{eq:tip}
\end{equation}
For the last limit, note that $X_\ve''$ approaches
$-J'P-JP'$ and that $P\cdot P'=0$ and $(P')^2=1$.
Thus the tangent has positive squared length for every
$\ve>0$, even as its norm tends to zero. Achronality
requires a further test, since two distinct points of the
cut must also remain free of timelike separation.

Consider points on opposite sides of $y$ whose angular
separation is $k\ve$, with $k>0$ fixed. The even derivatives
cancel in their difference, so a symmetric Taylor expansion
gives
\[
 X_\ve(y+k\ve/2)-X_\ve(y-k\ve/2)
  =k\ve X_\ve'+\frac{k^3\ve^3}{24}X_\ve'''+o(\ve^3).
\]
Differentiating $(X_\ve')^2=\ve^2R^2$ twice shows that
\[
 X_\ve'\cdot X_\ve'''
  =\tfrac12\ve^2(R^2)''-(X_\ve'')^2
  \longrightarrow -J^2 .
\]
For a smoothly convergent family of data we thus obtain
\begin{equation}
 \bigl[X_\ve(y+k\ve/2)-X_\ve(y-k\ve/2)\bigr]^2
   =\ve^4\left(k^2R^2-\frac{k^4}{12}J^2\right)+o(\ve^4),
 \label{eq:chord}
\end{equation}
where $R$ and $J$ on the right are evaluated at $y$ in the
limit. At any point where $J(y)\ne0$, choose
$k>\sqrt{12}\,R(y)/|J(y)|$. The chord is then timelike for
all sufficiently small $\ve$. In flat space the chord itself is a timelike
curve. On the quadric the plane through the two nearby
points and the ambient origin cuts out a timelike geodesic
joining them. In either case the cut contains timelike
separated points, excluding such a limit for a family of
achronal caps.

On the classical locus with a regular past vertex, the
shape part of the symplectic form pulls back to zero.
This follows from \eqref{eq:flatprimitive} in the flat
description and from the cancellation of the two projective
potentials in \eqref{eq:chiral}. Equivalently, on the local
slice $k_j=0$ every tangent variation has $\delta k_j=0$,
so $\sum_j\delta k_j\wedge\delta q_j$ vanishes there.
Quotienting the resulting null directions removes these
shape variations. If the null frame on the rim can still
be chosen independently, its clock variables retain their
symplectic form.

\paragraph{The circumference bound from one regular vertex.}
For positive $\Lambda$, a single regular vertex already
bounds the circumference of the rim. Use the normalized
arclength angle $\theta$, defined by
$R_0\,\dd\theta=R(y)\,\dd y$ with $R_0=L/(2\pi)$.
In this paragraph primes denote $\theta$ derivatives, and
all frame coefficients are expressed in this coordinate.
Since $R=R_0$ is constant, the condition $J=0$ implies
$D=0$, and \eqref{eq:JM} becomes
\[
 AB=M+\tfrac12\Lambda R_0^2 .
\]

Choose an orthonormal Lorentz frame at the vertex and let
$\psi(\theta)$ be the angle of the future null direction
$P(\theta)$ in that frame. Orient the sky so that $\psi'>0$.
A single traversal means
$\psi(\theta+2\pi)=\psi(\theta)+2\pi$. Since $P'=m$ and
$m^2=1$, the scale of $P$ is fixed by
\[
 P=\frac{1}{\psi'}(1,\cos\psi,\sin\psi).
\]
The projective potential $M=\mathcal T(\psi)$ in
\eqref{eq:flat} can now be read off from
$(P'')^2=(m')^2=-2AB+\Lambda R_0^2=-2M$. Differentiation
gives
\[
 M=-\frac{\psi'''}{\psi'}
    +\frac32\left(\frac{\psi''}{\psi'}\right)^2
    -\frac12(\psi')^2 .
\]

To bound its integral, take any smooth real antiperiodic
function $f$, so $f(\theta+2\pi)=-f(\theta)$. By continuity
it has a zero $\theta_0$, and hence another at
$\theta_0+2\pi$. The function
\[
 \phi(\theta)=\frac{1}{\sqrt{\psi'(\theta)}}
       \sin\!\left(\frac{\psi(\theta)-\psi(\theta_0)}{2}\right)
\]
satisfies $\phi''=M\phi/2$. Since $\psi$ increases by exactly
$2\pi$ on the interval, $\phi$ has simple zeros at its
endpoints and is strictly positive between them. We may therefore write
$f=\phi(f/\phi)$ with a smooth quotient up to the endpoints.
Expanding the derivative and using the equation for
$\phi$, we obtain
\[
 (f')^2+\tfrac12 M f^2
   =\phi^2\left[\left(\frac{f}{\phi}\right)'\right]^2
      +\left(\phi\phi'\left(\frac{f}{\phi}\right)^2\right)' .
\]
The boundary term vanishes at both zeros of $\phi$, giving
\begin{equation}
 \int_{\theta_0}^{\theta_0+2\pi}
   \left[(f')^2+\tfrac12 M f^2\right]\dd\theta
 =\int_{\theta_0}^{\theta_0+2\pi}
       \phi^2\left[\left(\frac{f}{\phi}\right)'\right]^2
         \dd\theta\geq0 .
 \label{eq:tipbound}
\end{equation}

Apply \eqref{eq:tipbound} to $\cos(\theta/2)$ and
$\sin(\theta/2)$, choosing a zero of each function in turn.
The integrands on the left are periodic, so we can add the
two inequalities over the same period. The squared functions
sum to one and the squared derivatives sum to $1/4$, giving
\[
 0\leq\frac{\pi}{2}+\frac12\oint M,\qquad
 \oint M\geq-\pi ,
\]
where $\oint$ now denotes integration over $\theta$.
Equality forces each test function to be proportional to
its corresponding $\phi$ and hence to satisfy $f''=Mf/2$.
Since the two functions have no common zero and each obeys
$f''=-f/4$, equality holds precisely for $M=-1/2$.

Combining this estimate with $A>0>B$ gives
\[
 0<\frac{1}{2\pi}\oint\frac{-AB}{R_0^2}
   \leq\frac12\left(\frac{1}{R_0^2}-\Lambda\right).
\]
For $\Lambda>0$ the right-hand side must be strictly positive,
which requires $L<2\pi/\sqrt{\Lambda}$. This argument uses
regularity at the past vertex alone and places no regularity
condition on a future vertex.

\paragraph{Two regular vertices and the observer's clock.}
To impose regularity at the future vertex, exchange the
null normals, sending $(A,B,W)$ to $(B,A,-W)$. Returning to
the coordinate $y$ and writing $C=-AB/R^2>0$, we find the
counterpart of $J$ on the second sheet,
\[
 J_q=R\left(-W-\frac{B'}{B}\right)+R'
     =-J-R\frac{C'}{C}.
\]
Thus $J=J_q=0$ makes $C$ constant around the rim. In proper
arclength $\dd\sigma=R\,\dd y$, with $\omega=W/R$ the
connection per unit length, these conditions give
\[
 \frac{\dd}{\dd\sigma}\left(\frac{A}{R}\right)
   =\omega\frac{A}{R},\qquad
 \frac{\dd}{\dd\sigma}\left(\frac{B}{R}\right)
   =-\omega\frac{B}{R}.
\]
The normal components therefore cancel when we differentiate
the tangent equation in \eqref{eq:develop}, giving
\[
 \frac{\dd m}{\dd\sigma}
   =\frac{B}{R}\ell+\frac{A}{R}n-\Lambda X,\qquad
 \frac{\dd^2m}{\dd\sigma^2}=-(2C+\Lambda)m .
\]
Closure excludes a constant tangent and requires
$2C+\Lambda>0$. The unit tangent consequently rotates in
a spacelike two-plane. Since $m=\dd X/\dd\sigma$, the rim
is a round circle, and a single traversal fixes its angular
frequency to $2\pi/L$.

To compute the central observer's proper time, use the
static radial coordinate $r$ for which a circle has
circumference $2\pi r$. The radial metric is
\[
 \dd s^2=-(1-\Lambda r^2)\,\dd t^2
            +\frac{\dd r^2}{1-\Lambda r^2},
\]
where $t$ is proper time at $r=0$. Integrating
$|\dd t/\dd r|=(1-\Lambda r^2)^{-1}$ along the two radial
null rays gives the duration of the diamond, so that
\begin{equation}
 2C+\Lambda=\left(\frac{2\pi}{L}\right)^2,\qquad
 \Delta t_{\rm tips}
    =2\int_0^{L/(2\pi)}\frac{\dd r}{1-\Lambda r^2}.
 \label{eq:twotips}
\end{equation}
In de Sitter space the central proper time diverges as
$R_0=L/(2\pi)$ approaches $1/\sqrt{\Lambda}$. For a uniform
marking the affine clock reads $(1-\ve)R_0$ on either sheet.
Its limit as the caps shrink is $R_0$, which stays finite
even as the rim approaches the horizon.

\paragraph{Which boundary data remain after reduction.}
Fixing the entire rim metric and quotienting its conjugate
boosts reduces this component to a point. If we fix only $L$
and retain an independent rim frame, the distribution of
length among the marked generators and its conjugate
momenta remain as canonical pairs.

A different prescription ties the frame to the central
observer by normalizing the radial rays to unit energy
at their respective vertices. On the outgoing leg this
sets $\dd r/\dd u=1$, so $A=R/R_0=2\pi R/L$ at $S$.
At the rim we keep this normalization of $\ell$ and rescale
the incoming ray to satisfy $\ell\cdot n=-1$. To see the
consequence for the clock form, recall that $p_R=-c\Gamma$, where $c=1/(8\pi\GN)$
and $\Gamma$ is the rapidity relative to a fixed reference
normalization of $A$. With $\delta$ denoting a variation of
the data, we have
\[
 \delta\Gamma=\frac{\delta R}{R}-\frac{\delta L}{L},
 \qquad
 \Omega_{\rm cl}=\oint\delta p_R\wedge\delta R
       =\frac{c}{L}\,\delta L\wedge\oint\delta R=0 .
\]
Here $\oint\delta R=\delta L$, so the clock form also
vanishes when the observer fixes the frame.

Imposing regularity before quantization thus changes the
degrees of freedom available to the state count. A search
for smooth diamonds in $\ker\widehat Q_\perp$ would miss
this reduction. In the capped theory, the set $J=0$ has
measure zero, even though every strictly positive upper bound
on $\widehat Q_\perp$ leaves infinitely many states whenever
the clock projection is nonzero, as shown in \eqref{eq:rank}.

\subsection{The length spectrum and the relative boost}
\label{sec:trace}

A measurement of the circumference of the rim $S$ can be
arbitrarily precise and still leave infinitely many
orthogonal states indistinguishable. To see this, keep the
wave packet in the circumference and the marked length
profile fixed and vary a single shape mode as in
\eqref{eq:sequence}. The resulting states
$\Psi_0,\Psi_1,\ldots$ all give the same distribution of
lengths. Since the circumference generates a uniform
relative boost of the null frames at $S$, the same degeneracy
enters the gluing argument of Section~5.4 of \cite{Chandrasekaran:2026uzk}.
We shall see how it affects both the sum over states and
the correlations that can be used to measure a boost.

\paragraph{The length spectrum selected by the clock.}
In the regular representation of \eqref{eq:H}, let $P_d$
project onto states with clock reading $T\leq d$ and choose
a unit vector $\Psi$ in $\cH_{\cD}=P_d\cH$. We write
$\widehat L$ for the circumference operator and $L$ for a
possible measurement outcome. As $x$ ranges over the real
line, $L(x)$ increases from $L_-$ to $L_+$, while the
coordinates $X=(X_j)$ specify how this length is distributed
among the marked generators. In terms of the normalized profile
$\rho(y)$, the length density and the clock reading are
\[
 R(y)=L\rho(y),\qquad \oint\rho=1,\qquad
 T=aL I(X),\qquad I(X)=\oint\rho^2 .
\]
Here $\oint$ denotes integration over the reference angle
$0\leq y<2\pi$, and $a=1-\ve$ is the fraction of the
initial length lost on the way to either inner cut.

The spectral measure $\mu_\Psi^L$ assigns to an interval
the probability of measuring a circumference in that
interval. At a given $L$ the clock admits precisely the
profiles for which $I(X)\leq d/(aL)$. Changing variables
from $x$ to $L$ in the norm of $\Psi$ therefore gives
\begin{equation}
 \dd\mu_\Psi^L(L)
  =\frac{\dd x}{\dd L}
    \left[\int_{I(X)\leq d/(aL)}
         \norm{\Psi(x(L),X)}_{\sh}^2\,\dd\nu(X)\right]\dd L,
 \qquad L_-<L<L_+ .
 \label{eq:spectrum}
\end{equation}
Here $\nu$ is the product Gaussian measure on the profile
coordinates and $\norm{\cdot}_{\sh}$ is the norm in the
shape Hilbert space. For the chosen parametrization of the
length interval, the inverse function and its derivative are
\[
 x(L)=\log\!\left(\frac{L-L_-}{L_+-L}\right),\qquad
 \frac{\dd x}{\dd L}
   =\frac{L_+-L_-}{(L-L_-)(L_+-L)} .
\]
Although this derivative diverges at both ends of the
coordinate interval, the density in \eqref{eq:spectrum}
integrates to $\norm{\Psi}^2=1$. The measure is absolutely
continuous, so no individual length carries positive
probability, including either endpoint.

The inequality $I(X)\geq1/(2\pi)$ restricts the length to
$L\leq L_{\max}=\min\{L_+,2\pi d/a\}$. For any $L$ in
$(L_-,L_{\max})$, the uniform profile satisfies $T<d$.
The argument following \eqref{eq:prob} shows that a set of
profiles of positive measure continues to satisfy it on a
small interval about that length. Every open subinterval of
$(L_-,L_{\max})$ therefore admits a normalized wave packet.
Moreover, at each allowed $(L,X)$ the clock projection
leaves the entire shape Hilbert space available. It follows
that
\[
 \operatorname{spec}\bigl(\widehat L|_{\cH_{\cD}}\bigr)
   =[L_-,L_{\max}]
\]
with infinite multiplicity almost everywhere in the interior.
Both endpoints belong to the spectrum because packets can
be localized arbitrarily close to them.

In the representation with sharp lengths, the use of
counting measure on the length labels allows a normalized
state to have a single prescribed circumference. Every
allowed length is then an eigenvalue of infinite multiplicity,
even though the eigenvalues fill a continuum and none is
isolated. Within a sector of fixed length $L_i$, the
operator simply acts as $\widehat L=L_i\one$.

\paragraph{The relative boost and the reflected history.}
Let $\eta$ be the rapidity of a uniform boost of one null
frame relative to the other at $S$. With $\GN$ denoting
Newton's constant, the boost charge $\widehat L/(8\pi\GN)$
generates the unitary transformation
\[
 B_\eta=\exp\!\left(\frac{\ii\eta\widehat L}{\lambda}\right),
 \qquad \lambda=8\pi\GN\hbar .
\]
At fixed circumference the boost multiplies every shape
state by the same phase. Now take a regular wave packet
supported in an interval of half-width $\Delta L$ centred
at $L_{\rm c}$. Applying $|e^{\ii t}-1|\leq |t|$ for real
$t$ throughout this interval gives
\[
 \left\|\left(B_\eta-e^{\ii\eta L_{\rm c}/\lambda}\one\right)
           \Psi\right\|
 \leq \frac{|\eta|\,\Delta L}{\lambda}\,\norm{\Psi}.
\]
At fixed rapidity we can make this bound arbitrarily small
by narrowing the interval, while retaining infinitely many
orthogonal states within it.

To relate this observation to gluing, propagate a state from
$S$ to the future cap by the unitary operator $U_f$, and join
the resulting history to its time reflection along the cap.
The half turn of the normal frame at the corner $S$
corresponds to continuing the boost rapidity to $\ii\pi$.
Since $\widehat L$ is bounded on the clock subspace, $B_\eta$
is entire in $\eta$ there. In terms of the dimensionless
circumference $\hat s$, the continued boost is
\[
 B_{\ii\pi}=\exp(-\hat s/2),\qquad
 \hat s=\frac{\widehat L}{4\GN\hbar}.
\]
Only the transformation of the normal frame at the corner
enters this continuation, so the bulk geometry may be kept
Lorentzian throughout.

To select a range of lengths, introduce a Gaussian window
$f_b$ centred at $s_b$ with width $\sigma_s>0$ in the
dimensionless length $s$. Assign its square root to each
half of the history and denote the resulting propagation
to the cap by $C_b$. The reflected history then has weight
$w(s)$ and is represented by the positive operator $Q_b$,
\begin{equation}
 \begin{aligned}
 f_b(s)&=\exp\!\left[-\frac{(s-s_b)^2}{2\sigma_s^2}\right],
 & w(s)&=e^{-s}f_b(s),\\
 C_b&=U_f e^{-\hat s/2}P_d f_b(\hat s)^{1/2},
 & Q_b&=C_b^\dagger C_b=P_d w(\hat s).
 \end{aligned}
 \label{eq:turn}
\end{equation}
Once the frames and joint terms are matched across the cap,
the complete sum over cap states pairs $U_f^\dagger$ with
$U_f$. The two half turns then give $e^{-\hat s}$, the only
weight left on $\cH_{\cD}$ when $f_b=1$. An additional
selection at the cap would insert a projection between the
two evolution operators and could change this result.

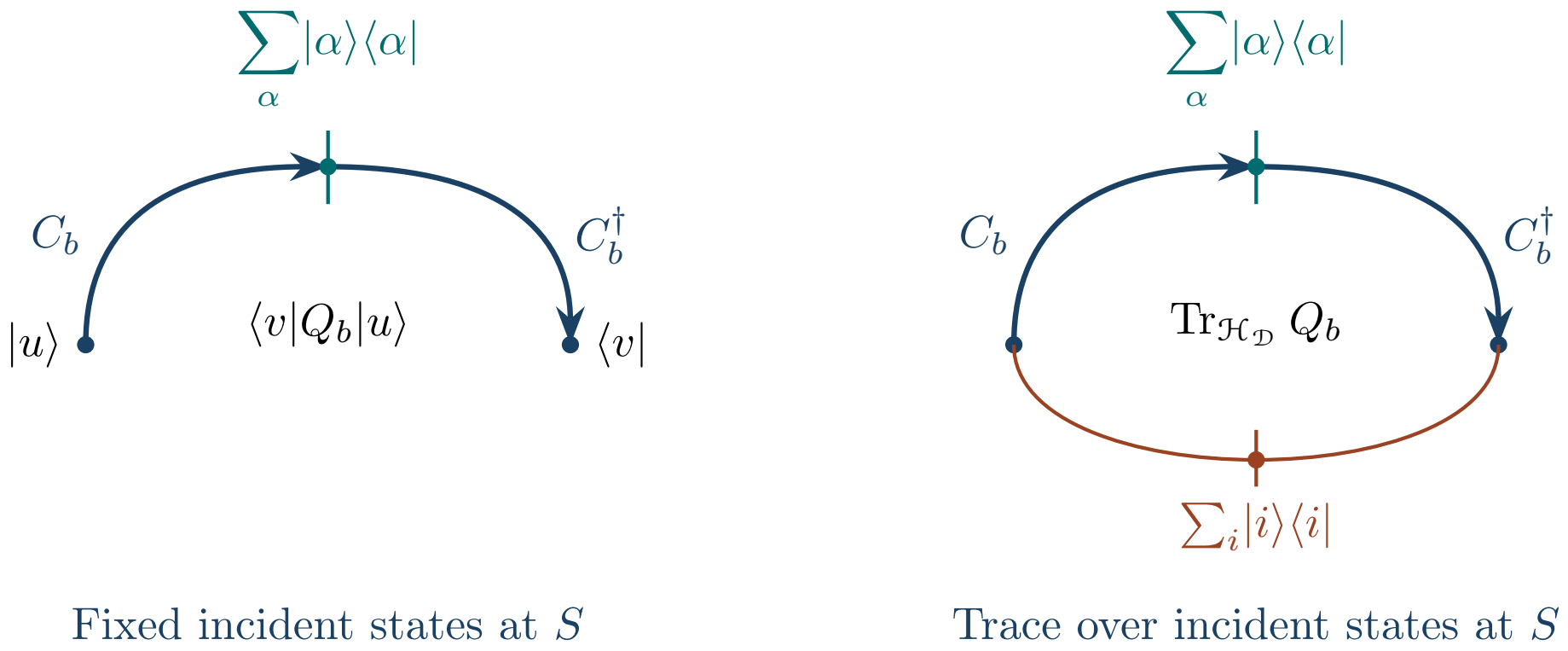
\begin{figure}[htbp]
\centering
\begin{tikzpicture}[x=1cm,y=1cm,>=Stealth,font=\small]
 \foreach \X in {0,7.2}{
  \begin{scope}[xshift=\X cm]
   \draw[ink,very thick,->] (-1.88,0)
     .. controls (-1.88,.96) and (-1.22,1.38) .. (0,1.38);
   \draw[ink,very thick,->] (0,1.38)
     .. controls (1.22,1.38) and (1.88,.96) .. (1.88,0);
   \draw[sea,thick] (0,1.09)--(0,1.66);
   \fill[sea] (0,1.38) circle (1.9pt);
   \node[above,sea] at (0,1.68)
     {$\displaystyle\sum_\alpha\ket{\alpha}\bra{\alpha}$};
   \node[ink,anchor=east] at (-1.78,.85) {$C_b$};
   \node[ink,anchor=west] at (1.78,.85) {$C_b^\dagger$};
   \fill[ink] (-1.88,0) circle (1.9pt) (1.88,0) circle (1.9pt);
  \end{scope}}
 \node[left] at (-1.93,0) {$\ket{u}$};
 \node[right] at (1.93,0) {$\bra{v}$};
 \node at (0,.16) {$\bra{v}Q_b\ket{u}$};
 \node[ink] at (0,-2.16) {Fixed incident states at $S$};
 \begin{scope}[xshift=7.2cm]
  \draw[rust,thick] (1.88,0)
    .. controls (1.88,-1.19) and (-1.88,-1.19) .. (-1.88,0);
  \draw[rust,thick] (0,-.66)--(0,-1.10);
  \fill[rust] (0,-.8925) circle (1.9pt);
  \node[rust,below] at (0,-1.09)
    {$\textstyle\sum_i\ket{i}\bra{i}$};
  \node at (0,.16) {$\Tr_{\cH_{\cD}}Q_b$};
  \node[ink] at (0,-2.16) {Trace over incident states at $S$};
 \end{scope}
\end{tikzpicture}
\caption{Both histories include the sum over cap states $\alpha$.
Holding $u$ and $v$ fixed at the rim gives a matrix element
of $Q_b$ (left). Identifying the two copies of the rim
introduces a second sum over incident states $i$ (right).
Continuous spectral labels are integrated with their
spectral measure.}
\label{fig:closure}
\end{figure}

\paragraph{Gluing at the cap and taking the trace at the rim.}
Figure~\ref{fig:closure} shows where a second sum over states
enters the calculation. When the states $u$ and $v$ at the
two copies of $S$ are held fixed, the gluing at the cap gives
\[
 \bra{v}Q_b\ket{u}
  =\sum_\alpha\overline{\bra{\alpha}C_b\ket{v}}\,
                        \bra{\alpha}C_b\ket{u},
\]
where $\{\ket{\alpha}\}$ is an orthonormal basis of cap
states. The Cauchy--Schwarz inequality bounds the absolute
sum by $\norm{C_b v}\,\norm{C_b u}$, which is finite for
every pair of normalized incident states \cite{Simon05}.

Identifying the two copies of $S$ and summing over an
orthonormal basis $\{\ket{i}\}$ of $\cH_{\cD}$ gives
\[
 \Tr_{\cH_{\cD}} Q_b=\sum_i\norm{C_b\ket{i}}^2 .
\]
Convergence of this second sum is the Hilbert--Schmidt
condition on $C_b$ \cite{Simon05}. To test it, recall that on the clock
subspace the dimensionless length is bounded above by
$s_*=L_{\max}/(4\GN\hbar)$. Both the Gaussian window and
the choice $f_b=1$ give the uniform bounds
\[
 m_b=e^{-s_*}\min_{0\leq s\leq s_*} f_b(s)>0,\qquad
 m_b\one\leq Q_b\leq\one .
\]
For any orthogonal projection $P$ of rank $N$ in this
subspace, summing the diagonal matrix elements in an
orthonormal basis of its range gives
\begin{equation}
 m_bN\leq\Tr(PQ_bP)\leq N .
 \label{eq:lower}
\end{equation}
A finite trace would therefore imply a finite-dimensional
clock subspace. For the projection $P_N$ onto the first $N$ shape states
in \eqref{eq:sequence}, the common length distribution
gives the precise rate of divergence,
\[
 \Tr(P_N Q_b P_N)
   =N\int w\!\left(\frac{L}{4\GN\hbar}\right)
                      \dd\mu_{\Psi_0}^L(L).
\]
The integral is finite and strictly positive, and each
additional orthogonal shape state contributes precisely
this same amount. Even a window confined to a small range
of lengths leaves the trace infinite whenever it gives
nonzero weight to some allowed packet, since we can use
that packet for every member of the family.

\paragraph{The role of shear in the boost argument.}
To understand why the four-dimensional argument for finite
dimensionality does not carry over, consider the correlation
across $S$ used in Section~5.4 of \cite{Chandrasekaran:2026uzk}. A relative boost
moves one of two smeared shear insertions along a null
generator while holding the other fixed. On a smooth
geometry the change in affine separation produces a nonzero
response in the short-distance correlation and hence in a
suitable bounded function of the two insertions. If almost
all the weight in a sum over intermediate states lies in
a sufficiently narrow area interval, the boost acts nearly
by a common phase and the response can be made arbitrarily
small. Gluing would then have to reconcile this small
response with the nonzero response on the uncut geometry.

On a one-dimensional cut in three spacetime dimensions,
let $q_{yy}$ be the induced metric, $q^{yy}$ its inverse
component and $K_{yy}$ the null second fundamental form
along the generator. The shear is
the trace-free part of this form, so on every admissible
configuration we have
\begin{equation}
 \sigma_{yy}=K_{yy}-(q^{yy}K_{yy})q_{yy}=0,\qquad
 \delta^j\sigma_{yy}=0\quad\text{for all }j\geq1 .
 \label{eq:noshear}
\end{equation}
Here $\delta^j$ denotes a variation of order $j$ within
the space of admissible fields. Since the identity holds
throughout that space, the mixed derivative with respect
to the two shear sources vanishes whenever the generating
functional can be normalized. The correlation vanishes
both before and after the boost, leaving no reference
value from which to compute a fractional change. Continuing
the number of transverse polarizations in the
four-dimensional result cannot recover this missing
information.

\paragraph{Measuring the relative phase between two lengths.}
The boost is nevertheless observable at the boundary if
the preparation allows interference between different
circumferences. To isolate this effect, choose two distinct
allowed lengths $L_0,L_1$ in the representation with sharp
lengths. At $L_0$ choose orthonormal states $u_i$ and at
$L_1$ choose orthonormal states $v_i$, with $i=1,2,\ldots$
labelling the same shape state in the two families. The
length translations and matrix units of
Section~\ref{sec:source} allow us to compare these states.
Let $V$ be the partial isometry that sends $u_i$ to $v_i$
and vanishes on the orthogonal complement of the closed
span of the $u_i$.

To describe both halves of the history in a single state,
identify each rank-one operator $\ket{u}\bra{v}$ with
$u\otimes\bar v$, where the bar denotes the conjugate
Hilbert space associated with the reversed orientation.
In this space the operator $\bar V$ acts by
$\bar V\bar u=\overline{Vu}$. Let $P$ project onto the first
$N$ pairs, so that its rank is $2N$, and write $w_j=w(L_j/(4\GN\hbar))$ for $j=0,1$.
Under this identification the operator $\sqrt{w(\hat s)}P$
gives, after normalization, the vector
\[
 \ket{\Phi_P}
 =\frac{1}{\sqrt{N(w_0+w_1)}}\sum_{i=1}^N
   \left(\sqrt{w_0}\,u_i\otimes\bar u_i
        +\sqrt{w_1}\,v_i\otimes\bar v_i\right).
\]
The squared amplitudes in this vector are the normalized
weights of the incident states in the trace of $PQ_bP$.
Boosting the first copy multiplies the two terms in each
pair by $e^{\ii\eta L_0/\lambda}$ and
$e^{\ii\eta L_1/\lambda}$, respectively. Their relative
phase appears in the expectation of the self-adjoint
observable
\[
 O=\tfrac12\left[V\otimes\bar V+
                      (V\otimes\bar V)^\dagger\right],
\]
which exchanges $u_i\otimes\bar u_i$ and $v_i\otimes\bar v_i$
with amplitude $1/2$. Let $\Delta_\eta\av{O}_P$ denote the
expectation in $(B_\eta\otimes\one)\ket{\Phi_P}$ minus its
value in $\ket{\Phi_P}$. Adding the two complex conjugate
interference terms in each pair gives
\begin{equation}
 \Delta_\eta\av{O}_P
  =\frac{\sqrt{w_0w_1}}{w_0+w_1}
     \left[\cos\!\left(\frac{\eta(L_1-L_0)}{\lambda}\right)-1\right].
 \label{eq:pairprobe}
\end{equation}
Because the $N$ identical contributions cancel the factor
of $N$ in the squared norm, this observable measures the
relative phase between the two lengths independently of
the number of complete pairs.

\paragraph{Dependence on the order of summation.}
If we retain only the $u_i$, their common phase drops out
of every expectation value and the response vanishes.
The dependence on the selection persists even for two
sequences of projections that eventually include every
state in both families. To see this, compare the first $N$
complete pairs with a selection of the first $N^2$ states
$u_i$ and the first $N$ states $v_i$.
In the second selection only $N$ pairs contribute to the
interference, while the squared norm before normalization
is $N^2w_0+Nw_1$. The response in \eqref{eq:pairprobe}
is therefore multiplied by
\[
 \frac{N(w_0+w_1)}{N^2w_0+Nw_1}
      =\frac{w_0+w_1}{Nw_0+w_1}\longrightarrow0 .
\]
Both sequences of projections approach the identity on the
closed span of the two families. For a boost giving a
nonzero response in \eqref{eq:pairprobe}, they nevertheless
give different limits for the normalized expectation.
Appendix~\ref{app:E} derives the corresponding result for
regular wave packets and constructs increasing finite-rank
projections with both behaviours.

\paragraph{Replica moments and the normalization of the trace.}
We can also test whether the normalized sums approach a
density operator as more incident states are included.
For this question a single estimate applies to every
choice of intermediate states.
Let $P$ now be any orthogonal projection of rank $N$ in
$\cH_{\cD}$. On its range define the density operator
and its von Neumann entropy by
\[
 \rho_P=\frac{PQ_bP}{\Tr(PQ_bP)},\qquad
 S(\rho_P)=-\Tr(\rho_P\log\rho_P).
\]
Cyclically joining $n$ copies of this normalized state gives
the replica moment $\Tr\rho_P^n$ for integers $n>1$, and
the eigenvalue formula extends it to every real $n>1$.

Each eigenvalue of $PQ_bP$ on the range of $P$ lies between
$m_b$ and one. By \eqref{eq:lower}, the largest eigenvalue
$p_{\max}$ of $\rho_P$ is therefore at most $1/(m_bN)$.
For the normalized eigenvalues $p_i$, convexity of $p^n$
gives $\sum_i p_i^n\geq N^{1-n}$, while
$\sum_i p_i^n\leq p_{\max}^{n-1}\sum_i p_i=p_{\max}^{n-1}$.
The entropy is bounded below by $-\log p_{\max}$ and above
by its value for the uniform distribution on $N$ states.
Combining these estimates gives
\begin{equation}
 \begin{aligned}
 N^{1-n}&\leq\Tr\rho_P^n\leq(m_bN)^{1-n},\qquad n>1,\\
 \log N+\log m_b&\leq S(\rho_P)\leq\log N .
 \end{aligned}
 \label{eq:replicabound}
\end{equation}
At fixed clock bound and window, every moment of order
$n>1$ tends to zero as $N$ grows. In particular, convergence
in trace norm would give a density operator of unit trace
and zero purity, which is impossible since the purity is
the sum of the squares of its eigenvalues.

This conclusion also explains why integrating $w$ against a
probability measure for the length cannot replace the sum
over incident states. Even without shape degeneracy, a
set of positive nonatomic measure on which $w$ is bounded
below by a positive constant can be divided into arbitrarily
many disjoint subsets of positive measure. Normalized
packets supported on these subsets are mutually orthogonal,
and each contributes at least that constant to the trace.

\paragraph{A bound from the energy at the anti-de Sitter boundary.}
The same lower-bound argument gives a useful counting
result when an independent physical input guarantees a
finite trace. Consider anti-de Sitter space with reflecting
boundary conditions, and let $H_\partial$ be the Hamiltonian
on the boundary Hilbert space $\cH_\partial$, with lower
energy bound $E_0$. Suppose that for some Euclidean time
$\beta>0$ the operator
\[
 W_\beta=\exp[-\beta(H_\partial-E_0)/\hbar]
\]
is trace class. On the spectral subspace of energies in
$[E_0,E_0+\Delta]$, with $\Delta>0$, the Boltzmann weight
is bounded below by $e^{-\beta\Delta/\hbar}$. Summing this
bound over an orthonormal basis of the subspace gives
\begin{equation}
 \dim\!\left(\one_{[E_0,E_0+\Delta]}(H_\partial)
             \cH_\partial\right)
 \leq e^{\beta\Delta/\hbar}\Tr W_\beta .
 \label{eq:boundaryenergy}
\end{equation}

For example, in the perturbative Brown--Henneaux vacuum
module at generic large central charge, the trace with the
vacuum energy subtracted is \cite{Brown:1986nw,Maloney:2007ud,Giombi:2008vd}
\[
 \Tr_{\rm vac} W_\beta
     =\prod_{m=2}^\infty(1-e^{-m\beta/\mathcal R})^{-2},
\]
where $\mathcal R$ is the anti-de Sitter radius. The two
factors at each level come from the two chiral families of
boundary excitations, and the product starts at $m=2$
because the level-one descendant of the vacuum vanishes.
Each level admits only finitely many partitions, and the
logarithm of the product converges for every $\beta>0$.

This calculation counts the states generated from a single
vacuum by boundary symmetries. To control the full trace
we also need the number or measure of primary states from
which the other families of descendants are generated.
Appendix~\ref{app:E} formulates a sufficient condition on
the gluing of disconnected regions under which
\eqref{eq:boundaryenergy} holds even when the diamond
circumference has a continuous spectrum.

\subsection{Marginal curves and a Lorentzian entropy formula}
\label{sec:marginal}

To decide which interior states enter a black hole entropy
calculation, we need a condition on the rim $S$ that we can
impose before choosing an exterior. Whether $S$ lies on an
event horizon depends on the future of the spacetime, whereas
the two null expansions can be measured at $S$ itself.
Following Section~5.5 of \cite{Chandrasekaran:2026uzk}, we take $S$ to be
marginally trapped \cite{Hayward:1993wb,Ashtekar:2004cn,Adami:2021kvx}. In three spacetime dimensions this local
condition has a further consequence for the global geometry,
since it restricts the ways in which the rim can close.

\paragraph{The inward sheet of a marginal curve.}
Let $\ell$ and $n$ be the future-directed outward and inward
null normals, normalized by $\ell\cdot n=-1$. If $R(y)\,\dd y$
is the length element on $S$, the coefficients
$A=R\Theta_\ell$ and $B=R\Theta_n$ measure its rate of change
along the two normals. Marginality means that $A=0$ and
$B<0$ at every point of the rim.

Let $u$ and $w$ be affine parameters along $\ell$ and $n$,
respectively, both vanishing at $S$. The null constraints
give the length densities $r_p$ on the outgoing sheet
$H_p$ and $r_q$ on the inward sheet $H_q$ as
\[
 r_p(u,y)=R(y)+uA(y)=R(y),\qquad
 r_q(w,y)=R(y)+wB(y).
\]
The outgoing sheet can never reach the prescribed inner
cut $r=\ve R$ with $0<\ve<1$. On the inward sheet the same
cut is reached at $w=-aR/B>0$, where $a=1-\ve$.
The loss of length per unit angle is $aR(y)$, which gives
the local inward clock reading. Provided the sheet remains
embedded and the inner cut bounds a spacelike cap, we can
reflect the inward history across that cap even though the
two-sided construction of
Section~\ref{sec:labels} no longer applies. The inward
normal supplies a regular rapidity coordinate
$\log(-B/B_0)$, where $B_0>0$ is a fixed reference value
for $|B|$. Under $n\mapsto e^{-\sigma}n$ this coordinate
shifts by $-\sigma$, as required for the inward frame.

\paragraph{The return condition for a disk.}
To determine whether a smooth disk can fill $S$, develop
the rim and its frame into the model space of curvature
$\Lambda$. For a contractible rim the position $X(y)$ and
the oriented frame must return to their initial values
after one circuit. Since $A=0$, the equation for the
outward normal in \eqref{eq:develop} reduces to
$\ell'=W\ell$, where $W=-n\cdot\nabla_y\ell$ and a prime
denotes differentiation with respect to the angular label
$y$. Thus, in the flat space used for the development,
\[
 \ell(y)=\exp\!\left(\int_0^y W(t)\,\dd t\right)k,
 \qquad k=\ell(0),\qquad
 \int_0^{2\pi}W(y)\,\dd y=0 .
\]
The last equality follows from the return of $\ell$ and
allows us to choose a periodic boost for which $\ell=k$
everywhere on the rim.

Since the tangent $X'$ obeys $X'\cdot k=0$ and $k$ is
null, adding any multiple of $k$ to $X'$ preserves its
squared length $R^2$. We can therefore project the curve
along $k$ without changing its speed. Choose a second
constant null vector $\tilde k$ with $k\cdot\tilde k=-1$.
Every vector orthogonal to $k$ splits uniquely into a
multiple of $k$ and a vector orthogonal to both $k$ and
$\tilde k$. Keeping the latter component realizes the
projection to $k^\perp/\operatorname{span}\{k\}$.
In Minkowski space we
apply the projection to $X(y)-X(0)$. For $\Lambda\ne0$
we apply it directly to $X(y)$, since $k$ is tangent to
the quadric $X\cdot X=1/\Lambda$ and hence $X\cdot k=0$.

Removing the null pair eliminates one timelike and one
spacelike direction from the ambient metric. The projected
curve thus lies on a Euclidean line in the Minkowski case.
For anti-de Sitter space of radius $\mathcal R$, where
$\Lambda=-1/\mathcal R^2$, the projection leaves a plane of
signature $(-,+)$ and preserves $X\cdot X=-\mathcal R^2$.
The curve must therefore stay on one branch of a hyperbola, parametrized by
$(\pm\mathcal R\cosh\chi,\mathcal R\sinh\chi)$ with
$\chi\in\mathbb R$. In both cases the projected curve has a
global arclength coordinate whose derivative has magnitude
$R(y)>0$ and hence fixed sign. After one circuit this
coordinate has changed by $\pm L$, where
$L=\int_0^{2\pi}R(y)\,\dd y$. The required return is
therefore impossible in either geometry.

\paragraph{A marginal rim that bounds a disk in de Sitter space.}
For $\Lambda>0$ the same projection leaves a Euclidean
plane, and the condition $X\cdot X=1/\Lambda$ places the
projected curve on a circle of radius
$\mathcal R=1/\sqrt{\Lambda}$. Choose an angle $\varphi$
that increases along this circle and write $e(\varphi)$
for its unit radial vector. The remaining freedom in the
developed rim is a displacement $f(\varphi)$ along $k$.

With primes now denoting $\varphi$ derivatives, the unit
tangent is $m=e'+f'k/\mathcal R$. Differentiating again
and using $e''=-e$ gives $m'=-e+f''k/\mathcal R$.
Comparison with $m'=B_\varphi k-\Lambda R_\varphi X$
determines the length density $R_\varphi$ and the inward
expansion coefficient $B_\varphi$ in this coordinate,
\begin{equation}
 X=\mathcal R e(\varphi)+f(\varphi)k,\qquad
 R_\varphi=\mathcal R,\qquad
 B_\varphi=\frac{f''+f}{\mathcal R}.
 \label{eq:dsmarg}
\end{equation}
The inward expansion is negative precisely when
$f''+f<0$ along the entire curve.

If the projection goes around the circle $p$ times, the
function $f$ is periodic with period $2\pi p$. For $p>1$
the continuous difference $f(\varphi+2\pi)-f(\varphi)$
has zero integral over this period and must vanish
somewhere. At such a point the two parameter values give
the same position $X$ on distinct traversals. Embeddedness
therefore forces a single traversal and fixes the
circumference to $L=2\pi\mathcal R$.

To exhibit a spacelike cap, take $f=-b\mathcal R$ with
$b>0$, so that $B_\varphi=-b$. The inward null normal must
be tangent to the quadric, orthogonal to $m$ and normalized
by $n\cdot k=-1$. These conditions give
$n=\tilde k-be+(b^2/2)k$. Since null geodesics on the
quadric are straight ambient lines, the inward sheet is
\begin{equation}
 X_q(w,\varphi)=X+wn
   =(\mathcal R-wb)e(\varphi)+w\tilde k
     +\left(-b\mathcal R+\tfrac12wb^2\right)k .
 \label{eq:dswall}
\end{equation}
At $w=a\mathcal R/b$ the length density is $\ve\mathcal R$.
In ambient coordinates with $k=(1,0,0,1)/\sqrt2$ and
$\tilde k=(1,0,0,-1)/\sqrt2$, the time coordinate and
the last spatial coordinate are constant on this cut.
It is a latitude on a global constant-time sphere and
bounds a spacelike polar disk. For generators marked
uniformly in $\varphi$, the inward clock reads
$T=a\mathcal R$. The circumference of the marginal rim is thus
fixed already at the classical level, without imposing any
quantization condition on the length.

\paragraph{A marginal circle in a flat quotient.}
The obstruction in flat space arose because the developed
curve had to return to the same point. For a noncontractible
circle its endpoints may instead be related by an isometry.
For example, in Minkowski coordinates $(U,V,z)$ with metric
$-2\,\dd U\,\dd V+\dd z^2$, make the identification
\[
 (U,V,z)\sim(e^{\omega L}U,e^{-\omega L}V,z+L),
 \qquad \omega\ne0 .
\]
The curve $V=0$, $U=-b e^{\omega z}$ with $b>0$ closes
in the quotient, and $z$ measures arclength along it.
Writing $U'=\dd U/\dd z$, choose the null normals
\[
 \ell=e^{\omega z}\partial_U,\qquad
 n=e^{-\omega z}\left(\partial_V+U'\partial_z
                   +\tfrac12(U')^2\partial_U\right).
\]
Their derivatives along the unit tangent
$\partial_z+U'\partial_U$ give $W=\omega$, $A=0$ and
$B=e^{-\omega z}U''=-b\omega^2$. The boost of rapidity
$\omega L$ in the identification accounts for the change
of the null frame over one circuit.

To check that the circle has a neighbourhood admitting a
time function, consider the invariant scalar
$V e^{\omega z}+\delta U e^{-\omega z}$. Its gradient has
squared norm $-2\delta+\delta^2b^2\omega^2$ on the circle.
Choosing $\delta>0$ sufficiently small makes the gradient
timelike on the circle and hence, by continuity, throughout
a collar around it. This establishes the existence of a
time function in the collar and leaves open the causal
structure of the full quotient.

\paragraph{The outer horizon of the rotating BTZ black hole.}
In anti-de Sitter space the angular circle of the
Ba\~nados--Teitelboim--Zanelli (BTZ) black hole likewise
closes under a quotient isometry \cite{Banados:1992wn,Carlip:1995qv}.
Let $\mathcal R$ be the anti-de Sitter radius, $r_+$ the
outer horizon radius and $r_-$ a signed parameter whose
magnitude gives the inner horizon radius and whose sign
records the orientation of the spin. We consider the
nonextremal case $r_+>|r_-|$.

In ingoing coordinates, $v$ is advanced time, $\varphi$
is an angle of period $2\pi$ and a circle at fixed $v,r$
has circumference $2\pi r$. The metric takes the form
\begin{equation}
 \begin{aligned}
 \dd s^2&=-F(r)\,\dd v^2+2\,\dd v\,\dd r
        +r^2\bigl(\dd\varphi+N^\varphi(r)\,\dd v\bigr)^2,\\
 F(r)&=\frac{(r^2-r_+^2)(r^2-r_-^2)}{\mathcal R^2r^2},
 \qquad N^\varphi(r)=-\frac{r_+r_-}{\mathcal R r^2}.
 \end{aligned}
 \label{eq:btzmetric}
\end{equation}
For each such circle we choose the future null normals
\[
 \ell=\partial_v-N^\varphi\partial_\varphi
                     +\tfrac12 F\partial_r,\qquad
 n=-\partial_r .
\]
They satisfy $\ell\cdot n=-1$, and the derivatives of the
length density $r$ along them give $A$ and $B$. To find
the normal connection, observe that
$W=-n\cdot\nabla_\varphi\ell=(\nabla_\varphi\ell)^v$.
Since $r^2N^\varphi$ is constant and
$\Gamma^v_{\varphi\varphi}=-r$, the frame data are
\begin{equation}
 R=r,\qquad A=F/2,\qquad B=-1,\qquad W=rN^\varphi .
 \label{eq:btzframe}
\end{equation}
At $r=r_+$ the outgoing expansion vanishes and
$W=-r_-/\mathcal R$. The derivative of $A$ along the
inward normal is $-F'(r_+)/2=-\kappa_H$, where
$\kappa_H$ is the surface gravity of the outer horizon.
The inward affine parameter is $w=r_+-r$, so the generators
reach $r=\ve r_+$ at $w=ar_+$. With uniform angular
markings the clock reads $T=ar_+$, and the entire collar
stays outside the inner horizon provided $|r_-|<\ve r_+$.

To see how the frame returns, denote by $H_\pm$ the two
$\mathrm{SL}(2,\mathbb R)$ matrices representing the BTZ
identification in the spin group. These holonomies around
the angular circle have absolute traces
\[
 |\Tr H_\pm|
   =2\cosh\!\left(\frac{\pi(r_+\pm r_-)}{\mathcal R}\right)>2 .
\]
For a disk the return is trivial in the isometry group,
so each spin matrix would be $\pm\one$ with absolute trace
two. The strict inequality in both factors explains why
the disk obstruction does not apply to the BTZ horizon.

\paragraph{The first law and the boost charge.}
Let $L_H=2\pi r_+$ and $c=1/(8\pi\GN)$, with $\GN$ Newton's
constant. The mass $M_B$ and angular momentum $J_B$ of the
black hole, the horizon angular velocity $\Omega_H$ and
the surface gravity $\kappa_H$ obey
\begin{equation}
 \begin{gathered}
 \begin{aligned}
 M_B&=\frac{r_+^2+r_-^2}{8\GN\mathcal R^2},
 &J_B&=\frac{r_+r_-}{4\GN\mathcal R}=-c\oint RW,\\
 \Omega_H&=\frac{r_-}{\mathcal R r_+},
 &\kappa_H&=\frac{r_+^2-r_-^2}{\mathcal R^2 r_+},
 \end{aligned}\\
 \delta M_B-\Omega_H\delta J_B=\kappa_H c\,\delta L_H .
 \end{gathered}
 \label{eq:firstlaw}
\end{equation}
The integral for $J_B$ uses $\dd\varphi$ and the frame of
\eqref{eq:btzframe}. When we vary both radii at fixed
$\mathcal R$, the $\delta r_-$ terms cancel and the
coefficient of $\delta r_+$ is $\kappa_H/(4\GN)$. This
checks the normalization $cL_H$ of the horizon boost charge \cite{Banados:1992wn,Carlip:1995qv,Iyer:1994ys}.

Even when the horizon circumference is fixed, the way
length is distributed among the marked generators can vary.
At fixed nonextremal holonomy the local reduction in
Appendix~\ref{app:B} retains the nonconstant modes of the
length density and their conjugate boosts. Fixing the
density and quotienting by these boosts reduces the local
orbit to a point. When the holonomy is allowed to vary,
its conjugate data must also enter the phase space.

\paragraph{From a boost weight to an entropy.}
The first law fixes the boost charge, while the choice of
boundary data determines how many states carry that charge.
Write $\hat s=\widehat L/(4\GN\hbar)$ for the dimensionless
circumference operator. Continuing the rapidity of the
normal frame to $\ii\pi$ gives
$\exp(-\pi c\widehat L/\hbar)=e^{-\hat s/2}$ on each half
of the history. Gluing the inward history to its time
reflection thus assigns weight $e^{-s}$ to each state of
dimensionless length $s$.

Let $P_d$ select readings $T\leq d$ and suppose that the
ordinary Hilbert space trace $Z(d)$ below is finite and
nonzero. Since $P_d$ commutes with $\hat s$, the logarithm
of the normalized state on its support is
$-\hat s-\log Z(d)$. Substituting it into the von Neumann
entropy $S(\rho_d)=-\Tr(\rho_d\log\rho_d)$ gives
\begin{equation}
 \begin{aligned}
 Z(d)&=\Tr(P_d e^{-\hat s}),&
 \rho_d&=\frac{P_d e^{-\hat s}}{Z(d)},\\
 S(\rho_d)&=\av{\hat s}_d+\log Z(d),&
 \av{\hat s}_d&=\Tr(\rho_d\hat s).
 \end{aligned}
 \label{eq:entropy}
\end{equation}
If exactly $N$ states share a fixed length $s$, their
common weight cancels upon normalization. In this sector
$Z=Ne^{-s}$ and the entropy is $\log N$, which vanishes
for the quantization of a single reduced point. Recovering
the leading Bekenstein--Hawking entropy at fixed length
would require $\log N=s+o(s)$ as $s$ grows.

The regular disk illustrates why the existence of the
trace is a separate assumption. By \eqref{eq:lower}, each
orthogonal state admitted by a fixed clock bound contributes
at least $e^{-s_*}$ to the unfiltered trace, where $s_*$
is the maximum allowed dimensionless length. The infinitely
many orthogonal shape states therefore rule out a finite
normalization on every nonzero clock subspace.

\paragraph{How the weighted count grows with the clock bound.}
To compare \eqref{eq:entropy} with a black hole saddle,
assume a common positive measure $\dd N$ counting states
with labels $(T,s)$ and their multiplicities. We consider
a family of arbitrarily large diamonds in which $d$ enters
only through the restriction $T\leq d$ and suppose that
\[
 Z(d)=\int_{T\leq d}e^{-s}\,\dd N
\]
is finite for each finite $d$ and positive for all
sufficiently large $d$. Let $\Pr_d$ and $\av{\cdot}_d$
denote probabilities and means under the normalized weight
$e^{-s}\dd N/Z(d)$ on this set. These definitions also
allow us to study a smoothed density of states, provided
we distinguish the resulting weighted volume from a
Hilbert space trace.

As the upper limit $t$ increases from zero to $d$, a
state of reading $T\leq d$ contributes to $Z(t)$ for an
interval of length $d-T$. Interchanging the integrals
therefore gives
\[
 \int_0^d Z(t)\,\dd t
    =\int_{T\leq d}(d-T)e^{-s}\,\dd N
    =\bigl(d-\av{T}_d\bigr)Z(d).
\]
Write $\overline Z(d)$ for the average of $Z(t)$ over $[0,d]$
and $q_d$ for the mean reading in units of $d$.
Since the derivative of $d\,\overline Z(d)$ equals $Z(d)$
almost everywhere, even for a discrete count, we obtain
\begin{equation}
 \begin{aligned}
 \overline Z(d)&=\frac1d\int_0^d Z(t)\,\dd t
                  =(1-q_d)Z(d),\qquad q_d=\frac{\av{T}_d}{d},\\
 \frac{\dd\log\overline Z}{\dd\log d}
    &=\frac{q_d}{1-q_d}
       \quad\text{almost everywhere where }\overline Z(d)>0 .
 \end{aligned}
 \label{eq:count}
\end{equation}
Suppose $q_d\to q$ with $0<q<1$ and put $p=q/(1-q)$.
Integrating over $[xd,d]$ for fixed $0<x\leq1$ gives
$\log[\overline Z(d)/\overline Z(xd)]\to p\log(1/x)$.
Since $\overline Z(d)/Z(d)\to1-q$, we conclude that
\[
 \Pr_d(T/d\leq x)=\frac{Z(xd)}{Z(d)}
     \longrightarrow x^p .
\]
Integrating from a fixed scale $d_0$ with
$\overline Z(d_0)>0$ also gives
$\log Z(d)=[p+o(1)]\log(d/d_0)$.

\paragraph{When the clock determines the length distribution.}
To infer a distribution of circumferences from the clock
law, we need to control the variation of the length density
around the rim. Suppose first that the clock alone sets
the upper length scale, so that
\[
 L_{\max}=\frac{2\pi d}{a},\qquad
 s_*=\frac{L_{\max}}{4\GN\hbar}.
\]
In the reference angle $y$ of period $2\pi$, write
$\rho(y)=R(y)/L$ for the normalized length profile and
$I=\int_0^{2\pi}\rho(y)^2\,\dd y$. The proper-length
average of the local reading $aR(y)$ gives $T=aLI$.
Since $\int_0^{2\pi}\rho(y)\,\dd y=1$, the Cauchy--Schwarz
inequality gives $2\pi I\geq1$. We therefore have
\[
 \av{\left|\frac{T}{d}-\frac{s}{s_*}\right|}_d
    =\av{\frac{L}{L_{\max}}(2\pi I-1)}_d .
\]
For uniform markings on the stationary BTZ horizon the
right-hand side vanishes exactly. A nonuniform profile can
give a positive contribution even in the absence of shear,
so we assume in addition that this mean difference tends
to zero as $d\to\infty$.

The rescaled reading and length then agree in probability.
To see the consequence for their joint distribution, fix
$0\leq x,y\leq1$ and put $z=\min(x,y)$. Whenever the two
rescaled variables differ by at most $\delta>0$, the
condition $T/d\leq z-\delta$ implies both $T/d\leq x$
and $s/s_*\leq y$, which together imply $T/d\leq z+\delta$.
The probability of the exceptional set is at most the
mean difference divided by $\delta$. Letting $d$ grow
before taking $\delta$ to zero gives the joint law and,
by boundedness, convergence of the means. When the measure
comes from an ordinary trace, \eqref{eq:entropy} also gives
the entropy,
\begin{equation}
 \begin{aligned}
 \Pr_d(T/d\leq x,\,s/s_*\leq y)
   &\longrightarrow \min(x,y)^p,\qquad
     \frac{\av{s}_d}{s_*}\longrightarrow q,\\
 S(\rho_d)&=\av{s}_d+p\log\av{s}_d+o(\log\av{s}_d).
 \end{aligned}
 \label{eq:conditional}
\end{equation}
The coefficient of the logarithm follows from the relation
between the clock scale and the size of the horizon.
Here $\av{s}_d\sim q s_*$ grows linearly with $d$, so that
$\log(d/d_0)=\log\av{s}_d+O(1)$. In the four-dimensional
Schwarzschild comparison of Section~5.5 of \cite{Chandrasekaran:2026uzk}, the
horizon area grows quadratically with the corresponding
length scale. This accounts for the factor of $1/2$ in
the four-dimensional coefficient $q/[2(1-q)]$, whereas
the circumference here gives $p=q/(1-q)$. The limiting
fraction $q$ must be determined separately in each theory.

\paragraph{Recovering the unweighted count.}
To determine how many states contribute to the weighted
count, let
$N_d(y)$ count the states with $T\leq d$ and $s\leq ys_*$
for $0<y\leq1$. Each contributes at least $e^{-ys_*}$
to $Z(d)$, so $N_d(y)\leq e^{ys_*}Z(d)$. For a lower
bound, choose $0<\delta<y$ and restrict attention to the
band $(y-\delta)s_*<s\leq ys_*$. By \eqref{eq:conditional}
this band carries a limiting fraction $y^p-(y-\delta)^p$
of the total weight, and each state in it contributes
at most $e^{-(y-\delta)s_*}$. Combining the bounds gives
\[
 \bigl[y^p-(y-\delta)^p+o(1)\bigr]e^{(y-\delta)s_*}Z(d)
 \leq N_d(y)\leq e^{ys_*}Z(d).
\]
Since $\log Z(d)=o(s_*)$, taking logarithms and dividing by
$s_*$ bounds the limiting ratio between $y-\delta$ and $y$.
Letting $\delta$ tend to zero after the large-size limit
therefore yields
\[
 \log N_d(y)=ys_*+o(s_*),\qquad 0<y\leq1 .
\]
At $y=1$ the leading logarithm of the full count is $s_*$,
whereas the entropy of the reflected state, when defined,
is asymptotic to $q s_*$. The difference records the effect
of the boost weight on the distribution of lengths.

For a smoothed density the same argument estimates the
volume of the allowed region. Identifying that volume
with a Hilbert space dimension requires a genuine count
of independent states. The bounded family used in
\eqref{eq:H} supplies neither the finite trace nor the
arbitrarily large diamonds assumed in this calculation.
These distinctions will matter when we compare the
Lorentzian formula with the BTZ saddle.

\subsection{Replicas and the BTZ density of states}
\label{sec:replicas}

The Lorentzian construction assigns the same boost weight
$e^{-s}$ to every state of dimensionless circumference
$s=L/(4\GN\hbar)$, where $L$ is the circumference of the rim
and $\GN$ is Newton's constant. To determine the entropy we
also need to know how many states receive that weight.
Following the replica construction of Section~5.6 of
\cite{Chandrasekaran:2026uzk,Lewkowycz:2013nqa,Solodukhin:1994yz}, we first examine how this multiplicity enters
when the circumference is measured with finite resolution.
We then compare the result with the density of states
obtained from the rotating Ba\~nados--Teitelboim--Zanelli
(BTZ) black hole.

\paragraph{Cyclic gluing of the reflected histories.}
Let $P_d$ select clock readings $T\leq d$ and let $\hat s$
denote the dimensionless circumference operator. We assume
that the trace in \eqref{eq:entropy} is finite, or that a
regulator makes it finite while preserving the joint
spectral decomposition of the clock and the circumference.
To select lengths near $s_b$, we use the Gaussian window of
\eqref{eq:turn} with standard deviation $\sigma_s>0$.
The reflected history and its normalized density operator
are then
\[
 f_b(s)=\exp\!\left[-\frac{(s-s_b)^2}{2\sigma_s^2}\right],
 \qquad Q_b=P_d e^{-\hat s} f_b(\hat s),\qquad
 \rho_b=\frac{Q_b}{\Tr Q_b}.
\]

Closing two copies of this history separately gives
$(\Tr Q_b)^2$, with an independent sum over incident states
on each copy. Joining the output of each copy to the input
of the other gives $\Tr Q_b^2$. In a basis diagonalizing
the clock and circumference, this cyclic gluing identifies
the state labels on the two copies. More generally, in a
cycle of $n$ copies, a length with multiplicity $N$ contributes
$N[e^{-s}f_b(s)]^n$ to the trace.

Let $\dd N_d(s)$ count the states admitted by the clock
in a length interval $\dd s$, including their multiplicities,
and write $\dd\mu_d(s)=e^{-s}\dd N_d(s)$ for the measure
that already includes one boost weight. Completing the square
in the remaining $n-1$ powers of $e^{-s}$ and the $n$ powers
of the window gives
\begin{equation}
 \begin{aligned}
 Z_{b,n}&=\Tr Q_b^n
    =\int \exp\!\left[-ns-\frac{n(s-s_b)^2}{2\sigma_s^2}\right]
              \dd N_d(s)\\
 &=\exp\!\left[-(n-1)s_b+\frac{(n-1)^2\sigma_s^2}{2n}\right]
    \int\exp\!\left[-\frac{n(s-s_n)^2}{2\sigma_s^2}\right]
              \dd\mu_d(s),\\
 s_n&=s_b-\frac{n-1}{n}\sigma_s^2 .
 \end{aligned}
 \label{eq:replicas}
\end{equation}
Thus the extra boost factors shift the centre towards
smaller lengths, while the width of the Gaussian decreases
to $\sigma_s/\sqrt n$. If a finite-rank projection $P$ mixes
different lengths, the cyclic trace is $\Tr[(P Q_b P)^n]$.
In that case the intermediate projections can change the
length, and the reduction to a single integral in
\eqref{eq:replicas} need no longer hold.

\paragraph{Entropy of the filtered state.}
The normalized replica moment is
$\Tr\rho_b^n=Z_{b,n}/Z_{b,1}^{\,n}$. We write
$\av{\cdot}_b$ for averages with respect to the probability
measure $f_b(s)\dd\mu_d(s)/Z_{b,1}$. If the spectral
continuation of the moment is differentiable at $n=1$,
its negative logarithmic derivative gives the von Neumann entropy
$S_b=-\Tr(\rho_b\log\rho_b)$,
\begin{equation}
 S_b=-\left.\partial_n\log
         \frac{Z_{b,n}}{Z_{b,1}^{\,n}}\right|_{n=1}
    =\av{s}_b+\frac{\av{(s-s_b)^2}_b}{2\sigma_s^2}
       +\log Z_{b,1}.
 \label{eq:repderiv}
\end{equation}
At fixed $s_b$ and $\sigma_s$, the three terms arise
respectively from the boost weight, the Gaussian window
and the normalization of the filtered state.

\paragraph{The contribution of the measurement width.}
Suppose that the variance of the window grows as
$\sigma_s^2=\xi s_b$ with $\xi>0$ fixed. The absolute width
then grows with the circumference, even though the relative
width $\sigma_s/s_b$ tends to zero. At fixed $n>1$ the
shift $s_b-s_n$ can then be of order $s_b$. We therefore
take the derivative at $n=1$ before making a local
approximation to the density near $s_b$.

To estimate \eqref{eq:repderiv}, take $s_b$ large with the
window well inside the allowed range. Assume that the
weighted measure can be approximated there by a smooth
density $W_d(s)=\dd\mu_d/\dd s$ with $W_d(s_b)>0$.
Assume that the density varies on the scale $s_b$ in the
sense that its first two derivatives satisfy
\[
 s_b^j\,|W_d^{(j)}(s)|\leq C\,W_d(s_b),
 \qquad j=1,2 ,
\]
throughout the relevant band, with $C$ independent of
$s_b$. We take this band to extend many standard deviations
on both sides of $s_b$ and assume that the neglected tails
give vanishing relative corrections to the normalization
and the second moment.

Writing $s=s_b+\sigma_s z$ reduces the window to
$e^{-z^2/2}$. The relative variation of $W_d$ at fixed $z$
is of order $\sigma_s/s_b$, and the linear term in its
Taylor expansion integrates to zero against the even
Gaussian. The zeroth and second Gaussian moments give
\[
 Z_{b,1}=\sqrt{2\pi}\,\sigma_s W_d(s_b)[1+o(1)],
 \qquad
 \frac{\av{(s-s_b)^2}_b}{\sigma_s^2}=1+o(1).
\]
Combining the factor $\sqrt{2\pi}\,\sigma_s$ in the
normalization with the contribution $1/2$ from the
second moment, we obtain
\begin{equation}
 S_b=\av{s}_b+\log W_d(s_b)
       +\tfrac12\log(2\pi e\,\xi s_b)+o(1).
 \label{eq:width}
\end{equation}
In particular, even a locally constant weighted density
produces a term $\tfrac12\log s_b$ when the measurement
admits a band of width proportional to $\sqrt{s_b}$.
We retain the actual mean $\av{s}_b$, since a variation of
the density across the window can shift the mean away from
$s_b$ by a finite amount.

\paragraph{The geometric contribution at the corner.}
To compare the trace with a gravitational path integral,
first hold fixed the curve where the replicas meet and
denote its circumference by $L$. After continuation of
the normal plane, each copy supplies a wedge of angle
$2\pi$. Gluing the wedges cyclically gives a cone of opening
angle $2\pi n$. Its angular deficit relative to a smooth
disk is $2\pi(1-n)$, and the scalar curvature integrated
over a small transverse disk is twice this deficit \cite{Fursaev:1995ef,Solodukhin:1994yz,Lewkowycz:2013nqa}.
Let $I_{\rm corner}(n)$ denote the contribution from this
neighbourhood to the Euclidean Einstein action. Subtracting
the action of $n$ separately closed copies gives
\begin{equation}
 \frac{I_{\rm corner}(n)-n I_{\rm corner}(1)}{\hbar}
   =-\frac{4\pi(1-n)L}{16\pi\GN\hbar}=(n-1)s .
 \label{eq:cone}
\end{equation}
Since the path integral carries weight $\exp(-I/\hbar)$,
the corner contributes $(1-n)s$ to the logarithm of the
normalized replica moment. Taking the negative derivative
at $n=1$ gives the contribution $s$ to the entropy.

If the location of the curve is also varied, the saddle
equations require the circumference to be stationary under
both independent normal deformations. In Lorentzian
language this requires both null expansions to vanish.
A marginal section of the future horizon, on which only
the outgoing expansion vanishes, need not satisfy this
condition. For stationary BTZ the smooth Euclidean core
has the same circumference as a section of the future
horizon. The extremality condition here concerns variations
of the curve and is compatible with nonzero surface gravity.

At exactly fixed $s$, the $N$ states in the Hilbert space
trace have equal probabilities. Their normalized replica
moment is $N^{1-n}$, so agreement with the leading corner
term in \eqref{eq:cone} requires $\log N=s+o(s)$.
Once the multiplicity accounts for that term, including
the conical contribution as an additional factor in the
same trace would count the corner twice.

\paragraph{The smooth Euclidean BTZ saddle.}
To go from the local corner term to a calculation of the
fluctuations about a particular geometry, we must specify
both the boundary conditions and the cycles that contract
in the interior. We impose
Brown--Henneaux boundary conditions at the reflecting
conformal boundary of three-dimensional anti-de Sitter
space \cite{Brown:1986nw,Coussaert:1995zp,Maloney:2007ud,Giombi:2008vd} and choose the Euclidean BTZ solid torus. Its thermal
cycle contracts at the core, while the angular cycle
remains noncontractible.

Let $\mathcal R$ be the anti-de Sitter radius, $r_+$ the
outer horizon radius and $r_-$ the signed inner horizon
parameter, with $r_+>|r_-|$. The mass $M_B$, angular
momentum $J_B$, angular velocity $\Omega_H$ and surface
gravity $\kappa_H$ are those of \eqref{eq:firstlaw}.
In terms of the two horizon parameters the angular velocity
and surface gravity are
\[
 \Omega_H=\frac{r_-}{\mathcal R r_+},\qquad
 \kappa_H=\frac{r_+^2-r_-^2}{\mathcal R^2r_+}.
\]
Smoothness at the core fixes the period $\beta$ of the
Euclidean time coordinate. We use renormalized couplings
and define the Euclidean angular potential for real
Lorentzian spin by analytic continuation.

The natural variables for the thermal weight are the two
combinations $\mathcal R M_B\pm J_B$, which distinguish
the two chiral sectors of the boundary theory. Denoting
the Brown--Henneaux central charge by $c_{\rm BH}$, we
define a constant $K_{\rm th}$, the dimensionless chiral
energies $e_\pm$ and their conjugate parameters $b_\pm$ by
\begin{equation}
 \begin{aligned}
 c_{\rm BH}&=\frac{3\mathcal R}{2\GN\hbar},\qquad
 K_{\rm th}=\frac{\pi^2 c_{\rm BH}}6,\qquad
 \beta=\frac{2\pi}{\kappa_H},\\
 e_\pm&=\frac{\mathcal R M_B\pm J_B}{2\hbar}
       =\frac{(r_+\pm r_-)^2}{16\GN\hbar\mathcal R},\\
 b_\pm&=\frac{\beta}{\mathcal R}(1\mp\mathcal R\Omega_H)
       =\frac{2\pi\mathcal R}{r_+\pm r_-},
 \qquad x_\pm=\frac{4\pi^2}{b_\pm}.
 \end{aligned}
 \label{eq:therm}
\end{equation}
Here $b_\pm$ are the dimensionless periods conjugate to the
two energies, while $x_\pm$ are the corresponding periods
after exchanging the thermal and angular cycles of the
boundary torus. This exchange allows us to evaluate the
fluctuations around BTZ using the vacuum spectrum in the
channel where the angular cycle contracts.

The bulk constraints vanish on the stationary solution.
The outer boundary contributes
$\beta(M_B-\Omega_H J_B)/\hbar=\sum_\pm b_\pm e_\pm$ to
the action in units of $\hbar$, and the core contributes
$-s_H$, where $s_H=L_H/(4\GN\hbar)$ and $L_H=2\pi r_+$.
Using $e_\pm=K_{\rm th}/b_\pm^2$ in \eqref{eq:therm}, we
obtain the horizon circumference in gravitational units
and the classical partition function,
\[
 s_H=\sum_\pm 2\sqrt{K_{\rm th}e_\pm},\qquad
 \log Z_{\cl}=s_H-\sum_\pm b_\pm e_\pm
              =\sum_\pm\frac{K_{\rm th}}{b_\pm}.
\]

\paragraph{The one-loop determinant.}
In Appendix~\ref{app:D} we evaluate the nonlocal part of
the determinant by summing the heat kernel over images of
the BTZ identification, following \cite{Giombi:2008vd,David:2009xg,Gaberdiel:2010xv,Vassilevich:2003xt}.
Writing $\mathcal D_1(x)$ for the contribution of one
chirality to the logarithm of the partition function,
we obtain through one loop
\begin{equation}
 \begin{aligned}
 \log Z_{\rm BTZ}
   &=\sum_\pm\left[\frac{K_{\rm th}}{b_\pm}
                      +\mathcal D_1(x_\pm)\right],\\
 \mathcal D_1(x)&=-\sum_{m=2}^\infty\log(1-e^{-mx}) .
 \end{aligned}
 \label{eq:Zbtz}
\end{equation}
In the description with the cycles exchanged, the integer
$m$ labels the level of a boundary excitation of the
vacuum. The sum begins at two because the level-one
descendant of the vacuum vanishes \cite{Brown:1986nw,Maloney:2007ud,Giombi:2008vd,David:2009xg}. The surviving modes
carry asymptotic charges, which explains how the
determinant can be nontrivial in a theory without local
propagating gravitons.

\paragraph{Thermal entropy at fixed angular potential.}
For the thermal state the normalized replica moment is
$Z_{\rm BTZ}(n\beta,\Omega_H)/Z_{\rm BTZ}(\beta,\Omega_H)^n$.
Increasing the period to $n\beta$ at fixed $\Omega_H$ sends
$b_\pm$ to $nb_\pm$ and $x_\pm$ to $x_\pm/n$. Thus the
replica derivative at $n=1$ gives
\begin{equation}
 \begin{aligned}
 S_{\rm thermal}
   &=(1-\beta\partial_\beta)\log Z_{\rm BTZ}
                          \big|_{\Omega_H}\\
   &=s_H+\sum_\pm\left[\mathcal D_1(x_\pm)
                          +x_\pm\mathcal D_1'(x_\pm)\right].
 \end{aligned}
 \label{eq:thermal}
\end{equation}
Here the prime denotes an ordinary derivative, and the
plus sign follows from $\beta\partial_\beta x_\pm=-x_\pm$.

At fixed couplings and large $r_+/\mathcal R$, both
$x_\pm=2\pi(r_+\pm r_-)/\mathcal R$ are large provided the
ratio $|r_-|/r_+$ stays away from one. The first term of
$\mathcal D_1(x)$ is then $e^{-2x}$, so the entropy
correction from each sector begins with $(1-2x)e^{-2x}$.
In this regime the determinant contributes no logarithm
of the horizon radius to the thermal entropy.

As $r_+-|r_-|$ becomes small compared with $\mathcal R$,
one chiral argument becomes small even for a large black
hole. For this sector Appendix~\ref{app:D} gives
\[
 \mathcal D_1(x)=\frac{\pi^2}{6x}+\frac32\log x
                       -\frac12\log(2\pi)+O(x).
\]
In the combination $\mathcal D_1+x\mathcal D_1'$ the
terms proportional to $1/x$ cancel, leaving a logarithmic
term $\tfrac32\log x$. This change of behaviour prevents
us from extending the large-$x$ estimate uniformly to the
extremal limit.

\paragraph{The density at fixed mass and angular momentum.}
To count states in prescribed intervals of $M_B$ and $J_B$,
we must invert the two Laplace transforms in $b_\pm$. The
inversion produces a power of the charges even where the
thermal determinant is exponentially close to one.
For either chiral sector the leading exponent, as a function
of the complex integration variable $\zeta$, is
\[
 \Phi_\pm(\zeta)=\zeta e_\pm+\frac{K_{\rm th}}{\zeta}.
\]
It is stationary at $\zeta=b_\pm=\sqrt{K_{\rm th}/e_\pm}$,
where its value and second derivative are
\[
 s_\pm=\Phi_\pm(b_\pm)=2\sqrt{K_{\rm th}e_\pm},\qquad
 \Phi_\pm''(b_\pm)=\frac{2e_\pm^{3/2}}{\sqrt{K_{\rm th}}}.
\]
Along the vertical contour $\zeta=b_\pm+\ii t$, the quadratic
term in the exponent is $-\Phi_\pm''(b_\pm)t^2/2$. Including
the inverse Laplace measure gives the factor
\[
 \int_{\mathbb R}\frac{\dd t}{2\pi}
          e^{-\Phi_\pm''(b_\pm)t^2/2}
 =\frac{1}{\sqrt{2\pi\Phi_\pm''(b_\pm)}}
 =\frac{K_{\rm th}^{1/4}}{2\sqrt{\pi}\,e_\pm^{3/4}}
\]
in each sector. The product of these factors is proportional to
$(e_+e_-)^{-3/4}$, hence to $(r_+^2-r_-^2)^{-3/2}$.
The transformation between $(e_+,e_-)$ and $(M_B,J_B)$
has constant Jacobian. Along a family with $r_-/r_+$
fixed away from extremality, the logarithm of the density
per unit mass and angular momentum therefore contains
$-3\log s_H+O(1)$ in addition to the leading term $s_H$.

Let $\dd N_{\rm BTZ}$ denote the smoothed number of states
in $\dd e_+\,\dd e_-$. Evaluating the one-loop factor at
the saddle and retaining the Gaussian fluctuations gives
\[
 \dd N_{\rm BTZ}\simeq
   \prod_{\pm}\left[
     e^{s_\pm+\mathcal D_1(x_\pm)}
     \frac{\dd e_\pm}{\sqrt{2\pi\Phi_\pm''(b_\pm)}}\right].
\]
Since $e_\pm=s_\pm^2/(4K_{\rm th})$, the same Gaussian
measure in the variables $s_\pm$ takes the form
\[
 \frac{\dd e_\pm}{\sqrt{2\pi\Phi_\pm''(b_\pm)}}
    =\frac{\dd s_\pm}{\sqrt{2\pi s_\pm}} .
\]

\paragraph{Counting states in intervals of circumference and spin.}
The clock selects a range of circumferences, so we express
the density in terms of the dimensionless length $s$ and
the signed ratio $u$ of the two horizon parameters,
\[
 s=s_++s_-,\qquad
 u=\frac{s_+-s_-}{s}=\frac{r_-}{r_+},\qquad
 s_\pm=\frac{s}{2}(1\pm u).
\]
At the saddle $s=s_H$, and the Jacobian and the dimensionless
angular momentum $j$ are given by
\[
 \left|\frac{\partial(s_+,s_-)}{\partial(s,u)}\right|
     =\frac{s}{2},\qquad
 j=\frac{J_B}{\hbar}=e_+-e_-=\frac{s^2u}{4K_{\rm th}} .
\]
Multiplying by the Lorentzian boost weight cancels the
leading exponential $e^{s_++s_-}$. We can express the
remaining measure either in terms of $u$ or in terms of $j$,
\begin{equation}
 \begin{aligned}
 e^{-s}\dd N_{\rm BTZ}
 &\simeq e^{\mathcal D_1(x_+)+\mathcal D_1(x_-)}
          \frac{\dd s\,\dd u}{2\pi\sqrt{1-u^2}}\\
 &=e^{\mathcal D_1(x_+)+\mathcal D_1(x_-)}
          \frac{2K_{\rm th}\,\dd s\,\dd j}
               {\pi s^2\sqrt{1-u^2}} .
 \end{aligned}
 \label{eq:weighted}
\end{equation}
For a fixed interval in $u$, the Jacobian $s/2$ cancels
the inverse power of $s$ from the two Gaussian factors.
For a fixed interval in $j$, the corresponding width in
$u$ decreases as $s^{-2}$. The logarithmic term assigned
to a density thus depends on which intervals are held
fixed as the black hole grows.

\paragraph{The clock distribution for a large diamond.}
Consider the states with $|u|\leq u_0$, where $0<u_0<1$
is independent of the size of the black hole. If the
inward sheet must stay outside the inner horizon down to
the cut $r=\ve r_+$, we also require $u_0<\ve$. Throughout
this range both $x_\pm$ are bounded below by
$2\pi(1-u_0)r_+/\mathcal R$, so the determinant tends
uniformly to one. Integrating \eqref{eq:weighted} over $u$
gives a limiting weight per unit $s$ of
\[
 w_0=\int_{-u_0}^{u_0}\frac{\dd u}{2\pi\sqrt{1-u^2}}
      =\frac{\arcsin u_0}{\pi}.
\]

For uniformly marked generators the inward clock reads
$T=ar_+$, where $a=1-\ve$ is the fractional loss of
circumference. Thus $T\leq d$ is equivalent to
$s\leq s_*=2\pi d/(4\GN\hbar a)$. Within the chosen range
of $u$, the total weight and the mean length are
\[
 Z(d)=\int_{s\leq s_*}e^{-s}\,\dd N_{\rm BTZ},\qquad
 \av{s}_d=\frac{1}{Z(d)}
                   \int_{s\leq s_*}s e^{-s}\,\dd N_{\rm BTZ}.
\]
Assuming a finite weighted contribution from small sizes,
the two integrals grow as $w_0s_*$ and $w_0s_*^2/2$,
respectively. Evaluating the entropy expression in
\eqref{eq:entropy} with this measure gives
\begin{equation}
 \begin{aligned}
 Z(d)&\sim w_0s_*,\qquad
 \frac{\av{s}_d}{s_*}\longrightarrow\frac12,\\
 S&=\av{s}_d+\log s_*+\log w_0+o(1).
 \end{aligned}
 \label{eq:example}
\end{equation}
The weighted fraction below $ys_*$ tends to $y$ for
$0\leq y\leq1$, so $T/d=s/s_*$ is asymptotically uniform.
In the notation of \eqref{eq:count} and \eqref{eq:conditional},
this gives $q=\lim_{d\to\infty}\av{T}_d/d=1/2$ and
$p=q/(1-q)=1$.

The term $\log s_*$ in \eqref{eq:example} comes from the
full range of lengths allowed by the clock. In
\eqref{eq:width} the corresponding term is
$\tfrac12\log s_b$ because the width of the measurement
window grows only as $\sqrt{s_b}$. The present estimate
uses the reflecting boundary conditions, the chosen range
of $u$ and the smoothed BTZ density as additional inputs
to the disk construction. Interpreting $S$ as a von Neumann
entropy requires control of the approximation to the trace
and its first moment. Extending the count to $|u|=1$ would
also require a uniform estimate near extremality.

\subsection{Spatial topology and null states}
\label{sec:topology}

Two boundary circles can be filled separately by two disks
or joined by an annulus. More generally, a spatial slice
can contain handles whose presence is invisible in the
intrinsic metric of either circle. Whenever several such
fillings are compatible with the same external data, we
must determine how many independent states they contribute
to the trace. Following Section~5.7 of \cite{Chandrasekaran:2026uzk}, we address
this question by computing overlaps between preparations.

\paragraph{Which fillings prepare independent states?}
Let $v_1,\ldots,v_m$ be preparations in a common sector,
so that they obey the same external boundary conditions.
Gluing $v_j$ to the orientation reversal of $v_i$ gives
their overlap. Collecting these overlaps in a Gram matrix
$G$ gives, for any complex coefficients $a_1,\ldots,a_m$,
\[
 G_{ij}=\ip{v_i}{v_j},\qquad
 \left\|\sum_{i=1}^m a_i v_i\right\|^2=a^\dagger G a .
\]
A superposition of zero norm is called a \emph{null state}.
Since $G$ is positive semidefinite, this occurs precisely
when the coefficient vector $a$ lies in $\ker G$. Once we
identify preparations that differ by a null state, the
number of independent states in this family is the rank of $G$.

For example, inserting an auxiliary cut and matching the
two sides with the identity in \eqref{eq:seam} leaves every
overlap unchanged. The difference between the original
and subdivided preparations is therefore null. If the
physical sector had dimension $D$, every collection of
more than $D$ fillings would satisfy some linear relation
after taking the quotient. On the regular capped disk,
however, the states in \eqref{eq:sequence} already give
identity Gram matrices of arbitrarily large finite order
at fixed topology.

Let $\cH_\Sigma$ be the Hilbert space for one boundary
component with the specified data, and choose a complete
orthonormal basis $\{u_i\}$ in this space. Reversing the
orientation of the second boundary conjugates its amplitudes.
We therefore write the disconnected preparations as
$q_{ij}=u_i\otimes\bar u_j$, where $\bar u_j$ belongs to the
conjugate Hilbert space $\overline{\cH_\Sigma}$.

Assume that the $q_{ij}$ form an orthonormal family in
the sector with two boundaries, leaving open for now
whether this family is complete.
For a connected preparation $M$, let $N_M$ be the operator
on $\cH_\Sigma$ whose matrix elements are the overlaps
$(N_M)_{ij}=\ip{q_{ij}}{M}$. If $P$ projects onto the
closed span of the products, orthonormality gives
\[
 PM=\sum_{i,j}(N_M)_{ij}\,q_{ij},\qquad
 \sum_{i,j}|(N_M)_{ij}|^2=\norm{PM}^2\leq\norm{M}^2 .
\]
The bound makes $N_M$ a Hilbert--Schmidt operator and
ensures that the series converges in norm. The question
of completeness is whether the inequality is saturated.

Suppose that gluing any two connected preparations directly
gives the same amplitude as summing over independent
complete bases at their two ends,
\[
 \ip{M_1}{M_2}=\Tr(N_{M_1}^\dagger N_{M_2}) .
\]
Taking $M_1=M_2=M$ and using orthogonality then gives
\begin{equation}
 \left\|M-\sum_{i,j}(N_M)_{ij}\,q_{ij}\right\|^2
  =\Tr(N_M^\dagger N_M)-\sum_{i,j}|(N_M)_{ij}|^2=0 .
 \label{eq:factorize}
\end{equation}
If these preparations generate the sector, its completion
after the null states are removed is the Hilbert tensor
product $\cH_\Sigma\widehat\otimes\overline{\cH_\Sigma}$.
The coefficients in \eqref{eq:factorize} can still depend
on the topology of the filling.

For a family of connected preparations $M_\alpha$, the
possible failure of this gluing identity is measured by
\[
 \ip{M_\alpha}{M_\beta}
 -\sum_{i,j}\overline{(N_{M_\alpha})_{ij}}\,(N_{M_\beta})_{ij}
 =\ip{(1-P)M_\alpha}{(1-P)M_\beta}.
\]
The right-hand side is the Gram matrix of the components
orthogonal to every product preparation. Positivity of
the inner product ensures that this matrix is positive
semidefinite, whereas the gluing identity requires it to
vanish. For a finite family its rank counts the independent
directions that the connected preparations add to the
product space.

\paragraph{The geometric data carried by a handle.}
To understand what the sum over intermediate states must
include, consider an oriented spatial surface of genus $g$
with $b$ boundary circles. In three-dimensional vacuum
gravity, the local geometry has constant curvature
$\Lambda$. Its global identifications can be described by
the flat connection for the isometry group of the model
space. Transport around a closed path $\gamma$ gives a
group element $H_\gamma$, the holonomy of that path.
This transport keeps track of the position as well as the
frame in the model space.

Choose a common base point, two generating loops $a_i,b_i$
for each handle and a path to each boundary circle.
Following such a path, going once around the boundary and
returning along the same path defines the based holonomy
$H_{\partial_j}$. Cutting the surface open along the
generating loops and connecting paths gives a fundamental
polygon. A circuit of its boundary is contractible, so
flatness requires the ordered product of transports along
its edges to be the identity. With the orientations induced
by this circuit, the relation reads
\begin{equation}
 \prod_{i=1}^{g}[H_{a_i},H_{b_i}]
 \prod_{j=1}^{b}H_{\partial_j}=\one,\qquad
 [H,K]=HKH^{-1}K^{-1}.
 \label{eq:cycles}
\end{equation}
Changing the reference frame at the base point conjugates
all the holonomies by the same group element.

For an annulus, \eqref{eq:cycles} reduces to
$H_{\partial_1}H_{\partial_2}=\one$. The two holonomies can
therefore be nontrivial, with inverse conjugacy classes.
In anti-de Sitter space they can, for example, be hyperbolic
as in the BTZ geometry. Two smooth disks filled independently
require trivial return around each boundary. Thus even when
the two descriptions agree on the boundary lengths, specifying
the holonomies can distinguish the allowed fillings.

\begin{figure}[htbp]
 \centering
 \begin{tikzpicture}[x=1cm,y=1cm,>=Stealth,font=\small]
  \begin{scope}[xshift=-3.1cm]
   \path[fill=sea!8,even odd rule] (0,0) circle (1.45) (0,0) circle (.64);
   \draw[ink,thick] (0,0) circle (1.45) (0,0) circle (.64);
   \draw[ink,thick,->] (16:1.45) arc (16:70:1.45);
   \draw[ink,thick,->] (145:.64) arc (145:43:.64);
   \draw[gray,dashed] (.64,0)--(1.45,0);
   \fill[ink] (1.04,0) circle (1.7pt);
   \node[ink,below] at (1.04,0) {$o$};
   \node[ink,left] at (-1.47,0) {$\partial_1$};
   \node[ink] at (0,0) {$\partial_2$};
   \node at (0,-1.96) {Annulus};
  \end{scope}
  \begin{scope}[xshift=3.1cm]
   \path[fill=sea!8,even odd rule] (-1.8,-1.37) rectangle (1.8,1.37)
                 (.94,.63) circle (.40);
   \draw[ink,thick] (-1.8,-1.37) rectangle (1.8,1.37);
   \draw[ink,thick] (.94,.63) circle (.40);
   \draw[ink,thick,->] (.94,1.03) arc (90:-12:.40);
   \node[ink] at (.94,.63) {$\partial$};
   \foreach \y in {-1.37,1.37}{
    \draw[ink,thick,->] (-.11,\y)--(.29,\y);}
   \foreach \x in {-1.8,1.8}{
    \draw[ink,thick,->] (\x,-.06)--(\x,.23);
    \draw[ink,thick,->] (\x,.10)--(\x,.39);}
   \draw[sea,very thick] (-1.8,-.4)--(1.8,-.4);
   \draw[sea,very thick,->] (.4,-.4)--(1.07,-.4);
   \draw[rust,very thick] (-.62,-1.37)--(-.62,1.37);
   \draw[rust,very thick,->] (-.62,.39)--(-.62,.87);
   \fill[ink] (-.62,-.4) circle (2pt);
   \node[below left,ink] at (-.62,-.4) {$p$};
   \node[sea,below] at (1.10,-.4) {$a$};
   \node[rust,left] at (-.62,.83) {$b$};
   \node at (0,-1.96) {Torus with one boundary};
  \end{scope}
 \end{tikzpicture}
 \caption{On the annulus, the two boundary orientations are
 opposite and the dashed paths transport the boundary
 holonomies to the base point $o$. On the right, identifying
 opposite sides of the rectangle as indicated by matching
 arrows turns $a$ and $b$ into closed loops meeting once at
 $p$. The circle marked $\partial$ remains a physical boundary after the identification.}
 \label{fig:topologycycles}
\end{figure}
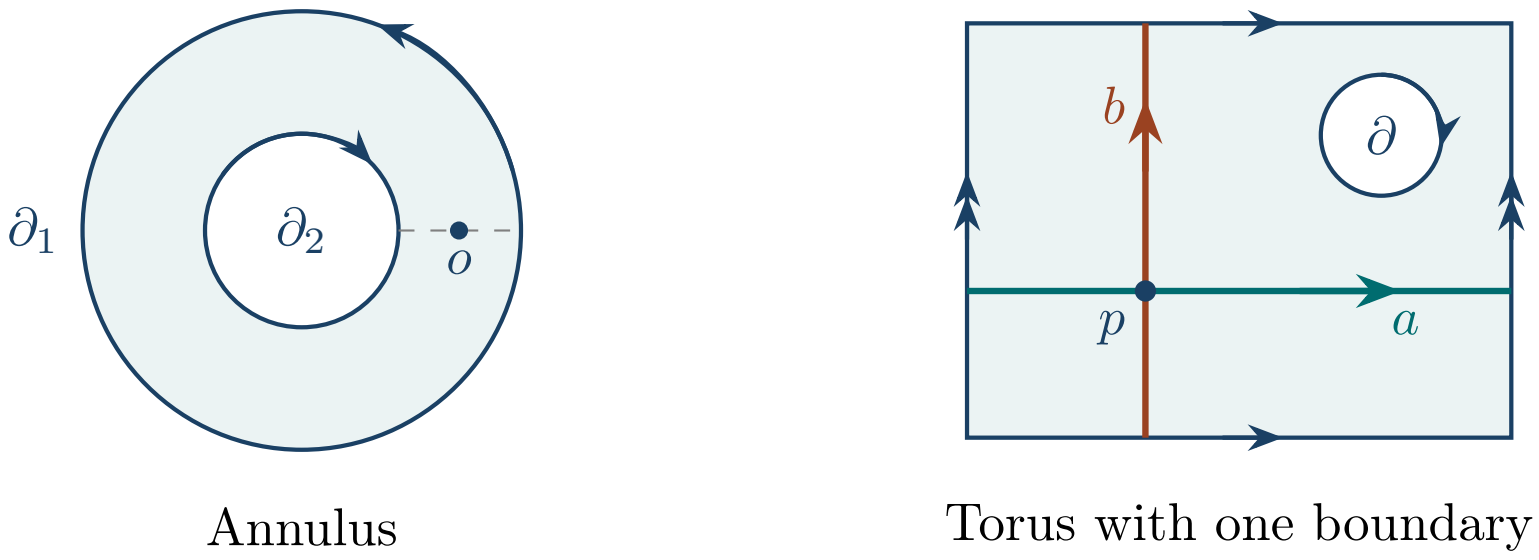

For the torus in Figure~\ref{fig:topologycycles} the relation
becomes $[H_a,H_b]H_\partial=\one$ with suitable based paths.
Fixing the boundary holonomy up to conjugation constrains
the commutator and still allows the individual handle
holonomies to vary. To find out which variations describe
physical degrees of freedom, we must determine how they
enter the symplectic form.

\paragraph{The symplectic form on a cut surface.}
On the simply connected polygon, which we denote by
$\mathcal P_0$, every cut gives rise to a pair of edges
with opposite orientations. The physical boundaries of
the original surface occur only once. This distinction
will determine which terms cancel when we glue the polygon
back together.

The gravitational Cartan connection $\mathcal A_{\rm g}$
combines the coframe $e$, which measures displacements in
the local Lorentz frame, with the spin connection $\omega$,
which transports that frame. Write $D$ for the Lorentz
covariant derivative and $F$ for the curvature of $\omega$.
We choose the bracket of two translation generators so
that the translational and Lorentz components of the
curvature of $\mathcal A_{\rm g}$ are respectively
$De$ and $F-\Lambda e\wedge e$. The first vanishes by
torsion freedom and the second by the vacuum Einstein
equations. This explains why the full connection is flat
even when the spacetime curvature is nonzero.

On the simply connected polygon we can therefore write
$\mathcal A_{\rm g}=h^{-1}\dd h$, where $h$ takes values
in the isometry group. Let $\delta_1$ and $\delta_2$
denote two variations of the solution. For a Lie algebra
element $(v,U)$ we write $v^I$ for the translation
components and $U^{IJ}=-U^{JI}$ for the Lorentz components.
The variations of $h$ and the invariant pairing used in
the gravitational symplectic form are
\begin{equation}
 \begin{aligned}
 \zeta_i&=h^{-1}\delta_i h,\qquad i=1,2,\\
 \big((v,U),(w,V)\big)
    &=\tfrac12\epsilon_{IJK}
                 \big(v^I V^{JK}+w^I U^{JK}\big).
 \end{aligned}
 \label{eq:holpair}
\end{equation}
Here $\epsilon_{IJK}$ is the volume tensor of the oriented
internal Lorentz frame. For Lie algebra valued forms we
pair the algebra indices in the same way and take the
exterior product of the form components.

Varying $h^{-1}\dd h$ gives
$\delta_i\mathcal A_{\rm g}=D_{\mathcal A_{\rm g}}\zeta_i$,
where $D_{\mathcal A_{\rm g}}=\dd+[\mathcal A_{\rm g},\,\cdot\,]$
is the covariant derivative for the full connection.
Flatness implies $D_{\mathcal A_{\rm g}}^2=0$, so invariance
of the pairing gives
\[
 \dd\big(\zeta_2,D_{\mathcal A_{\rm g}}\zeta_1\big)
   =-\big(\delta_1\mathcal A_{\rm g}\wedge
                 \delta_2\mathcal A_{\rm g}\big).
\]
With $c=1/(8\pi\GN)$ and $\GN$ Newton's constant,
Stokes' theorem expresses the spatial symplectic form as
a boundary integral,
\begin{equation}
 -c\int_{\mathcal P_0}
       \big(\delta_1\mathcal A_{\rm g}\wedge
            \delta_2\mathcal A_{\rm g}\big)
  =c\int_{\partial\mathcal P_0}
       \big(\zeta_2,D_{\mathcal A_{\rm g}}\zeta_1\big).
 \label{eq:holboundary}
\end{equation}

Let the first edge run from $A$ to $B$ and denote by
$\tilde h$ the value of the group map on the partner edge
at corresponding points. Matching the connection gives
$\tilde h=Hh$ with $H$ constant along the edge. For a cut
across a noncontractible cycle, $H$ records its holonomy.
Although $\dd H=0$ along the edge, a variation between
solutions can have $\delta_i H\ne0$.

Writing $\tilde\zeta_i=\tilde h^{-1}\delta_i\tilde h$ and
$\Ad_h X=hXh^{-1}$, we obtain
\[
 \tilde\zeta_2-\zeta_2
    =\Ad_{h^{-1}}(H^{-1}\delta_2H),\qquad
 \Ad_h(D_{\mathcal A_{\rm g}}\zeta_1)
    =\dd(\delta_1 h\,h^{-1}).
\]
The reversed orientation of the partner subtracts its
integral from that of the first edge. Moving the adjoint
action to the second entry of the pairing in
\eqref{eq:holboundary} leaves an exact differential, so
the contribution of the pair is
\begin{equation}
 -c\left(H^{-1}\delta_2H,\,
              [\delta_1 h\,h^{-1}]_A^B\right),
 \label{eq:holedge}
\end{equation}
where the bracket denotes the value at $B$ minus the value
at $A$. The full sum, including the physical boundaries,
is antisymmetric in $\delta_1,\delta_2$ by
\eqref{eq:holboundary}. We may therefore replace each term
by half its difference under exchange of the variations.

Equation \eqref{eq:holedge} pairs a change in holonomy
with a change in the relative frame at the two endpoints.
Quotienting the motions of these frames independently would
remove this pairing. For an auxiliary subdivision with a
fixed identity transition the contribution already vanishes
because $\delta_iH=0$.

\paragraph{The Poisson bracket of intersecting loops.}
To test which information survives the matching, consider
a smooth function $F$ of a holonomy that is invariant
under conjugation. Such a class function gives the same
value in every frame at the base point. We use the pairing
\eqref{eq:holpair} to define its gradient in the Lie algebra
by
\[
 \big(\nabla F(H),X\big)
   =\left.\frac{\dd}{\dd t}F\big(H\exp(tX)\big)\right|_{t=0}
\]
for every Lie algebra element $X$. This definition identifies
a tangent vector at $H$ with a Lie algebra element by left
translation.

Varying the path-ordered exponential defining $H_\alpha$
inserts the variation of the connection at each point of
the loop $\alpha$. In the variation of $F(H_\alpha)$ the
insertion is paired with the gradient transported to that
point. The functional derivative is therefore supported on
$\alpha$. In oriented local coordinates, the inverse of the
spatial symplectic form pairs the two components of the
connection antisymmetrically with a factor $1/c$. For two
loops this pairing contributes only where the loops meet.

Let $\alpha$ and $\beta$ be oriented loops in the interior
that intersect transversely, and let $F_1$ and $F_2$ be
class functions. With the sign convention of
\eqref{eq:holboundary}, the resulting Goldman bracket is
\begin{equation}
 \{F_1(H_\alpha),F_2(H_\beta)\}
 =\frac1c\sum_{p\in\alpha\cap\beta}
       \mathrm{sgn}_p\,
       \big(\nabla F_1(H_{\alpha,p}),\nabla F_2(H_{\beta,p})\big).
 \label{eq:loops}
\end{equation}
In each summand $H_{\alpha,p}$ and $H_{\beta,p}$ denote
the holonomies of the two loops based at the intersection
$p$ \cite{Goldman:1986InvariantFunctions,Atiyah:1982fa,Witten:1988hc}. The sign is positive if the ordered tangents to
$\alpha$ and $\beta$ agree with the surface orientation
and negative otherwise. A change of frame at $p$ acts
on both gradients by the same adjoint transformation,
leaving their pairing invariant.

For disjoint loops the sum is empty and the bracket
vanishes. For the loops $a,b$ in
Figure~\ref{fig:topologycycles}, the rightward and upward
tangents give a single positive intersection. Whenever the
two gradients have nonzero pairing there, the observables
retain a nonzero Poisson bracket after the edges are
identified.

The same distinction between physical data and frame choices
enters the dimension of the space of holonomies \cite{Witten:1988hc,Atiyah:1982fa,Goldman:1986InvariantFunctions}. Consider
a regular irreducible family of anti-de Sitter solutions
with the conjugacy class at each boundary fixed and no
boundary markings. The isometry group has dimension six,
and each handle contributes two group elements. A generic
boundary holonomy has a two-dimensional stabilizer under
conjugation, so its conjugacy class has dimension four.

If the relation \eqref{eq:cycles} has rank six and common
conjugation removes six more directions, the real dimension
of the resulting space is
\[
 2g\cdot6+4b-6-6=12g+4b-12 .
\]
For the torus with one boundary this leaves four real
parameters at a regular point. The rank and stabilizer
assumptions fail for a disk or a reducible annulus, so
the formula does not apply to those examples. This count
of classical parameters by itself gives no upper bound on
the dimension of the quantum state space.

If the allowed conjugacy classes carry a nonatomic measure,
two independent draws agree with probability zero. The same
holds when one class must be the inverse of the other to
account for the orientation of the cut. In a gluing integral
we must therefore pair the state spaces at matching classes
and integrate once over the common label. This requires a
measure on that label and a specification of the fillings
that are allowed to contribute. Disk amplitudes alone do
not determine either choice for a surface with handles.

Whether or not the products span the full sector, their
superpositions can entangle the two ends. The isometry
$\ket{u}\bra{v}\mapsto u\otimes\bar v$ lets us construct
such states from Hilbert--Schmidt operators on $\cH_\Sigma$
without assigning a geometry to every operator.

For example, the pulse in Appendix~\ref{app:E} supplies
two orthonormal channels $u,v$ with mixing angle $\theta$.
Keeping the projectors onto these channels gives the
operator and its associated vector
\[
 \begin{aligned}
 N&=\cos\theta\,\ket{u}\bra{u}
            -\ii\sin\theta\,\ket{v}\bra{v},\\
 \ket{\Phi}&=\cos\theta\,u\otimes\bar u
            -\ii\sin\theta\,v\otimes\bar v .
 \end{aligned}
\]
Orthogonality ensures unit norm and removes the cross terms
when we trace over either end. The reduced state has
eigenvalues $1-p$ and $p$, where $p=\sin^2\theta$, and
its entropy is $-p\log p-(1-p)\log(1-p)$. Only the
orthogonality of the channels enters this calculation,
so the circumference may fluctuate within either one.

\paragraph{Correlations of a single shape mode.}
For a countably infinite family of channels, take
$u_l=\Psi_l$ from \eqref{eq:sequence}. These states share
the same wavefunction of length and profile and differ
only in the degree $l$ of a normalized holomorphic monomial
on one shape disk. Let $z$ be the complex coordinate on
that disk and $b_j$ its squared radius. Multiplication by
$z$ acts as the raising operator $T_z$, with
\[
 T_z u_l=\sqrt{\frac{m_{l+1}}{m_l}}\,u_{l+1},\qquad
 m_l=\int_0^{b_j} t^l e^{-t}\,\dd t .
\]
Weight the channel of degree $l$ by $r^{l/2}$ with $0<r<1$.
Since $\overline{T_z}\,\bar u_l=\overline{T_z u_l}$,
raising both degrees by one connects successive terms of
the normalized state, giving
\begin{equation}
 \begin{aligned}
 \ket{\Psi_r}
   &=\sqrt{1-r}\sum_{l\geq0}r^{l/2}\,u_l\otimes\bar u_l,\\
 \av{T_z\otimes\overline{T_z}}_{\Psi_r}
   &=(1-r)\sqrt r\sum_{l\geq0}r^l\frac{m_{l+1}}{m_l}
     \leq b_j\sqrt r .
 \end{aligned}
 \label{eq:entangled}
\end{equation}
The ratio of moments is a positive mean of $t$ in $[0,b_j]$.
Each one-point function vanishes because raising the degree
takes a channel to an orthogonal one, so the positive
correlation in \eqref{eq:entangled} is connected.
The reduced probabilities $(1-r)r^l$ sum to one and give
the entropy $S=-\log(1-r)-\frac{r}{1-r}\log r$. The decay
with $l$ comes from the preparation, since at fixed
circumference a half turn weights all channels equally.

In four dimensions the shear focuses the null generators,
allowing correlations between radiative modes to appear in
the second affine derivatives of the horizon areas.
This is the effect probed in Section~5.7 of \cite{Chandrasekaran:2026uzk}.

For the corresponding measurement in three dimensions,
let $L_L(u_L)$ and $L_R(u_R)$ be the circumferences of cuts
at constant affine parameter on the two null sheets.
We hold the generator labels and affine frames fixed.
Each cut has only one tangent direction, so the shear
vanishes identically. By \eqref{eq:null} each local length
element varies linearly along its generator. After
integrating over the labels, each circumference is affine
in its own parameter. Quantizing this relation gives
\begin{equation}
 \left\langle
   \partial_{u_L}^2\widehat L_L(u_L)\,
   \partial_{u_R}^2\widehat L_R(u_R)
 \right\rangle_{\rm conn}=0 .
 \label{eq:horizoncorr}
\end{equation}
The subscript denotes the connected expectation, obtained
by subtracting the product of the two one-point functions.
Each differentiated operator vanishes separately, even in
the entangled state \eqref{eq:entangled}. The initial
circumferences and their slopes can still fluctuate.
Appendix~\ref{app:E} also considers a Hamiltonian
displacement of the rim that changes the affine frame
held fixed in \eqref{eq:horizoncorr}.

\section{Conclusions}
\label{sec:conclusions}

In this work we have extended the characteristic
quantization of gravity developed in~\cite{Chandrasekaran:2026uzk} to
three-dimensional vacuum Einstein gravity with an
arbitrary cosmological constant. The absence of local
gravitational radiation allows us to solve the null
constraints explicitly and to identify the degrees of
freedom that remain once the global conditions for a disk
filling have been imposed. In particular, we have seen
that the spacelike caps retain the full symplectic form
associated with the shape of the boundary, even though
the null generators carry no independent radiative data.

Our principal result concerns the relation between the
geometric size of a causal diamond and the dimension of
its Hilbert space. Within the quantization constructed
here, an upper bound on the gravitational clock restricts
the circumference of the diamond while leaving infinitely
many orthogonal states accessible. This conclusion persists
even when the integrated contribution of the normal
connection to the transverse constraint is restricted to
an arbitrarily small positive interval. Requiring the null
generators to meet at regular vertices imposes considerably
stronger geometric conditions and changes the classical
phase space before quantization.

These observations clarify the role of the gluing
assumptions in the gravitational derivation of black hole
entropy. Although the Lorentzian continuation of the
relative boost produces the expected exponential weight
in the circumference, the corresponding trace diverges
in the regular disk theory. Our comparison with the BTZ
black hole illustrates how additional global and asymptotic
data enter the counting of states and how the choice of
ensemble affects the logarithmic corrections to the
entropy.

An important question for future work is whether a more
complete prescription for gravitational gluing, incorporating
the allowed spatial topologies and their holonomy degrees
of freedom, can further restrict the space of independent
states. Three-dimensional gravity provides a setting in
which this question can be investigated independently of
the complications associated with local gravitational
radiation.

\clearpage
\appendix
\section{Null constraints and symplectic reduction}\label{app:A}

The boundary term at a null face is easiest to derive before fixing its generators to be affine. We give the derivation here since setting the inaffinity to zero in the action at the outset can obscure which data are paired at the two ends of the face \cite{Lee:1990nz,Wald:1999wa,Harlow:2019yfa,Lehner:2016vdi,Parattu:2015gga,Jubb:2016qzt,Hayward:1993my,Chandrasekaran:2021hxc,Sheikh-Jabbari:2022mqi,Adami:2024gdx}. We then construct the local coordinates used for the shape integral in Section~\ref{sec:labels}.

\subsection{The variational principle and the exposed corner}

Orient $H_p$ from $C_0$ to $S$ and $H_q$ from $S$ to $C_1$ by future generators $\ell_s$, with $\epsilon_p=1$ and $\epsilon_q=-1$. Write $\mu$ for the cut measure, $\eta_s$ for the null measure satisfying $\iota_{\ell_s}\eta_s=\mu$, and $\kappa_s=-n_s\cdot\nabla_{\ell_s}\ell_s$. For future unit cap normals $N_i$ put $a_i=-N_i\cdot\ell_s$ at the corresponding joint and $a_S=-\ell_p\cdot\ell_q$. In fixed reference units for the normalizations the boundary polarization is
\begin{equation}
 \begin{aligned}
 \frac{I_\partial}{c}={}&\sum_{s=p,q}\epsilon_s
 \left\{\int_{H_s}\eta_s(\kappa_s+\Theta_s)
             -\left[\int_C\mu\right]_-^+\right\}
 -\left[\int_{\Sigma_i}K_i\,\epsilon_{\Sigma_i}\right]_0^1\\
 &+\sum_{i=0,1}\int_{C_i}\mu\log a_i
       -\int_S\mu\log(a_S/2).
 \end{aligned}
 \label{eq:bdy}
\end{equation}
Here $K_i$ is the trace of the second form with $K_{ab}=h_a{}^c h_b{}^d\nabla_c N_d$. The fixed-triad variation of the spin connection on a face in \eqref{eq:pal} is $-\epsilon_s c\,\eta_s(\delta_\omega\kappa_s+\delta_\omega\Theta_s)$, canceled by \eqref{eq:bdy}. Once torsion and its variation vanish, the integral of the expansion is the change in cut length. The subtraction in braces then leaves just the inaffinity integral.

For the metric calculation improve the Palatini potential by $\dd\alpha$ with $\alpha=(c/2)\star_g(e_I\wedge\delta e^I)$. Substituting $D\delta e^I=-\delta\omega^I{}_J\wedge e^J$ yields
\begin{equation}
 \theta_{ab}[p]=\frac c2(\epsilon_g)_{dab}
           (\nabla_e p^{de}-\nabla^d p),\qquad
 p_{ab}=\delta g_{ab}+\mathcal L_\chi g_{ab},\qquad
 p=g^{ab}p_{ab},
 \label{eq:improve}
\end{equation}
where $\chi=\delta X\circ X^{-1}$ describes the motion of the reference collar. The exact improvement cancels the internal Lorentz rotation of the triad. Equation \eqref{eq:improve} already includes the motion of the embedding, since on shell $\theta[\mathcal L_\chi g]=\iota_\chi\mathcal L+\dd Q_\chi$, with $\mathcal L$ the Lagrangian form and $Q_\chi=-(c/2)\star_g\dd\chi^\flat$.

For clarity, work at $t=0$ in a background grid with $g_{tu}=-a_H$, $g_{yy}=r^2$, the other components zero on the sheet, and $\ell=\partial_u$. We require only $p_{uu}=0$ on this sheet. If $\ell^\flat=-e^\psi\dd t$, define $H=-p_{tu}/a_H$, $U=-p_{uy}/r^2$ and $\rho_0=\delta\psi-H$, so $\delta\ell=\rho_0\ell+U\partial_y$. The variation of the normalization and the connection gives
\begin{equation}
 \begin{aligned}
 \Upsilon&=\tfrac12(\ell\cdot\delta n-n\cdot\delta\ell)=\rho_0+H/2,
 &\kappa&=\partial_u\log a_H+\frac{\partial_t g_{uu}}{2a_H},\\
 \delta\kappa&=(\partial_u+\kappa)\rho_0+2WU+\partial_u H+
 \frac{\partial_t p_{uu}-H\partial_t g_{uu}}{2a_H}.
 \end{aligned}
 \label{eq:kappavar}
\end{equation}
In particular the transverse derivative of $p_{uu}$ must be kept. Subtracting $c\,\delta(\kappa\eta)$ from the potential in the positive canonical orientation cancels it. Using $\delta r=p_{yy}/(2r)$, the remaining component is
\begin{equation}
 \begin{aligned}
 \frac2c\{\theta-c\,\delta(\kappa\eta)\}_{uy}
 ={}&-2\kappa\delta r+2r\Theta\rho_0-2rWU\\
 &+\partial_u(2\delta r-rH-2r\rho_0)+\partial_y(rU).
 \end{aligned}
 \label{eq:face}
\end{equation}
Thus the potential on the cut is $b_C=c\,\delta\mu-c\mu\Upsilon$ and the only bulk momentum of $r$ at fixed generators is $-c\kappa$. For a general angular grid with $q=r^2(\dd y-V\dd u)^2$, $k=\partial_u+V\partial_y$ and $\ell=e^\varphi k$, the bulk term becomes
\begin{equation}
 E_\ell=c[-e^{-\varphi}\kappa_\ell\delta r
            +r\Theta_k\delta\varphi-r W_\ell\delta V]\,\dd u\wedge\dd y .
 \label{eq:grid}
\end{equation}
For an angular displacement $\zeta$ of an affine transported grid, $\delta V=-\partial_u\zeta$ and the last term integrates to $c[\oint rW\zeta]_-^+$ by \eqref{eq:null}. Similarly for a reparametrization $V_0(s)$ with $\kappa_s=\partial_s\log V_0'$ one can integrate $c\int r\,\delta\kappa_s\,\dd s$ twice by parts. The coefficient of $\delta V_0$ is $c(r_{ss}-\kappa_s r_s)/V_0'$, and only $c[r\delta\log V_0'-(r_s/V_0')\delta V_0]_-^+$ remains on shell. In particular there is no radial canonical pair hidden in a choice of affine parameter.

At a spacelike cap with outward unit conormal $U_C$ within the cap, variation of the extrinsic curvature term leaves, in future canonical orientation,
\begin{equation}
 \Theta_{\rm cap}=\frac c2\int_\Sigma\epsilon_\Sigma(K^{ij}-Kh^{ij})p_{ij}
                   +\frac c2\int_C\mu\,p_{NU_C}.
 \label{eq:cap}
\end{equation}
At $C_i$, write $\ell_s=a_i(N_i+\epsilon_s U_C)$. The inner products imply $\delta\log a_i=\Upsilon_s+\epsilon_s p_{NU_C}/2$ and $\delta\log a_S=\Upsilon_p+\Upsilon_q$ at $S$. Consequently the corner variations in the oriented action add up to
\begin{equation}
 \begin{aligned}
 b_{C_i}-\epsilon_s(c/2)\mu p_{NU_C}+c\,\delta(\mu\log a_i)
      &=c(1+\log a_i)\delta\mu,\\
 -b_{S,p}-b_{S,q}-c\,\delta[\mu\log(a_S/2)]
      &=-c[2+\log(a_S/2)]\delta\mu .
 \end{aligned}
 \label{eq:joints}
\end{equation}
The constants multiplying $\delta\mu$ are exact variations of lengths. The cancellation uses the same varied embedding on the incident pieces of each joint.

To recover the disk form, choose a local development and denote its frame rotation by $M_\delta$. Then $\delta e=D\xi-M_\delta e$ and $\delta\omega^{IJ}=DM_\delta^{IJ}+\Lambda(\xi^I e^J-\xi^J e^I)$. The derivative term in \eqref{eq:pal} integrates to $c\oint Rb$ in a collar adapted to the cut, while the algebraic term integrates to the volume contribution in \eqref{eq:omega}. Commuting frame variations and varying the volume primitive gives
\begin{equation}
 \delta b=\alpha\wedge\beta_m-\Lambda f\wedge g,\qquad
 \delta\int_D X^*(\iota_\xi\epsilon_g)=\oint R f\wedge g .
 \label{eq:curl}
\end{equation}
The two terms proportional to $\Lambda$ therefore combine with coefficient $+c$ in the second line of \eqref{eq:omega}. Taking a local two-form $\mathcal B_0$ with $\dd\mathcal B_0=\epsilon_g$, we can equally well use the cut primitive $\vartheta=c\oint[Rb-2\Lambda\mathcal B_0(\delta X,X')]$ up to an exact variation. The annulus contributes $\vartheta_S-\vartheta_{C_0}$ and the cap contributes $\vartheta_{C_0}$.

We can now keep track of the markings of the two exposed characteristic legs. Change the frame by a boost $a_F(y)$ and the end label to $s(y)$. A variation at fixed new label is $\delta-(\delta s/s')\partial_y$ on pulled-back functions, so
\begin{equation}
 \vartheta(a_F\mid s)=\vartheta(0\mid y)+
 c\oint R\,[\delta a_F-(W+a_F')\zeta_s],\qquad
 \zeta_s=\delta s/s'.
 \label{eq:mark}
\end{equation}
For a reference length $l_0$ the two outward ordered frames corresponding to the parameters $v$ have boosts $a_p=\log[R/(l_0A)]$ and $a_q=\log[-l_0B/R]$. Put $\lambda_0=a_q-a_p$ and $W_s=W+a_s'$. The identification at the corner compares the frame on one leg at fixed labels of the other. The resulting block is
\begin{equation}
 \begin{aligned}
 \Theta_{\rm corner}&=\vartheta(a_p\mid s_q)-\vartheta(a_q\mid s_p)
    =c\oint R[-\delta\lambda_0+W_q\zeta_{s_p}-W_p\zeta_{s_q}],\\
 \Theta_{\rm corner}\big|_{s_p=y,\,s_q=Y}
    &=\oint[-cR\,\delta(\lambda_0-\gamma)+p_Y\,\delta Y],
    \qquad p_Y Y'=-cJ .
 \end{aligned}
 \label{eq:crossed}
\end{equation}
In the second line we have also shifted the second frame by $-\gamma$ in the first labels. One can check the crossed labels by changing both markings together, using $W_q-W_p=\lambda_0'$. Pairing each frame with its own label would instead change the potential by $c\oint R(W_p+W_q)(\zeta_{s_q}-\zeta_{s_p})$, whose curl generally does not vanish. Restoring each cap and bringing both outer rims to the same marking by \eqref{eq:mark} cancels \eqref{eq:crossed} without imposing $\lambda_0=0$ or $J=0$.

\subsection{Canonical shape coordinates and the existence of the caps}\label{app:chart}

We give a local construction for all values of $\Lambda$ to explain why it is legitimate to integrate independently over the disks in \eqref{eq:domain}. Let $\Pi$ remove the modes $0,\pm1$ and take $\phi=y+x$ in the resulting slice near $x=0$. The infinitesimal projective directions at the origin are precisely the removed modes, so the implicit function theorem fixes a local representative. The projective form with unit coefficient, normalized to pair a variation with $\delta_\xi\phi=\phi'\xi$ by $\oint\xi\delta\mathcal T$, is
\begin{equation}
 \Omega_0=\frac12\oint\left[
 (\delta\log\phi')'\wedge\delta\log\phi'-\delta\phi'\wedge\delta\phi\right],
 \qquad \Omega_0(u,v)=\oint v\,\mathcal D_x u .
 \label{eq:orbit}
\end{equation}
Integrating by parts gives
\begin{equation}
 \mathcal D_x u=\Pi\left[-\partial_y\!\left(\frac{(u'/\phi')'}{\phi'}\right)-u'\right],
 \qquad \mathcal D_0=-\partial_y^3-\partial_y .
 \label{eq:operator}
\end{equation}
On the high modes $\mathcal D_0$ is an isomorphism $H^m_\Pi\to H^{m-3}_\Pi$ for $m\geq9$. In a small ball $\mathcal D_x$ is a norm continuous analytic perturbation in these spaces, so we can invert the full interpolation between the two operators. To give explicitly the change of variables, let $\Phi$ be the time-one map of
\begin{equation}
 \frac{\dd x}{\dd t}=
 -[\mathcal D_0+t(\mathcal D_x-\mathcal D_0)]^{-1}
   \int_0^1 u(\mathcal D_{ux}-\mathcal D_0)x\,\dd u,\qquad 0\leq t\leq1 .
 \label{eq:moser}
\end{equation}
The integral represents the radial primitive of $\Omega_0-\Omega_0|_{x=0}$. Cartan's formula shows that the derivative of the interpolating form pulled back by this flow vanishes \cite{Moser:1965VolumeElements}. The vector field is quadratic at zero, so on a smaller ball the flow exists up to time one and $\Phi^*\Omega_0=\Omega_0|_{x=0}$. This use of the order-three inverse avoids assuming a general Darboux theorem for weak symplectic forms.

For real high-mode fields $u,v_{\sh}$ set $p=c\mathcal D_0 v_{\sh}$ and, for $\kappa\ne0$, take
\begin{equation}
 \phi_\pm=y+\Phi(u\pm\kappa v_{\sh}),\qquad
 M=\frac{\mathcal T(\phi_+)+\mathcal T(\phi_-)}2,\qquad
 J=\frac{\mathcal T(\phi_+)-\mathcal T(\phi_-)}{2\kappa}.
 \label{eq:shapechart}
\end{equation}
The map commutes with complex conjugation and rotations of the circle. Using \eqref{eq:chiral} to fix the two coefficients of the orbit forms and skewness of $\mathcal D_0$ gives
\begin{equation}
 \Omega_{\sh}=\frac{c}{2\kappa}\big[\Omega_0(\phi_+)-\Omega_0(\phi_-)\big]
             =\oint\delta p\wedge\delta u .
 \label{eq:shapedarboux}
\end{equation}
The difference divided by $\kappa$ is real also for $\kappa=\ii\sqrt{\Lambda}$. In the flat limit $\psi=y+\Phi(u)$ and $J=\cL_M(\dd\Phi_u v_{\sh}/\psi')$. The three components of $l(\psi)/\psi'$ span the kernel of $\cL_M$, so skewness enforces precisely the translation conditions in \eqref{eq:flat}. Equality of the two projective potentials fixes equal representatives on the slice, and at zero curvature the differential is injective there. Hence $J=0$ if and only if $p=0$ in this chart. Taking real Fourier coefficients $q_j=\sigma u_j$, $k_j=p_j/\sigma$ with $\sigma>0$ yields \eqref{eq:domain} \cite{Witten:1987ty,Alekseev:1988ce}.

Return of the frame would be of little use if some of these labels failed to give a region with the specified caps. To check this, set $A=1$ temporarily by a reciprocal boost. At the round solution $AB=(\Lambda r_0^2-1)/2$ is bounded away from zero uniformly on $L_-\leq2\pi r_0\leq L_+$. The solutions of \eqref{eq:develop} and their first two derivatives depend continuously on the small data. In particular
\begin{equation}
 X_p(v)=X+(v-1)R\ell/A,\qquad X_q(v)=X+(v-1)Rn/B
 \label{eq:walls}
\end{equation}
remain close to the round walls on the entire compact interval $\ve\leq v\leq1$. The exponential bounds on the angular coordinates make the closure compact in each fixed smooth norm. More explicitly, rotation equivariance permits analytic continuation of the translated inputs to a narrower strip, where the flow \eqref{eq:moser} is locally Lipschitz. Cauchy estimates on a still smaller strip give the derivative bounds used in \eqref{eq:duhamel}.

Write the static metric in optical coordinates as
\begin{equation}
 f(r)=1-\Lambda r^2,\qquad s(r)=\int_0^r\frac{\dd r'}{f(r')},\qquad
 \dd s_{\rm spacetime}^2=f(r)\left[-\dd t^2+\dd s^2+
 \frac{r^2}{f(r)}\dd\theta^2\right].
 \label{eq:optical}
\end{equation}
For the round annuli the projection to the spatial disk is $(s(vr_0),y)$ and the two heights are $\mp[s(r_0)-s(vr_0)]$. Under a small perturbation $\partial_y\theta>1/2$ and $\partial_v s|_\theta$ has a uniform positive lower bound. Thus the walls are graphs whose radial height derivatives have opposite signs, bounded away from zero. Since they agree at the outer rim they remain ordered. The projected rim remains strictly convex in a projective chart of the constant curvature optical metric.

To fill an end write $d_0=s(r_0)-s(\ve r_0)$ and interpolate its height $t_{C_i}(\theta)$ to the constant $\mp d_0$ by $\mp d_0+\zeta(s)[t_{C_i}(\theta)\pm d_0]$, with $\zeta=1$ in the end collar and zero near the center. For sufficiently small widths the optical gradient has norm less than $1/2$. The caps are spacelike, and the positive lower bound on $d_0$ keeps them ordered. The null graphs have gradient norm one, so each joined graph is one-Lipschitz on the convex projected disk, giving achronality there. This construction keeps a nonzero inner collar. It gives no uniform neighborhood in the limit $\ve\to0$, in agreement with \eqref{eq:chord}.

\section{Boundary terms in the Hamiltonian}\label{app:B}

For a prescribed displacement the Hamiltonian can be computed either from a time split of the first-order action or by contracting the disk form \cite{CrnkovicWitten87,Lee:1990nz,Iyer:1994ys,Wald:1999wa,Harlow:2019yfa,Chandrasekaran:2018aop,Chandrasekaran:2019ewn,Adami:2020ugu,Adami:2021nnf,Sheikh-Jabbari:2022mqi,Chandrasekaran:2021hxc,Adami:2024gdx,Freidel:2021cjp,Speranza:2022lxr}. We first relate the two calculations and then examine the additional terms which occur when the displacement itself depends on the geometry.

Write $\langle v,Z\rangle=\epsilon_{IJK}v^I Z^{JK}/2$ for the invariant pairing. Separating $F_{ti}=\dot\omega_i-D_i\omega_t$ in \eqref{eq:pal} and integrating the spatial derivative off $\omega_t$ gives the canonical Hamiltonian before the boundary improvement,
\begin{equation}
 H_{\rm P}=-c\int_\Sigma\left[
 \langle e_t,F_\Sigma-\Lambda e_\Sigma\wedge e_\Sigma\rangle+
 \langle D_\Sigma e_\Sigma,\omega_t\rangle\right]
 +c\int_{\partial\Sigma}\langle e_\Sigma,\omega_t\rangle .
 \label{eq:hp}
\end{equation}
The interior multipliers impose \eqref{eq:spaceform}. In the improved potential the surface term for a spacetime displacement $\xi$ is obtained from $\int_{\partial\Sigma}(\delta Q_\xi-Q_{\delta\xi}-\iota_\xi\theta)$ with the chosen boundary polarization. The subtraction holds the displacement fixed during the variation. For example, a vector vanishing on the cut with unit boost derivative has $Q_\xi=c\mu$ for the normalized binormal, reproducing the charge in \eqref{eq:boostpair}.

For a direct evaluation in the moving frame, vary \eqref{eq:frame}, commute the variation through the derivative along $y$ and use \eqref{eq:tilts}. The curvature contribution to $\delta A$ is $m\cdot{\rm Riem}(\xi,X')\ell=\Lambda Rg$. Including the other components gives
\begin{equation}
 \begin{aligned}
 \delta R&=x_m'+Af+Bg, &\delta W&=b'+B\alpha-A\beta_m,\\
 \delta A&=Ab+D_-\alpha+\Lambda Rg,&
 \delta B&=-Bb+D_+\beta_m+\Lambda Rf .
 \end{aligned}
 \label{eq:deform}
\end{equation}
Substitution in \eqref{eq:omega} gives \eqref{eq:contract} after integrating $x_m'$ and the two tilt derivatives by parts. Thus the Hamiltonian flow of any functional of the cut data is obtained from \eqref{eq:deform} by taking $(b,x_m,f,g)=c^{-1}(H_R,H_W,-H_A,H_B)$, where the subscripts on $H$ denote functional derivatives. For example $H=c\oint FM$ gives
\begin{equation}
 x_m=DF-F',\qquad b=-\Lambda RF,\qquad
 f=-(FAB+x_m')/A,\qquad g=AF .
 \label{eq:Mflow}
\end{equation}
Then $\alpha=\delta R=\delta A=0$, so $\delta J=R\delta W$ and $\delta M=(\partial_y+D)b'-\Lambda Rx_m'$. Inserting \eqref{eq:Mflow} yields the $F$ terms of \eqref{eq:currents}. The $Y$ terms follow from angular transport with the clock part of the charge removed.

Denote the four terms in \eqref{eq:Hrim} by $K[s],T_{\rm ang}[h],P[f],N[g]$ in order. With prescribed smearings the angular generators obey the circle algebra, $\{T_{\rm ang}[h],T_{\rm ang}[k]\}=T_{\rm ang}[[h,k]]$, and $\{T_{\rm ang}[h],Z[z]\}=Z[hz']$ for $Z=K,P,N$. The other nonzero brackets are
\begin{equation}
 \begin{aligned}
 \{P[f],K[s]\}&=P[fs],\qquad \{N[g],K[s]\}=-N[gs],\\
 \{P[f],N[g]\}&=c\oint\left[\frac{(D_+ f)(D_-g)}{R}-\Lambda Rfg\right].
 \end{aligned}
 \label{eq:PN}
\end{equation}
The derivative term comes from the variation of the direction of the normal on the displaced cut. For a useful check on its sign set $w=g/A$ and $t=(g'-Wg)/(RA)$. Varying $N[g]$ at fixed $g$ and using $w'-Dw=Rt$ gives
\begin{equation}
 \frac1c\delta N[g]=\oint\left[-gB\delta\Gamma+
 (t'-Dt+\Lambda Rw)\delta R+w\delta M+t\delta J\right].
 \label{eq:Nvar}
\end{equation}
This reproduces both $\dot R=gB$ and $A\dot\Gamma=D_-(At)+\Lambda gR$.

If the rates $u=(s,h,f,g)$ depend on the solution, put $\mathbf I=c(R,RW,-A,B)$. The one-form of the specified motion and its obstruction to local integrability are
\begin{equation}
 \alpha_u=\oint u\cdot\delta\mathbf I
 =\delta\oint u\cdot\mathbf I-\oint\mathbf I\cdot\delta u,\qquad
 \delta\alpha_u=\oint\delta u_i\wedge\delta\mathbf I_i .
 \label{eq:obstruction}
\end{equation}
The last expression must vanish on allowed variations, and periods must vanish for a single valued generator. A speed $f=f(R)$ by itself contributes $-c\oint f_R\delta R\wedge\delta A$. Adding the boost $s=-Af_R$ cancels this obstruction and gives $H=-c\oint Af(R)$. Equivalently, if the desired radial velocity is given directly, \eqref{eq:lift} supplies the appropriate response. Both examples illustrate why inserting field dependent rates in a charge after variation generally gives a different motion.

We can follow the same issue at the inner edge. For $u=-aR/A$ put $z=(uW+u')/(\ve R)=-aJ/(\ve RA)$. The tangent and opposite normal on the graph are $m_C=m+z\ell$ and $n_C=n+\Lambda uX+zm+(z^2+\Lambda u^2)\ell/2$. Differentiating $X_C=X+u\ell$ and resolving its velocity on this frame gives
\begin{equation}
 \begin{aligned}
 g_C&=g,\qquad x_C=x_m+u\alpha-gz,\qquad
 \dot u=u(\dot R/R-\dot\Gamma)+\dot\ve R/A,\\
 f_C&=f+\dot u+ub-\tfrac12g(z^2+\Lambda u^2)-zx_C,
 \qquad b_C=b-z\alpha-\Lambda ug .
 \end{aligned}
 \label{eq:capmotion}
\end{equation}
Here the one-forms are evaluated on the motion. For a pure relabeling $x_m=Rh$, $b=hW$ at fixed $\ve$, one gets $x_C=\ve Rh$ and $f_C=g_C=0$. More generally the induced cap velocity cannot be specified independently of the outer one. If $G_\ve$ denotes this map at fixed $\ve$, the decomposition of \eqref{eq:split} implies
\begin{equation}
 G_\ve^*\alpha_C=\ve\,\delta_{\rm cl}H+\delta_{\sh}H,\qquad
 \alpha_{\rm ann}=(1-\ve)\delta_{\rm cl}H,\qquad
 \delta G_\ve^*\alpha_C=(\ve-1)\delta_{\sh}\delta_{\rm cl}H .
 \label{eq:flux}
\end{equation}
The cap and annulus can each have a nonintegrable motion while the sum is Hamiltonian. For $N[g]$ the mixed derivative is already present in the $M/A$ term.

For comparison, work in coordinates in which the cut is at fixed $v$ and write
\begin{equation}
 \begin{aligned}
 \dd s^2&=-F\dd t^2-2N\dd t\,\dd v+r^2(\dd y+V\dd t)^2,\qquad r=vR,\\
 \ell_v&=\partial_v,\qquad
 n_v=N^{-1}(\partial_t-V\partial_y-F\partial_v/(2N)).
 \end{aligned}
 \label{eq:Bgrid}
\end{equation}
The $vv$ equation gives $N_v=0$ since $\kappa_v=N_v/N$ and $r_v=R>0$. Computing $-\!n_v\cdot\nabla_y\ell_v$ and using \eqref{eq:vframe} gives $-r^2V_v/(2N)+N'/(2N)=J/r$. The transverse expansion then determines $F$,
\begin{equation}
 \begin{aligned}
 V&=V(1)+\frac{N'}{R^2}(1-v^{-1})+\frac{NJ}{R^3}(v^{-2}-1),\\
 F&=\frac{2N}{R}\big[r_t-(rV)'-N\widetilde B(v)\big],\\
 \widetilde B(v)&=\widetilde B_1+\frac{\Lambda R}2(v^2-1)
   +(J/R^2)'(1-v^{-1})+\frac{J^2}{2R^3}(1-v^{-2}).
 \end{aligned}
 \label{eq:Bsol}
\end{equation}
With $f_N=-\log N$ and $\Pi_v=-2J+rN'/N$, direct evaluation of $Q_{\partial_t}$ gives the oriented difference of fixed-cut charges
\begin{equation}
 H_{\rm cut}=\frac c2\left[\oint
 \left\{r\left[(\partial_t-V\partial_y)f_N+\frac{F_v}{N}\right]-V\Pi_v\right\}
 \right]_-^+ .
 \label{eq:fixed}
\end{equation}
For a moving graph $v=b(t,y)$ the null condition is $F+2N(b_t-Vb')+N^2(b')^2/r^2=0$. The angular velocity relative to its null generator is $V-Nb'/r^2$, which is one of the corrections missed by applying \eqref{eq:fixed} at a time dependent value of $v$.

More generally if $\iota_t$ embeds canonical coordinates in the instantaneous data and $\iota_t^*\Theta=\theta+\delta\chi_t$, substitution in the action yields
\begin{equation}
 H_c=H\circ\iota_t-\Theta(\dot\iota_t)+\partial_t\chi_t,\qquad
 I=I_c+[\chi_t]_{t_i}^{t_f}.
 \label{eq:moving}
\end{equation}
For an integral with endpoints $v_\pm(t)$ the last derivative contains $[k\dot v]_{v_-}^{v_+}$ in addition to the integral of $\partial_t k$. An exact joint $\delta F$ in $\Theta$ is accompanied by $-\partial_t F$ in $H$ and $F\circ\iota_t$ in $\chi_t$, canceling in $H_c$ but leaving the external phase. For \eqref{eq:lift} use $R=F_t(y,R_i)$ and $\Gamma=\Gamma_i/\partial_{R_i}F_t$. With the primitive $c\oint R\delta\Gamma$ one has $\chi_t=c\oint F_t\Gamma_i/\partial_{R_i}F_t$ and $\partial_t\chi_t-\Theta(\dot\iota_t)=-H_v\circ\iota_t$. Thus the Hamiltonian vanishes in the comoving chart as it should. For a compensated bulk diffeomorphism $p$ in \eqref{eq:improve} vanishes along the gauge direction. Two transported primitives can then differ after the compensating action only by a function of time, which cancels in $U_0^\dagger U_F$. An exposed frame change in \eqref{eq:mark} has no such cancellation.

We record two applications where restricting the symplectic form before inverting it matters. First consider the constant mean curvature disk of \cite{AndradeeSilva:2022iic,AndradeeSilva:2023cci} on the common domain with $\Lambda\leq0$, $R=R_0$ fixed and local boosts quotiented. In a cap frame the Palatini primitive equals $c\,\delta\int_\Sigma K\epsilon_\Sigma$ plus the ADM bulk term in \eqref{eq:cap}. The first term is removed by the cap action and a relative collar boost adds $c\oint R_0\delta\beta$, with zero curl. Thus both descriptions give the same reduced form. With $K=-\tau_Y$ and uniformizing coordinates on a unit disk, write the metric as $e^\phi\bar h$ and the trace-free second form as $S_{ij}$, with $\bar h$ flat. If the boundary label is $y=\psi(\theta)$ the constraints read
\begin{equation}
 \bar\Delta\phi+e^{-\phi}|S|_{\bar h}^2
       -(\tau_Y^2/2-2\Lambda)e^\phi=0,\quad
 \phi|_{\partial}=2\log(R_0\psi'),\quad
 S=\operatorname{Re}(q(z)\dd z^2),\quad \partial_{\bar z}q=0 .
 \label{eq:CMC}
\end{equation}
The trace-free part of the variation of the metric is a Lie derivative, whose pairing with the divergence-free tensor reduces to the rim. In polar coordinates $(r,\theta)$ the primitive up to an exact variation is $\oint\widehat\pi\,\delta\psi/\psi'-(c/2)\operatorname{Area}\,\delta\tau_Y$ with $\widehat\pi=-c S_{r\theta}|_{1}$. Regularity of $q$ eliminates the first three real modes of $\widehat\pi$. The null data of this same solution are obtained from the unit outward tangent-normal $U$ on the cap,
\begin{equation}
 A_C=\frac{R_0}{\sqrt2}(K_{mm}+k_g),\quad
 B_C=\frac{R_0}{\sqrt2}(K_{mm}-k_g),\quad
 W_C=R_0 K_{mU},\quad J=R_0[W_C-(\log A_C)'] .
 \label{eq:CMCmap}
\end{equation}
For a noncircular planar ellipse in a Minkowski time slice all the extrinsic momentum data vanish, yet $J=-R_0(\log k_g)'$ is nonzero. This example separates the geometric correspondence of the two symplectic forms from a modewise identification of their currents.

Second, restrict \eqref{eq:deform} to $A=0$ near a uniform marginal rim at fixed return. Put $R_0=L/(2\pi)$, $W_0=\oint W/(2\pi)$. Then
\begin{equation}
 \delta A=\mathcal L_-g,\qquad \mathcal L_\pm=D_\pm R^{-1}D_\pm+\Lambda R,\qquad
 \lambda_j^\pm=\frac{(\ii j\pm W_0)^2+\Lambda R_0^2}{R_0}
 \quad (j\in\Z)
 \label{eq:margop}
\end{equation}
at the uniform solution. Neither operator has a periodic kernel for nonextremal BTZ, so $g=0$ on this locus. The $f$ displacement changes $B$ by $\mathcal L_+f$ and lies in the kernel of the pullback since its contraction is $-c\oint f\delta A$. The other variations satisfy $\delta R=x_m'$ and $\delta W=b'$. Writing $R=R_0\varphi'$, $W=W_0\varphi'+\sigma'$ and substituting in \eqref{eq:omega} gives
\begin{equation}
 \Omega_{\rm marg}=c\oint\delta R\wedge\delta[\sigma+W_0(\varphi-y)],
 \qquad \delta L=\delta W_0=0 .
 \label{eq:margform}
\end{equation}
The constants drop out of this form. In the de Sitter example \eqref{eq:dsmarg} one fixes the ambient null line and removes the rigid first harmonics of $F$, obtaining the same expression with $W_0=0$. At extremal BTZ the constant mode of \eqref{eq:margop} is resonant, so the nonextremal reduction and the determinant calculation below cannot be applied there without modification.

\section{Representations of the algebra of observables}\label{app:C}

\subsection{The projected action and its contact terms}

We derive the short time rule used in \eqref{eq:mid}. For one disk strip the Gaussian from the measure by representing the holomorphic wavefunction $f$ as $\Psi=e^{-|z|^2/2}f$ in the flat area measure with the same constant normalization. The symmetric primitive in \eqref{eq:reducedaction} and the characteristic of a real Hamiltonian are
\begin{equation}
 \theta_{\sh}=\frac{\ii\hbar}2(z\,\dd\bar z-\bar z\,\dd z),\qquad
 \dot z=\frac{\ii}{\hbar}H_{\bar z}.
 \label{eq:character}
\end{equation}
First consider smooth symbols constant in a neighborhood of the boundary. Their Hamiltonian flows $\Phi_t$ preserve area and are complete. Transport the wave along the characteristic with the reduced phase,
\begin{equation}
 (U^{\rm pre}_H(t)\Psi)(\Phi_t z)=
 \exp\left[\frac{\ii}{\hbar}\int_0^t
 (\theta_{\sh}(X_H)-H)(\Phi_u z)\,\dd u\right]\Psi(z).
 \label{eq:pre}
\end{equation}
Differentiation gives $Q^{\rm pre}_H=-\ii\hbar X_H+H-\theta_{\sh}(X_H)$. Acting on a holomorphic wave and removing the Gaussian from the result leaves $H_{\bar z}\partial_z f+(H-\bar z H_{\bar z})f$. In a matrix element against $\bar g$ the derivative in the first term can be integrated by parts. Differentiating the Gaussian cancels the last term, while differentiating $H_{\bar z}$ leaves a local correction. On finitely many disks we therefore have
\begin{equation}
 \cP Q^{\rm pre}_H\cP=T_{H-\Delta H},\qquad
 \Delta=\sum_j\partial_{z_j}\partial_{\bar z_j}
        =\frac{\hbar}{2}\sum_j(\partial_{q_j}^2+\partial_{k_j}^2).
 \label{eq:delta}
\end{equation}
To obtain the positive first moment we multiply each lifted step by $\exp(-\ii\delta t\,\Delta H/\hbar)$ before projecting. The two pieces of \eqref{eq:delta} must be combined at fixed resolution. A source meeting the disk face gives an additional surface integral of $\bar g f H_{\bar z}e^{-|z|^2}(n_1-\ii n_2)/2$ in the same normalization, where $(n_1,n_2)$ is the Euclidean outward normal. We define a bounded measurement reaching the face by a uniformly bounded strong limit of interior symbols after the time limit. There is no assumption of a complete active flow across the face.

For $d_r$ real variables the step between $\bm X$ and $\bm X'$ is now
\begin{equation}
 \int\frac{\dd^{d_r}\bm p}{(2\pi\hbar)^{d_r}}
 e^{\ii\bm p\cdot(\bm X'-\bm X)/\hbar}
 \cP e^{-\ii\delta t\,\Delta H/\hbar} U^{\rm pre}_H(\delta t)\cP,
 \qquad H=H\left(\frac{\bm X'+\bm X}2,\bm p,\cdot\right).
 \label{eq:step}
\end{equation}
To first order this is the identity minus $\ii\delta t\,\widehat H/\hbar$, with \eqref{eq:mid} following from the momentum delta functions. For finite Fourier sums and smooth interior active symbols the second derivative in time is bounded on polarized unit vectors by Cauchy estimates on a slightly larger interior polydisk. The same estimate holds after a fixed number of derivatives in the finitely many Fourier phases of the real momenta. Regard the phases as coordinates of a finite torus and integrate by parts more times than its dimension. The Fourier coefficients of the remainder then have sum norm $O(\delta t^2)$ even if the physical shifts are incommensurate. Telescoping the product on smooth time intervals gives the ordered exponential in operator norm. A bounded strong approximation to a symbol at the face is controlled afterwards by \eqref{eq:duhamel}.

There is an exact change-of-variables identity for the real midpoint prescription. For a time dependent shift $(X,p)\mapsto(X+\alpha,p+\beta)$, integration by parts of $\beta\dot X$ adds the endpoint $[\beta X]$ and gives
\begin{equation}
 H_F'=H_F(X+\alpha,p+\beta)-(p+\beta)\dot\alpha+X\dot\beta .
 \label{eq:shiftham}
\end{equation}
Conjugation by $D=e^{-\ii\beta X/\hbar}e^{\ii\alpha p/\hbar}$ and addition of $\ii\hbar\dot D D^\dagger$ give the same answer. For shifts vanishing at the endpoints the corresponding change of source and action leaves the relative operator unchanged. Differentiation in the regular theory gives the time ordered identity $\av{\mathrm T(\delta I)\mathcal O}=\ii\hbar\av{\mathrm T\delta\mathcal O}$ including the changes of the insertions.

No nonzero additive translation maps a bounded disk onto itself. For a passive coordinate change $z'=z+\xi$ translate the disk as well, use the Gaussian in $z'$ with the old normalization constant, and set
\begin{equation}
 (V_\xi f)(z')=e^{\bar\xi z'-|\xi|^2/2}f(z'-\xi),\qquad
 \xi=(\alpha-\ii\beta)/\sqrt{2\hbar}.
 \label{eq:passive}
\end{equation}
Its modulus squared times the new Gaussian recovers the original integral. Its phase is precisely the change of primitive $(\beta q-\alpha k)/2$ in action units. Replacing the links by $V_{t+\delta t}K_{\delta t}V_t^\dagger$ cancels all interior maps. For a time dependent change the Hamiltonian acquires $\ii\hbar\dot V_tV_t^\dagger$ wherever this derivative exists.

Even away from the boundary we cannot promote this passive covariance to covariance under arbitrary active canonical motions. Take $F$ of \eqref{eq:eigen} vanishing identically for $r\geq r_0<b$ and $G=(z+\bar z)h_1(r)$ with a positive bump supported in $r_0<r<b$. The two classical functions have zero Poisson bracket, but
\begin{equation}
 \bra{l+1}[T_F,T_G]\ket l=
 (f_{l+1}-f_l)\,
 \frac{\int_0^b h_1(r) r^{l+1}e^{-r}\dd r}{\sqrt{m_lm_{l+1}}}\ne0 .
 \label{eq:counter}
\end{equation}
Conjugating a $G$ pulse by the evolution of $F$ therefore changes its quantum matrix element. The contact for such an active variation is $[T_F,T_G]/(\ii\hbar)-T_{\{F,G\}}$. The representation realizes the causal relations \eqref{eq:relative} and the transported changes of variables just derived, without requiring that every classical canonical map be an active quantum symmetry.

There is a useful further check on which products can be used in the same Hilbert space. Suppose we tried to retain the exact mixed current algebra \eqref{eq:algebra} on the first moments of a smooth positive resolution. With $M_n=c\oint e^{\ii ny}M$ and $J_n=c\oint e^{\ii ny}J$ the putative commutator would give
\begin{equation}
 \av{[\widehat M_n,\widehat J_{-n}]}=
 \hbar\left(2n\av{\widehat M_0}+2\pi c n^3\right).
 \label{eq:centraltest}
\end{equation}
On a common invariant domain use $\widehat M_n^\dagger=\widehat M_{-n}$ and similarly for $J$. Applying twice the elementary bound $2|\ip uv|\leq\norm u^2+\norm v^2$ with a positive conversion factor $\alpha$ gives, for a unit vector $\Psi$,
\begin{equation}
 \begin{aligned}
 \sum_{1\leq|n|\leq N}\left(\norm{\widehat J_n\Psi}^2+
       \alpha^2\norm{\widehat M_n\Psi}^2\right)
 &\geq 2\alpha\hbar\sum_{n=1}^N
 \left|2n\av{\widehat M_0}+2\pi c n^3\right|
 \sim\alpha\pi c\hbar N^4 .
 \end{aligned}
 \label{eq:centralbound}
\end{equation}
On the other hand \eqref{eq:contact} bounds the left side by the expectation of the sum of the measured squared moduli, which by Parseval is bounded by $2\pi c^2\av{T_{\oint(J^2+\alpha^2 M^2)}}$. The latter is finite on our label domain. Thus an exact current representation with its central terms, such as one might seek by quantizing the projective orbits directly, requires a different prescription for the composite observables. Its resolution of the identity cannot be inserted into \eqref{eq:uncut}. This distinction is also relevant to comparisons with group theoretic quantization at fixed metric~\cite{AndradeeSilva:2023okr}.

One can track the obstruction more explicitly in an auxiliary AdS representation with the exact current commutators. Suppose two commuting unitary positive energy vacuum modules $a_n,b_n$ exist, each with central charge $C_{\rm Vir}=12\pi c/(\hbar\kappa)$, and quotient their null vectors. The oppositely oriented choice of modes
\begin{equation}
 \widehat J_n=\hbar(a_n-b_{-n}),\qquad
 \widehat M_n+\pi c\,\delta_{n0}=\hbar\kappa(a_n+b_{-n})
 \label{eq:auxvir}
\end{equation}
reproduces \eqref{eq:centraltest}. Indeed the two central terms for $\widehat J$ cancel, while the mixed bracket adds them and the shift of $\widehat M_0$ converts $n^3-n$ to $n^3$. This is a separate representation of the current algebra. The price of using it to construct a geometric square is already visible at uniform $R=r$, where
\begin{equation}
 \oint\frac{-AB}{R^2}=-\frac1{r^2}\oint M+\frac1{2r^4}\oint J^2-\pi\Lambda .
 \label{eq:currentgeom}
\end{equation}
Set $\alpha_0=\hbar/(2\pi c)$, $E=a_0+b_0$ and $d_n=C_{\rm Vir}(n^3-n)/12$. Truncate the Fourier series of $J$ at $|n|=N$. In $\oint\widehat J_{\leq N}^2/(2\pi\alpha_0^2)$ put every positive frequency of each module to the right. The commutators yield a subtraction $\sum_{n=1}^N(2nE+2d_n)$ and the remainder is
\begin{equation}
 (a_0-b_0)^2+2\sum_{n=1}^N(a_{-n}a_n+b_{-n}b_n)
       -2\sum_{n=1}^N(a_nb_n+a_{-n}b_{-n}).
 \label{eq:pairterm}
\end{equation}
Subtracting just the vacuum expectation would miss the operator $N(N+1)E$. Even after both subtractions the last sum creates mutually orthogonal opposite-chirality pairs of squared total norm $4\sum_{n=1}^N d_n^2\sim C_{\rm Vir}^2 N^7/252$ on the vacuum. Smearing under the auxiliary evolution generated by $\widehat M_0$ with a smooth compactly supported time profile $f$ replaces this vacuum norm squared by $4\sum_n d_n^2|\widetilde f(2\kappa n)|^2$, which converges by rapid decay. Such time smearing is an additional operation and gives no equal-cut identity for \eqref{eq:contact}.

For $\Lambda>0$ the two projective components are exchanged by adjunction. If one assumes a common invariant domain with polynomially bounded mode norms on each vector and a unitary integrated zero-mode flow, conjugating $\widehat M_n\pm\ii\sqrt{\Lambda}\widehat J_n$ by $\exp(\ii t\widehat M_0/\hbar)$ multiplies these combinations by $e^{\pm\sqrt{\Lambda}nt}$. Applying the polynomial bound to vectors translated by both signs of a fixed time forces exponential decay of the original mode norms in both directions. This contradicts \eqref{eq:centraltest}. The domain and the finite current flow are essential to this obstruction. Neither is required to define the measured de Sitter observables of Section~\ref{sec:labels}.

\subsection{Sharp preparations, weak closure and unitary evolution}

Here we justify the common norm used in passing from \eqref{eq:uncut} to \eqref{eq:sharp}. First take a finite word acting on a finitely supported sharp vector and replace every occupied point by a translated normalized bump. Choose the widths small enough that distinct input centers have disjoint bumps, and likewise for distinct output centers, retaining the same bump for coincident outputs. Continuity of the coefficients implies $\norm A_{\rm d}\leq\norm A_{\rm reg}$ in the limit. Conversely the subgroup of $\R$ generated by the finitely many shifts is a free abelian group of finite rank. Let $F_N$ be integer cubes in a basis of that group, with $F_N^\circ$ the points $h$ for which $h-s\in F_N$ for every active $s$. Apply the discrete norm bound to $\sum_{g\in F_N}\ket{x+g}\Psi(x+g)$, retain only the outputs at $x+h$ with $h\in F_N^\circ$, and integrate over $x$. Translation invariance gives
\begin{equation}
 |F_N^\circ|\,\norm{A\Psi}^2\leq |F_N|\,\norm A_{\rm d}^2\norm\Psi^2 .
 \label{eq:cubes}
\end{equation}
The ratio $|F_N^\circ|/|F_N|$ tends to one, proving equality of norms and hence the claimed extension to $\cA$.

The operator topology is significant even in the regular realization alone. Put $V_t=e^{\ii t x}$. For any word in the norm closure take a countable union of the shifts of finite approximants. By simultaneous recurrence on finite tori one can choose $t_k\to\infty$ with $e^{\ii t_k s}\to1$ for every such shift. It follows that $\norm{V_{t_k}^\dagger A V_{t_k}-A}\to0$, also after compression by $P_d$. Yet $V_{t_k}\to0$ weakly by the Riemann--Lebesgue lemma. If $A$ were compact, $A V_{t_k}\Psi$ would tend to zero in norm for every $\Psi$, forcing $A=0$. Rank-one real clock kernels are supplied by the weak closure in \eqref{eq:factors}. Their strong approximation by histories gives no estimate in trace norm.

For the differential evolution \eqref{eq:generator}, let $\Pi_m$ cut off the Fourier transform in $x$ at $|k|\leq m$ and solve the bounded evolution with $\Pi_m\widehat H\Pi_m$. The projection commutes with $\partial_x$. Differentiating the norm of the solution and its first two derivatives, the leading term cancels by symmetry while the commutators contain at most two derivatives of the vector and three of the coefficients. On a bounded time interval this gives
\begin{equation}
 \norm{\Psi_m(t)}_{H_x^2}\leq e^{C|t-t_i|}\norm{\Psi_i}_{H_x^2},
 \qquad
 \norm{\Pi_m\widehat H\Pi_m-\widehat H}_{H_x^2\to L^2}\leq C'/m .
 \label{eq:H2}
\end{equation}
The second estimate follows from the Fourier tail inequality applied to the input and to $\widehat H\Psi$. Duhamel's formula makes the propagators Cauchy on $H_x^2$ and hence strongly convergent on $\cH$. Reversing time gives the inverse. For autonomous coefficients the invariant dense domain $H_x^2$ is a core, and the adjoint domain consists of the $L^2$ vectors for which the displayed differential expression is distributionally in $L^2$. The same evolution is obtained by replacing $p_x$ in the symmetric product by $\hbar\sin(\delta p_x/\hbar)/\delta$ and sending $\delta$ to zero on regular vectors. This last assertion concerns a strong limit and does not define a momentum on the sharp Hilbert space \cite{Stone:1932UnitaryGroups,ReedSimon80}.

\subsection{An observable of four marked generators}\label{app:four}

The length measurements used in Section~\ref{sec:clock} commute with the entire shape algebra. To see the shape of the disk in a measurement we can instead compare four null directions, with the virtue that an overall choice of frame drops out. The following construction also gives a test of the joint range of the two projective sectors at finite length.

Let $u_\pm(y_0,y)$ be the solutions of $u_\pm''=T_\pm u_\pm/2$ which vanish at $y_0$ with unit derivative. In the coordinates \eqref{eq:Sch} they are
\begin{equation}
 u_\pm(y_0,y)=
 \frac{2\sin[(\phi_\pm(y)-\phi_\pm(y_0))/2]}
      {\sqrt{\phi_\pm'(y)\phi_\pm'(y_0)}} .
 \label{eq:fundamental}
\end{equation}
For $y_0<y<y_0+2\pi$ these functions are positive on the real degree-one AdS component. On the de Sitter neighborhood of the circle they are conjugate with no intermediate zeros, provided the celestial loop stays simple. Thus $U_0=u_+u_->0$ in either case. Choose a continuous logarithm starting at zero in the ratio below and put
\begin{equation}
 d_{y_0}(y)=\int_{y_0}^y R(y')\,\dd y'+\frac1\kappa\log\frac{u_-}{u_+},
 \qquad W_* = U_0\,d_{y_0}' .
 \label{eq:arcdist}
\end{equation}
The second term is real also for imaginary $\kappa$. Using the Wronskian in the derivative, followed by the two Hill equations, gives
\begin{equation}
 W_*=RU_0+\kappa^{-1}(u_+u_-'-u_+'u_-),\qquad
 W_*'=R'U_0+RU_0'-JU_0=RU_0\big[(\log U_0)'-D\big].
 \label{eq:wronsk}
\end{equation}
At each end $W_*$ vanishes quadratically with leading coefficient $R$, and for the round solution it equals $RU_0$ throughout. Suppose it first ceased to be positive in the interior along a regular path from the circle. At a first minimum both $W_*$ and $W_*'$ would vanish, fixing the sum of the two logarithmic derivatives to $D$ and their difference, in the order $+,-$, to $\kappa R$. At this point
\begin{equation}
 W_*''=RU_0\left[M-D'-\tfrac12D^2-\tfrac12\kappa^2 R^2\right]
       =RU_0\,AB<0 .
 \label{eq:minimum}
\end{equation}
This excludes such a minimum. The continuous branch of the logarithm returns to zero at the end of the circuit by deformation from the round solution, so $d_{y_0}$ increases strictly from zero to $L$.

For four cyclically ordered labels put $u_{ij}^\pm=u_\pm(y_i,y_j)$ on the forward arc, and define the logarithms of the projective cross ratios by
\begin{equation}
 \mathcal O_\pm=\log\frac{u_{12}^\pm u_{34}^\pm}{u_{13}^\pm u_{24}^\pm},\qquad
 \frac{\mathcal O_- -\mathcal O_+}{\kappa}=
 d_{y_1}(y_2)-d_{y_1}(y_3)+d_{y_4}(y_3)-d_{y_4}(y_2).
 \label{eq:ratio}
\end{equation}
In the last two terms we follow the arc through the origin of the next period. The complementary arcs give the same $u_{ij}$ and the ordinary arc lengths cancel. The first difference lies in $(-L,0)$ and the second in $(0,L)$. Therefore the allowed configurations obey
\begin{equation}
 |\mathcal O_- -\mathcal O_+|<\sqrt{-\Lambda}\,L\quad(\Lambda<0),
 \qquad
 |\operatorname{Im}\mathcal O_+|<\tfrac12\sqrt{\Lambda}\,L\quad(\Lambda>0).
 \label{eq:ratiobound}
\end{equation}
At zero curvature the divided difference gives $|\delta_F\log\mathcal X|<L/2$, where $\mathcal X$ is the flat cross ratio and $\delta_F M=\cL_M F=J$. For fixed separated marks there is a uniform margin on the compact family in Section~\ref{sec:labels}. The two order inequalities for each real combination pass through the positive map $T$. Although the two projective potentials have commuting classical brackets in \eqref{eq:chiral}, arbitrary independent choices of their cross ratios would fail this geometric test.

For an example of a quantum response, take AdS and write $g_{n,a}=\sum_i e_{n,a}(y_i)\partial_{\phi_i}\mathcal O|_{\phi=y}$ with $a=c,s$ denoting cosine and sine. Use $h_{n,a}$ for a second quartet. Since $\dd\Phi_0=\one$ in \eqref{eq:shapechart} and $\mathcal D_0\cos ny=-(n^3-n)\sin ny$, the first variation for chirality $\epsilon=\pm1$ is
\begin{equation}
 \mathcal O^\epsilon=\mathcal O_0+
 \sum_{n\geq2}\left[g_{n,c}u_{n,c}+g_{n,s}u_{n,s}
 +\frac{\epsilon\kappa}{c(n^3-n)}
   (g_{n,s}p_{n,c}-g_{n,c}p_{n,s})\right]+O(\delta_s^2).
 \label{eq:ratiolinear}
\end{equation}
The remainder is uniform for separated marks. Write $\Delta_0(b)=m_1(b)/m_0(b)=1-b/(e^b-1)$ and use the same $b_n$ in the two real slots at frequency $n$. Applying \eqref{eq:diskshift} in the constant shape vector then gives
\begin{equation}
 \av{[T_{\mathcal O^\epsilon},T_{\mathcal O'^{\epsilon'}}]}=
 \frac{\ii\hbar\kappa(\epsilon+\epsilon')}{c}
 \sum_{n\geq2}\frac{\Delta_0(b_n)}{n^3-n}
       (g_{n,c}h_{n,s}-g_{n,s}h_{n,c})+O(\delta_s^3).
 \label{eq:ratioresponse}
\end{equation}
For $(0,\pi/2,\pi,3\pi/2)$ the derivative vector is $(-1,1,-1,1)/2$. Rotating this quartet by $\pi/4$ to obtain the second gives $4(-1)^j/\pi$ for the determinant in parentheses at $n=2+4j$ and zero otherwise. The alternating terms decrease strictly, and $\Delta_0(b_n)\sim\delta_s^2e^{-2\tau n}/(4\hbar)$ at small width. This gives a nonzero equal-chirality response at fixed $\GN,\hbar$. It probes a relative change of the directions of the marked rays without exciting a local polarization on the null sheet.

\section{Fluctuations about the classical solution}\label{app:D}

\subsection{The constrained saddle and the integration over a common frame}

For a regulated set of Darboux coordinates the second variation of $\int(p\dot q-H)\dd t$ gives the operator
\begin{equation}
 \mathbb K=
 \begin{pmatrix}
 -H_{qq}&-\partial_t-H_{qp}\\
 \partial_t-H_{pq}&-H_{pp}
 \end{pmatrix}.
 \label{eq:hessian}
\end{equation}
The boundary conditions pair the two branches of the reflected history. With the same boundary conditions in numerator and denominator, the Gaussian average of $e^{\ii j\cdot\delta\phi}$ gives $\exp[-\ii\hbar j\mathbb K^{-1}j/2]$ on the complement of the kernel. A missing radiative block contributes the empty determinant one. This statement leaves untouched the integral over the remaining boundary values. In particular at zero Hamiltonian the real midpoint kernel is a delta function, and trying to evaluate its diagonal still fails.

To impose a fixed circumference let $q=q_{yy}$ in the following variation. Since $L=\oint\sqrt q$, its first and mixed second derivatives are
\begin{equation}
 \delta L=\frac12\oint\frac{\delta q}{\sqrt q},\qquad
 \delta'\delta L=\oint\left(\frac{\delta'\delta q}{2\sqrt q}
                 -\frac{\delta q\,\delta' q}{4q^{3/2}}\right).
 \label{eq:lengthsecond}
\end{equation}
Represent the restriction to $s_0$ by $\int\dd\zeta\,e^{-\nu(s-s_0)}/(2\pi)=\delta(s-s_0)$ with $\nu=1-n+\ii\zeta$. At $\zeta=0$ the coefficient of $\delta^2s$ from the multiplier cancels that of the defect \eqref{eq:cone}. The mixed quadratic term is $2\delta\nu\,\delta s$. If a family of stationary solutions at the same sources possesses a zero vector $\partial_s\phi_s$ normalized by $\delta s=1$, and its normalized coordinate is $z=\mathcal J\delta s$, the mixed matrix element is $1/\mathcal J$. Integrating $z$ and the Fourier multiplier gives $\mathcal J$ in the measure. A generic variation of the BTZ radius at fixed thermal potentials is not such a zero vector. In particular, rescaling $g$ by a constant leaves $R_{\mu\nu}$ unchanged and changes $2\Lambda g_{\mu\nu}$ at nonzero $\Lambda$.

The residual frame integrals can be checked directly at the uniform marginal rim. A relabeling $\eta$ and boost $\omega$ preserving $R,B,W$ obey $R\eta'=0$, $B(\eta'-\omega)=0$ and $W\eta'+\omega'=0$. With $B\ne0$ only a rigid rotation survives. Integrating a periodic delta function of the sum of the $n$ angles with normalized Haar measure $\prod_j\dd\alpha_j/(2\pi)$ gives one by Fourier expansion. If both expansions vanish there is also a constant boost stabilizer and its noncompact gauge volume requires a separate quotient.

The local characteristic displacement in \eqref{eq:margop} gives another useful determinant check. Fix $B$ by the $f$ shifts at nonextremal BTZ, put $v_0=R_0/\mathcal R>|W_0|$ and cut off the real modes symmetrically at $N$. The absolute gauge derivative is
\begin{equation}
 |\det\mathcal L_+|_N=
 R_0^{-(2N+1)}(v_0^2-W_0^2)
 \prod_{j=1}^N[j^2+(v_0+W_0)^2][j^2+(v_0-W_0)^2].
 \label{eq:fp}
\end{equation}
After stripping $R_0^{-(2N+1)}\prod_{j=1}^N j^4$ the limit is
$\sinh[\pi(v_0+W_0)]\sinh[\pi(v_0-W_0)]/\pi^2$ by Euler's product. The same factor occurs inversely in the Liouville density when expressed in the constraint and gauge coordinates $(-cA,B)$. Indeed their Poisson block on the constraint surface has off-diagonal entries $-\mathcal L_+^t,\mathcal L_+$ up to the ordering of the coordinates. Its determinant to power $1/2$ is precisely \eqref{eq:fp}, and taking the Schur complement on the remaining coordinates gives its reciprocal in the volume form. They cancel at finite $N$. For an artificial seam the corresponding real Gaussian identity is
\begin{equation}
 \det\mathbb K=\det\mathbb K_{bb}\,
  \det(\mathbb K_{ee}-\mathbb K_{eb}\mathbb K_{bb}^{-1}\mathbb K_{be})
 \label{eq:schur}
\end{equation}
for a nonsingular common boundary block $bb$ and exterior block $ee$. The boundary integration supplies the first factor to power $-1/2$ and the effective exterior integral supplies the second to the same power. A complex ghost supplies power $+1$. Counting separate seam determinants after this integration would change the gluing prescription.

In a covariant gauge the principal symbols provide a local check. The de Donder ghost operator is $-\nabla^2\delta^\mu{}_\nu-R^\mu{}_\nu$, and the six real metric components and three complex ghosts give $-6/2+3=0$ for the local polarization count. Curvature couplings and boundary conditions remain in the full determinant. On a smooth closed three-manifold the interior heat trace of a Laplace type operator has powers $t^{-3/2+j}$ for integer $j\geq0$. The local conical excess along a regular closed fixed curve has powers $t^{-1/2+j}$ from the tangential heat kernel~\cite{Vassilevich:2003xt,Solodukhin:2011gn,Fursaev:1995ef}. Neither contains a $t^0$ term, although the leading length divergence renormalizes the length coupling. True boundaries and the removal of zero modes can change this argument. Thus a logarithm in a particular ensemble must be computed with its actual boundary and zero mode integrals.

\subsection{The smooth solid torus and the choice of ensemble}

On the Euclidean hyperbolic saddle decompose the metric perturbation into its transverse traceless, trace and pure diffeomorphism parts. Dividing by the gauge orbit volume gives a Jacobian
$\big[\det'_{1,T}(-\nabla^2+2/\mathcal R^2)\det'_0(-\nabla^2+3/\mathcal R^2)\big]^{1/2}$. With the usual rotation of the conformal contour, the trace Gaussian cancels the scalar factor in this parametrization~\cite{Giombi:2008vd,David:2009xg}. The Einstein determinant is therefore \cite{Giombi:2008vd,David:2009xg,Vassilevich:2003xt}
\begin{equation}
 Z_{\rm 1\,loop}=
 \left[\frac{\det'_{1,T}(-\nabla^2+2/\mathcal R^2)}
             {\det'_{2,TT}(-\nabla^2-2/\mathcal R^2)}\right]^{1/2}.
 \label{eq:det}
\end{equation}
The primes refer to kernels treated by a quotient or by collective coordinates. Throughout we absorb the identity image of the heat trace into local renormalized couplings.

For completeness let the Euclidean quotient have multiplier $q=e^{-\ell_0+\ii\theta}$, $\ell_0>0$, and put $\mathcal R=1$ temporarily. The nonidentity images of the transverse spin $j=1,2$ heat kernel, including both orientations, give~\cite{Giombi:2008vd,David:2009xg}
\begin{equation}
 K_j(t)=\sum_{p=1}^\infty
 \frac{\ell_0\cos(pj\theta)}{\sqrt{4\pi t}\,|\sin[p(\theta+\ii\ell_0)/2]|^2}
 \exp\left[-\frac{p^2\ell_0^2}{4t}-(j+1+\mu_j^2)t\right],
 \qquad (\mu_1^2,\mu_2^2)=(2,-2).
 \label{eq:images}
\end{equation}
The proper time integral of $(K_2-K_1)/(2t)$ uses
$\int_0^\infty t^{-3/2}e^{-a^2/(4t)-b^2t}\dd t=2\sqrt{\pi}\,e^{-ab}/a$ for $a,b>0$. The corresponding $b$ is one for the tensor and two for the vector. Using $4|\sin[p(\theta+\ii\ell_0)/2]|^2=e^{p\ell_0}|1-q^p|^2$ we find
\begin{equation}
 \begin{aligned}
 \log Z_{\rm 1\,loop}
 &=\sum_{p=1}^\infty
 \frac{q^{2p}+\bar q^{2p}-|q|^{2p}(q^p+\bar q^p)}{p|1-q^p|^2}\\
 &=\sum_{p=1}^\infty\frac1p
 \left(\frac{q^{2p}}{1-q^p}+\frac{\bar q^{2p}}{1-\bar q^p}\right)
 =-\sum_{m=2}^\infty\log|1-q^m|^2 .
 \end{aligned}
 \label{eq:product}
\end{equation}
Interchanging the thermal and spatial cycles relative to thermal AdS and continuing the angular potential sends $q,\bar q$ to $e^{-x_+},e^{-x_-}$, respectively. This yields \eqref{eq:Zbtz}. The projective vacuum modes have already been excluded in \eqref{eq:product}, so no second horizon character is to be appended.

For one chirality the combination in \eqref{eq:thermal} is
\begin{equation}
 \mathcal D_1(x)+x\mathcal D_1'(x)=
 -\sum_{m=2}^\infty\left[\log(1-e^{-mx})+\frac{mx}{e^{mx}-1}\right].
 \label{eq:chirent}
\end{equation}
When $x$ is small the Dedekind transformation of the product starting at one gives a term $\pi^2/(6x)+\tfrac12\log(x/(2\pi))-x/24$ in its negative logarithm, up to exponentially small corrections. Removing the first factor adds $\log(1-e^{-x})$. Thus
\begin{equation}
 \begin{aligned}
 \mathcal D_1(x)&=\frac{\pi^2}{6x}+\frac32\log x-\tfrac12\log(2\pi)
             -\frac{13x}{24}+O(x^2),\\
 \mathcal D_1(x)+x\mathcal D_1'(x)
 &=\tfrac32\log x+\tfrac32-\tfrac12\log(2\pi)+O(x).
 \end{aligned}
 \label{eq:soft}
\end{equation}
The inverse power is linear in the original thermal period and cancels in the entropy. The soft logarithm applies to the approach to extremality through nonextremal saddles~\cite{Kolanowski:2024zrq}. It does not evaluate a path integral at exactly zero temperature or determine which saddle dominates there.

Now invert the two Laplace transforms per unit $e_+,e_-$. Suppressing the sign label and putting $K=K_{\rm th}$ in the next few formulas, the chiral exponent is $\Phi=be+K/b$. Its saddle and Gaussian width on the imaginary contour are
\begin{equation}
 b_*=\sqrt{K/e},\qquad
 \Phi_*=2\sqrt{Ke},\qquad
 \Phi''_*=\frac{2K}{b_*^3},\qquad
 (2\pi\Phi''_*)^{-1/2}=\frac{K^{1/4}}{2\sqrt{\pi}\,e^{3/4}} .
 \label{eq:saddle}
\end{equation}
Here $e$ in the denominator is the chiral energy. Evaluating the smooth determinant at the saddle to this order gives
\begin{equation}
 \rho(e_+,e_-)\simeq
 \frac{8\GN\hbar\,\mathcal R^2}{(r_+^2-r_-^2)^{3/2}}\,
 \exp[s_H+\mathcal D_1(x_+)+\mathcal D_1(x_-)] .
 \label{eq:micro}
\end{equation}
The density per unit $M_B,J_B$ acquires the constant $\mathcal R/(2\hbar^2)$. At fixed $K$ and spin fraction bounded away from extremality this is the $-3\log s_H$ term of the fixed-charge calculation~\cite{Carlip:2000nv,Cardy:1986ie,Sen:2012dw,Das:2001ic,Strominger:1997eq}. Taking $c_{\rm BH}$ large at fixed geometry instead scales $e_\pm$ and $K$ together and gives $-\log c_{\rm BH}$ in the same dimensionless cells.

To see the effect of summing over the angular momentum at fixed $E=\mathcal R M_B/\hbar$, put $e_\pm=(E\pm j)/2$, so $\dd e_+\dd e_-=\dd E\dd j/2$. Expanding about the maximum at zero spin,
\begin{equation}
 s_M=2\sqrt{2KE},\qquad
 s(E,j)=s_M\left[1-\frac{j^2}{8E^2}+O(j^4/E^4)\right],\qquad
 \av{j^2}_E\simeq\frac{4E^2}{s_M}.
 \label{eq:spin}
\end{equation}
The mean deficit $\av{s_M-s}_E$ is $1/2$ to this order. A unit-spacing spin sum at large width contributes $+\tfrac32\log s_M$ at fixed $K$ and leaves $-\tfrac32\log s_M$ in the mass density. Direct inversion of $\exp(2K/b)$ gives the same prefactor $(2K)^{1/4}/(2\sqrt{\pi}\,E^{3/4})$.

Changing the variable of each chiral density in \eqref{eq:saddle} to $s_\pm$ gives
\begin{equation}
 e^{-s_\pm}\rho_\pm(e_\pm)\dd e_\pm
 \simeq e^{\mathcal D_1(x_\pm)}\frac{\dd s_\pm}{\sqrt{2\pi s_\pm}},
 \qquad \left|\frac{\partial(s_+,s_-)}{\partial(s,u)}\right|=\frac s2,
 \qquad j=\frac{s^2u}{4K}.
 \label{eq:Jacobian}
\end{equation}
These identities give \eqref{eq:weighted}. Equivalently, at fixed spin the first law requires $(\partial M_B/\partial s)_{J_B}=\hbar\kappa_H/(2\pi)$, which grows linearly with $s$ at large radius away from extremality. The logarithm changes by one unit on passing from a fixed mass cell to a fixed circumference cell.

\begin{table}[ht]
\centering
\caption{Large nonextremal BTZ saddles at fixed $\GN,\hbar,\mathcal R$. Each entry refers to the entropy or the logarithm of the density in the indicated variables. The last row uses the extra smoothed counting prescription of \eqref{eq:example}.}
\label{tab:logs}
\small
\begin{tabular}{@{}ll@{}}
\toprule
Quantity held fixed or integrated & Result through logarithmic order\\
\midrule
Thermal period and angular potential & $s_H+O(\sum_\pm x_\pm e^{-2x_\pm})$\\
Mass and angular momentum & $s_H-3\log s_H+O(1)$\\
Mass, summed over angular momentum & $s_M-\tfrac32\log s_M+O(1)$\\
Unit $s$ cell at fixed spin & $s-2\log s+O(1)$\\
Unit $s$ cell with $|u|\leq u_0<1$ & $s+\log[\arcsin(u_0)/\pi]+o(1)$\\
Weighted count up to the inward clock cutoff & $\av{s}_d+\log s_*+O(1)$\\
\bottomrule
\end{tabular}
\end{table}

For positive curvature a different comparison is furnished by the round Euclidean three-sphere \cite{Anninos:2020hfj,Gibbons:1976ue}. Its volume is $2\pi^2\mathcal R^3$ and its scalar curvature is $6/\mathcal R^2$, so $-I_E/\hbar=2\pi\mathcal R/(4\GN\hbar)\equiv s_0$. With the sphere normalization of \cite{Anninos:2020hfj}, the six residual isometries of $\mathrm{SO}(4)$ contribute an inverse group volume scaling as $s_0^{-3}$. The normalization can be read from
\begin{equation}
 \left|\sqrt{4/z}\sin(\pi/z)\right|^2
 =\frac{4\pi^2}{|z|^3}\,[1+O(|z|^{-2})],\qquad
 z=2+\frac{\ii s_0}{2\pi},
 \label{eq:sphere}
\end{equation}
which gives $s_0-3\log s_0+5\log(2\pi)$ through one loop in that convention. The sphere integral includes the group volume and edge contributions. The circumference of the embedded marginal disk at the same couplings was already fixed by \eqref{eq:dsmarg}. In flat space the absence of a contractible marginal curve prevents an analogous comparison without additional quotient data.

\section{Gravitational amplitudes at fixed and fluctuating length}\label{app:E}

\subsection{Clock readings in a wave packet}

For the weighted clock there is a direct analogue of the resolvent calculation in Section~5.2 of \cite{Chandrasekaran:2026uzk}. Given a normalized vector $\Omega$, minimize $\norm{\Psi-\Omega}^2+\ip\Psi{\widehat T\Psi}/b$ over $\Psi$ without imposing a second normalization, where $b>0$ has units of length. Pointwise minimization and the scalar inequality $tb^2/(b+t)^2\leq b/4$ give
\begin{equation}
 \Psi_b=b(b+\widehat T)^{-1}\Omega,\qquad
 \norm{\Omega-\Psi_b}\leq\frac{\norm{\widehat T}}{b+\norm{\widehat T}},
 \qquad \norm{(1-P_d)\Psi_b}^2\leq\frac{b}{4d}.
 \label{eq:resolvent}
\end{equation}
Since the symbols of the two factors in the inverse identity depend only on position, every nonconstant term in their Moyal product vanishes. The ordinary inverse is exact at finite $\hbar$. There is no auxiliary focusing cutoff to remove.

We can exhibit the fluctuations due to the marking by setting $m_j=\oint h^j/(2\pi)$ in this paragraph, so $m_1=0$. Expanding the normalized ratio $\av{e^{2h}}_y/\av{e^h}_y^2$ of angular averages gives
\begin{equation}
 2\pi I=1+m_2+m_3+\tfrac7{12}m_4-\tfrac54m_2^2+O(\norm h_\infty^5).
 \label{eq:fluct}
\end{equation}
Write $Y_j=\tanh X_j$ and $t_k=\mathbb E(Y_j^k)$ under the product measure. Orthonormality gives $m_2=\sum_j\epsilon_j^2 Y_j^2/(2\pi)$ and the odd orders vanish upon averaging. Thus at fixed length
\begin{equation}
 \frac{\mathbb ET}{U}=1+\frac{t_2}{2\pi}\sum_j\epsilon_j^2+O(\delta_h^4),
 \qquad
 \frac{\Var T}{U^2}=\frac{t_4-t_2^2}{(2\pi)^2}\sum_j\epsilon_j^4+O(\delta_h^6).
 \label{eq:variance}
\end{equation}
These are expansions in the preparation width. Assigning them a loop order would require a prescription for its dependence on $\hbar$. When length fluctuates independently one has the exact identity $\Var T=a^2[\mathbb E(I^2)\Var L+(\mathbb EL)^2\Var I]$. As a one-mode check, $h=t\cos(ny)$ gives $T/U=I_0(2t)/I_0(t)^2$ in terms of the modified Bessel function. At the same amplitude the answer is independent of the mode number and increases with $|t|$ by strict log convexity.

The distribution of $I$ for positive profile width is absolutely continuous. To see this, condition on all but one real Fourier coefficient. As a function of the remaining coefficient the ratio of angular means is real analytic. Continuing the coefficient along the real axis to large positive values concentrates the normalized exponential at the finitely many maxima of that harmonic, making $I$ unbounded. It follows that the function is nonconstant even on the admitted interval. On the countably many monotone intervals away from its isolated critical points it sends an absolutely continuous law to an absolutely continuous law. Integrating out the other coefficients proves the claim. In particular angular truncation does not leave a finite probability on a clock threshold even at sharp incident length.

We next derive \eqref{eq:small} without expanding in the widths \cite{Lifshits:1997LowerTail,Aurzada:2008SmallDeviations,Rozovsky:2016FastDecay,Rozovsky:2016Power,LiShao01}. Applying the mean value theorem to $e^{h(y)}-e^{h(y')}$ for two independent uniformly distributed angles bounds its variance from above and below. Explicitly,
\begin{equation}
 e^{-4H_h}m_2\leq
 2\pi I-1=\frac{\Var_y(e^h)}{\av{e^h}_y^2}
 \leq e^{4H_h}m_2,\qquad
 m_2=\frac{\delta_h^2}{2\pi}\sum_{n\geq1}
 e^{-2\tau n}(Y_{n,c}^2+Y_{n,s}^2).
 \label{eq:smallbound}
\end{equation}
The density of $Y$ is proportional to $e^{-(\operatorname{arctanh}Y)^2/2}/(1-Y^2)$ on $(-1,1)$, hence bounded and positive near zero. Put $N=t/(2\tau)+O(1)$ with $t=\log(1/\delta)$. The event $2\pi I-1\leq\delta$ restricts the first $N$ pairs to an ellipsoid of squared rescaled radius $C\delta$. Multiplying its volume by the density bound gives
\begin{equation}
 p_d\leq C_1^{2N}\,\frac{\pi^N(C\delta)^N}{N!}\,e^{\tau N(N+1)} .
 \label{eq:ellipsoid}
\end{equation}
For a lower bound take the constant offset in $N$ large enough that the deterministic tail in the sufficient inequality costs at most half the allowed amount. Require $|Y_{n,c}|,|Y_{n,s}|\leq c_1\sqrt{\delta/N}\,e^{\tau n}$ in the first $N$ pairs. The largest of these bounds is $O(N^{-1/2})$, so the density is uniformly bounded below on the resulting rectangle and
\begin{equation}
 p_d\geq(c_2\delta/N)^N e^{\tau N(N+1)} .
 \label{eq:rectangle}
\end{equation}
Both logarithms equal $-Nt-N\log N+\tau N(N+1)+O(N)$ by Stirling's formula, proving \eqref{eq:small}. The second term in that formula would be missed by holding the number of angular modes fixed as the threshold approaches its minimum.

A length-changing preparation gives a further check of \eqref{eq:uncut}. On one shape disk choose the operator $X_+=D_s W(x)T_{z h_1(|z|^2)}$, where the real window $W$ has support disjoint from its translate by $s$ and is one on the incoming packet. The Hamiltonian is $g(t)(X_++X_+^\dagger)$ with $g$ real. Since the window prevents a second forward step, only two channels occur for a vacuum input. Their transition amplitude follows by integrating the two-dimensional Hamiltonian,
\begin{equation}
 \begin{aligned}
 a_0&=\frac{\int_0^b h_1(r)r e^{-r}\dd r}{\sqrt{m_0(b)m_1(b)}},
 \qquad \theta=\frac{a_0}{\hbar}\int g(t)\dd t,\\
 \psi\ket0&\longmapsto
 \cos\theta\,\psi\ket0-\ii\sin\theta\,D_s\psi\ket1 .
 \end{aligned}
 \label{eq:pulse}
\end{equation}
Here the packet may include a profile wavefunction. With probabilities taken in its incoming law we obtain
\begin{equation}
 p_d(\theta)=\cos^2\theta\,\Pr(aL(x)I\leq d)
       +\sin^2\theta\,\Pr(aL(x+s)I\leq d).
 \label{eq:shiftprob}
\end{equation}
Above the weighted average of the two within-channel variances of $L$ there is an additional variance $\sin^2\theta\cos^2\theta\,(\mathbb E[L(x+s)-L(x)])^2$. This term survives for sharp incidence, even though no gravitational radiation traverses the cone. The boost overlap of the excited channel involves $\mathbb E\exp(\ii\eta[L(x+s)-L(x)]/\lambda)$, including the incident phase.

For a real boost, inserting $P_d$ changes a matrix element between $u,v$ by at most $\norm{(1-P_d)u}\norm{(1-P_d)v}$ since $[P_d,B_\eta]=0$. A Hamiltonian need not commute with the same projection. On its range, for bounded time independent $\widehat H$,
\begin{equation}
 P_d e^{-\ii t\widehat H/\hbar}P_d-
 e^{-\ii tP_d\widehat H P_d/\hbar}\big|_{\cH_{\cD}}
 =-\frac{t^2}{2\hbar^2}P_d\widehat H(1-P_d)\widehat H P_d+O(t^3).
 \label{eq:leak}
\end{equation}
For \eqref{eq:generator} with coefficients decomposable in the profile, probability obeys a continuity equation in $x$. Writing $x_d=x(d/(aI(X)))$ and using $H_x^1$ data, it yields
\begin{equation}
 \partial_t\norm{P_d\Psi}^2
 =-\int_{|x_d|<\infty}
 \ip{\Psi(x_d,X)}{A_v(x_d,X)\Psi(x_d,X)}_{\sh}\,\dd\nu(X).
 \label{eq:fluxquant}
\end{equation}
For example, $A_v=(d-T)A_0(x,X)$ with regular bounded coefficients has zero current at the cut for both forward and reverse propagation, so this subspace reduces the evolution. The final selection in \eqref{eq:shiftprob} imposes no such restriction on the drive.

\subsection{Reflection, regulated traces and the boundary energy test}

Reflection of the history reverses the order of its insertions, conjugates the endpoint phases and takes the adjoint of the projected operators. In \eqref{eq:uncut} continuation of the boost to $\ii\pi$ weights a transition by $e^{-\pi\Delta L/\lambda}$. A shear insertion in higher dimensions carries additional information about the reversal of its tangent. In view of \eqref{eq:noshear}, the continuation of an independent boundary operator here has to be specified through its own transformation law. We work out the response of the shift in \eqref{eq:pairprobe} for a regular wave packet.

For a finite rank $P$ vectorize $\sqrt{w(\hat s)}P$ in $\cH_{\cD}\otimes\overline{\cH_{\cD}}$ and divide by $\sqrt{\Tr(Pw)}$. Its second marginal is the transpose of $PwP/\Tr(Pw)$. Boosting the second copy and subtracting a common phase at $s_0$ gives, by $|e^{\ii u}-1|\leq |u|$,
\begin{equation}
 |\Delta_\eta\av O_P|\leq\frac{|\eta|}{\pi}\norm O
 \left(\frac{\Tr[PwP(\hat s-s_0)^2]}{\Tr(Pw)}\right)^{1/2}.
 \label{eq:probeineq}
\end{equation}
The factor of two from varying the bra and ket multiplies $L/\lambda=s/(2\pi)$. Thus the kinematic smallness of a relative boost in a narrow length band is independent of the existence of a closed trace.

Choose two allowed narrow packets $\varphi(x)$ and $\varphi(x-h)$ with disjoint supports, a common profile packet and the first two states of one shape disk. Take orthogonal spectators $i$ and call the resulting states $u_i,v_i$. Let $A=D_h W(x)\ket1\bra0$ with the window of \eqref{eq:pulse}. For the projection onto $N$ pairs, the first-copy boost changes the expectation of the observable in \eqref{eq:pairprobe} by
\begin{equation}
 \Delta_\eta\av O_P=
 \frac{\int\dd x\,|\varphi(x)|^2\sqrt{w_xw_{x+h}}\,
   [\cos(\eta\Delta L(x)/\lambda)-1]}
      {\int\dd x\,|\varphi(x)|^2(w_x+w_{x+h})},
 \quad
 \begin{aligned}
 w_x&=w(s(x)),\\
 \Delta L(x)&=L(x+h)-L(x).
 \end{aligned}
 \label{eq:packetprobe}
\end{equation}
Indeed, only the $u_i$ to $v_i$ matrix elements and their reverses contribute, and the factor of $N$ cancels. For a second-copy boost the two integrals of the square-root weight and the bracket in the numerator factorize, each with probability $|\varphi|^2\dd x$, since $P$ projects onto packets. Either prescription gives \eqref{eq:pairprobe} at sharp incidence.

Complete this orthonormal family to a basis of the regular sector. Starting from a finite initial segment, we can add an arbitrarily large number of unused pairs, or just the $u_i$ of unused pairs. The squared norm of the initial segment is bounded by its rank, while the added norm squared grows at least as $m_b$ times the added rank. Cauchy--Schwarz then bounds the normalized cross terms by a quantity tending to zero. At each stage also include the next element of the completed basis. By choosing the added rank sufficiently large at each stage we obtain increasing exhaustions whose responses tend respectively to \eqref{eq:packetprobe} and to zero. The ambiguity concerns the closed normalized contraction. The vector amplitude \eqref{eq:uncut} has no ordering ambiguity of this kind.

A resolved closure for which all intermediate sums converge helps isolate the source of the entropy. For a single shape disk take a common allowed length and profile packet $\chi$ and weight the incident columns of $C$ by $e^{-tl/2}$, $t>0$, leaving the other shape modes in fixed vectors. Orthogonality of the columns follows because the boost acts trivially on the disk. With $A_\chi=\ip\chi{e^{-\hat s}\chi}$ the replicas and entropy are
\begin{equation}
 Z_n(t)=\frac{A_\chi^n}{1-e^{-nt}},\qquad
 \frac{Z_n(t)}{Z_1(t)^n}=\frac{(1-e^{-t})^n}{1-e^{-nt}},\qquad
 S(t)=-\log(1-e^{-t})+\frac{t}{e^t-1}.
 \label{eq:resolved}
\end{equation}
In particular $S(t)=1-\log t+O(t^2)$ as $t\downarrow0$. This logarithm is set by the preparation, and even the fluctuations of the common length packet cancel in the normalized ratio. Explicitly, let the length probability be a Gaussian of center $L_c$ and variance $\sigma_L^2$ restricted to an allowed interval, and let $P(m)$ denote the mass assigned to this interval by the unrestricted Gaussian of mean $m$ and the same variance. Completing the square with $\ell_G=4\GN\hbar$ gives
\begin{equation}
 \log A_\chi=-\frac{L_c}{\ell_G}+\frac{\sigma_L^2}{2\ell_G^2}
       +\log\frac{P(L_c-\sigma_L^2/\ell_G)}{P(L_c)} .
 \label{eq:packetnormal}
\end{equation}
The second cumulant is visible in the open overlap although it has disappeared from $S(t)$.

For an unfiltered closure even compact spectral smearing need not help. Choose a smooth compactly supported function equal to one on the bounded spectrum of $cL$ on $\cH_{\cD}$. Its insertion leaves the identity unchanged. A finite cyclic positive functional of nonzero mass on $\cB(\cH_{\cD})$ cannot extend this trace, since two isometries onto complementary copies of the infinite dimensional space would give $\tau(\one)=2\tau(\one)$. The same obstruction applies to a KMS state at inverse temperature one for the bounded inner dynamics $\alpha_t(B)=e^{\ii t\hat s}B e^{-\ii t\hat s}$ on this full factor. All elements are analytic, and the KMS identity would turn $\omega(e^{\hat s}B)/\omega(e^{\hat s})$ into a tracial state. Positivity follows by moving $e^{\hat s/2}$ across the expectation and cyclicity by applying the identity to $e^{\hat s}A,B$.

Finally we can test the additional hypothesis needed for a boundary energy argument using a disconnected experiment. Let $E_I$ be a length spectral projection and choose a unit vector $\chi$ with $p=\ip\chi{E_I\chi}\in(0,1)$. In the two normalized directions $E_I\chi$ and $(1-E_I)\chi$ the diagonal entries of the Hermitian part of $\ket\chi\bra\chi(E_I-p)$ are $p(1-p)$ and $-p(1-p)$. For a boundary basis $\{e_i\}$ the disconnected contraction with $W_\beta$ of \eqref{eq:boundaryenergy} therefore contains the terms
\begin{equation}
 +p(1-p)\ip{e_i}{W_\beta e_i},\qquad
 -p(1-p)\ip{e_i}{W_\beta e_i}.
 \label{eq:disconnect}
\end{equation}
Summing each pair first gives zero, irrespective of the boundary density of states. Requiring convergence over arbitrary finite subsets allows us to retain just the positive entries and forces $\sum_i\ip{e_i}{W_\beta e_i}<\infty$. This implication requires no discrete diamond length. It uses precisely the freedom to close both external factors with an unconditionally convergent sum, which was absent when the two incident vectors were held fixed in \eqref{eq:uncut}.

To see what the extra hypothesis would buy us, suppose that $W_\beta$ is indeed trace class and that the boundary algebra contains the spectral projections of $H_\partial$. The bounded energy windows in \eqref{eq:boundaryenergy} then have finite rank. In a nonempty sector the lowest eigenvalue exists, and the algebra restricted to its eigenspace contains a minimal nonzero projection $P_0$. Choose a unit vector $\Omega_0$ in its range. Since $P_0 A P_0$ is a scalar multiple of $P_0$ for every boundary observable $A$, $P_0$ has rank one on the cyclic sector of $\Omega_0$. On that sector we obtain
\begin{equation}
 A P_0 B^\dagger=\ket{A\Omega_0}\bra{B\Omega_0}.
 \label{eq:boundaryfactor}
\end{equation}
The weak closure contains the full factor on this sector. The argument uses the availability of the ground state projection and the finite multiplicity established by the thermal trace.

A half-cylinder with this boundary Hamiltonian prepares a normalizable pair of states because $W_\beta^{1/2}$ is Hilbert--Schmidt. For a single asymptotic oscillator of positive frequency $\omega$ in the perturbative character, the normalized coefficients of $\ket{n,\bar n}$ are $\sqrt{1-e^{-\beta\omega}}\,e^{-n\beta\omega/2}$. The two annihilation operators therefore have correlation
\begin{equation}
 \av{a_L a_R}=(1-e^{-\beta\omega})\sum_{n\geq1}
 n e^{-(2n-1)\beta\omega/2}=\frac1{2\sinh(\beta\omega/2)} .
 \label{eq:oscillator}
\end{equation}
For a rotating ensemble $\omega$ is the frequency relative to the thermal generator. Comparing this sum with \eqref{eq:entangled}, we see exactly where the suppression with increasing excitation enters. In \eqref{eq:oscillator} it is supplied by the energy of an asymptotic mode, whereas for the disk it was supplied by the preparation of the two ends. A boost of the common rim, whose charge is the same on every member of \eqref{eq:sequence} at fixed length, cannot supply that suppression.

\clearpage
\IfFileExists{JHEP.bst}{\bibliographystyle{JHEP}}{\bibliographystyle{gravity}}
\bibliography{references}

\end{document}